\documentclass[letterpaper]{article}
\usepackage[T1]{fontenc}
\usepackage[utf8]{inputenc}
\usepackage{lmodern}
\usepackage{arxiv}
\usepackage{indentfirst}
\usepackage{amsmath,amssymb,mathtools,amsthm}
\usepackage{microtype}
\usepackage{graphicx,booktabs,array,longtable,calc}
\usepackage{float,placeins,caption,subcaption}
\usepackage{algorithm,algpseudocode}
\usepackage{xcolor}
\usepackage{xurl}
\usepackage{hyperref}
\usepackage{bookmark}
\definecolor{linkblue}{HTML}{184F83}
\hypersetup{
  pdftitle={Robust Cross-Validation for Regression under Covariate Perturbations},
  pdfauthor={Deqi Zheng; Xiaoyang Xu; Yuhong Yang},
  pdfkeywords={robust cross-validation; covariate perturbation; model selection; oracle inequality; robust regression; adversarial robustness},
  colorlinks=true,allcolors=linkblue}
\renewcommand{\shorttitle}{\small Robust Cross-Validation under Covariate Perturbations}
\renewcommand{\headeright}{Preprint}
\renewcommand{\undertitle}{Preprint}
\allowdisplaybreaks
\usepackage[
  backend=biber,
  style=authoryear,
  giveninits=true,
  maxcitenames=3,
  mincitenames=1,
  maxbibnames=99,
  uniquename=false
]{biblatex}
\defbibfilter{supplementonly}{segment=1 and not segment=0}

\AtEveryBibitem{%
  \ifentrytype{misc}
    {}
    {\clearfield{doi}\clearfield{url}}%
}

\newtheorem{definition}{Definition}
\newtheorem{lemma}{Lemma}
\newtheorem{theorem}{Theorem}

\newtheorem{proposition}{Proposition}
\newtheorem{example}{Example}
\newtheorem{assumption}{Assumption}
\newtheorem{corollary}{Corollary}

\title{Robust Cross-Validation for Regression\\under Covariate Perturbations}
\author{Deqi Zheng\textsuperscript{1}\thanks{Deqi Zheng and Xiaoyang Xu contributed equally to this work.}
  \qquad Xiaoyang Xu\textsuperscript{1}\footnotemark[1]
  \qquad Yuhong Yang\textsuperscript{2}\thanks{Corresponding author. Email: \href{mailto:yyangsc@mail.tsinghua.edu.cn}{yyangsc@mail.tsinghua.edu.cn}.}\\[.55em]
  \textsuperscript{1}Qiuzhen College, Tsinghua University\\[.15em]
  \textsuperscript{2}Yau Mathematical Sciences Center, Tsinghua University\\[.15em]
  Beijing 100084, China}
\date{}
\begin{document}
\maketitle

\begin{abstract}
\hspace*{1.5em}%
In sensor monitoring, cybersecurity, and artificial intelligence, covariate
perturbations from measurement noise or deliberate manipulation can severely
degrade regression predictions. Ordinary cross-validation evaluates models
only on clean data and can select procedures whose risk deteriorates sharply
under perturbation. Yet despite extensive work on robust estimation and
weighted cross-validation, model selection under covariate perturbations
remains largely unexplored, because perturbations alter the target risk and,
in adversarial settings, entangle validation noise with worst-case
evaluation. We establish a unified cross-validation framework for stochastic
and adversarial perturbations. In the stochastic regime, perturbing
validation covariates yields stochastic robust cross-validation (SRCV),
achieving selection consistency and oracle inequalities for growing candidate
families. In the adversarial regime, two direct error-law-free criteria
(worst-case and endpoint-averaged validation) satisfy sharp risk bounds via a
center--radius error decomposition, yet can be inconsistent. Incorporating
error-law corrections yields aligned adversarial cross-validation (AACV),
restoring pairwise consistency and growing-family oracle bounds. We also
construct finite-sample certificates for adversarial risk differences and prove
a sharp certification threshold under variance uncertainty in a two-candidate
model. Nested-linear and power-plant studies illustrate robust selection,
misspecification effects, and certification boundaries.
\end{abstract}


\section{Introduction}
Cross-validation (CV) \parencite{Stone1974,Geisser1975} is a standard tool
for assessing out-of-sample predictive performance and selecting among
competing prediction procedures. Early
theory connected leave-one-out CV to AIC \parencite{Stone1977,Akaike1974}
and showed that the training--validation split governs linear model
selection consistency \parencite{Shao1993}. Subsequent work extended
selection consistency to general parametric and nonparametric comparisons
\parencite{Yang2007}, established oracle inequalities for multi-fold CV
over candidate estimators \parencite{VanDerVaartDudoitVanDerLaan2006}, and
clarified how data-splitting choices balance estimation accuracy against
validation power \parencite{ZhangYang2015,ZhanYang2022}; see
\textcite{ArlotCelisse2010} and \textcite{Lei2025} for surveys of CV
methodology and stability-based theory.

Across these settings, valid procedure selection requires the population
target of the validation criterion to match the prediction risk of
interest. When future covariates are subject to perturbation, however, this
correspondence breaks down: a procedure with the smallest unperturbed
prediction risk can perform substantially worse under covariate
perturbation. Such covariate perturbations are pervasive in practice. In
environmental and industrial monitoring, instruments and sensors suffer
calibration drift or acquisition noise
\parencite{SpinelleGerbolesVillaniAleixandreBonavitacola2015}; in
cybersecurity and modern artificial intelligence, prediction systems face
false-data injection and deliberate adversarial manipulation
\parencite{MoGaroneCasavolaSinopoli2010,GoodfellowShlensSzegedy2015}. In
such regression tasks, the target remains the true regression mean at the
unperturbed covariates, while each candidate predictor is evaluated on
perturbed inputs: performance is either averaged over a specifiable random
perturbation distribution (connecting to measurement-error theory
\parencite{CarrollRuppertStefanskiCrainiceanu2006}) or evaluated under the
worst admissible perturbation (connecting to distributionally robust
optimization and adversarial regression
\parencite{SinhaNamkoongDuchi2018,XingZhangCheng2021,PengYang2024,PengYang2025}).
Much of this work studies the construction and risk of robust predictors.
For a two-stage linear regression procedure, \textcite{Xing2023GeneratedData}
uses an approximation to noisy adversarial leave-one-out validation to tune
the first-stage ridge penalty. Existing CV modifications for
nonstandard risks, such as targeted CV \parencite{ZhangDingYang2023} and
importance-weighted CV \parencite{SugiyamaKrauledatMuller2007}, reweight
observations for a shifted marginal distribution and cannot accommodate
perturbations between each prediction input and its target response. Developing a general framework for comparing regression procedures by cross-validation under covariate perturbations remains an open problem.

To address this problem, we develop robust cross-validation criteria
for both stochastic and adversarial covariate perturbations. In the
stochastic regime, applying the target perturbation law to validation
covariates yields stochastic robust cross-validation (SRCV). Its population
target matches the squared stochastic robust risk up to
candidate-independent noise, so SRCV achieves pairwise selection
consistency under suitable data splitting and satisfies oracle inequalities
for growing candidate families.

Adversarial perturbations pose a much harder challenge. The natural
analogue, direct adversarial cross-validation (DACV), scores each candidate
by its worst squared validation residual over admissible perturbations.
In the nested linear example of Section~\ref{subsec:nested_dacv_example},
response noise reverses the ranking over a range of perturbation radii.
At each such radius, DACV selects the higher-risk reduced model with
probability tending to one. To analyze this mismatch, we introduce a center--radius decomposition of
each candidate's prediction range, splitting squared adversarial risk into
a prediction-radius term, a center-error term, and their interaction. This
decomposition bounds DACV's excess risk when noise is small or an oracle
is insensitive to perturbations. Endpoint-averaged adversarial
cross-validation (EACV) omits the interaction and has a sharp factor-two
risk bound, though large center errors can reverse its ranking. Given error-law
information, aligned adversarial cross-validation (AACV) estimates the interaction, achieving pairwise consistency under risk-scale
bias and variance control and growing-family oracle bounds under an
additional conditional tail requirement.

Can finite validation data \emph{certify} that a selected procedure
outperforms its rivals? Pointwise selection consistency alone provides no
such guarantee. Related work quantifies uncertainty in model choice
\parencite{HansenLundeNason2011}, variable selection
\parencite{FerrariYang2015,LiLuoFerrariHuQin2019}, and CV estimates
\parencite{BayleBayleJansonMackey2020,BatesHastieTibshirani2024,Lei2025}.
Our simultaneous bounds account for the latent center--radius interaction
and can certify unique optimality or bound the excess adversarial risk of
a data-selected candidate. In a two-candidate example, a confidence-set
argument \parencite{RobinsVanDerVaart2006} yields a sharp threshold on
the risk gap under variance uncertainty. Below this threshold, any
uniformly valid rule certifies the better fit at the benchmark law with
probability at most its error level.

In nested linear simulations, only the full model uses the perturbed
covariate. When this model is correctly specified, SRCV tracks the switch
to the reduced model near \(r=\sqrt3\). EACV and AACV track the adversarial
switch near \(r=1\), while DACV switches too early. At \(r=0.95\), certificates
remain inconclusive even when selection accuracy exceeds \(98\%\).
Under a shared omitted covariate, DACV and EACV each fail on one side of the
switch, whereas reciprocal-transform AACV (unlike a shrinking local quadratic
approximation) recovers the optimal fit on both sides. In a power-plant case
study of six linear and nonlinear procedures, SRCV tracks a radius-driven
shift missed by ordinary CV, while under adversarial perturbations the
criteria disagree across radii and certification rules out the linear models
at large radii without separating the surviving nonlinear models.

Section~\ref{sec:rcv_criteria} defines the robust risks and their direct validation
scores, and Section~\ref{sec:assumptions} establishes consistency and oracle
bounds for SRCV. Section~\ref{sec:direct_adv_inconsistency} explains why DACV
can reverse risk rankings and introduces EACV. Section~\ref{sec:main-results}
develops error-law corrections for AACV. Section~\ref{sec:certification} gives
finite-sample risk certificates and their limits. Section~\ref{sec:rcv_guidelines}
guides the choice of criterion and data split, Section~\ref{sec:simulations} reports simulations
and a power-plant study, and Section~\ref{sec:discussion} discusses extensions.

\section{Direct Robust CV: SRCV and DACV}
\label{sec:rcv_criteria}

\subsection{Robust Losses}

Let \((X,Y)\in\mathbb R^d\times\mathbb R\), and let
\(\mathcal D_n=\{(X_i,Y_i)\}_{i=1}^n\) be an i.i.d.\ sample. Write \(P_X\)
for the marginal law of \(X\), and let
\(f(x)=\mathbb E(Y\mid X=x)\) be a measurable version that is finite
\(P_X\)-almost surely. With \(\xi=Y-f(X)\), we have
\(Y_i=f(X_i)+\xi_i\) and \(\mathbb E(\xi_i\mid X_i)=0\).

A perturbation
correspondence \(A:\mathbb R^d\to2^{\mathbb R^d}\) assigns to each \(x\) its
admissible perturbed inputs, with \(x\in A(x)\).
Examples include norm balls \(A(x)=\{x':\|x'-x\|_p\le r\}\),
with \(p=2\) or \(p=\infty\)
\parencite{GoodfellowShlensSzegedy2015,Madry2018,CarliniWagner2017},
and coordinatewise boxes
\(A(x)=\prod_{j=1}^d[x_j-\delta_j,x_j+\delta_j]\), with \(\delta_j\ge0\)
\parencite{SpinelleGerbolesVillaniAleixandreBonavitacola2015,MoGaroneCasavolaSinopoli2010}.
Setting \(\delta_j=0\) leaves coordinate \(j\) unchanged.
Perturbations affect only the predictor's input; the target remains
\(f(X)\).

\begin{definition}[Robust \(L_{R,p,q}\) loss]
\label{def:robust_loss}
Let \(\hat f_m\) be an estimator constructed from a training sample
\(\mathcal D_m\), and let \(X\sim P_X\) be a fresh test covariate independent
of \(\mathcal D_m\). When \(1\le p<\infty\), let \(X'\mid X=x\) be drawn from
the specified perturbation law supported on \(A(x)\). Define
\begingroup
\small
\renewcommand{\arraystretch}{0.72}
\begin{equation*}
L_{R,p,q}(\hat f_m,f)\triangleq
\begin{cases}
\left\{
\mathbb E_{X}\left[
\left\{
\mathbb E_{X'}
\left(|f(X)-\hat f_m(X')|^p\mid X,\mathcal{D}_m\right)
\right\}^{q/p}
\right]
\right\}^{1/q},
& 1\le p,q<\infty,\\[0.35em]
\left\{
\mathbb E_{X}\left[
\sup_{x'\in A(X)} |f(X)-\hat f_m(x')|^q
\right]
\right\}^{1/q},
& p=\infty,\;1\le q<\infty,\\[0.35em]
\operatorname*{ess\,sup}_{x\sim P_X}
\left\{
\mathbb E_{X'}
\left(|f(x)-\hat f_m(X')|^p\mid X=x,\mathcal{D}_m\right)
\right\}^{1/p},
& 1\le p<\infty,\;q=\infty,\\[0.35em]
\operatorname*{ess\,sup}_{x\sim P_X}\sup_{x'\in A(x)}
|f(x)-\hat f_m(x')|,
& p=\infty,\;q=\infty.
\end{cases}
\end{equation*}
\endgroup
Throughout, we assume that the fitted predictors and pointwise worst-case losses
are jointly measurable in their arguments, including the training sample.
\end{definition}

The inner index \(p\) aggregates error over perturbations: finite \(p\)
corresponds to stochastic averaging, whereas \(p=\infty\) gives the
worst-case error. The outer index \(q\) aggregates over clean test covariates.
For finite \(q\), taking \(A(x)=\{x\}\) recovers ordinary \(L_q(P_X)\)
prediction error. Our selection targets are \(L_{R,2,2}(\hat f_m,f)\) and
\(L_{R,\infty,2}(\hat f_m,f)\).

\subsection{Direct Validation Criteria}

Partition the sample into a training set \(\mathcal D_t\) and a validation set
\(\mathcal D_v\), with \(\mathcal D_n=\mathcal D_t\cup\mathcal D_v\),
\(|\mathcal D_t|=n_1\), \(|\mathcal D_v|=n_2\), and \(n_1+n_2=n\).
The split is fixed in advance or randomized independently of the observations.
For notational convenience, index the split as
\(\mathcal D_t=\{(X_i,Y_i):1\le i\le n_1\}\) and
\(\mathcal D_v=\{(X_i,Y_i):n_1+1\le i\le n\}\).
Let \(\mathcal A_1,\dots,\mathcal A_{K_n}\) be the candidate procedures.
For each \(k=1,\dots,K_n\), let
\(\hat f_{n_1,k}(x)=\hat f_k(x;\mathcal D_t)\) denote the estimator fitted on
the training sample \(\mathcal D_t\) by procedure \(\mathcal A_{k}\). Define
the squared stochastic and adversarial robust losses by
\(R_{n_1,k}^{SR}\triangleq L_{R,2,2}^2(\hat f_{n_1,k},f)\) and
\(R_{n_1,k}^{A}\triangleq L_{R,\infty,2}^2(\hat f_{n_1,k},f)\).
We define two direct CV criteria for stochastic and adversarial perturbations.

\medskip
\noindent\textbf{Stochastic Robust Cross-Validation (SRCV).}
Given the validation covariates, draw \(X_i'\) independently from the
specified perturbation law conditional on \(X_i\), using auxiliary
randomness independent of the sample responses. Use the same draws across
candidates. We define the SRCV score by
\begin{equation}
CV_{n_1,n_2}^{SR}(k)
=
\sum_{i=n_1+1}^n\bigl(Y_i-\hat f_{n_1,k}(X_i')\bigr)^2,
\qquad k=1,\dots,K_n,
\label{eq:cv_sr}
\end{equation}
and select
\(
\hat k_{n_1,n_2}^{SR}
\in
\operatorname*{arg\,min}_{1\le k\le K_n}CV_{n_1,n_2}^{SR}(k).
\)

\medskip
\noindent\textbf{Direct Adversarial Cross-Validation (DACV).}
DACV uses the worst-case squared residual at each validation observation:
\begin{equation}
CV_{n_1,n_2}^{A,D}(k)
=
\sum_{i=n_1+1}^n\sup_{x'\in A(X_i)}
\bigl(Y_i-\hat f_{n_1,k}(x')\bigr)^2,
\qquad k=1,\dots,K_n,
\label{eq:cv_adv_direct}
\end{equation}
with selector
\(
\hat k_{n_1,n_2}^{A,D}
\in
\operatorname*{arg\,min}_{1\le k\le K_n}CV_{n_1,n_2}^{A,D}(k).
\)

We next establish selection consistency and an oracle inequality for SRCV.

\section{Consistency and Oracle Inequalities for SRCV}
\label{sec:assumptions}

\subsection{Pairwise Consistency}

For \(K_n=2\), we adapt the comparison framework of \textcite{Yang2007} to
the stochastic robust loss \(L_{R,2,2}\).

\begin{definition}[Asymptotic superiority]
\label{def:asymptotic_superiority}
Let \(L(\hat f,f)\) be a target loss. Procedure \(\mathcal A_1\) is
asymptotically better than \(\mathcal A_2\) under \(L\) if, for every
\(0<\varepsilon<1\), there exists \(c_\varepsilon>0\) such that, for all
sufficiently large \(n\),
\(
\mathbb P\!\left(
L(\hat f_{n,2},f)\ge (1+c_\varepsilon)L(\hat f_{n,1},f)
\right)\ge 1-\varepsilon.
\)
\end{definition}

When the two losses have the same rate, a smaller leading constant can
make \(\mathcal A_1\) asymptotically better.

\begin{definition}[Exact rate]
\label{def:exact_rate}
For a deterministic sequence \(a_n>0\), a nonnegative random sequence
\(Z_n\) has exact order \(a_n\) in probability (\(Z_n\asymp_p a_n\)) if
\(Z_n=O_p(a_n)\) and for every \(0<\varepsilon<1\) there exists
\(d_\varepsilon>0\) such that
\(\mathbb P(Z_n\ge d_\varepsilon a_n)\ge 1-\varepsilon\)
for all sufficiently large \(n\).
\end{definition}
In particular, the robust loss can be of constant order (\(a_m\asymp1\))
when fixed perturbations induce irreducible error.

\begin{assumption}[Noise moments]
\label{ass:validation_noise}
There exists a constant \(\bar\sigma^2<\infty\) such that
\(\mathbb E(\xi_i\mid X_i)=0\) and
\(\mathbb E(\xi_i^2\mid X_i)\le\bar\sigma^2\) almost surely for all
\(i=1,\ldots,n\).
\end{assumption}

\begin{assumption}[Uniform boundedness over candidate procedures]
\label{ass:uniform_envelope}
There exists a deterministic sequence \(B_m>0\) such that
\(\mathbb P\bigl(\max_{1\le k\le K_n}L_{R,\infty,\infty}(\hat f_{n_1,k},f)\le B_{n_1}\bigr)\to 1\).
\end{assumption}

The envelope \(B_{n_1}\) may grow with the training sample size.

\begin{assumption}[Ordering and rates in the stochastic regime]
\label{ass:stochastic_rates}
Procedure \(\mathcal A_1\) is asymptotically better than \(\mathcal A_2\)
under \(L_{R,2,2}(\hat f,f)\). In addition, for deterministic positive
sequences \(p_m^{SR}\) and \(q_m^{SR}\), as \(m\to\infty\),
\(L_{R,2,2}(\hat f_{m,1},f)\asymp_p p_m^{SR}\) and
\(L_{R,2,2}(\hat f_{m,2},f)\asymp_p q_m^{SR}\).
\end{assumption}

\begin{assumption}[Uniform stochastic moment control]
\label{ass:stochastic_moments}
There exists a deterministic sequence \(\Lambda_m^{SR}>0\) such that
\(
\mathbb P\!\left(
L_{R,4,4}(\hat f_{n_1,k},f)
\le \Lambda_{n_1}^{SR} L_{R,2,2}(\hat f_{n_1,k},f)
\;\text{for all }1\le k\le K_n
\right)\to 1.
\)
\end{assumption}

Assumption~\ref{ass:stochastic_moments} controls the variance of
\(\{f(X)-\hat f_{n_1,k}(X')\}^2\) over the joint law of \((X,X')\).
Conditional on the training sample, the difference between the two average
SRCV scores is unbiased for the difference in squared stochastic robust losses.

\begin{theorem}[Consistency of SRCV]
\label{thm:sr_consistency_main}
Let \(K_n=2\). Under Assumptions~\ref{ass:validation_noise}--\ref{ass:stochastic_moments}, if
\begin{equation}
n_1, n_2\to\infty,\qquad
n_2\bigl(\Lambda_{n_1}^{SR}\bigr)^{-4}\to\infty,\qquad
\frac{\sqrt{n_2}\,\max\{p_{n_1}^{SR},q_{n_1}^{SR}\}}{1+B_{n_1}}\to\infty,
\label{eq:split_sr_main}
\end{equation}
then \(\mathbb P(\hat k_{n_1,n_2}^{SR}=1)\to 1\).
\end{theorem}

For a fixed finite family, SRCV consistently selects \(\mathcal A_1\) if
the theorem's conditions hold for every pair \((\mathcal A_1,\mathcal A_k)\)
with \(k>1\).

\subsection{Oracle Inequality for SRCV}
\label{sec:oracle_stochastic}

For a possibly growing family of fitted candidates, we bound the excess
stochastic robust risk of the SRCV selector. The maximum deviation of the
centered scores from their target risks is
\[
\epsilon_{n_1,n_2}^{SR}
:=\max_{1\le k\le K_n}
\left|\frac{CV_{n_1,n_2}^{SR}(k)-\sum_{i=n_1+1}^{n}\xi_i^2}{n_2}
-R_{n_1,k}^{SR}\right|.
\]
The squared noise term is common to all candidates, so centering preserves
the minimizer. For uniform concentration, we strengthen
Assumption~\ref{ass:validation_noise} to conditional sub-Gaussianity.

\begin{assumption}[Conditional sub-Gaussian noise]
\label{ass:sg_validation_noise_oracle}
There exists \(\sigma>0\) such that for every \(t\in\mathbb R\),
\(\mathbb E\{\exp(t\xi)\mid X\}\le\exp(\sigma^2t^2/2)\) almost surely.
\end{assumption}

\begin{theorem}[Oracle inequality for SRCV]
\label{thm:oracle_stochastic_main}
\label{prop:uniform_stochastic_main}
Under Assumptions~\ref{ass:uniform_envelope}, \ref{ass:stochastic_moments},
and~\ref{ass:sg_validation_noise_oracle}, let
\(U_{n_1}^{SR}\) be a deterministic positive sequence satisfying
\(
\mathbb P\!\left(
\max_{1\le k\le K_n}
L_{R,2,2}(\hat f_{n_1,k},f)
\le U_{n_1}^{SR}
\right)\to 1.
\)
Bounding the \(K_n\) validation averages simultaneously introduces the
factor \(\ell_n:=\sqrt{\log(2K_n)/n_2}\). Define
\(
\omega_n^{SR}:=(\Lambda_{n_1}^{SR}U_{n_1}^{SR})^2\ell_n+B_{n_1}^2\ell_n^2+\sigma\ell_n\left\{U_{n_1}^{SR}\bigl(1+\Lambda_{n_1}^{SR}\sqrt{\ell_n}\bigr)
+B_{n_1}\ell_n\right\}.
\)
Then:
\begin{enumerate}\setlength{\itemsep}{0pt}\setlength{\parskip}{0pt}\setlength{\topsep}{2pt}\setlength{\partopsep}{0pt}
\item\label{item:oracle-srcv-concentration}
\(\epsilon_{n_1,n_2}^{SR}=O_p(\omega_n^{SR}).\)
\item\label{item:oracle-srcv-comparison}
For every validation sample,
\(
R_{n_1,\hat k_{n_1,n_2}^{SR}}^{SR}
\le
\min_{1\le k\le K_n}R_{n_1,k}^{SR}
+
2\epsilon_{n_1,n_2}^{SR}.
\)
\item\label{item:oracle-srcv-rate}
Consequently,
\(
R_{n_1,\hat k_{n_1,n_2}^{SR}}^{SR}
\le
\min_{1\le k\le K_n}R_{n_1,k}^{SR}
+
O_p(\omega_n^{SR}).
\)
\end{enumerate}
\end{theorem}

The first two terms in \(\omega_n^{SR}\) arise from fluctuations in squared
prediction error. The term proportional to \(\sigma\) comes from the product
of prediction error and validation noise.
Assumption~\ref{ass:uniform_envelope} permits \(U_{n_1}^{SR}=B_{n_1}\).
Specializing Theorem~\ref{thm:oracle_stochastic_main} to \(K_n=2\)
recovers the split conditions in \eqref{eq:split_sr_main} under
Assumptions~\ref{ass:uniform_envelope}--\ref{ass:sg_validation_noise_oracle}
(Supplementary Section~\ref{subsec:supp-proof-stochastic-oracle-corollary}).

We next ask whether DACV, also a direct CV method, admits analogous
guarantees under adversarial perturbations.

\section{From Direct to Center--Radius Validation}
\label{sec:direct_adv_inconsistency}

DACV appears to be well-motivated, but somewhat surprisingly, it can select a procedure with larger adversarial risk even as the
training and validation samples grow.

\subsection{Failure of DACV in Nested Linear Regression}
\label{subsec:nested_dacv_example}

Consider the Gaussian regression model
\begin{equation}
Y=\beta_1X_1+\beta_2X_2+\xi,\qquad
X=(X_1,X_2)^\top\sim N(0,I_2),\qquad
\xi\sim N(0,\sigma^2),
\label{eq:nested-linear-dgp}
\end{equation}
where \(\xi\) is independent of \(X\), \(\sigma>0\), and
\(\beta_2\ne0\). On the same training sample, fit the reduced and full
regressions by least squares without intercepts. The fitted predictors are
\(\hat f_{n_1,1}(x)=\hat\alpha_{n_1}x_1\) and
\(\hat f_{n_1,2}(x)=\hat\beta_{1,n_1}x_1+\hat\beta_{2,n_1}x_2\), respectively.
We perturb only the second coordinate, using the attack set
\(
A_r(x_1,x_2)=\{(x_1,x_2+\delta):|\delta|\le r\}.
\)
For example, a machine's energy use may depend on a reliably recorded
speed \(X_1\) and a temperature \(X_2\) measured with error of magnitude at
most \(r\).

\begin{figure}[!htb]
\centering
\includegraphics[width=0.75\linewidth]{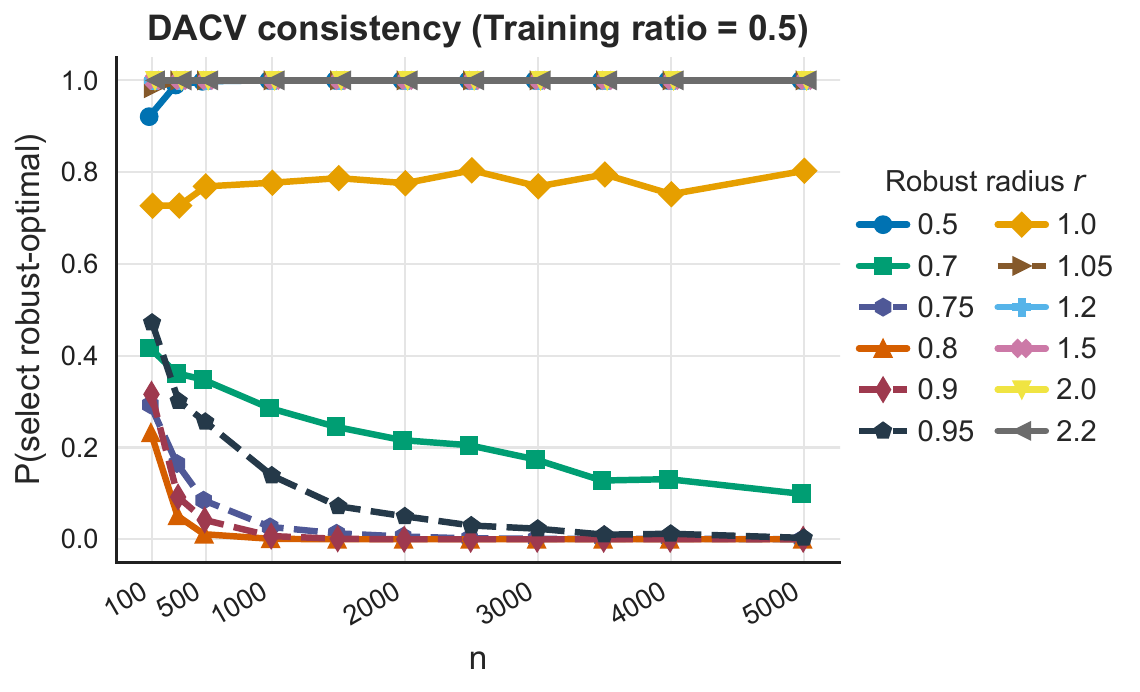}
\caption{DACV agreement with the adversarial-risk oracle over \(1{,}000\)
replications (\(n_1=n_2\)).}
\label{fig:nested-dacv-failure}
\end{figure}

By Theorem~\ref{eacv:thm:nested} in Section~\ref{subsec:illustrative_example},
the adversarial risks of the reduced and full models converge in probability
to \(\beta_2^2\) and \(\beta_2^2r^2\), respectively, for fixed \(r\) as
\(n_1\to\infty\). Thus the limiting oracle
favors the full model for \(r<1\) and the reduced model for \(r>1\). For
\((\beta_1,\beta_2,\sigma)=(1,1,0.5)\), the limiting DACV switching
radius is approximately \(0.678\). At every fixed radius between this
threshold and \(1\), DACV selects the higher-risk reduced model with
probability tending to one as both sample sizes grow
(Figure~\ref{fig:nested-dacv-failure}). This reversal occurs because
perturbing \(X_2\) leaves the reduced prediction unchanged, whereas
choosing the worst perturbation using the noisy response \(Y\) adds a
noise-dependent penalty to the full model's population score.

\subsection{Center--Radius Decomposition and EACV}
\label{subsec:eacv_definition}

For each procedure \(k\), let
\(
m_{n_1,k}^A(x)=\inf_{x'\in A(x)}\hat f_{n_1,k}(x'),\;
M_{n_1,k}^A(x)=\sup_{x'\in A(x)}\hat f_{n_1,k}(x')
\)
be its finite, measurable prediction endpoints. Their center and radius are
\[
c_{n_1,k}^A(x)=\frac{M_{n_1,k}^A(x)+m_{n_1,k}^A(x)}2,\qquad
\rho_{n_1,k}^A(x)=\frac{M_{n_1,k}^A(x)-m_{n_1,k}^A(x)}2.
\]
The center error is \(\theta_{n_1,k}^{A}=f-c_{n_1,k}^{A}\).
For fixed \(k\) and \(x\), write \(m,M,c,\rho,\theta\) for these five
quantities evaluated at \(x\). The squared worst-case error is
\begin{equation}
\sup_{x'\in A(x)}\{f(x)-\hat f_{n_1,k}(x')\}^2
=(|\theta|+\rho)^2=\theta^2+\rho^2+2\rho|\theta|.
\label{eacv:eq:target}
\end{equation}
For candidate comparison, \(\theta^2\) can be replaced by \((Y-c)^2\),
since \(\mathbb E\{(Y-c)^2\mid X=x,\mathcal D_t\}=\theta^2+\mathbb E(\xi^2\mid X=x)\)
adds the same noise variance to every candidate. By contrast,
substituting \(y\) for \(f(x)\) throughout \eqref{eacv:eq:target} yields
the DACV score \(S_{n_1,k}^{A,D}(x,y)=(|y-c|+\rho)^2\), which also
replaces \(|\theta|\) by \(|Y-c|\) in the interaction term and can
introduce candidate-dependent bias.

\medskip
\noindent\textbf{Endpoint-averaged Adversarial Cross-Validation (EACV).}
EACV omits the interaction
\(2\rho|\theta|\) and uses the score
\begin{equation}
S_{n_1,k}^{A,E}(x,y)=(y-c)^2+\rho^2
=\tfrac12\{(y-m)^2+(y-M)^2\}.
\label{eacv:eq:avg}
\end{equation}
EACV averages the two squared endpoint residuals. DACV takes their maximum.
Summing the EACV scores over the validation sample gives
\begin{equation}
CV_{n_1,n_2}^{A,E}(k)
=
\sum_{i=n_1+1}^n S_{n_1,k}^{A,E}(X_i,Y_i),
\qquad k=1,\dots,K_n.
\label{eacv:eq:eacv}
\end{equation}
Choose \(\hat k_{n_1,n_2}^{A,E}\in
\operatorname*{arg\,min}_{1\le k\le K_n}CV_{n_1,n_2}^{A,E}(k)\).
In the nested linear example of Section~\ref{subsec:nested_dacv_example},
EACV consistently selects the lower-risk full model at each fixed radius
in the interval where DACV fails (Theorem~\ref{eacv:thm:nested}).

To compare the population scores of DACV and EACV with adversarial risk, define
\begin{equation}
Q_{n_1,k}^{A}=\mathbb E_X\!\left[
\bigl(\theta_{n_1,k}^{A}\bigr)^2+\bigl(\rho_{n_1,k}^{A}\bigr)^2
\right],\qquad
\Gamma_{n_1,k}^{A}=2\mathbb E_X\!\left[\rho_{n_1,k}^{A}|\theta_{n_1,k}^{A}|\right].
\label{eacv:eq:qgamma}
\end{equation}
The DACV noise contribution is
\[
\Pi_{n_1,k}^{A}=2\mathbb E\!\left[
\rho_{n_1,k}^{A}(X)
\bigl\{|Y-c_{n_1,k}^{A}(X)|-|\theta_{n_1,k}^{A}(X)|\bigr\}
\mid\mathcal D_t\right].
\]
\begin{proposition}[Population scores and adversarial risk]
\label{eacv:prop:centers}
If Assumption~\ref{ass:validation_noise} holds and \(R_{n_1,k}^{A}<\infty\)
for every \(k\), then \(\Gamma_{n_1,k}^{A},\Pi_{n_1,k}^{A}\ge0\) and
\begin{equation}
\begin{split}
\mathbb E(S_{n_1,k}^{A,E}\mid\mathcal D_t)-\mathbb E\xi^2
&=Q_{n_1,k}^{A}=R_{n_1,k}^{A}-\Gamma_{n_1,k}^{A},\\
\mathbb E(S_{n_1,k}^{A,D}\mid\mathcal D_t)-\mathbb E\xi^2
&=T_{n_1,k}^{A}:=R_{n_1,k}^{A}+\Pi_{n_1,k}^{A}.
\end{split}
\label{eacv:eq:centers}
\end{equation}
\end{proposition}
Differences in \(\Gamma_{n_1,k}^{A}\) or \(\Pi_{n_1,k}^{A}\) across
candidates can reverse the risk ordering.

\subsection{Risk Bounds and Selection Properties for DACV and EACV}
\label{subsec:eacv_guarantees}

\paragraph*{Risk bounds.}
Write \(R_{n_1,*}^{A}=\min_{1\le k\le K_n}R_{n_1,k}^{A}\) and let
\(k^\star=k_{n_1}^{A,\star}\) denote an oracle index attaining this minimum.
For \(C\in\{D,E\}\), write \(\hat k_{n_1,n_2}^{A,C}\) for the empirical
selector. The maximum deviation of the centered validation scores from
their conditional means is
\begin{equation}
\epsilon_{n_1,n_2}^{A,C}=
\max_{1\le k\le K_n}\left|
\frac{CV_{n_1,n_2}^{A,C}(k)-\sum_{i=n_1+1}^{n}\xi_i^2}{n_2}
-\mathbb E\!\left\{S_{n_1,k}^{A,C}(X,Y)-\xi^2\mid\mathcal D_t\right\}
\right|,
\label{eacv:eq:deviation}
\end{equation}
where the conditional expectation is
\(T_{n_1,k}^{A}\) for DACV and \(Q_{n_1,k}^{A}\) for EACV.
High-probability upper bounds on \(\epsilon_{n_1,n_2}^{A,C}\) as
\(K_n\) grows are given in Supplementary Section~\ref{eacv:proof:uniform}.

\begin{proposition}[DACV risk bounds]
\label{eacv:prop:doracle}
Under the assumptions of Proposition~\ref{eacv:prop:centers}, let
\(k_{n_1}^{A,D}\in\operatorname*{arg\,min}_{k}T_{n_1,k}^{A}\). Then
\begin{equation}
R_{n_1,k_{n_1}^{A,D}}^{A}-R_{n_1,*}^{A}
\le\Pi_{n_1,k^\star}^{A}\le2\sqrt{\mathbb E(\xi^2)\,R_{n_1,*}^{A}}.
\label{eacv:eq:doracle}
\end{equation}
On every validation sample, the empirical selector has excess risk at most
\(\Pi_{n_1,k^\star}^{A}+2\epsilon_{n_1,n_2}^{A,D}\).
\end{proposition}

If \(\Pi_{n_1,k^\star}^{A}=0\) at some oracle,
every population DACV minimizer attains \(R_{n_1,*}^{A}\).

\begin{proposition}[EACV risk bounds]
\label{eacv:thm:factor}
\label{eacv:prop:oracle}
For a finite candidate family with \(R_{n_1,k}^{A}<\infty\) for all \(k\),
let \(k_{n_1}^{A,E}\in\operatorname*{arg\,min}_kQ_{n_1,k}^{A}\).
Then \(Q_{n_1,k}^{A}\le R_{n_1,k}^{A}\le2Q_{n_1,k}^{A}\) for every \(k\),
and hence
\(R_{n_1,k_{n_1}^{A,E}}^{A}\le2R_{n_1,*}^{A}\). Under Assumption~\ref{ass:validation_noise},
\begin{equation}
R_{n_1,\hat k_{n_1,n_2}^{A,E}}^{A}
\le2R_{n_1,*}^{A}+4\epsilon_{n_1,n_2}^{A,E}.
\label{eacv:eq:eoracle}
\end{equation}
\end{proposition}

\begin{theorem}[Sharp risk ratios for the population selectors]
\label{eacv:thm:ratios}
Conditional on the training sample, consider all regression problems and
noise laws satisfying the assumptions of Proposition~\ref{eacv:prop:centers}
with \(K_n\ge2\), \(R_{n_1,*}^{A}>0\), and a fixed noise-to-risk ratio
\(u=\mathbb E(\xi^2)/R_{n_1,*}^{A}\ge0\).
The worst-case risk ratios for population EACV and DACV are
\begin{equation}
\sup\frac{R_{n_1,k_{n_1}^{A,E}}^{A}}{R_{n_1,*}^{A}}=2,\qquad
\sup\frac{R_{n_1,k_{n_1}^{A,D}}^{A}}{R_{n_1,*}^{A}}=1+2\sqrt u.
\label{eacv:eq:sharp-ratios}
\end{equation}
\end{theorem}
DACV has the smaller worst-case risk ratio when \(u<1/4\), and EACV when
\(u>1/4\).

\vspace{-3mm}
\paragraph*{Selection consistency.}
With excess risk \(\Delta_{n_1,k}^{A}=R_{n_1,k}^{A}-R_{n_1,*}^{A}\), the
expected score differences relative to the oracle \(k^\star\), or
\emph{effective gaps}, are
\begin{equation}
\begin{aligned}
d_{n_1,k}^{A,E}
&=Q_{n_1,k}^{A}-Q_{n_1,k^\star}^{A}
=\Delta_{n_1,k}^{A}-(\Gamma_{n_1,k}^{A}-\Gamma_{n_1,k^\star}^{A}),\\
d_{n_1,k}^{A,D}
&=T_{n_1,k}^{A}-T_{n_1,k^\star}^{A}
=\Delta_{n_1,k}^{A}+(\Pi_{n_1,k}^{A}-\Pi_{n_1,k^\star}^{A}).
\end{aligned}
\label{eacv:eq:de-dd}
\end{equation}
Let \(V_{n_1,k,j}^{A,C}=
\operatorname{Var}(S_{n_1,k}^{A,C}-S_{n_1,j}^{A,C}\mid\mathcal D_t)\) be
the paired score variance.

\begin{theorem}[Selection Consistency of DACV and EACV]
\label{eacv:thm:gap}
Under the assumptions of Proposition~\ref{eacv:prop:centers}, fix
\(C\in\{D,E\}\) and suppose \(V_{n_1,k,j}^{A,C}<\infty\) for all \(k,j\).
Let \(E_n\) be the event that the oracle is unique and
\(d_{n_1,k}^{A,C}>0\) for every \(k\ne k^\star\).
As \(n\to\infty\), if \(\mathbb P(E_n)\to1\) and
\begin{equation}
\sum_{k\ne k^\star}
\frac{V_{n_1,k,k^\star}^{A,C}}{n_2(d_{n_1,k}^{A,C})^2}
\xrightarrow{\mathbb P}0,
\label{eacv:eq:gapcondition}
\end{equation}
where the sum is set to zero on \(E_n^c\), then
\(\mathbb P(\hat k_{n_1,n_2}^{A,C}=k^\star)\to1\).
\end{theorem}
Because the common \(\xi^2\) term cancels in the paired score difference,
the variance condition \(V_{n_1,k,j}^{A,C}<\infty\) holds under
Assumption~\ref{ass:validation_noise} and
\(L_{R,\infty,4}(\hat f_{n_1,k},f)<\infty\) for all \(k\), even without
a fourth moment of \(\xi\) (Supplementary Section~\ref{eacv:proof:variance}).

\vspace{-3mm}
\paragraph*{Selection failure.}
The next two examples show that DACV, EACV, or both can select the
higher-risk candidate. In both examples, take \(X=0\), \(f(0)=0\),
\(A(0)=[-1,1]\), and \(\xi\sim N(0,1)\); all stated selections hold with
probability tending to one as \(n_2\to\infty\).

\begin{example}[Separate failures of EACV and DACV]
\label{eacv:ex:separate}
First, take \(\hat f_{n_1,1}(z)=1\) and \(\hat f_{n_1,2}(z)=b(1+z)/2\)
with \(1<b<\sqrt2\). Then \(R_{n_1,1}^{A}=1<b^2=R_{n_1,2}^{A}\), whereas
\(Q_{n_1,2}^{A}=b^2/2<1=Q_{n_1,1}^{A}\), so EACV selects candidate~2
while DACV always selects candidate~1.

Second, take \(\hat f_{n_1,1}(z)=az\) and \(\hat f_{n_1,2}(z)=\sqrt a\)
with \(0<a<1\). Then
\(R_{n_1,1}^{A}=Q_{n_1,1}^{A}=a^2<a=R_{n_1,2}^{A}=Q_{n_1,2}^{A}\),
whereas \(T_{n_1,1}^{A}=a^2+2a\sqrt{2/\pi}>a=T_{n_1,2}^{A}\), so EACV
selects candidate~1 while DACV selects candidate~2.
\end{example}

\begin{example}[Joint failure of EACV and DACV]
\label{eacv:ex:joint}
Take \(\hat f_{n_1,1}(z)=z\) and \(\hat f_{n_1,2}(z)=3(z-1)/5\). Then
\(R_{n_1,1}^{A}=1<36/25=R_{n_1,2}^{A}\), whereas
\(Q_{n_1,2}^{A}=18/25<1=Q_{n_1,1}^{A}\) and
\(T_{n_1,2}^{A}<T_{n_1,1}^{A}\), so both DACV and EACV select
candidate~2.
\end{example}

The center--radius decomposition explains why neither DACV nor EACV is
generally consistent. The interaction \(2\rho|\theta|\) can determine the
risk ordering. EACV omits this term, while DACV replaces \(|\theta|\) with
\(|Y-c|\), and either choice can reverse the ordering.

\section{Aligned Adversarial Cross-Validation}
\label{sec:main-results}

Aligned adversarial cross-validation (AACV) adds an estimate of the
interaction in \eqref{eacv:eq:target} to the EACV score so that the
validation criterion realigns with the adversarial risk and achieves
selection consistency under controlled correction error.

\subsection{Definition and Pairwise Consistency}

For each validation observation \(i\) and candidate \(k\), write
\(c_{i,k}^A,\rho_{i,k}^A,\theta_{i,k}^A\) for the prediction center,
radius, and center error evaluated at \(X_i\). Let \(\hat\psi_{i,k}^A\)
estimate the unknown absolute center error \(|\theta_{i,k}^A|\). The
corrected score and the AACV criterion are
\begin{equation}
S_{n_1,k}^{A,\psi}(X_i,Y_i)
= S_{n_1,k}^{A,E}(X_i,Y_i)+2\rho_{i,k}^A\hat\psi_{i,k}^A,\qquad
CV_{n_1,n_2}^{A,\psi}(k)
= \sum_{i=n_1+1}^n S_{n_1,k}^{A,\psi}(X_i,Y_i),
\label{eq:cv_adv_aligned}
\end{equation}
where \(1\le k\le K_n\). Choose \(\hat k_{n_1,n_2}^{A,\psi}\in
\operatorname*{arg\,min}_{1\le k\le K_n}CV_{n_1,n_2}^{A,\psi}(k)\).
With the exact correction \(\hat\psi_{i,k}^A=|\theta_{i,k}^A|\), the
conditional mean of \(CV_{n_1,n_2}^{A,\psi}(k)/n_2\) given \(\mathcal D_t\)
is \(R_{n_1,k}^A+\mathbb E(\xi^2)\), so the population scores rank
candidates by adversarial risk.

Assumption~\ref{ass:abstract_psi} specifies the locality and accuracy required
of the correction. Section~\ref{sec:known_error_implementations} gives two
constructions for known error laws.

\begin{assumption}[Locality, bias and variance of the correction]
\label{ass:abstract_psi}
For each candidate \(k\), conditional on \(\mathcal D_t\) and all validation
covariates, the corrections \(\hat\psi_{i,k}^A\) are independent across
\(i\), and the conditional law of each correction depends on the validation
covariates only through \(X_i\). There exist deterministic sequences
\(b_n^A\ge0\) and \(v_n^A>0\) such that, with probability tending to one,
for all \(n_1+1\le i\le n\) and \(1\le k\le K_n\),
\[
\left|\mathbb E(\hat\psi_{i,k}^A\mid\mathcal D_t,X_i)-|\theta_{i,k}^A|\right|
\le b_n^A,\qquad
\operatorname{Var}(\hat\psi_{i,k}^A\mid\mathcal D_t,X_i)\le v_n^A.
\]
\end{assumption}

We next state the adversarial counterparts of
Assumptions~\ref{ass:stochastic_rates} and~\ref{ass:stochastic_moments}.

\begin{assumption}[Ordering and rates in the adversarial regime]
\label{ass:adversarial_rates}
Procedure \(\mathcal A_1\) is asymptotically better than \(\mathcal A_2\)
under \(L_{R,\infty,2}\). For deterministic positive sequences \(p_m^A\)
and \(q_m^A\), as \(m\to\infty\),
\(
L_{R,\infty,2}(\hat f_{m,1},f)\asymp_p p_m^A,\;
L_{R,\infty,2}(\hat f_{m,2},f)\asymp_p q_m^A.
\)
\end{assumption}

\begin{assumption}[Uniform adversarial moment control]
\label{ass:adversarial_moments}
There exists a deterministic sequence \(\Lambda_m^A>0\) such that
\(
\mathbb P\!\left(
L_{R,\infty,4}(\hat f_{n_1,k},f)
\le \Lambda_{n_1}^A L_{R,\infty,2}(\hat f_{n_1,k},f)
\text{ for all }1\le k\le K_n
\right)\to1.
\)
\end{assumption}

\begin{theorem}[Consistency of AACV]
\label{thm:adv_consistency_main}
Let \(K_n=2\) and write \(s_m^A:=\max\{p_m^A,q_m^A\}\).
Under Assumptions~\ref{ass:validation_noise}, \ref{ass:uniform_envelope},
and \ref{ass:abstract_psi}--\ref{ass:adversarial_moments}, if
\begin{equation}
n_1,n_2\to\infty,\qquad
n_2(\Lambda_{n_1}^A)^{-4}\to\infty,\qquad
\frac{\sqrt{n_2}\,s_{n_1}^A}{1+B_{n_1}}\to\infty,
\label{eq:split_adv_main}
\end{equation}
and \(b_n^A=o(s_{n_1}^A)\) and \(v_n^A=o\bigl(n_2(s_{n_1}^A)^2\bigr)\),
then \(\mathbb P(\hat k_{n_1,n_2}^{A,\psi}=1)\to1\).
\end{theorem}
The split conditions in \eqref{eq:split_adv_main} parallel those for
SRCV, while the rates on \(b_n^A\) and \(v_n^A\) control the bias and
variance of the radius-weighted correction.

\subsection{Known-Error Implementations for AACV}
\label{sec:known_error_implementations}

Under the envelope and tuning conditions below, both known-error
corrections satisfy Assumption~\ref{ass:abstract_psi}. Write
\(W_{i,k}^A:=Y_i-c_{i,k}^A\) for \(n_1<i\le n\) and \(k=1,2\).

\subsubsection{Bounded-Envelope Gaussian--Hermite Correction}
\label{subsec:gaussian_impl_main}

Assume that, conditionally on \((X_i,\mathcal D_t)\),
\(\xi_i\sim N(0,\sigma_i^2)\) with known
\(0<\sigma_i\le\bar\sigma<\infty\). Adapting \textcite{CaiLow2011}, we
approximate \(|u|\) on \([-B_{n_1},B_{n_1}]\) by an even polynomial and
estimate its monomials unbiasedly via Hermite polynomials, with
\(B_{n_1}\) supplied by Assumption~\ref{ass:uniform_envelope}. On
\(\mathcal E^{BE}_{n_1}:=\{\max_{k=1,2}L_{R,\infty,\infty}(\hat f_{n_1,k},f)\le B_{n_1}\}\),
we have \(|\theta^A_{i,k}|\le B_{n_1}\).

Let \(\mathcal H_m\) be the probabilists' Hermite polynomial, so
\(\mathbb E[\mathcal H_m(Z)]=\mu^m\) for \(Z\sim N(\mu,1)\), and let
\(T_j\) be the first-kind Chebyshev polynomial of degree \(j\). We use
the truncated even Chebyshev expansion of \(|u|\):
\[
G_J(u)
:=
\frac{2}{\pi}T_0(u)
+
\frac{4}{\pi}\sum_{j=1}^{J}
(-1)^{j+1}\frac{T_{2j}(u)}{4j^2-1}
=
\sum_{m=0}^{J} g_{2m}u^{2m},
\qquad u\in[-1,1].
\]
For a deterministic truncation order \(J_n\in\mathbb Z_{\ge0}\), define
the bounded-envelope Gaussian--Hermite correction by
\begin{equation}
\hat\psi^{A,BE}_{i,k}
:=
\sum_{m=0}^{J_n}
g_{2m}B_{n_1}^{1-2m}\sigma_i^{2m}
\mathcal H_{2m}\!\left(\frac{W^A_{i,k}}{\sigma_i}\right).
\label{eq:psi_gaussian_hybrid_main}
\end{equation}
For \(J\ge1\), define the variance envelope
\[
\mathfrak v_J(B)
:=
C_vB^2
\min\!\left\{
\begin{aligned}
&\exp\!\left[C_vJ+2J\log(J+1)
+2J\log\!\left(1+\frac{\bar\sigma^2}{B^2}\right)\right],\\[-3pt]
&\exp\!\left[
C_v\left(\frac{\bar\sigma^2J^4}{B^2}\right)^{1/3}
\right]-1
\end{aligned}
\right\},
\]
and set \(\mathfrak v_0(B):=0\), where \(C_v>0\) is a sufficiently large
universal constant; the first branch governs fixed or moderate
\(\bar\sigma/B\), whereas the second sharpens the bound when
\(\bar\sigma/B\) is small and vanishes as \(\bar\sigma\to0\).

\begin{proposition}[Uniform bias and variance bounds]
\label{prop:gaussian_hybrid_bounds_main}
Under the Gaussian validation-error condition above and
Assumption~\ref{ass:uniform_envelope}, the correction
\(\hat\psi^{A,BE}_{i,k}\) in \eqref{eq:psi_gaussian_hybrid_main}
satisfies, on \(\mathcal E^{BE}_{n_1}\),
\begin{align}
\max_{\substack{n_1+1\le i\le n\\ k=1,2}}
\left|
\mathbb E\!\left(\hat\psi^{A,BE}_{i,k}\mid \mathcal D_t,X_i\right)
-|\theta^A_{i,k}|
\right|
&\le
\frac{2B_{n_1}}{\pi(2J_n+1)},
\label{eq:gaussian_hybrid_bias_main}\\
\max_{\substack{n_1+1\le i\le n\\ k=1,2}}
\mathrm{Var}\!\left(\hat\psi^{A,BE}_{i,k}\mid \mathcal D_t,X_i\right)
&\le
\mathfrak v_{J_n}(B_{n_1}).
\label{eq:gaussian_hybrid_var_main}
\end{align}
\end{proposition}

\begin{corollary}[Consistency of Gaussian--Hermite AACV]
\label{thm:gaussian_known_error_main}
Assume the Gaussian validation-error condition stated above,
Assumptions~\ref{ass:uniform_envelope}, \ref{ass:adversarial_rates}, and
\ref{ass:adversarial_moments}, and the split condition
\eqref{eq:split_adv_main}. Let \(J_n\in\mathbb Z_{\ge0}\)
be deterministic and let \(\hat k^{A,BE}_{n_1,n_2}\) denote the AACV
selector using \(\hat\psi^{A,BE}_{i,k}\). If
\(B_{n_1}/(J_n+1)=o(s_{n_1}^A)\) and
\(\mathfrak v_{J_n}(B_{n_1})=o\bigl(n_2(s_{n_1}^A)^2\bigr)\),
then \(\mathbb P(\hat k^{A,BE}_{n_1,n_2}=1)\to1\).
\end{corollary}

When \(B_{n_1}\asymp1\) and \(s_{n_1}^A\asymp1\), choosing
\(J_n=\lfloor c\log n_2/\log\log n_2\rfloor\) with sufficiently small
\(c>0\) satisfies both rate conditions; for vanishing losses, \(J_n\)
must be chosen jointly with the sample split. Supplementary
Section~\ref{subsec:supp-aacv-additional-details} also discusses the
global correction of \textcite{CaiLow2011}, which does not require a
known bound on \(|\theta^A_{i,k}|\).

\subsubsection{Reciprocal Transform on a Nonvanishing Band}

Adapting Fourier deconvolution for absolute moments
\parencite{Pensky2017}, we start from the identity
\(|u|=(2/\pi)\int_0^\infty \{1-\cos(tu)\}t^{-2}\,dt\) (\(u\in\mathbb R\)).
Let \(\varphi_{\xi,i}(t):=\mathbb E(e^{\mathrm{i}t\xi_i}\mid X_i,\mathcal D_t)\)
(\(t\in\mathbb R\)) be the known measurable conditional characteristic
function of \(\xi_i\). Because
\(\mathbb E(e^{\mathrm{i}tW^A_{i,k}}\mid\mathcal D_t,X_i)
=e^{\mathrm{i}t\theta^A_{i,k}}\varphi_{\xi,i}(t)\), dividing by
\(\varphi_{\xi,i}(t)\) removes the noise factor in conditional
expectation. For deterministic \(0<t_n<T_n\) with \(t_n\downarrow0\) and
\(T_n\uparrow\infty\), define
\begin{equation}
\hat\psi^{A,TR}_{i,k}
:=
\begin{cases}
\displaystyle
\frac{2}{\pi}\int_{t_n}^{T_n}
\frac{1-\Re\!\left\{e^{\mathrm{i}tW^A_{i,k}}/\varphi_{\xi,i}(t)\right\}}{t^2}\,dt,
&\displaystyle\inf_{t\in[t_n,T_n]}|\varphi_{\xi,i}(t)|>0,\\[6pt]
0,&\text{otherwise}.
\end{cases}
\label{eq:transform_estimator_main}
\end{equation}

\begin{corollary}[Consistency of reciprocal-transform AACV]
\label{thm:transform_known_error_main}
Under Assumptions~\ref{ass:validation_noise}, \ref{ass:uniform_envelope},
\ref{ass:adversarial_rates}, and \ref{ass:adversarial_moments}, the split
condition \eqref{eq:split_adv_main}, and the known
characteristic-function setup above, let \(\hat k^{A,TR}_{n_1,n_2}\)
denote the AACV selector using \(\hat\psi^{A,TR}_{i,k}\). Suppose there
exists a deterministic positive sequence \(\kappa_n\) such that
\begin{equation}
\mathbb P(E_n^{\mathrm{band}})\to 1,\quad
E_n^{\mathrm{band}}
:=
\left\{
\inf_{\substack{n_1+1\le i\le n\\ t_n\le t\le T_n}}
|\varphi_{\xi,i}(t)|>0,
\;\;
\sup_{n_1+1\le i\le n}
\int_{t_n}^{T_n}\frac{dt}{t^2\,|\varphi_{\xi,i}(t)|}
\le \kappa_n
\right\}.
\label{eq:band_nonvanishing_main}
\end{equation}
If \(B_{n_1}^2t_n+T_n^{-1}=o(s_{n_1}^A)\) and
\(\kappa_n^2=o\bigl(n_2(s_{n_1}^A)^2\bigr)\),
then \(\mathbb P(\hat k^{A,TR}_{n_1,n_2}=1)\to1\).
\end{corollary}

Here \(B_{n_1}^2t_n+T_n^{-1}\) bounds the frequency-truncation bias on
the envelope event and \(\kappa_n^2\) controls the conditional variance
on \(E_n^{\mathrm{band}}\). The band condition covers zero-free
finite-variance laws such as Laplace, centered gamma-type, and Gaussian
errors when the cutoffs balance bias and variance. Laws with zeros on
the working band require a different zero-handling construction, such as
Laplace-transform inversion \parencite{BelomestnyGoldenshluger2021};
further examples and boundary cases are given in Supplementary
Section~\ref{subsec:supp-aacv-additional-details}.

\subsection{Oracle Inequality for AACV}
\label{sec:oracle_adversarial}

For a possibly growing candidate family, define the maximum deviation of
the centered AACV scores from their target risks by
\[
\epsilon_{n_1,n_2}^{A,\psi}
:=
\max_{1\le k\le K_n}
\left|
\frac{CV_{n_1,n_2}^{A,\psi}(k)-\sum_{i=n_1+1}^n \xi_i^2}{n_2}
-R_{n_1,k}^A
\right|.
\]
For uniform concentration, we use
Assumption~\ref{ass:sg_validation_noise_oracle} and strengthen
Assumption~\ref{ass:abstract_psi} with a conditional sub-Gaussian tail
bound on the centered corrections.

\begin{assumption}[Sub-Gaussian correction noise]
\label{ass:psi_quality}
Let
\(\widetilde\psi_{i,k}^A:=\hat\psi_{i,k}^A-\mathbb E(\hat\psi_{i,k}^A\mid \mathcal D_t,X_i)\).
With probability tending to one, simultaneously for all
\(n_1+1\le i\le n\), \(1\le k\le K_n\), and \(t\in\mathbb R\),
\(\mathbb E[\exp(t\widetilde\psi_{i,k}^A)\mid \mathcal D_t,X_i]\le\exp(v_n^A t^2/2)\),
with the sequence \(v_n^A\) of Assumption~\ref{ass:abstract_psi}.
\end{assumption}

Applied to all \(K_n\) candidates, the reciprocal-transform correction in
\eqref{eq:transform_estimator_main} is conditionally bounded on
\(E_n^{\mathrm{band}}\) and satisfies Assumption~\ref{ass:psi_quality}
with \(v_n^A=O(\kappa_n^2)\). The Gaussian--Hermite bias--variance
bounds in Proposition~\ref{prop:gaussian_hybrid_bounds_main} alone do not
verify this tail condition, because higher-degree Hermite polynomials of
Gaussian residuals have heavier-than-sub-Gaussian tails.

\begin{theorem}[Oracle inequality for AACV]
\label{thm:oracle_adversarial_main}
\label{prop:uniform_adversarial_main}
Suppose Assumptions~\ref{ass:uniform_envelope},
\ref{ass:sg_validation_noise_oracle}, \ref{ass:abstract_psi},
\ref{ass:adversarial_moments}, and \ref{ass:psi_quality} hold. Let
\(U_{n_1}^{A}\) be a deterministic positive sequence satisfying
\(
\mathbb P\bigl(
\max_{1\le k\le K_n}
L_{R,\infty,2}(\hat f_{n_1,k},f)
\le U_{n_1}^{A}
\bigr)\to 1.
\)
With \(\ell_n=\sqrt{\log(2K_n)/n_2}\), define
\(\eta_n^A:=(\Lambda_{n_1}^A)^2(U_{n_1}^{A})^2\ell_n+B_{n_1}^2\ell_n^2\)
and
\(\omega_n^A:=\eta_n^A+\bigl\{b_n^A+(\sigma+\sqrt{v_n^A})\ell_n\bigr\}\bigl((U_{n_1}^{A})^2+\eta_n^A\bigr)^{1/2}\).
Then:
\begin{enumerate}\setlength{\itemsep}{0pt}\setlength{\parskip}{0pt}\setlength{\topsep}{2pt}\setlength{\partopsep}{0pt}
\item\label{item:oracle-aacv-concentration}
\(\epsilon_{n_1,n_2}^{A,\psi}=O_p(\omega_n^A).\)
\item\label{item:oracle-aacv-comparison}
For every validation sample,
\(
R^A_{n_1,\hat k_{n_1,n_2}^{A,\psi}}
\le
\min_{1\le k\le K_n}R^A_{n_1,k}
+
2\epsilon_{n_1,n_2}^{A,\psi}.
\)
\item\label{item:oracle-aacv-rate}
Consequently,
\(
R^A_{n_1,\hat k_{n_1,n_2}^{A,\psi}}
\le
\min_{1\le k\le K_n}R^A_{n_1,k}
+
O_p(\omega_n^A).
\)
\end{enumerate}
\end{theorem}

Assumption~\ref{ass:uniform_envelope} permits \(U_{n_1}^{A}=B_{n_1}\).
In \(\omega_n^A\), \(\eta_n^A\) controls fluctuations in the empirical
average of the squared worst-case prediction error, while
\(\sigma\ell_n\), \(b_n^A\), and \(\sqrt{v_n^A}\ell_n\) reflect
validation noise, correction bias, and correction fluctuations.
Specializing Theorem~\ref{thm:oracle_adversarial_main} to \(K_n=2\)
recovers the split and correction rates of
Theorem~\ref{thm:adv_consistency_main} under
Assumptions~\ref{ass:uniform_envelope},
\ref{ass:sg_validation_noise_oracle}, and
\ref{ass:abstract_psi}--\ref{ass:psi_quality}
(Supplementary Section~\ref{subsec:supp-proof-adversarial-oracle-corollary}).

\section{Certifying Adversarial Risk Comparisons}
\label{sec:certification}

Whereas selection consistency is a pointwise asymptotic property,
certification seeks finite-sample guarantees. Formally, a certification
rule outputs either a claim about a fitted candidate (such as unique
optimality or an excess-risk bound) or abstention, and is \emph{uniformly
valid at level \(\alpha\)} over a class \(\mathcal P\) if
\(\sup_{P\in\mathcal P}\mathbb P_P(\text{false certification})\le\alpha\).

Under stochastic perturbations, this task is direct: paired SRCV score
differences are conditionally unbiased, so simultaneous confidence bounds
immediately certify a data-selected candidate
(Supplementary Proposition~\ref{cert:prop:srcv_cert}). Because the
adversarial setting is more involved, we focus this section on adversarial
risk comparisons: each risk difference splits into an unbiasedly estimable
EACV difference and a latent interaction difference, so certification also
requires bounding these interactions using explicit noise or signal
information.

\subsection{Certification from Simultaneous Confidence Bounds}
\label{subsec:energy_certificate}

Fix the training sample \(\mathcal D_t\). For each fitted candidate \(k\),
write \(c_k\) and \(\rho_k\) for its prediction center and radius, and let
\(\theta_k=f-c_k\). Averaging over a fresh covariate \(X\sim P_X\) gives the
center-error and radius energies
\(Q_k^\theta=\mathbb E_X\theta_k^2\) and \(Q_k^\rho=\mathbb E_X\rho_k^2\).
Then \(Q_k=Q_k^\theta+Q_k^\rho\) and
\(
R_k=Q_k+\Gamma_k,\;
0\leq\Gamma_k=2\mathbb E_X(\rho_k|\theta_k|)
\leq 2\sqrt{Q_k^\rho Q_k^\theta}.
\)
For an ordered pair \((k,j)\), write \(g_{k,j}^{E}=Q_j-Q_k\).

\begin{proposition}[Energy-based certification]
\label{cert:thm:cert}
Suppose \(K_n\ge2\) and \(R_{n_1,k}^{A}<\infty\) for all \(k\). Let
nonnegative upper bounds
\(Q_{n_1,n_2,k}^{A,\theta,+},Q_{n_1,n_2,k}^{A,\rho,+}\) and lower bounds
\(g_{n_1,n_2,k,j}^{A,E,-}\) satisfy
\(\mathbb P(\mathcal E_{n_1,n_2}\mid\mathcal D_t)\ge1-\alpha\)
(\(0<\alpha<1\)), where
\[
\mathcal E_{n_1,n_2}
=\bigl\{
Q_{n_1,k}^{A,\theta}\le Q_{n_1,n_2,k}^{A,\theta,+},\;
Q_{n_1,k}^{A,\rho}\le Q_{n_1,n_2,k}^{A,\rho,+},\;
g_{n_1,k,j}^{A,E}\ge g_{n_1,n_2,k,j}^{A,E,-},\;
\forall\, 1\le k,j\le K_n,\ k\ne j
\bigr\}.
\]
On \(\mathcal E_{n_1,n_2}\), simultaneously for all \(1\le k\le K_n\),
\begin{equation}
R_{n_1,k}^{A}
-\min_{1\le j\le K_n}R_{n_1,j}^{A}
\le
\bigg[
2\sqrt{
Q_{n_1,n_2,k}^{A,\rho,+}
Q_{n_1,n_2,k}^{A,\theta,+}}-\min_{j\ne k}
g_{n_1,n_2,k,j}^{A,E,-}
\bigg]_+,
\label{cert:eq:regret}
\end{equation}
and whenever
\(2\sqrt{Q_{n_1,n_2,k}^{A,\rho,+}Q_{n_1,n_2,k}^{A,\theta,+}}<\min_{j\ne k}g_{n_1,n_2,k,j}^{A,E,-}\),
candidate \(k\) is the unique adversarial-risk oracle.
\end{proposition}
By simultaneous coverage, these guarantees apply to any data-selected
candidate \(\hat k\).

For sharper pairwise inference and suboptimality detection, suppose
simultaneous confidence intervals
\([\Gamma_{n_1,n_2,k}^{A,-},\Gamma_{n_1,n_2,k}^{A,+}]\) for
\(\Gamma_{n_1,k}^{A}\) and
\([g_{n_1,n_2,k,j}^{A,E,-},g_{n_1,n_2,k,j}^{A,E,+}]\) for
\(g_{n_1,k,j}^{A,E}\) hold with probability at least \(1-\alpha\) given
\(\mathcal D_t\). On that event, for all \(k\ne j\),
\begin{equation}
R_{n_1,k}^{A}-R_{n_1,j}^{A}\in
\big[-g_{n_1,n_2,k,j}^{A,E,+}
+\Gamma_{n_1,n_2,k}^{A,-}
-\Gamma_{n_1,n_2,j}^{A,+},\; -g_{n_1,n_2,k,j}^{A,E,-}
+\Gamma_{n_1,n_2,k}^{A,+}
-\Gamma_{n_1,n_2,j}^{A,-}
\big].
\label{cert:eq:twosided}
\end{equation}
Candidate \(k\) is certified as the unique oracle if every upper
endpoint (\(j\ne k\)) in \eqref{cert:eq:twosided} is negative, and as
having excess risk above \(\varepsilon\ge0\) if some lower endpoint
exceeds \(\varepsilon\) (Supplementary
Proposition~\ref{cert:prop:twosided}).

\subsection{Construction of Simultaneous Confidence Bounds}
\label{subsec:certification_routes}

Suppose Assumptions~\ref{ass:validation_noise}
and~\ref{ass:uniform_envelope} hold with known bounds \(\bar\sigma^2\)
and \(B_{n_1}\); all coverage guarantees below hold conditional on
\(\mathcal D_t\), almost surely on
\(\mathcal H_{n_1}^{A}:=\{\max_{1\le k\le K_n}L_{R,\infty,\infty}(\hat f_{n_1,k},f)\le B_{n_1}\}\)
(where \(\mathbb P(\mathcal H_{n_1}^{A})\to1\)). Fix
\(\alpha_\rho,\alpha_g,\alpha_t,\alpha_\theta>0\) summing to at most
\(\alpha\), recall \(W_{i,k}^{A}=Y_i-c_{i,k}^{A}\)
(\(n_1+1\le i\le n\)), and set
\(t_{n_1,k}^{A}:=\mathbb E_X(\rho_{n_1,k}^{A}\theta_{n_1,k}^{A})=\mathbb E(\rho_{i,k}^{A}W_{i,k}^{A}\mid\mathcal D_t)\)
(here \(2|t_{n_1,k}^{A}|\le\Gamma_{n_1,k}^{A}\)).

\begin{proposition}[Simultaneous bounds for radius energy and paired moments]
\label{cert:prop:moment_bounds}
Under the preceding conditions, let \(n_2\ge1\) and \(K_n\ge2\). Define
\begin{equation}
Q_{n_1,n_2,k}^{A,\rho,+}
=\min\left\{B_{n_1}^2,\;
\frac1{n_2}\sum_{i=n_1+1}^n(\rho_{i,k}^{A})^2
+B_{n_1}^2\sqrt{\frac{\log(K_n/\alpha_\rho)}{2n_2}}\right\}
\label{cert:eq:radius-upper}
\end{equation}
and the interval endpoints
\begin{equation}
\begin{split}
g_{n_1,n_2,k,j}^{A,E,\pm}
&=\frac1{n_2}\sum_{i=n_1+1}^n
\{S_{n_1,j}^{A,E}(X_i,Y_i)-S_{n_1,k}^{A,E}(X_i,Y_i)\}\pm\sqrt{\frac{K_n(K_n-1)(B_{n_1}^4+16B_{n_1}^2\bar\sigma^2)}
{2n_2\alpha_g}},\\
t_{n_1,n_2,k}^{A,\pm}
&=\frac1{n_2}\sum_{i=n_1+1}^n\rho_{i,k}^{A}W_{i,k}^{A}
\pm\sqrt{\frac{K_n(B_{n_1}^4/16+B_{n_1}^2\bar\sigma^2)}
{n_2\alpha_t}}.
\end{split}
\label{cert:eq:paired-bounds}
\end{equation}
These bounds cover all
\(Q_{n_1,k}^{A,\rho}\), \(g_{n_1,k,j}^{A,E}\), and \(t_{n_1,k}^{A}\)
simultaneously with probability at least
\(1-\alpha_\rho-\alpha_g-\alpha_t\).
\end{proposition}

\begin{proposition}[Center-energy bounds from validation residuals]
\label{cert:prop:residual_bounds}
Under the conditions of Proposition~\ref{cert:prop:moment_bounds}, define
\begin{equation}
Q_{n_1,n_2,k}^{A,\theta,+}
=\min\left\{B_{n_1}^2,\;
\frac1{n_2}\sum_{i=n_1+1}^n(W_{i,k}^{A})^2
+\sqrt{\frac{K_n(B_{n_1}^4+4B_{n_1}^2\bar\sigma^2)}
{n_2\alpha_\theta}}\right\}.
\label{cert:eq:center-basic}
\end{equation}
These bounds cover all \(Q_{n_1,k}^{A,\theta}\) simultaneously with
probability at least \(1-\alpha_\theta\).
\end{proposition}

Proposition~\ref{cert:prop:residual_bounds} avoids subtracting
\(\mathbb E\xi^2\) and requires no fourth moment of \(\xi\); sharper bounds
using either a known bound on \(\mathbb E\xi^4\) or feature projection are
given in Supplementary Proposition~\ref{cert:prop:residual_variance_bounds}
and Supplementary Section~\ref{proof:cert:thm:energy}. The preceding
confidence bounds give the interaction bounds
\(\Gamma_{n_1,n_2,k}^{A,-}=2\max\{0,-t_{n_1,n_2,k}^{A,+},t_{n_1,n_2,k}^{A,-}\}\)
and
\(\Gamma_{n_1,n_2,k}^{A,+}=2\sqrt{Q_{n_1,n_2,k}^{A,\rho,+}Q_{n_1,n_2,k}^{A,\theta,+}}\).
On \(\mathcal H_{n_1}^{A}\), the conditional probability of false
certification is at most \(\alpha\). Unconditionally, this probability
is bounded by \(\alpha+(1-\alpha)\mathbb P\{(\mathcal H_{n_1}^{A})^c\}\).
The pairwise statistics in
Supplementary Theorem~\ref{eacv:thm:certificate} can be computed without specifying
the noise variance. The finite-sample construction there uses upper bounds
on the variances of these statistics.

\subsection{Selection Versus Uniform Certification: An Example}
\label{subsec:certification_limits}

To illustrate why consistent selection need not yield informative
certification, fix \(r,\Delta_0>0\), let \(X=(X_0,0)\) with
\(X_0\sim\operatorname{Unif}[0,1]\), and perturb only the second
coordinate via \(A_r(u,0)=\{(u,z):|z|\le r\}\). Compare the
perturbation-sensitive predictor \(\hat f_{n_1,1}(u,z)=z\) (center \(0\),
radius \(r\)) with the constant \(\hat f_{n_1,2}(u,z)=\sqrt{r^2+\Delta_0}\)
(radius \(0\)). For any regression function \(f\) with \(\mathbb E_X f=0\),
expanding the two risks cancels \(\mathbb E_X f^2\) and \(r^2\), leaving
\[
R_{n_1,1}^{A}-R_{n_1,2}^{A}=2r\,\mathbb E_X|f(X)|-\Delta_0.
\]
Now fix \(w,t>0\) and define a benchmark law \(P_0\) with \(f=0\) and
\(\xi=Z_1+Z_2\), where \(Z_1,Z_2,X\) are mutually independent and
\(Z_1,Z_2\) are symmetric two-point random variables on \(\{\pm\sqrt w\}\)
and \(\{\pm t\}\) (so \(\operatorname{Var}(\xi)=t^2+w\)). Under \(P_0\),
\(R_{n_1,1}^{A}=r^2<r^2+\Delta_0=R_{n_1,2}^{A}\), and EACV consistently
selects candidate~1.

\begin{proposition}[Variance uncertainty and certification]
\label{cert:thm:impossibility}
Let \(\mathcal P\) be the class of distributions with the preceding design
and predictors, regression function satisfying \(\mathbb E_X f=0\) and
\(|f|\le\sqrt w\), and symmetric error \(\xi\) independent of \(X\) with
\(|\xi|\le t+\sqrt w\) and \(\operatorname{Var}(\xi)\in[t^2,t^2+w]\);
note that \(P_0\in\mathcal P\). Fix \(N\ge1\) and \(\alpha_N\in(0,1)\),
and let \(C_N\in\{0,1\}\) be any (possibly randomized) rule based on \(N\)
i.i.d.\ observations, where \(C_N=1\) certifies candidate~1 as the unique
oracle and \(C_N=0\) abstains. If \(0<\Delta_0<2r\sqrt w\) and
\[
\sup_{P\in\mathcal P:\,R_{n_1,1}^{A}(P)>R_{n_1,2}^{A}(P)}
\mathbb P_P(C_N=1)\le\alpha_N,
\]
then \(\mathbb P_{P_0}(C_N=1)\le\alpha_N\).
\end{proposition}

Intuitively, an alternative in \(\mathcal P\) transfers the variance-\(w\)
component \(Z_1\) from the noise into a finely oscillating \(f\) with
\(\mathbb E_X f=0\) and \(|f(X)|=\sqrt w\), leaving noise variance \(t^2\)
and flipping the oracle to candidate~2 since \(2r\sqrt w>\Delta_0\). For
any fixed \(N\), sufficiently fine oscillations make mixtures of these
alternatives indistinguishable from \(P_0\), forcing
\(\mathbb P_{P_0}(C_N=1)\le\alpha_N\) as in honest confidence-set theory
\parencite{RobinsVanDerVaart2006}. For laws with the response marginal of
\(P_0\), \(\mathbb E Y^2=t^2+w\). A variance floor \(\mathbb E\xi^2\ge t^2\)
then gives \(\mathbb E_X f^2=\mathbb E Y^2-\mathbb E\xi^2\le w\).
Thus \(2r\sqrt w<\Delta_0\) ensures \(R_{n_1,1}^{A}<R_{n_1,2}^{A}\),
giving the sharp threshold \(w=(\Delta_0/(2r))^2\) in this example
(Supplementary Proposition~\ref{cert:prop:sharp}).

Supplementary Section~\ref{supp:complementary_limits} establishes two
related limits: no universal single-response score captures the latent
interaction, and knowing only the noise variance (without the error shape
or structure on \(f\)) still leaves worst-case selection error bounded
away from zero.

\section{Guidelines for Robust Cross-Validation}
\label{sec:rcv_guidelines}
\label{subsec:eacv_choice}

Practical robust cross-validation turns on three decisions: matching the
criterion to the perturbation mechanism and noise information, sizing the
data split to the robust-loss scale, and using certification to distinguish
clear winners from unresolved tradeoff regimes.

\subsection{Criterion Selection}
Fix the perturbation mechanism and magnitude before validation: the
perturbation law for random perturbations, or the attack set \(A(x)\) for
adversarial ones (using a declared finite grid when exact extrema are
intractable, and scanning a radius grid when the perturbation radius is
uncertain).

For random perturbations, use SRCV with common perturbation draws across
candidates and auxiliary randomization independent of the responses. For
adversarial perturbations, use AACV when the error law is credible and the
correction meets the accuracy conditions for the candidate family in
Section~\ref{sec:main-results}.
Persistent center error can invalidate local G--H tuning
(Supplementary Proposition~\ref{prop:supp_omitted_aacv}). Interpret a
working-law plug-in conditionally on that law. Without error-law
information, consider EACV for its sharp worst-case population risk
ratio of two (Proposition~\ref{eacv:thm:factor}). DACV has a smaller
worst-case population risk ratio when
\(\mathbb E(\xi^2)<R_{n_1,*}^{A}/4\) (Theorem~\ref{eacv:thm:ratios}).
DACV is also a natural choice when an oracle is insensitive to
perturbations (Proposition~\ref{eacv:prop:doracle}).
Disagreement between DACV and EACV
shows that the noisy center--radius interaction changes the score ranking.
Use the bounds in Section~\ref{sec:certification} to assess which risk
comparisons the data support.

\subsection{Data Splitting and Tuning}
For a single independent training--validation split with bounded envelopes
and moment ratios, the sufficient split conditions in
Theorems~\ref{thm:sr_consistency_main} and~\ref{thm:adv_consistency_main}
reduce to \(n_1,n_2\to\infty\) and \(n_2s_{n_1}^2\to\infty\).
Here \(s_{n_1}\) is the larger of the two candidates' root-loss rates
in the stochastic or adversarial regime.
With nonvanishing losses (\(s_{n_1}\asymp1\)), any fixed training fraction
strictly between zero and one meets these conditions. At the parametric
root-loss rate (\(s_{n_1}\asymp n_1^{-1/2}\)), the latter condition becomes
\(n_2/n_1\to\infty\) \parencite{Shao1993,Yang2007}.
For nonparametric procedures, the required split can also depend on the
perturbation radius, as illustrated in Supplementary
Section~\ref{supp:rcv_split_examples} using the rates of \textcite{PengYang2025}.

For DACV and EACV, if the risk and the population score share a unique
minimizer with probability tending to one, choose \(n_2\) to satisfy
\eqref{eacv:eq:gapcondition} (Theorem~\ref{eacv:thm:gap}). For AACV, choose
the truncation order \(J_n\) or frequency cutoffs \((t_n,T_n)\) jointly
with the split to satisfy the bias and variance rates in
Corollaries~\ref{thm:gaussian_known_error_main}
and~\ref{thm:transform_known_error_main}.

\subsection{Certification and Tradeoff Regimes}
With known bounds \(\bar\sigma^2\) and \(B_{n_1}\), the simultaneous
bounds in Section~\ref{sec:certification} provide uniform finite-sample
certification if the envelope holds almost surely throughout the model
class. Because variance uncertainty can force any uniformly valid rule
to abstain (Proposition~\ref{cert:thm:impossibility}), withholding
certification does not imply that the selected candidate is suboptimal.
At each radius, retain all candidates that the simultaneous bounds do not rule out.

\section{Numerical Studies}
\label{sec:simulations}

We examine selection and certification in a nested linear regression
model and a power-plant case study. Additional experimental details
appear in the Supplementary Material.

\subsection{A Closed-Form Nested-Linear Example}

We revisit the nested linear model in Section~\ref{subsec:nested_dacv_example}.
The simulations use \((\beta_1,\beta_2,\sigma)=(1,1,0.5)\).

\subsubsection{Closed-Form Oracles and Switching Thresholds}
\label{subsec:illustrative_example}

In \eqref{eq:nested-linear-dgp} with \(\sigma>0\) and \(\beta_2\ne0\),
the squared \(L_2(P_X)\) errors of the reduced and full fits relative to \(f\) are
\(\tau_{n_1,1}^2=(\hat\alpha_{n_1}-\beta_1)^2+\beta_2^2\) and
\(\tau_{n_1,2}^2=(\hat\beta_{1,n_1}-\beta_1)^2+(\hat\beta_{2,n_1}-\beta_2)^2\).
Write \(b_{n_1}=|\hat\beta_{2,n_1}|\). The switching formulas below apply
when \(b_{n_1}>0\) and \(\tau_{n_1,1}^2>\tau_{n_1,2}^2\), an event whose
probability tends to one by OLS consistency.

\begin{proposition}[Stochastic Robust Risk and the SRCV Switching Radius]
\label{prop:switching-thresholds-unified}
For \(X'=(X_1,X_2+\delta)\) with \(\delta\sim\mathrm{Unif}[-r,r]\)
independent of \((X,Y)\), the stochastic risks are
\(R_{n_1,1}^{SR}=\tau_{n_1,1}^2\) and
\(R_{n_1,2}^{SR}=\tau_{n_1,2}^2+r^2b_{n_1}^2/3\).
Since \(\mathbb E\{CV_{n_1,n_2}^{SR}(k)\mid\mathcal D_t\}/n_2
=R_{n_1,k}^{SR}+\sigma^2\) for \(k=1,2\), population SRCV and the
stochastic oracle switch from the full to the reduced fit at the same radius,
\[
r_{n_1,SR}=
\frac{\sqrt{3(\tau_{n_1,1}^2-\tau_{n_1,2}^2)}}{b_{n_1}}
\xrightarrow{\mathbb P}\sqrt3.
\]
\end{proposition}

\begin{theorem}[Adversarial Risk and the Switching Radii of DACV and EACV]
\label{eacv:thm:nested}
For the attack set \(A_r\), the adversarial risks and centered population
scores satisfy
\begin{equation}
\begin{aligned}
Q_{n_1,1}^{A}&=R_{n_1,1}^{A}=T_{n_1,1}^{A}=\tau_{n_1,1}^2,
&Q_{n_1,2}^{A}&=\tau_{n_1,2}^2+r^2b_{n_1}^2,\\
R_{n_1,2}^{A}&=Q_{n_1,2}^{A}+2\sqrt{2/\pi}\,rb_{n_1}\tau_{n_1,2},
&T_{n_1,2}^{A}&=Q_{n_1,2}^{A}+2\sqrt{2/\pi}\,rb_{n_1}\sqrt{\tau_{n_1,2}^2+\sigma^2}.
\end{aligned}
\label{eacv:eq:linearcenters}
\end{equation}
Population DACV, the adversarial oracle, and population EACV switch
from the full to the reduced model at \(r_{n_1,D},r_{n_1,A},r_{n_1,E}\),
respectively, where
\[
r_{n_1,A}=\frac{\sqrt{\tau_{n_1,1}^2-(1-2/\pi)\tau_{n_1,2}^2}
-\sqrt{2/\pi}\,\tau_{n_1,2}}{b_{n_1}},
\qquad r_{n_1,D}<r_{n_1,A}\le r_{n_1,E}.
\]
The second inequality is strict if and only if \(\tau_{n_1,2}>0\).
As \(n_1\to\infty\),
\begin{equation}
r_{n_1,E},r_{n_1,A}\xrightarrow{\mathbb P}1,
\qquad
r_{n_1,D}\xrightarrow{\mathbb P} r_D^\infty:=\sqrt{1+h_\sigma^2}-h_\sigma<1,
\qquad h_\sigma=\sqrt{2/\pi}\,\sigma/|\beta_2|.
\label{eacv:eq:rdlimit}
\end{equation}
As \(n_1,n_2\to\infty\), EACV is consistent at every fixed \(r\ne1\).
For every fixed \(r\in(r_D^\infty,1)\), DACV selects the higher-risk
reduced model with probability tending to one.
\end{theorem}

The earlier DACV switch explains Figure~\ref{fig:nested-dacv-failure}.
The interaction also affects the fluctuations of the oracle radii.
The limit of \(\sqrt{n_1}(r_{n_1,SR}-\sqrt3)\) is Gaussian, whereas that of
\(\sqrt{n_1}(r_{n_1,A}-1)\) is non-Gaussian (Supplementary
Proposition~\ref{prop:switching-asymptotics-supp} and
Figure~\ref{fig:nested-thresholds}). Supplementary
Section~\ref{supp:nested_linear_theory} gives the proofs, local limits near
\(r=1\), and an OLS-based certificate for \(0<r<1\) without specifying
the error shape.

\subsubsection{Experimental Design}

Both OLS fits use the same training and validation splits. We compare
SRCV with the stochastic oracle and the four adversarial rules with the
adversarial oracle. The two AACV curves use the known Gaussian noise law
with the zero-calibrated local Gaussian--Hermite (G--H) correction or the
reciprocal transform (RT). We report \(1{,}000\) replications per sample
size (\(n=100\) to \(5{,}000\)), equal splits, and the \(95\%\) OLS-based
adversarial-risk certificate at tolerance \(\epsilon=0.05\).
Supplementary Section~\ref{subsec:supp_nested_linear_details} gives the
tuning details and full split grid (training fractions \(0.1\) to \(0.9\)).

\subsubsection{Representative Results}

\begin{figure}[!tb]
\centering
\includegraphics[width=0.9\linewidth]{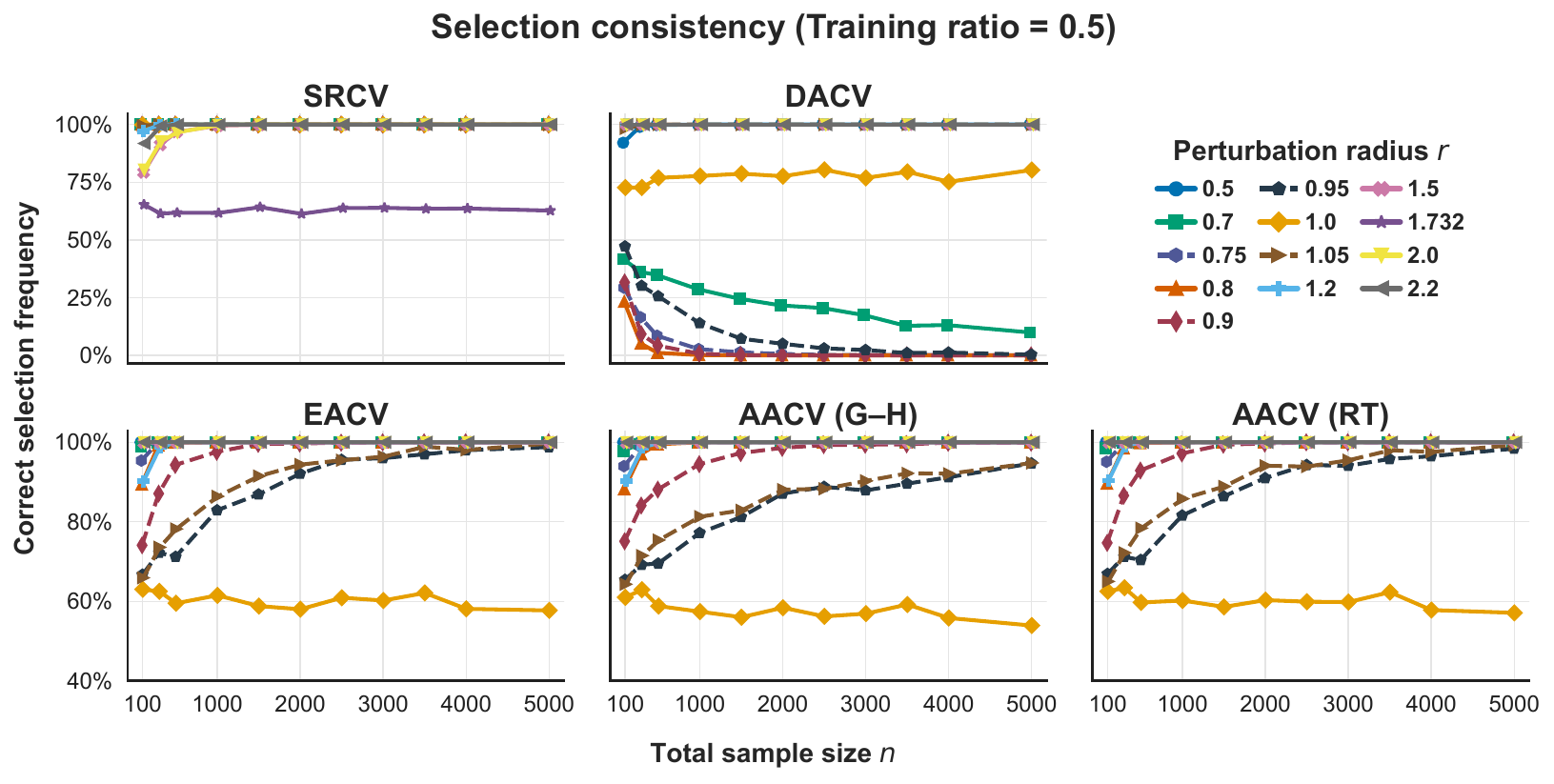}
\caption{Oracle agreement over \(1{,}000\) replications under equal splits
(\(n_1=n_2\)). Lower panels start at \(40\%\); \(r=1.732\) marks
\(\sqrt{3}\) for SRCV.}
\label{fig:nested-consistency}
\end{figure}

Under equal splits (Figure~\ref{fig:nested-consistency}), adversarial
oracle agreement at \(n=5{,}000\) and \(r=0.95\) reaches \(98.8\%\) for
EACV, \(94.7\%\) for AACV (G--H), and \(98.4\%\) for AACV (RT), versus
\(0.3\%\) for DACV. At the limiting switch \(r=1\), DACV always selected
the reduced fit, which was optimal in \(80.3\%\) of replications, close
to its limiting probability of \(79.4\%\) (Supplementary
Proposition~\ref{prop:switching-asymptotics-supp}). Oracle agreement
for EACV and AACV ranged from \(53.9\%\) to \(57.7\%\).

\begin{figure}[!htb]
\centering
\includegraphics[width=0.9\linewidth]{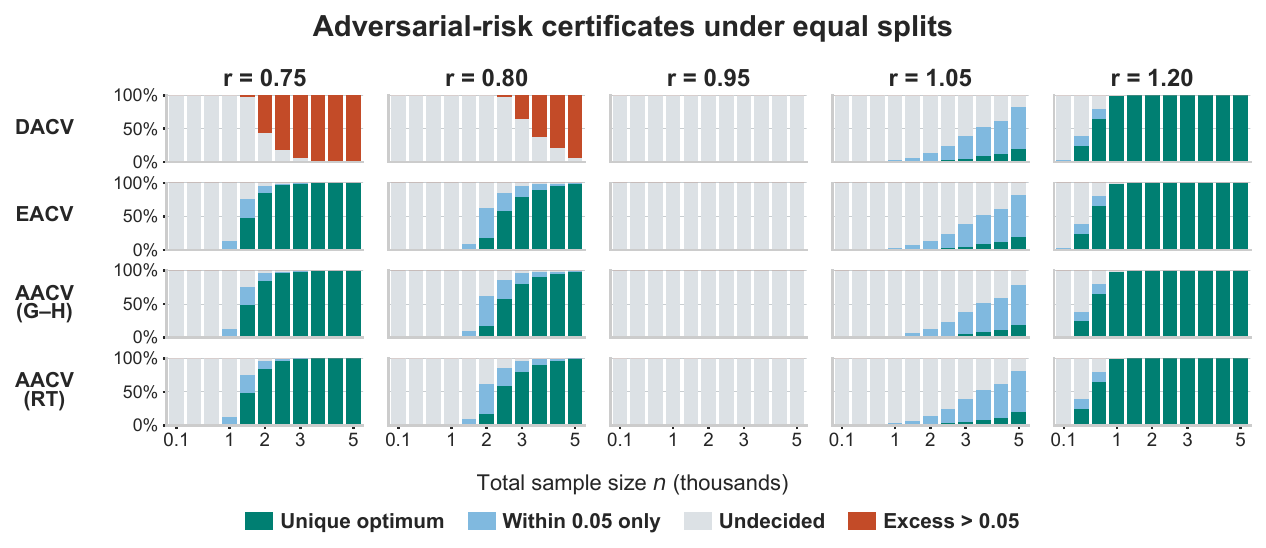}
\caption{Adversarial-risk certificates over \(1{,}000\) replications under
equal splits (\(n_1=n_2\)), using a shared \(95\%\) risk-difference
interval per replication. \textit{Within \(0.05\) only} certifies excess
risk \(\le 0.05\) without unique optimality.}
\label{fig:nested-certificates}
\end{figure}

For certification (Figure~\ref{fig:nested-certificates}), at \(n=2{,}000\)
EACV and both AACV variants are certified uniquely optimal in \(84.5\%\) of
replications at \(r=0.75\) and \(17.1\%\) at \(r=0.80\), whereas DACV is
certified above the \(0.05\) tolerance in \(56.5\%\) and \(0\%\),
respectively. At \(r=0.95\), all four decisions remain undecided across all
sample sizes despite high oracle agreement for EACV and AACV. At
\(n=5{,}000\), all four methods mostly certify within-tolerance accuracy at
\(r=1.05\) and certify the reduced fit as uniquely optimal in every
replication at \(r=1.20\).

\begin{figure}[!htb]
\centering
\includegraphics[width=0.9\linewidth]{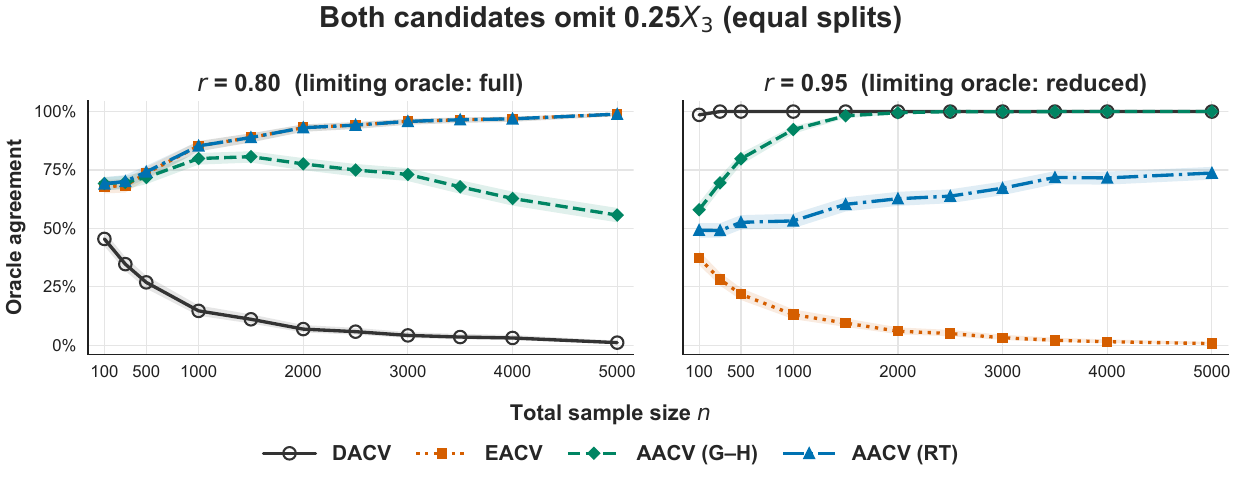}
\caption{Oracle agreement on the same \(1{,}000\) equal splits per sample size.
Each split uses its own lower-risk fit at each radius. Bands are pointwise
\(95\%\) Wilson intervals. EACV and RT coincide from \(n=1{,}000\) on the left.}
\label{fig:nested-omitted-selection}
\end{figure}

To test misspecification, where the full fit's center error no longer
vanishes, we add an independent \(0.25X_3\) (\(X_3\sim N(0,1)\)) omitted by
both candidates while still perturbing only \(X_2\)
(Figure~\ref{fig:nested-omitted-selection}). The limiting adversarial oracle
now switches from the full to the reduced fit at \(r\simeq0.8202\): DACV's
noise inflation favors the inferior reduced fit at \(r=0.80\), whereas EACV
omits the full fit's persistent interaction and favors the inferior full fit
at \(r=0.95\). For AACV, the same correction bias can reverse the risk
ranking at one radius and reinforce it at another. Under persistent center error, the shrinking
quadratic window of local G--H increasingly over-penalizes the full fit and
drives selection toward the reduced fit on both sides of the switch (at
\(n=5{,}000\), agreement falls to \(55.7\%\) at \(r=0.80\) while reaching
\(100\%\) at \(r=0.95\)), whereas the RT integral recovers the oracle on both
sides (\(98.9\%\) and \(73.7\%\); Supplementary
Proposition~\ref{prop:supp_omitted_aacv}).

\subsection{Case Study: Power-Plant Output}
\label{subsec:ccpp_case_study}

\subsubsection{Candidate Procedures and Experimental Design}

The UCI Combined Cycle Power Plant dataset contains \(9{,}568\) hourly
observations of net electrical output (\(\mathrm{PE}\), in MW) and four sensor
covariates: ambient temperature, exhaust vacuum, ambient pressure, and relative
humidity \parencite{TufekciKaya2014UCI,Tufekci2014CCPP}. Full-sample OLS
attains \(R^2=0.929\), motivating linear baselines alongside flexible nonlinear
learners under small sensor perturbations. We compare six candidates: OLS,
five-fold CV ridge and lasso, distance-weighted \(k\)-nearest neighbors (KNN),
\(300\)-tree random forests, and early-stopping histogram gradient boosting,
with all standardization and internal tuning confined to each inner training
split.

Each outer replication reserves \(20\%\) of the observations for testing.
Repeated inner splits allocate the remaining observations to training and
validation in a \(3:1\) ratio. Each criterion selects the most frequent
winner across inner splits, breaking ties by mean validation score.
In the stochastic regime (\(25\) outer \(\times\)
\(15\) inner splits, \(20\) radii \(r\in[0,0.50]\)), perturbations follow
\(\delta\sim\mathrm{Unif}([-r,r]^4)\) on the standardized scale. In the
adversarial regime (\(30\) outer \(\times\) \(3\) inner splits, \(37\) radii
\(r\in[0,0.90]\)), each fit is evaluated at the unperturbed input and, for
\(r>0\), the \(16\) cube corners \(rs\) (\(s\in\{-1,+1\}^4\)), comparing DACV,
EACV, and a working Gaussian--Hermite AACV (\(J=2\), \(B=6\widehat\sigma\),
with \(\widehat\sigma\) from out-of-fold gradient-boosting training
residuals) alongside \(95\%\) simultaneous outer-test certification. Full
tuning grids and sensitivity analyses appear in Supplementary
Section~\ref{subsec:supp_ccpp_details}.

\subsubsection{Stochastic Robust Selection}

\begin{figure}[!htb]
\centering
\includegraphics[width=0.85\textwidth]{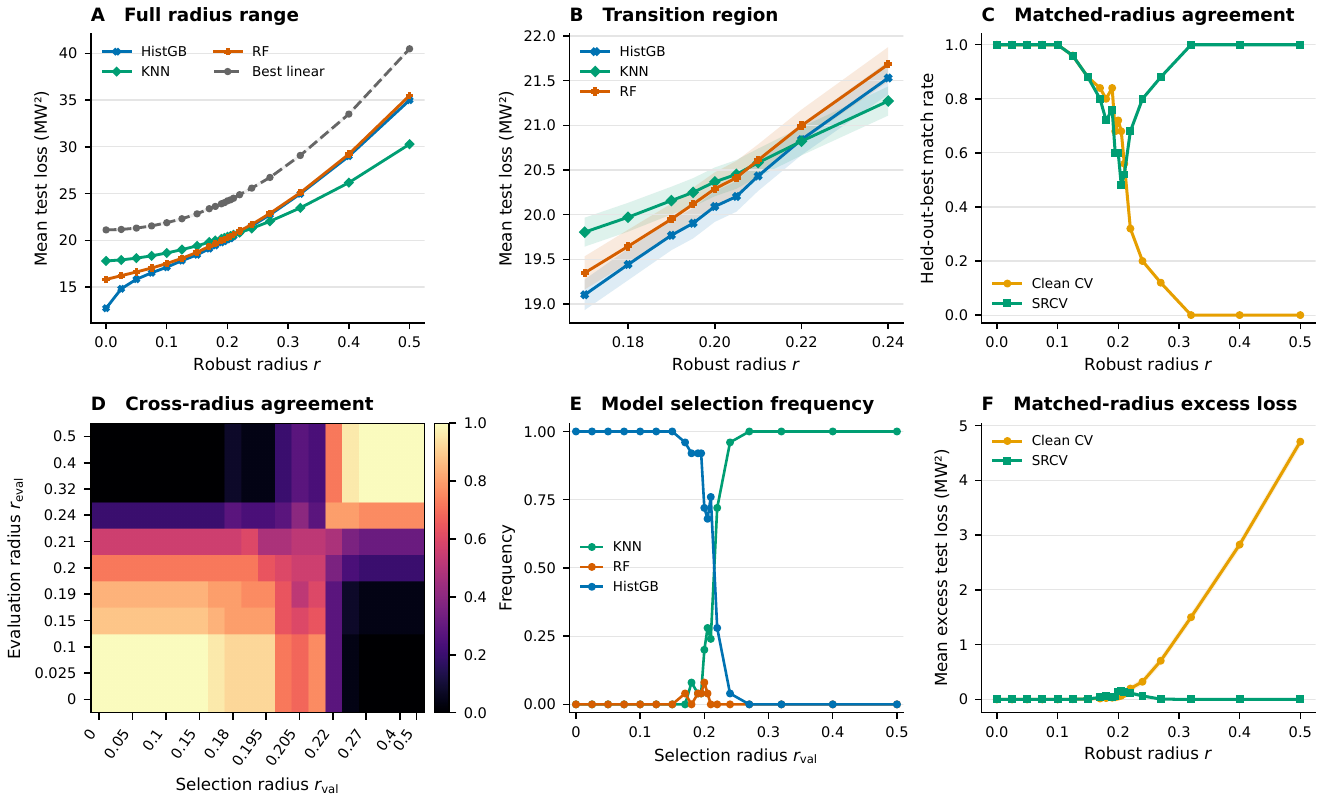}
\caption{Stochastic validation on the power-plant data over \(25\) outer
splits: (A, B) mean test loss over the full grid and transition region;
(C) matched-radius agreement with the test-set minimizer; (D, E) SRCV
cross-radius agreement and selection frequencies; (F) matched-radius mean
excess test loss. Shading in B shows \(\pm 1\) standard error across splits.}
\label{fig:ccpp_primary_results}
\label{fig:ccpp_srcv_mismatch}
\end{figure}

Figure~\ref{fig:ccpp_primary_results} compares clean CV and SRCV against each
outer split's test-set minimizer of average stochastic robust loss. Histogram
gradient boosting leads
at small radii while KNN takes over across \(r\in[0.17,0.24]\) (panels A
and B); SRCV tracks this switch whereas ordinary (clean) CV stays with gradient
boosting (panel C). At \(r=0.50\), clean CV incurs a mean excess test loss
of \(4.71\,\mathrm{MW}^2\), while SRCV selects the test-set minimizer in
all \(25\) splits with zero excess loss (panels C and F). When selection
and evaluation radii lie on opposite sides of the transition, agreement
drops sharply (panels D and E; mismatched excess losses appear in
Supplementary Figure~\ref{fig:supp_ccpp_srcv_excess}).

\subsubsection{Adversarial Scores, Model Selection and Certification}

\begin{figure}[!htb]
\centering
\includegraphics[width=0.85\textwidth]{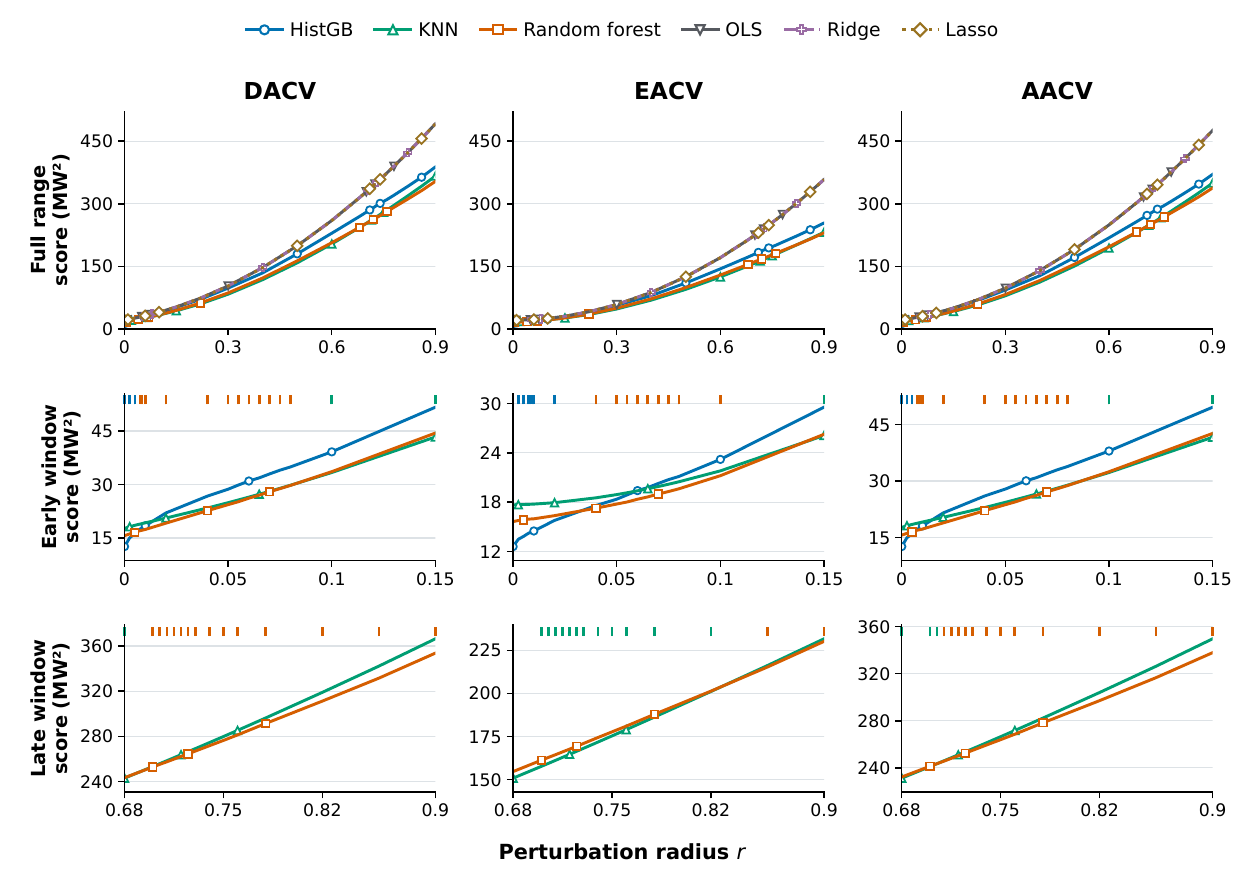}
\caption{Mean test-set adversarial scores over three inner fits and \(30\)
outer splits. Lower panels zoom in on the early and late crossings; colored
ticks mark the lowest mean score at each radius.}
\label{fig:ccpp_adv_scores}
\end{figure}

Along the radius grid (Figure~\ref{fig:ccpp_adv_scores}), all three criteria
shift their top test-set ranking from histogram gradient boosting to random
forest, KNN, and back to random forest, but EACV delays every transition
(\(0.04,0.15,0.86\)) relative to DACV (\(0.0075,0.10,0.70\)) and working
AACV (\(0.0075,0.10,0.71\)). At \(r=0.78\), EACV ranks KNN below random
forest (\(186.29\) versus \(187.89\,\mathrm{MW}^2\)), whereas DACV and
working AACV rank random forest lower; because \(f\) is unknown, these
crossings reflect differences among scoring criteria rather than verified
true-risk switches.

\begin{figure}[!htb]
\centering
\includegraphics[width=0.85\textwidth]{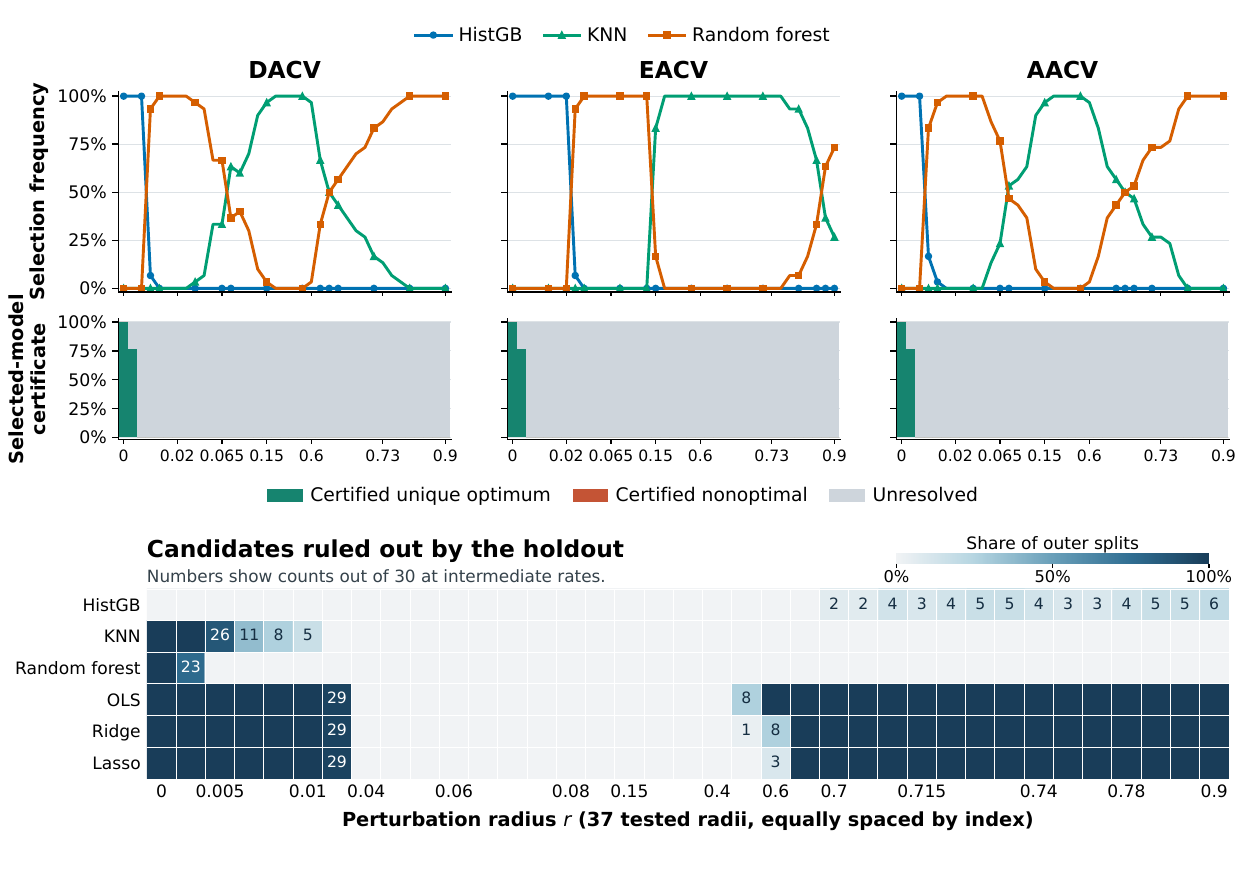}
\caption{Adversarial selection and test-set certification over \(30\) outer
splits and \(37\) radii. Top: selection frequencies. Middle: certification
outcomes for each selector. Bottom: share of splits certifying at least one
rival better than each candidate.}
\label{fig:ccpp_adv_decisions}
\end{figure}

For each outer split and radius, we use the held-out observations to
construct asymptotic one-sided upper confidence limits for all paired
adversarial-risk differences at a nominal simultaneous level of \(95\%\)
(Supplementary Theorem~\ref{eacv:thm:certificate}).
Figure~\ref{fig:ccpp_adv_decisions} classifies each selected model as
uniquely optimal, nonoptimal, or unresolved.

At most three candidates remained in \(662\) of the \(1{,}110\)
split--radius pairs. At \(r=0.78\), all \(30\) splits ruled out OLS, ridge,
and lasso. Random forest and KNN remained in all \(30\) splits and
gradient boosting in \(26\).

All three criteria selected gradient boosting in the \(53\) pairs with a
certified unique optimum (\(30\) at \(r=0\) and \(23\) at \(r=0.0025\)).
The criteria disagreed in \(542\) split--radius pairs. Although no
disagreement was resolved, the bounds narrowed the field to at most
three candidates in \(421\) of these pairs.
In \(25\) of the \(30\) splits at \(r=0.78\), EACV selected KNN and both
other criteria selected random forest
(Supplementary Table~\ref{tab:ccpp_disagreements} and
Figures~\ref{fig:supp_ccpp_heldout_excess} and~\ref{fig:supp_ccpp_mismatch_excess}).

\FloatBarrier
\section{Discussion}
\label{sec:discussion}

Under stochastic covariate perturbations, expected SRCV scores rank the
fitted procedures by robust risk. Under adversarial perturbations, response
noise can reverse the DACV ranking. Our center--radius decomposition yields error-law
corrections for comparing fits and bounds that can rule out inferior
candidates even when the winner remains uncertain.

Our theory assumes one independent split and a specified perturbation model.
Adversarial scoring requires tractable prediction extrema, and AACV alignment
requires control of correction bias and variability. Extensions include repeated
or multi-fold CV, data-driven error-law estimation and radius selection, and
non-quadratic or classification losses.

\section*{Data and Code Availability}

The Combined Cycle Power Plant data are publicly available from the UCI
Machine Learning Repository at \url{https://doi.org/10.24432/C5002N}.
Reproduction code and instructions are available at
\url{https://github.com/zdacongming-glitch/Reproducibility-of-RCV}.

\noindent\textbf{Declaration of generative AI use.} The authors used ChatGPT-6
for language editing, reference management, and coding assistance.

\FloatBarrier
\printbibliography[segment=0]

\clearpage
\newrefsegment
\setcounter{section}{0}
\renewcommand{\thesection}{S.\arabic{section}}
\renewcommand{\thesubsection}{S.\arabic{section}.\arabic{subsection}}
\renewcommand{\thesubsubsection}{S.\arabic{section}.\arabic{subsection}.\arabic{subsubsection}}
\renewcommand{\theHsection}{supp.\arabic{section}}
\renewcommand{\theHsubsection}{supp.\arabic{section}.\arabic{subsection}}
\renewcommand{\theHsubsubsection}{supp.\arabic{section}.\arabic{subsection}.\arabic{subsubsection}}
\setcounter{equation}{0}
\renewcommand{\theequation}{S\arabic{equation}}
\renewcommand{\theHequation}{supp.\arabic{equation}}
\setcounter{figure}{0}
\renewcommand{\thefigure}{S\arabic{figure}}
\renewcommand{\theHfigure}{supp.\arabic{figure}}
\renewcommand{\thetable}{S\arabic{table}}
\renewcommand{\theHtable}{supp.\arabic{table}}

\pdfbookmark[1]{Supplementary Material Contents}{supp-contents}
\phantomsection
\label{sec:supp_contents}
\section*{\centering Supplementary Material Contents}
\begingroup
\normalsize
\setlength{\parskip}{0pt}
\setlength{\tabcolsep}{0pt}
\setlength{\LTpre}{0pt}
\setlength{\LTpost}{0pt}
\renewcommand{\arraystretch}{1.48}
\newcommand{\suppcontentsrow}[2]{%
  \hspace*{1em}\hyperref[#1]{\ref*{#1}} &
  \hspace*{1em}\hyperref[#1]{#2} & \hyperref[#1]{\pageref*{#1}}\\}
\newcommand{\suppcontentssubrow}[2]{%
  \hspace*{2em}\hyperref[#1]{\ref*{#1}} &
  \hspace*{2em}\hyperref[#1]{#2} & \hyperref[#1]{\pageref*{#1}}\\}
\newcommand{\suppcontentssection}[2]{%
  \noalign{\vskip 3pt}%
  \textbf{\hyperref[#1]{\ref*{#1}}} &
  \textbf{\hyperref[#1]{#2}} & \textbf{\hyperref[#1]{\pageref*{#1}}}\\*}

\begin{longtable}{@{}p{.13\linewidth}p{.77\linewidth}@{\extracolsep{\fill}}r@{}}
 & & \textit{Page}\\*
\suppcontentssection{sec:supp_proofs}{SRCV}
\suppcontentsrow{subsec:supp-proof-srcv-consistency}{Pairwise consistency}
\suppcontentsrow{subsec:supp-proof-oracle-stochastic}{Oracle inequality and its two-candidate consequence}
\suppcontentsrow{supp:certification_srcv}{Certification of stochastic risk comparisons}
\suppcontentssection{supp:eacv_proofs}{DACV and EACV}
\suppcontentsrow{eacv:proof:centers}{Population scores and noise contributions}
\suppcontentsrow{eacv:proof:oracle}{Population and empirical risk bounds}
\suppcontentsrow{eacv:proof:ratios}{Sharp risk ratios}
\suppcontentsrow{eacv:proof:gap}{Effective gaps, paired variances, and concentration}
\suppcontentsrow{supp:dacv_structural}{Structural reversal under DACV}
\suppcontentsrow{supp:selection_examples}{Separate and joint selection failures}
\suppcontentssection{supp:aacv_proofs}{AACV}
\suppcontentsrow{subsec:supp-proof-aacv-consistency}{Pairwise consistency}
\suppcontentsrow{subsec:supp-aacv-additional-details}{Gaussian--Hermite and reciprocal-transform corrections}
\suppcontentsrow{subsec:supp-proof-oracle-adversarial}{Oracle inequality and its two-candidate consequence}
\suppcontentssection{supp:certification_proofs}{Inference on adversarial risk differences}
\suppcontentsrow{proof:cert:thm:cert}{One-sided and two-sided certification}
\suppcontentsrow{supp:certification_moment_bounds}{Confidence bounds for energies and paired moments}
\suppcontentsrow{supp:certification_energy_extensions}{Center-energy extensions: noise variance and projection}
\suppcontentsrow{supp:local_certificates}{Observable pairwise upper bounds}
\suppcontentsrow{proof:cert:thm:impossibility}{Variance uncertainty and its matching threshold}
\suppcontentsrow{supp:complementary_limits}{Response-local scores, unknown error laws, and the fallback rule}
\suppcontentssection{supp:rcv_guidelines}{Robust-loss orders and data splitting}
\suppcontentssection{sec:supp_simulation_details}{Numerical studies}
\suppcontentsrow{supp:nested_linear_theory}{Stochastic and adversarial switches, local limits, and certification}
\suppcontentsrow{subsec:supp_nested_linear_details}{Linear simulations: designs, tuning, and radius grids}
\suppcontentssubrow{supp:nested_sample_size}{Selection and certification across sample sizes}
\suppcontentssubrow{supp:nested_omitted}{Omitted-covariate experiment}
\suppcontentsrow{supp:nested_local_corrections}{Local Gaussian--Hermite and reciprocal-transform theory}
\suppcontentsrow{subsec:supp_ccpp_details}{Power-plant study}
\suppcontentssubrow{supp:ccpp_srcv_results}{SRCV and stochastic test loss}
\suppcontentssubrow{supp:ccpp_working_results}{Adversarial selection under the working benchmark}
\suppcontentssubrow{supp:ccpp_pair_certification}{Paired outer-holdout certification}
\noalign{\vskip 3pt}
 & \textbf{\hyperref[supp:references]{Supplementary References}} &
 \hyperref[supp:references]{\pageref*{supp:references}}\\*
\end{longtable}

\endgroup
\setcounter{table}{0} 

\clearpage

\section{SRCV: Consistency, Oracle Inequality, and Risk Comparisons}
\label{sec:supp_proofs}

\subsection{Pairwise Consistency}
\label{subsec:supp-proof-srcv-consistency}

\paragraph*{Empirical separation for two fitted candidates.}
Write \(R_k=L_k^2\) for the fitted risk of candidate \(k\).
Both pairwise theorems assume that procedure~1 is asymptotically better
than procedure~2 and that \(L_1\asymp_p p\), \(L_2\asymp_p q\).
Set \(s=\max(p,q)\). By Definitions~\ref{def:asymptotic_superiority}
and~\ref{def:exact_rate}, for all sufficiently large training sizes the
events \(L_2\ge(1+c)L_1\), \(L_1\ge d p\), and \(L_2\le D q\) each have
probability at least \(3/4\) for some fixed \(c,d,D>0\). Their intersection
has positive probability, so the deterministic rates satisfy
\((1+c)dp\le Dq\). Thus \(q\asymp s\), and the upper loss rates give
\(\max_k R_k=O_p(s^2)\).

Now fix \(0<\delta<1\). With probability at least \(1-\delta\), both
\(L_2\ge(1+c)L_1\) and \(L_2\ge d q\) hold for suitable
\(c,d>0\) depending on \(\delta\). On this event,
\(R_2-R_1\ge\{1-(1+c)^{-2}\}d^2q^2\). Hence there exists \(c_\delta>0\)
such that
\begin{equation}
\mathbb P(R_2-R_1\ge c_\delta s^2)\ge 1-\delta
\quad\text{for all sufficiently large training sizes}.
\label{supp:eq:pairwise-risk-separation}
\end{equation}
In particular, suppose the difference of the average scores (candidate~2
minus candidate~1) is \(R_2-R_1+E_n\), with \(E_n=o_p(s^2)\).
A selection of candidate~2, including a possible tie, then has probability
at most \(\delta+\mathbb P(|E_n|\ge c_\delta s^2)\). First let the sample
sizes grow at fixed \(\delta\), then let \(\delta\downarrow0\).

For each candidate, let \(Z_{i,k}\ge0\) be its squared target error
on validation observation \(i\), with mean \(R_k\) conditional on
\(\mathcal D_t\). Throughout these proofs, a bar denotes the average over
the \(n_2\) validation observations. Suppose the observations are
conditionally independent across \(i\) and, on a training event of
probability tending to one,
\(\mathbb E(Z_{i,k}^2\mid\mathcal D_t)\le\Lambda^4 R_k^2\) for \(k=1,2\).
On that event, conditional Chebyshev and a union bound give, for \(t>0\),
\begin{equation}
\mathbb P\!\left(\exists k\in\{1,2\}:
     |\bar Z_k-R_k|>tR_k\mid\mathcal D_t\right)
\le \frac{2\Lambda^4}{n_2t^2}.
\label{supp:eq:pairwise-empirical-separation}
\end{equation}
If \(R_k=0\), nonnegativity gives \(\bar Z_k=0\) almost surely.
Take \(t=(\Lambda^4/n_2)^{1/4}\). Under the split condition it tends to
zero, and the right side of \eqref{supp:eq:pairwise-empirical-separation}
is \(2(\Lambda^4/n_2)^{1/2}=o(1)\). Off an event of probability \(o(1)\),
\(\max_k|\bar Z_k-R_k|\le t\max_k R_k\), giving \(o_p(s^2)\).

We will also use conditional Chebyshev bounds with random variances.
If \(W_n\) is centered given a sigma-field \(\mathcal F\), and its
conditional variance is at most \(D_n\) on an \(\mathcal F\)-measurable
event \(H_n\), then for every \(\eta>0\),
\begin{equation}
\mathbb P(|W_n|>\eta s^2)
\le \mathbb P(H_n^c)
 +\mathbb E\!\left[\mathbf 1_{H_n}\min\{1,D_n/(\eta^2s^4)\}\right].
\label{supp:eq:conditional-small-error}
\end{equation}
If \(\mathbb P(H_n^c)=o(1)\) and \(\mathbf 1_{H_n}D_n/s^4=o_p(1)\),
the integrand is bounded by one and tends to zero in probability.
Consequently \(W_n=o_p(s^2)\).

\begin{proof}[Proof of Theorem~\ref{thm:sr_consistency_main}]
Set \(e_{i,k}=f(X_i)-\hat f_{n_1,k}(X_i')\) and \(Z_{i,k}=e_{i,k}^2\).
The independent validation observations and perturbation draws give
\(\mathbb E(Z_{i,k}\mid\mathcal D_t)=R_{n_1,k}^{SR}\).
Assumption~\ref{ass:stochastic_moments} supplies the moment bound in
\eqref{supp:eq:pairwise-empirical-separation} with
\(\Lambda=\Lambda_{n_1}^{SR}\). Write \(s=\max(p_{n_1}^{SR},q_{n_1}^{SR})\).
The squared noise cancels from the paired scores in \eqref{eq:cv_sr}, giving
\[
\frac{CV_{n_1,n_2}^{SR}(2)-CV_{n_1,n_2}^{SR}(1)}{n_2}
=\bar Z_2-\bar Z_1+2\overline{\xi(e_2-e_1)} .
\]
Let \(\mathcal F_v=\sigma(\mathcal D_t,(X_i,X_i')_{i=n_1+1}^n)\).
The response-independent perturbation draws preserve the conditional
noise means and second-moment bounds given \(\mathcal F_v\). The errors
are independent across validation observations. Thus the last term has
conditional mean zero and conditional variance at most
\[
\frac{4\bar\sigma^2}{n_2}\overline{(e_2-e_1)^2}
\le\frac{8\bar\sigma^2}{n_2}(\bar Z_1+\bar Z_2).
\]
Here \(\bar Z_1+\bar Z_2=O_p(s^2)\) and \eqref{eq:split_sr_main} implies
\(n_2s^2\to\infty\). Dividing the variance bound by \(s^4\) therefore
gives \(O_p(1/(n_2s^2))=o_p(1)\).
By \eqref{supp:eq:conditional-small-error} the noise term is \(o_p(s^2)\).
Together with the bound on \(\bar Z_k-R_k\), the average score
difference is \(R_{n_1,2}^{SR}-R_{n_1,1}^{SR}+o_p(s^2)\).
The argument following \eqref{supp:eq:pairwise-risk-separation} proves
\(\mathbb P(\hat k_{n_1,n_2}^{SR}=1)\to1\).
\end{proof}

\subsection{Oracle Inequality for SRCV}
\label{subsec:supp-proof-oracle-stochastic}
\label{subsec:supp-proof-uniform-stochastic}

\begin{proof}[Proof of Theorem~\ref{thm:oracle_stochastic_main}]
Write \(e_{i,k}=f(X_i)-\hat f_{n_1,k}(X_i')\), \(Z_{i,k}=e_{i,k}^2\)
and \(R_k=R_{n_1,k}^{SR}\). A bar denotes a validation average. The
centered score \(\tilde R_k=CV_{n_1,n_2}^{SR}(k)/n_2-\overline{\xi^2}\)
satisfies
\[
\tilde R_k-R_k
=\underbrace{\bar Z_k-R_k}_{\text{squared prediction error}}
 +\underbrace{2\overline{\xi e_k}}_{\text{validation noise}} .
\]
Condition first on the training data. On the joint event supplied by the
assumptions, \(0\le Z_{i,k}\le B^2\) almost surely,
\(R_k\le U^2\), and \(\mathbb E(Z_{i,k}^2\mid\mathcal D_t)\le\Lambda^4 U^4\),
where \(B=B_{n_1}\), \(U=U_{n_1}^{SR}\), and \(\Lambda=\Lambda_{n_1}^{SR}\).
For each \(k\) the \(Z_{i,k}\) are independent across observations.
Bernstein's inequality and a union bound over the candidates therefore give
\begin{equation}
\max_k|\bar Z_k-R_k|\le d(x),\qquad
d(x)=\Lambda^2U^2\sqrt{\frac{2x}{n_2}}+\frac{2B^2x}{3n_2},
\label{supp:eq:squared-loss-concentration}
\end{equation}
with conditional probability at least \(1-2K_ne^{-x}\) for \(x>0\).

Now also condition on all validation inputs and their shared perturbations.
The errors remain independent and conditionally sub-Gaussian with variance
proxy \(\sigma^2\). Hence \(2\overline{\xi e_k}\) has variance proxy
\(4\sigma^2\bar Z_k/n_2\), including the case \(\bar Z_k=0\). Except on
a set of conditional probability at most \(2K_ne^{-x}\), all these terms
are bounded in absolute value by \(2\sigma\sqrt{2x\bar Z_k/n_2}\).
Combining the bounds and taking \(x=\log(4K_n/\delta)\), we obtain
\[
\epsilon_{n_1,n_2}^{SR}
\le d(x)+2\sigma\sqrt{2x/n_2}\sqrt{U^2+d(x)}
\]
with probability at least \(1-\delta-o(1)\) for every fixed \(0<\delta<1\).
Here \(x/n_2=O_\delta(\ell_n^2)\), and
\(\sqrt{U^2+d(x)}\le U+O_\delta(\Lambda U\sqrt{\ell_n}+B\ell_n)\).
Substitution yields \(\epsilon_{n_1,n_2}^{SR}=O_p(\omega_n^{SR})\).

Finally, let \(k^\star\) minimize \(R_k\) and let \(\hat k\) minimize the
validation score. Subtracting a common squared-noise term preserves its
minimizers. For \(\epsilon=\max_k|\tilde R_k-R_k|\), every sample satisfies
\begin{equation}
R_{\hat k}\le\tilde R_{\hat k}+\epsilon
\le\tilde R_{k^\star}+\epsilon\le R_{k^\star}+2\epsilon .
\label{supp:eq:centered-minimizer}
\end{equation}
Inserting the concentration rate proves the last assertion.
\end{proof}

\subsubsection{Two-Candidate Consequence}
\label{subsec:supp-proof-stochastic-oracle-corollary}

\begin{corollary}[Two-procedure consistency from the SRCV oracle inequality]
\label{cor:consistency_from_stochastic_oracle_main}
For \(K_n=2\), Theorem~\ref{thm:oracle_stochastic_main} gives
\(\mathbb P(\hat k_{n_1,n_2}^{SR}=1)\to1\) under
Assumptions~\ref{ass:uniform_envelope}--\ref{ass:sg_validation_noise_oracle}
and the split conditions in \eqref{eq:split_sr_main}.
\end{corollary}

\begin{proof}
Write \(s=\max(p_{n_1}^{SR},q_{n_1}^{SR})\), \(\Lambda=\Lambda_{n_1}^{SR}\)
and \(B=B_{n_1}\). Assumption~\ref{ass:stochastic_rates} gives
\(\max_k\sqrt{R_{n_1,k}^{SR}}=O_p(s)\).
Put \(h_n=\max\{\Lambda^2/\sqrt{n_2},1/(\sqrt{n_2}s)\}\).
The split conditions give \(h_n\to0\). With \(C_n=h_n^{-1/4}\),
both \(C_n^2\Lambda^2/\sqrt{n_2}\) and \(C_n/(\sqrt{n_2}s)\) tend to
zero. Thus \(U=C_ns\) bounds both root losses with probability tending
to one. For \(K_n=2\), \(\ell_n=\sqrt{\log(4)/n_2}\), and the split
also gives \(B/(\sqrt{n_2}s)\to0\). Consequently
\[
D_n=(\Lambda U)^2\ell_n+B^2\ell_n^2=o(s^2),\qquad
\ell_n(U+\sqrt{D_n})=o(s^2).
\]
These estimates give \(\omega_n^{SR}=o(s^2)\). By the oracle inequality,
the selected excess risk is \(o_p(s^2)\). On the event in
\eqref{supp:eq:pairwise-risk-separation}, selecting candidate~2 incurs
excess risk at least \(c_\delta s^2\). Letting \(\delta\downarrow0\) proves
the claim.
\end{proof}

\subsection{Certifying Stochastic Robust Risk Comparisons}
\label{supp:certification_srcv}

\begin{proposition}[Simultaneous bounds for stochastic robust risk differences]
\label{cert:prop:srcv_cert}
Suppose Assumptions~\ref{ass:validation_noise} and~\ref{ass:uniform_envelope}
hold with known bounds \(\bar\sigma^2\) and \(B_{n_1}\). For \(n_2\ge1\),
\(K_n\ge2\), and \(0<\alpha<1\), use the shared perturbation draws
in \eqref{eq:cv_sr} and set
\begin{equation}
\begin{aligned}
h_n^{SR}
&=\sqrt{\frac{\binom{K_n}{2}
  (B_{n_1}^4+16B_{n_1}^2\bar\sigma^2)}{n_2\alpha}},\\
d_{n_1,n_2,k,j}^{SR,\pm}
&=\frac{CV_{n_1,n_2}^{SR}(k)-CV_{n_1,n_2}^{SR}(j)}{n_2}
  \ \pm h_n^{SR},\qquad k\ne j.
\end{aligned}
\label{cert:eq:srcv-bounds}
\end{equation}
Almost surely on the envelope event
\(\mathcal H_{n_1}^{A}=\{\max_{1\le k\le K_n}
L_{R,\infty,\infty}(\hat f_{n_1,k},f)\le B_{n_1}\}\),
the intervals \([d_{n_1,n_2,k,j}^{SR,-},d_{n_1,n_2,k,j}^{SR,+}]\)
cover \(R_{n_1,k}^{SR}-R_{n_1,j}^{SR}\) simultaneously for all \(k\ne j\)
with conditional probability at least \(1-\alpha\) given \(\mathcal D_t\).
\end{proposition}

\begin{proof}
Fix a training sample satisfying the envelope bound and write
\(e_{i,k}^{SR}=f(X_i)-\hat f_{n_1,k}(X_i')\).
Since \(X_i'\in A(X_i)\), \(|e_{i,k}^{SR}|\le B_{n_1}\) almost surely.
The paired score difference for observation \(i\) is
\[
D_{i,k,j}^{SR}
=(e_{i,k}^{SR})^2-(e_{i,j}^{SR})^2+2\xi_i(e_{i,k}^{SR}-e_{i,j}^{SR}).
\]
Given \((\mathcal D_t,X_i)\), the perturbation draw is independent of \(Y_i\).
Conditioning also on \(X_i'\) therefore preserves the zero mean and the
second-moment bound in Assumption~\ref{ass:validation_noise}.
Thus \(\mathbb E(D_{i,k,j}^{SR}\mid\mathcal D_t)=R_{n_1,k}^{SR}-R_{n_1,j}^{SR}\).
The squared-error difference and the noise term are uncorrelated given
\(\mathcal D_t\), with variances at most \(B_{n_1}^4\) and
\(16B_{n_1}^2\bar\sigma^2\), respectively. Averaging over the independent
validation observations divides the variance bound by \(n_2\).
By Chebyshev's inequality and a union bound over the \(\binom{K_n}{2}\)
unordered pairs, the conditional probability that any paired mean deviates
from its target by more than \(t h_n^{SR}\) is at most \(\alpha/t^2\) for
\(t>0\). Reversing a pair preserves the absolute error, so \(t=1\) gives
the claimed coverage for all ordered pairs.
\end{proof}

On the simultaneous coverage event, candidate \(k\) is certified as the
unique oracle if every upper endpoint for \(k\) is negative. For the SRCV
selector, this means that the two smallest average scores differ by more
than \(h_n^{SR}\). For \(\varepsilon\ge0\), upper endpoints at most
\(\varepsilon\) against all competitors certify excess risk at most
\(\varepsilon\), and a lower endpoint above \(\varepsilon\) against any
competitor certifies excess risk greater than \(\varepsilon\).
These rules apply to a candidate chosen on the same validation sample.

For fixed \(\alpha\), the half-width is \(O(n_2^{-1/2})\) when \(K_n\) and
\(B_{n_1}\) are bounded. Let \(\delta_n^{SR}\) be the second-smallest
fitted stochastic risk minus the smallest, counting ties. The tail bound
in the proof and \(\mathbb P(\mathcal H_{n_1}^{A})\to1\) give a maximum
absolute error of \(O_p(h_n^{SR})\) for the paired means. If
\(\delta_n^{SR}/h_n^{SR}\xrightarrow{\mathbb P}\infty\), SRCV therefore
selects and certifies the unique oracle with probability tending to one.

\section{DACV and EACV: Risk Bounds and Selection}
\label{supp:eacv_proofs}

\subsection{Population Scores and Noise Contributions}
\label{eacv:proof:centers}

A fresh pair \((X,\xi)\) is independent of the training sample.
Write \(v(x)=\mathbb E(\xi^2\mid X=x)\), \(\mu(x)=\mathbb E(|\xi|\mid X=x)\),
and \(\Omega=\mathbb E_X v(X)=\mathbb E\xi^2\). For \(u\in\mathbb R\), define
\(g_x(u)=\mathbb E(|u+\xi|\mid X=x)-|u|\).
Since \(Y-c_{n_1,k}^{A}(X)=\theta_{n_1,k}^{A}(X)+\xi\), conditioning
first on \(X\) and \(\mathcal D_t\) gives
\[
\Pi_{n_1,k}^{A}
=2\mathbb E_X\!\left[\rho_{n_1,k}^{A}(X)\,
g_X\bigl(\theta_{n_1,k}^{A}(X)\bigr)\right].
\]
Under the assumptions of Proposition~\ref{eacv:prop:centers},
\begin{align}
0\le g_x(u)&\le\mu(x),\qquad
g_x(u)=2\mathbb E[\{-\operatorname{sgn}(u)(u+\xi)\}_+
  \mid X=x],\label{eacv:eq:crossing}\\
0\le2\mathbb E_X (\rho_{n_1,k}^{A}\mu)-\Pi_{n_1,k}^{A}&\le2\Gamma_{n_1,k}^{A},\qquad
\Pi_{n_1,k}^{A}\le2\sqrt{\Omega R_{n_1,k}^{A}}.\label{eacv:eq:premiumbounds}
\end{align}
Here $\operatorname{sgn}(0)=1$. If $\Gamma_{n_1,k}^{A}\to0$ while
$\mathbb E_X (\rho_{n_1,k}^{A}\mu)$ does not vanish, the EACV discrepancy vanishes but the DACV
noise contribution remains. By \eqref{eacv:eq:crossing}, $\Pi_{n_1,k}^{A}=0$
if and only if, for $P_X$-almost every $x$ with $\rho_{n_1,k}^{A}(x)>0$,
$\operatorname{sgn}(u)(u+\xi)\ge0$ almost surely given $X=x$, where
$u=\theta_{n_1,k}^{A}(x)$. At $u=0$, conditional mean zero then implies
$\xi=0$ almost surely given $X=x$.

\paragraph*{Proof of Proposition~\ref{eacv:prop:centers} and the additional identities.}
For a finite prediction interval with endpoints $m_{n_1,k}^{A}=c_{n_1,k}^{A}-\rho_{n_1,k}^{A}$ and $M_{n_1,k}^{A}=c_{n_1,k}^{A}+\rho_{n_1,k}^{A}$,
\[
 \sup_{z\in{A}(x)}|u-\widehat f_{n_1,k}(z)|
 =\max\{|u-c_{n_1,k}^{A}+\rho_{n_1,k}^{A}|,|u-c_{n_1,k}^{A}-\rho_{n_1,k}^{A}|\}=|u-c_{n_1,k}^{A}|+\rho_{n_1,k}^{A}.
\]
Every prediction lies between the endpoints, which gives the upper bound.
Sequences of predictions approaching either endpoint give the reverse
inequality, even if an extremum is not attained. Averaging the squared
residuals at the endpoints proves \eqref{eacv:eq:avg}.

Since $Y-c_{n_1,k}^{A}=\theta_{n_1,k}^{A}+\xi$,
\[
 S_{n_1,k}^{A,E}-\xi^2=\bigl(\theta_{n_1,k}^{A}\bigr)^2+\bigl(\rho_{n_1,k}^{A}\bigr)^2+2\theta_{n_1,k}^{A}\xi.
\]
By conditional Cauchy--Schwarz and Assumption~\ref{ass:validation_noise},
\(\mathbb E(|\theta_{n_1,k}^{A}\xi|\mid\mathcal D_t)
\le\bar\sigma\{\mathbb E_X[(\theta_{n_1,k}^{A})^2]\}^{1/2}<\infty\).
The cross term has mean zero given \(X\) and \(\mathcal D_t\), so
\(\mathbb E(S_{n_1,k}^{A,E}\mid\mathcal D_t)=Q_{n_1,k}^{A}+\Omega\).
Adding $2\rho_{n_1,k}^{A}|\theta_{n_1,k}^{A}+\xi|$ gives
\[
\begin{aligned}
\mathbb E(S_{n_1,k}^{A,D}\mid\mathcal D_t)-\Omega
&=Q_{n_1,k}^{A}+2\mathbb E_X\!\left[
\rho_{n_1,k}^{A}\,\mathbb E(|\theta_{n_1,k}^{A}+\xi|\mid X,\mathcal D_t)\right]\\
&=R_{n_1,k}^{A}+\Pi_{n_1,k}^{A}.
\end{aligned}
\]
All terms are integrable because $\mathbb E_X \bigl(\rho_{n_1,k}^{A}\bigr)^2\le R_{n_1,k}^{A}$ and
\(\mathbb E(\rho_{n_1,k}^{A}|\xi|\mid\mathcal D_t)\le\sqrt{R_{n_1,k}^{A}\Omega}\).

Conditional Jensen gives $g_x(u)\ge0$, and the triangle inequality gives $g_x(u)\le\mu(x)$. For $s=\operatorname{sgn}(u)$ with $s=1$ at $u=0$, the real-number identity
$|z|-sz=2(-sz)_+$ and $su=|u|$ imply
\[
 g_x(u)=\mathbb{E}\{|u+\xi|-s(u+\xi)\mid X=x\}
       =2\mathbb{E}\{(-s(u+\xi))_+\mid X=x\}.
\]
Taking conditional expectations in \(\big||u+\xi|-|\xi|\big|\le|u|\) gives
$0\le\mu(x)-g_x(u)\le2|u|$.
Multiply by $2\rho_{n_1,k}^{A}$, substitute $u=\theta_{n_1,k}^{A}$, and integrate to obtain the first part of \eqref{eacv:eq:premiumbounds}. Finally,
\[
 \Pi_{n_1,k}^{A}\le2\mathbb E_X (\rho_{n_1,k}^{A}\mu)\le2(\mathbb E_X \bigl(\rho_{n_1,k}^{A}\bigr)^2)^{1/2}(\mathbb E_X \mu^2)^{1/2}
 \le2\sqrt{R_{n_1,k}^{A}\Omega},
\]
where conditional Jensen yields $\mu^2\le v$. If $\Gamma_{n_1,k}^{A}\to0$, the first inequality in \eqref{eacv:eq:premiumbounds} gives
$\Pi_{n_1,k}^{A}=2\mathbb E_X (\rho_{n_1,k}^{A}\mu)+o(1)$, as claimed. The crossing characterization follows because the nonnegative random variable in \eqref{eacv:eq:crossing} has expectation zero exactly when it is zero almost surely.
\qed

\subsection{Population and Empirical Risk Bounds}
\label{eacv:proof:oracle}
\label{eacv:proof:factor}

\paragraph*{Proof of the population bounds and sharpness in Proposition~\ref{eacv:prop:oracle}.}
For $a,b\ge0$, $a^2+b^2\le(a+b)^2\le2(a^2+b^2)$. Substitute $a=|\theta_{n_1,k}^{A}|$, $b=\rho_{n_1,k}^{A}$ and integrate. Then
$R_{n_1,k_{n_1}^{A,E}}^{A}\le2Q_{n_1,k_{n_1}^{A,E}}^{A}\le2Q_{n_1,k_{n_1}^{A,\star}}^{A}\le2R_{n_1,*}^{A}$.
For sharpness, let $X=0$, $f(0)=0$, and $A(0)=[-1,1]$,
and take $\widehat f_{n_1,1}(z)=z-1$ and
$\widehat f_{n_1,2}(z)=\sqrt{2+\epsilon}$, where $0<\epsilon<2$. Then
\[
(Q_{n_1,1}^{A},R_{n_1,1}^{A})=(2,4),\qquad
(Q_{n_1,2}^{A},R_{n_1,2}^{A})=(2+\epsilon,2+\epsilon).
\]
The smaller surrogate score belongs to the worse candidate, and its risk
ratio is $4/(2+\epsilon)\to2$. These score expectations remain finite
after adding any independent noise with finite variance, including noise
with nonzero variance.

\qed

Keeping the interaction differences in the empirical comparison refines
the EACV bound. The same argument also gives a bound for DACV.
\begin{proposition}[Additional empirical oracle bounds]
\label{eacv:prop:oracle-extensions}
Under the assumptions of Proposition~\ref{eacv:prop:centers},
let $k_{n_1}^{A,\star}\in\operatorname*{arg\,min}_kR_{n_1,k}^{A}$. For every sample,
\begin{equation}
R_{n_1,\hat k_{n_1,n_2}^{A,E}}^{A}-R_{n_1,*}^{A}
\le\Gamma_{n_1,\hat k_{n_1,n_2}^{A,E}}^{A}-\Gamma_{n_1,k_{n_1}^{A,\star}}^{A}+2\epsilon_{n_1,n_2}^{A,E}.
\label{eacv:eq:eoracleexact}
\end{equation}
If $\Gamma_{n_1,k}^{A}\le\eta Q_{n_1,k}^{A}$ for every candidate and some $0\le\eta\le1$, then
\begin{equation}
R_{n_1,\hat k_{n_1,n_2}^{A,E}}^{A}\le(1+\eta)R_{n_1,*}^{A}+2(1+\eta)\epsilon_{n_1,n_2}^{A,E}.
\label{eacv:eq:etaoracle}
\end{equation}
\end{proposition}
When $R_{n_1,*}^{A}\ll\Omega$, the excess-risk bound in \eqref{eacv:eq:doracle} can be
larger than the oracle risk. The EACV bound remains multiplicative apart
from the empirical remainder. Proposition~\ref{eacv:thm:rate} shows that this
difference can occur in the risks of the selectors themselves.

\paragraph*{Proof of Propositions~\ref{eacv:prop:doracle}
and~\ref{eacv:prop:oracle-extensions}, and the empirical bound in
Proposition~\ref{eacv:prop:oracle}.}
Dividing the criterion by $n_2$ and subtracting the common
$n_2^{-1}\sum_{i=n_1+1}^n\xi_i^2$ leaves the selector unchanged. Therefore
\[
\begin{aligned}
 Q_{n_1,\hat k_{n_1,n_2}^{A,E}}^{A}
 &\le \frac{CV_{n_1,n_2}^{A,E}(\hat k_{n_1,n_2}^{A,E})
 -\sum_{i=n_1+1}^n\xi_i^2}{n_2}+\epsilon_{n_1,n_2}^{A,E}\\
 &\le \frac{CV_{n_1,n_2}^{A,E}(k_{n_1}^{A,\star})
 -\sum_{i=n_1+1}^n\xi_i^2}{n_2}+\epsilon_{n_1,n_2}^{A,E}\\
 &\le Q_{n_1,k_{n_1}^{A,\star}}^{A}+2\epsilon_{n_1,n_2}^{A,E}.
\end{aligned}
\]
Apply $R_{n_1,k}^{A}\le2Q_{n_1,k}^{A}$ and $Q_{n_1,k_{n_1}^{A,\star}}^{A}\le R_{n_1,*}^{A}$ to obtain \eqref{eacv:eq:eoracle}. Writing \(R=Q+\Gamma\) for each candidate in the displayed comparison gives \eqref{eacv:eq:eoracleexact}. If $\Gamma_{n_1,k}^{A}\le\eta Q_{n_1,k}^{A}$, use $R_{n_1,k}^{A}\le(1+\eta)Q_{n_1,k}^{A}$ to obtain \eqref{eacv:eq:etaoracle}.
For DACV, $T_{n_1,k_{n_1}^{A,D}}^{A}\le T_{n_1,k_{n_1}^{A,\star}}^{A}$ and $\Pi_{n_1,k_{n_1}^{A,D}}^{A}\ge0$ give
\[
 R_{n_1,k_{n_1}^{A,D}}^{A}\le T_{n_1,k_{n_1}^{A,D}}^{A}\le R_{n_1,*}^{A}+\Pi_{n_1,k_{n_1}^{A,\star}}^{A}\le R_{n_1,*}^{A}+2\sqrt{\Omega R_{n_1,*}^{A}}.
\]
Applying the same empirical comparison to DACV adds $2\epsilon_{n_1,n_2}^{A,D}$ to the
bound. Since the proof never divides by the oracle risk, it also covers
$R_{n_1,*}^{A}=0$.
\qed

\paragraph*{Oracle alignment.}
If \(\Pi_{n_1,k_{n_1}^{A,\star}}^{A}=0\) at a true oracle, then
\[
\min_{1\le k\le K_n}R_{n_1,k}^{A}
\le R_{n_1,k_{n_1}^{A,D}}^{A}
\le T_{n_1,k_{n_1}^{A,D}}^{A}
\le T_{n_1,k_{n_1}^{A,\star}}^{A}
=\min_{1\le k\le K_n}R_{n_1,k}^{A}.
\]
Thus every DACV population minimizer is a latent-risk oracle.
The empirical excess risk is at most \(2\epsilon_{n_1,n_2}^{A,D}\)
by Proposition~\ref{eacv:prop:doracle}.
Zero prediction radius makes the noise contribution zero.
More generally, \eqref{eacv:eq:crossing} shows that it is zero if the noisy
center residual does not cross the sign of the latent center residual
where the radius is positive. One sufficient condition there is
\[
|\xi|\le|\theta_{n_1,k_{n_1}^{A,\star}}^{A}(X)|
\quad\text{almost surely}.
\]
If the latent center residual is zero on that set, this sufficient
condition requires zero noise there.

\paragraph*{Weighted quadratic criteria.}

\begin{proposition}[Weighted quadratic criteria]
\label{eacv:prop:weighted}
For a finite candidate family with finite latent risks, fix $\lambda>0$ and
let $Q_{n_1,\lambda,k}^{A}=\mathbb E_X (\bigl(\theta_{n_1,k}^{A}\bigr)^2+\lambda\bigl(\rho_{n_1,k}^{A}\bigr)^2)$ and
$k_{n_1,\lambda}^{A}\in\operatorname*{arg\,min}_kQ_{n_1,\lambda,k}^{A}$. The smallest universal
risk multiplier for this selector is
\begin{equation}
C_\lambda=1+\max\{\lambda,\lambda^{-1}\}.
\label{eacv:eq:lambda}
\end{equation}
Within this family, $\lambda=1$ uniquely minimizes the multiplier.
\end{proposition}

\paragraph*{Proof of Proposition~\ref{eacv:prop:weighted}.}
For the general quadratic family, weighted Cauchy--Schwarz gives
\[
 (a+b)^2\le(1+\lambda^{-1})(a^2+\lambda b^2).
\]
Equality holds when $a=\lambda b$. The lower inequality
\[
 (a+b)^2\ge\min(1,\lambda^{-1})(a^2+\lambda b^2)
\]
follows by comparing coefficients and dropping $2ab\ge0$. Equality in this lower ratio is attained at $b=0$ for $\lambda\le1$ and at $a=0$ for $\lambda\ge1$.
Thus, with $M_\lambda=1+\lambda^{-1}$ and $l_\lambda=\min(1,\lambda^{-1})$,
\[
 R_{n_1,k_{n_1,\lambda}^{A}}^{A}\le M_\lambda Q_{n_1,\lambda,k_{n_1,\lambda}^{A}}^{A}
 \le M_\lambda Q_{n_1,\lambda,{k_{n_1}^{A,\star}}}^{A}\le (M_\lambda/l_\lambda)R_{n_1,k_{n_1}^{A,\star}}^{A}.
\]
The ratio $M_\lambda/l_\lambda$ equals \eqref{eacv:eq:lambda}.

To check sharpness, realize any constant $(a,b)$ by $X=0$, $f(0)=0$, ${A}(0)=[-1,1]$, and predictor $z\mapsto-a+bz$. Choose a first pair with ratio $M_\lambda$ and scale it so $Q_{n_1,\lambda,1}^{A}=1$. Choose a second pair with ratio $l_\lambda$ and scale it so $Q_{n_1,\lambda,2}^{A}=1+\epsilon$. For sufficiently small $\epsilon>0$, the surrogate selects the first pair while the second has smaller true risk; their risk ratio is $M_\lambda/[l_\lambda(1+\epsilon)]$. Let $\epsilon\downarrow0$. Minimizing $1+\max(\lambda,\lambda^{-1})$ proves uniqueness of $\lambda=1$.
\qed

\subsection{Sharp Risk Ratios}
\label{eacv:proof:ratios}

\paragraph*{Proof of Theorem~\ref{eacv:thm:ratios}.}
The upper bounds follow by dividing the population risk bounds in
Propositions~\ref{eacv:prop:doracle} and~\ref{eacv:prop:oracle} by
\(R_{n_1,*}^{A}>0\) and substituting \(u=\mathbb E(\xi^2)/R_{n_1,*}^{A}\).

For the EACV lower bound, let \(X=0\), \(f(0)=0\), \(A(0)=[-1,1]\), and
let the independent noise take values \(\pm\sqrt u\) with equal
probabilities. At \(u=0\), take zero noise. For
\[
\hat f_{n_1,1}(z)=1,\qquad
\hat f_{n_1,2}(z)=\frac b2(1+z),\qquad 1<b<\sqrt2,
\]
the minimum risk is \(R_{n_1,1}^{A}=1\), while
\(R_{n_1,2}^{A}=b^2\) and
\(Q_{n_1,2}^{A}=b^2/2<Q_{n_1,1}^{A}=1\).
The noise variance is \(u\), so this problem has the required ratio.
EACV selects candidate 2. Letting \(b\uparrow\sqrt2\) makes its risk ratio
tend to two.

For the DACV lower bound at \(u>0\), use the same design, target, attack
set, and noise, with
\[
\hat f_{n_1,1}(z)=z,\qquad
\hat f_{n_1,2}(z)=\sqrt{1+2\sqrt u-\delta},
\qquad 0<\delta<2\sqrt u.
\]
Here
\[
R_{n_1,1}^{A}=1,\qquad
T_{n_1,1}^{A}=1+2\sqrt u,\qquad
R_{n_1,2}^{A}=T_{n_1,2}^{A}=1+2\sqrt u-\delta.
\]
Candidate 1 is the unique oracle, but DACV selects candidate 2.
Letting \(\delta\downarrow0\) gives the lower bound \(1+2\sqrt u\).
At \(u=0\), every noise contribution vanishes and
\(T_{n_1,k}^{A}=R_{n_1,k}^{A}\), so the DACV risk ratio is one.
All comparisons in the lower-bound constructions are strict.
\qed

\subsection{Selection Consistency and Validation Fluctuations}
\label{eacv:proof:gap}

\subsubsection{Conditional Tail Bounds}
\label{eacv:app:tools}

All bounds below may be applied conditionally on training. A bound proved
on a training event yields an unconditional bound by averaging its
conditional value (capped at one) and adding the probability of the
complement. For centered \(Z\) with variance \(w\), Cantelli's inequality gives
\begin{equation}\label{eacv:eq:cantellitool}
\max\{\mathbb P(Z\ge t),\mathbb P(Z\le-t)\}\le\frac{w}{w+t^2},
\qquad t>0.
\end{equation}
Apply Markov's inequality to \((Z+w/t)^2\) and then replace \(Z\) by \(-Z\).
For independent centered \(Z_i\) with \(|Z_i|\le L\) and
\(\sum_i\mathbb E Z_i^2\le w\), Bernstein's inequality gives, for \(u>0\),
\begin{equation}\label{eacv:eq:bernsteintool}
\mathbb P\!\left(\left|\sum_i Z_i\right|>\sqrt{2wu}+2Lu/3\right)\le2e^{-u}.
\end{equation}
Indeed the exponential series bounds the log moment generating function of
the sum by \(\lambda^2w/\{2(1-|\lambda|L/3)\}\) for \(|\lambda|L<3\).
Exponential Markov applied to both signs yields the displayed bound.

\paragraph*{Finite-sample bound and proof of Theorem~\ref{eacv:thm:gap}.}
Under the assumptions of Proposition~\ref{eacv:prop:centers}, fix
\(C\in\{D,E\}\) and suppose the paired score variances are finite.
Write \(k^\star=k_{n_1}^{A,\star}\), resolving any oracle ties by a
fixed rule based on the training sample. Conditional on \(\mathcal D_t\),
suppose the oracle is unique and \(d_{n_1,k}^{A,C}>0\) for every
\(k\ne k^\star\). Then
\begin{equation}
\mathbb P(\hat k_{n_1,n_2}^{A,C}\ne k^\star\mid\mathcal D_t)
\le\min\!\left\{1,\;
\sum_{k\ne k^\star}
\frac{V_{n_1,k,k^\star}^{A,C}}
{V_{n_1,k,k^\star}^{A,C}+n_2(d_{n_1,k}^{A,C})^2}\right\}.
\label{eacv:eq:cantelli}
\end{equation}
An incorrect selection requires some \(k\ne k^\star\) to have an average
validation score no larger than that of \(k^\star\). By
Proposition~\ref{eacv:prop:centers} and conditional independence across
validation observations, their mean score difference has conditional mean
\(d_{n_1,k}^{A,C}\) and variance \(V_{n_1,k,k^\star}^{A,C}/n_2\).
Applying \eqref{eacv:eq:cantellitool} to the negative of the centered
difference and taking a union bound gives \eqref{eacv:eq:cantelli}. A zero variance
makes the positive score difference deterministic. For \(K_n=1\), the
error probability and the empty sum are both zero.

On the event \(E_n\) of Theorem~\ref{eacv:thm:gap}, the right side of
\eqref{eacv:eq:cantelli} is at most the sum in \eqref{eacv:eq:gapcondition}.
Use one as the bound on \(E_n^c\). Since \(\mathbb P(E_n^c)\to0\),
the conditional error probability converges to zero in probability.
It is bounded by one, so its expectation tends to zero.
\qed

\begin{proposition}[Inconsistency with two candidates]
\label{eacv:prop:reversal}
Under the assumptions of Proposition~\ref{eacv:prop:centers}, let
\(K_n=2\), fix \(C\in\{D,E\}\), and suppose \(V_{n_1,1,2}^{A,C}<\infty\).
Let \(F_n=\{R_{n_1,1}^{A}<R_{n_1,2}^{A},\ d_{n_1,2}^{A,C}<0\}\).
If \(\mathbb P(F_n)\to1\) and
\(V_{n_1,1,2}^{A,C}/\{n_2(d_{n_1,2}^{A,C})^2\}\xrightarrow{\mathbb P}0\),
with the ratio set to zero on \(F_n^c\), then
\(\mathbb P(\hat k_{n_1,n_2}^{A,C}=2)\to1\).
\end{proposition}

\paragraph*{Proof of Proposition~\ref{eacv:prop:reversal}.}
On \(F_n\), candidate \(1\) is the unique oracle, and the average
score difference between candidates \(2\) and \(1\) has conditional mean
\(d_{n_1,2}^{A,C}<0\) and variance \(V_{n_1,1,2}^{A,C}/n_2\).
Not selecting candidate \(2\) requires this difference to be nonnegative.
Applying \eqref{eacv:eq:cantellitool} with threshold
\(-d_{n_1,2}^{A,C}>0\) bounds the conditional probability of this event by
\(V_{n_1,1,2}^{A,C}/\{V_{n_1,1,2}^{A,C}
+n_2(d_{n_1,2}^{A,C})^2\}\).
Together with \(\mathbb P(F_n^c)\to0\), the variance-to-gap condition implies
\(\mathbb P(\hat k_{n_1,n_2}^{A,C}=2)\to1\).
\qed

\subsubsection{Paired Score Variances}
\label{eacv:proof:variance}

For the bounds below, define the worst absolute error
\[
a_{n_1,k}^{A}(x)=|\theta_{n_1,k}^{A}(x)|+\rho_{n_1,k}^{A}(x).
\]
By \eqref{eacv:eq:target},
\(\mathbb E_X \{a_{n_1,k}^{A}(X)\}^4
=L_{R,\infty,4}^{4}(\hat f_{n_1,k},f)\).
For the quadratic term, write
\[
q_{n_1,k}^{A}(x)=\theta_{n_1,k}^{A}(x)^2+\rho_{n_1,k}^{A}(x)^2.
\]

\begin{proposition}[Comparison variances]\label{eacv:prop:variance}
Under Assumption~\ref{ass:validation_noise}, suppose
\(\mathbb E_X(a_{n_1,\ell}^{A})^4<\infty\) for both \(\ell=k,j\). Then
\begin{align}
 V_{n_1,k,j}^{A,E}
 &=\operatorname{Var}(q_{n_1,k}^{A}-q_{n_1,j}^{A}\mid\mathcal D_t)+4\mathbb E_X \{v(X)(c_{n_1,j}^{A}-c_{n_1,k}^{A})^2\}\label{eacv:eq:veexact}\\
 &\le2(\mathbb E_X \bigl(a_{n_1,k}^{A}\bigr)^4+\mathbb E_X \bigl(a_{n_1,j}^{A}\bigr)^4)+8\bar\sigma^2(R_{n_1,k}^{A}+R_{n_1,j}^{A}),\nonumber\\
 V_{n_1,k,j}^{A,D}
 &\le4(\mathbb E_X \bigl(a_{n_1,k}^{A}\bigr)^4+\mathbb E_X \bigl(a_{n_1,j}^{A}\bigr)^4)+16\bar\sigma^2(R_{n_1,k}^{A}+R_{n_1,j}^{A}).\label{eacv:eq:vdbound}
\end{align}
Both comparisons can therefore have finite variance without a fourth moment of $\xi$. No universal variance ordering between DACV and EACV follows.
\end{proposition}

\paragraph*{Proof.}
For EACV,
\[
 S_{n_1,k}^{A,E}-S_{n_1,j}^{A,E}=q_{n_1,k}^{A}-q_{n_1,j}^{A}+2(\theta_{n_1,k}^{A}-\theta_{n_1,j}^{A})\xi.
\]
The second summand has conditional mean zero given $X$, so its covariance with the first is zero. Total variance yields \eqref{eacv:eq:veexact}. Since $0\le q_{n_1,k}^{A}\le \bigl(a_{n_1,k}^{A}\bigr)^2$ and
$(\theta_{n_1,k}^{A}-\theta_{n_1,j}^{A})^2\le2(\bigl(a_{n_1,k}^{A}\bigr)^2+\bigl(a_{n_1,j}^{A}\bigr)^2)$,
\[
\begin{aligned}
 \operatorname{Var}(q_{n_1,k}^{A}-q_{n_1,j}^{A})
 &\le\mathbb{E}(q_{n_1,k}^{A}-q_{n_1,j}^{A})^2\\
 &\le2\{\mathbb E_X \bigl(a_{n_1,k}^{A}\bigr)^4+\mathbb E_X \bigl(a_{n_1,j}^{A}\bigr)^4\},\\
 4\mathbb E_X \{v(\theta_{n_1,k}^{A}-\theta_{n_1,j}^{A})^2\}
 &\le8\bar\sigma^2(R_{n_1,k}^{A}+R_{n_1,j}^{A}).
\end{aligned}
\]
For DACV, represent the centered loss as
\[
 H_{n_1,k}^{A}=S_{n_1,k}^{A,D}-\xi^2
 =\sup_{z\in{A}(X)}\{u_{n_1,k}(X,z)^2+2\xi u_{n_1,k}(X,z)\},
 \quad u_{n_1,k}(X,z)=f(X)-\widehat f_{n_1,k}(z).
\]
Every $|u_{n_1,k}(X,z)|\le a_{n_1,k}^{A}$, hence $|H_{n_1,k}^{A}|\le \bigl(a_{n_1,k}^{A}\bigr)^2+2a_{n_1,k}^{A}|\xi|$. Squaring and conditioning gives
\[
 \mathbb{E} \bigl(H_{n_1,k}^{A}\bigr)^2\le2\mathbb E_X \bigl(a_{n_1,k}^{A}\bigr)^4+8\bar\sigma^2R_{n_1,k}^{A}.
\]
Because $S_{n_1,k}^{A,D}-S_{n_1,j}^{A,D}=H_{n_1,k}^{A}-H_{n_1,j}^{A}$, its variance is at most
$2\mathbb{E} \bigl(H_{n_1,k}^{A}\bigr)^2+2\mathbb{E} \bigl(H_{n_1,j}^{A}\bigr)^2$, which proves \eqref{eacv:eq:vdbound}. Both variance orderings occur for fixed prediction ranges and \(f=0\). With ranges \(\{0\}\) and \([-1,1]\) and standard Gaussian noise, the EACV difference is constant and the DACV difference contains \(2|\xi|\). With ranges \([2,3]\) and \([1,3]\) and symmetric noise \(\xi=\pm0.1\), both DACV scores equal \((\xi-3)^2\), while the EACV difference equals \(1.5-\xi\).
\qed

\subsubsection{Splitting Conditions for a Fixed Candidate Family}
\label{supp:eacv_split}
\label{eacv:proof:split}

Let $K_n\ge2$ be fixed, $s_n>0$, and let $\delta_{n_1}^{A}=\min_{k\ne{k_{n_1}^{A,\star}}}(R_{n_1,k}^{A}-R_{n_1,k_{n_1}^{A,\star}}^{A})$. Suppose the oracle is unique with probability tending to one and
\begin{equation}\label{eacv:eq:rates}
 \max_k R_{n_1,k}^{A}={O_{\mathbb{P}}}(s_n^2),\qquad s_n^2/\delta_{n_1}^{A}={O_{\mathbb{P}}}(1),\qquad
 \mathbb E_X \bigl(a_{n_1,k}^{A}\bigr)^4\le\Lambda_n^4 \bigl(R_{n_1,k}^{A}\bigr)^2\quad(k\le K_n)
\end{equation}
on training events whose probabilities tend to one. No envelope is required in this moment argument.
\begin{corollary}[Uncorrected selection under negligible bias differences]\label{eacv:cor:split}
Under Assumption~\ref{ass:validation_noise} and \eqref{eacv:eq:rates}, suppose
\begin{equation}\label{eacv:eq:split}
 \Lambda_n^4/n_2\to0,\qquad \bar\sigma^2/(n_2 s_n^2)\to0.
\end{equation}
EACV is selection-consistent if
$\max_k|\Gamma_{n_1,k}^{A}-\Gamma_{n_1,k_{n_1}^{A,\star}}^{A}|={o_{\mathbb{P}}}(s_n^2)$.
DACV is selection-consistent if
$\max_k|\Pi_{n_1,k}^{A}-\Pi_{n_1,k_{n_1}^{A,\star}}^{A}|={o_{\mathbb{P}}}(s_n^2)$.
Either absolute-difference condition can be replaced by the requirement that its effective gaps retain a fixed positive fraction of $\delta_{n_1}^{A}$ with probability tending to one.
\end{corollary}
The scale $s_n$ describes the square root of the risk. In the
two-procedure setting, Assumption~\ref{ass:adversarial_rates} allows the
choice $\max(p^A_{n_1},q^A_{n_1})$. The conditions
$n_2\Lambda_n^{-4}\to\infty$ and
$\sqrt{n_2}\,s_n/(1+B_{n_1})\to\infty$ imply \eqref{eacv:eq:split}.
Retaining a fixed positive fraction of the risk gap suffices here. Smaller
positive score gaps can also be resolved when the paired fluctuations are smaller.

\begin{proof}

On the moment event, Proposition~\ref{eacv:prop:variance} bounds every fixed-family comparison variance by
\[
 {O_{\mathbb{P}}}(\Lambda_n^4s_n^4+\bar\sigma^2s_n^2).
\]
Since $s_n^2/\delta_{n_1}^{A}={O_{\mathbb{P}}}(1)$, an ${o_{\mathbb{P}}}(s_n^2)$ maximal bias difference is ${o_{\mathbb{P}}}(\delta_{n_1}^{A})$. Thus the effective gaps are at least $\delta_{n_1}^{A}/2$ with probability tending to one. The fixed sum in \eqref{eacv:eq:gapcondition} is
\[
 {O_{\mathbb{P}}}\left(\frac{\Lambda_n^4}{n_2}+\frac{\bar\sigma^2}{n_2 s_n^2}\right)={o_{\mathbb{P}}}(1).
\]
Apply the conditional Cantelli bound on the moment and separation events, adding their vanishing complement probabilities. If the effective gaps directly retain a positive fraction of $\delta_{n_1}^{A}$, the same calculation applies without the absolute-bias condition.

For the two-candidate rates, \eqref{supp:eq:pairwise-risk-separation}
and the exact upper orders verify the inverse-gap and maximal-risk
conditions in \eqref{eacv:eq:rates}.
\end{proof}

\subsubsection{Uniform Concentration for DACV and EACV}
\label{eacv:proof:uniform}

\begin{proposition}[Uniform EACV concentration]\label{eacv:prop:uniform}
On a training event suppose $a_{n_1,k}^{A}\le B$, $R_{n_1,k}^{A}\le U^2$, and $\mathbb E_X \bigl(a_{n_1,k}^{A}\bigr)^4\le\Lambda^4\bigl(R_{n_1,k}^{A}\bigr)^2$ for all $k\le K_n$. Strengthen Assumption~\ref{ass:validation_noise} to
$\mathbb{E}(e^{t\xi}\mid X,\mathcal D_t)\le e^{\sigma^2t^2/2}$ for every $t\in\mathbb{R}$. For $0<\alpha<1$ set $u=\log(4K_n/\alpha)$ and
\[
 A_{n_2}=\Lambda^2U^2\sqrt{2u/n_2}+\frac{2B^2u}{3n_2}.
\]
Conditional probability at least $1-\alpha$ then gives
\begin{equation}\label{eacv:eq:uniformE}
 \epsilon_{n_1,n_2}^{A,E}\le A_{n_2}+2\sigma\sqrt{2(U^2+A_{n_2})u/n_2}.
\end{equation}
Combining this event with Proposition~\ref{eacv:prop:oracle} gives the corresponding growing-family oracle inequalities. Unconditional failure probability includes that of the training event.
\end{proposition}

\paragraph*{Proof.}
Fix the stated training event. The variables $q_{n_1,k}^{A}(X_i)-Q_{n_1,k}^{A}$ are independent, centered, bounded in absolute value by $B^2$, and have variance at most
$\mathbb E_X \bigl(q_{n_1,k}^{A}\bigr)^2\le \mathbb E_X \bigl(a_{n_1,k}^{A}\bigr)^4\le\Lambda^4U^4$.
Applying \eqref{eacv:eq:bernsteintool} and a union bound gives
\[
 \max_k\left|\frac1{n_2}\sum_{i=n_1+1}^n q_{n_1,k}^{A}(X_i)-Q_{n_1,k}^{A}\right|\le A_{n_2}
\]
except on a conditional event of probability at most $2K_n e^{-u}$. On this event,
$n_2^{-1}\sum_{i=n_1+1}^n\theta_{n_1,k}^{A}(X_i)^2
\le n_2^{-1}\sum_{i=n_1+1}^n q_{n_1,k}^{A}(X_i)\le U^2+A_{n_2}$ for every $k$.
Conditional on the validation covariates and training,
$2n_2^{-1}\sum_{i=n_1+1}^n\theta_{n_1,k}^{A}(X_i)\xi_i$ is centered sub-Gaussian
with variance proxy
\[
 \frac{4\sigma^2}{n_2^2}\sum_{i=n_1+1}^n\theta_{n_1,k}^{A}(X_i)^2
 \le\frac{4\sigma^2}{n_2}(U^2+A_{n_2}).
\]
The standard exponential Markov calculation for that moment-generating-function bound yields
\[
 \left|\frac2{n_2}\sum_{i=n_1+1}^n\theta_{n_1,k}^{A}(X_i)\xi_i\right|
 \le2\sigma\sqrt{2(U^2+A_{n_2})u/n_2}
\]
for all $k$ except on a conditional event of probability at most $2K_n e^{-u}$.
Integrate over the covariates and combine the two events. Since
$4K_n e^{-u}=\alpha$ and
\[
\begin{split}
n_2^{-1}CV_{n_1,n_2}^{A,E}(k)-\frac1{n_2}\sum_{i=n_1+1}^n\xi_i^2-Q_{n_1,k}^{A}
&=\frac1{n_2}\sum_{i=n_1+1}^n q_{n_1,k}^{A}(X_i)-Q_{n_1,k}^{A}\\
&\quad+\frac2{n_2}\sum_{i=n_1+1}^n\theta_{n_1,k}^{A}(X_i)\xi_i,
\end{split}
\]
the desired bound follows.
\qed

\begin{proposition}[Uniform DACV concentration]
\label{eacv:prop:uniform-dacv}
Under the assumptions of Proposition~\ref{eacv:prop:uniform}, let
\(u=\log(4K_n/\alpha)\), where \(0<\alpha<1\).
For each training realization in the stated event, with conditional
probability at least \(1-\alpha\),
\begin{equation}
\begin{split}
\epsilon_{n_1,n_2}^{A,D}
\le{}&2\sqrt{\frac{(\Lambda^4U^4+4\sigma^2U^2)u}{n_2}}
+4\sigma U\sqrt{\frac{u}{n_2}}\\
&+\frac{2(B^2+8\sigma B)u}{3n_2}.
\end{split}
\label{eacv:eq:uniformD}
\end{equation}
\end{proposition}

\paragraph*{Proof.}
Fix a training realization in the stated event. Write
\[
H_{n_1,k}^{A}=S_{n_1,k}^{A,D}(X,Y)-\xi^2,\qquad
\overline H_{n_1,k}^{A}(X)
=\mathbb E(H_{n_1,k}^{A}\mid X,\mathcal D_t).
\]
The population decomposition gives
\(\mathbb E_X\overline H_{n_1,k}^{A}=T_{n_1,k}^{A}\).
Since \(0\le g_X(\theta_{n_1,k}^{A})\le
\mathbb E(|\xi|\mid X,\mathcal D_t)\le\sigma\),
\[
0\le\overline H_{n_1,k}^{A}(X)
=\bigl(a_{n_1,k}^{A}(X)\bigr)^2
+2\rho_{n_1,k}^{A}(X)g_X(\theta_{n_1,k}^{A}(X))
\le B^2+2\sigma B.
\]
Moreover,
\[
\operatorname{Var}(\overline H_{n_1,k}^{A}(X)\mid\mathcal D_t)
\le 2\mathbb E_X\bigl(a_{n_1,k}^{A}\bigr)^4
+8\sigma^2R_{n_1,k}^{A}
\le 2\Lambda^4U^4+8\sigma^2U^2.
\]
The validation covariates are independent conditional on training.
Thus \eqref{eacv:eq:bernsteintool} and a union bound give
\[
\begin{split}
\max_{k\le K_n}\left|
\frac1{n_2}\sum_{i=n_1+1}^{n}\overline H_{n_1,k}^{A}(X_i)
-T_{n_1,k}^{A}\right|
\le{}&2\sqrt{\frac{(\Lambda^4U^4+4\sigma^2U^2)u}{n_2}}\\
&+\frac{2(B^2+2\sigma B)u}{3n_2},
\end{split}
\]
except on a conditional event of probability at most \(2K_ne^{-u}\).

For the remaining fluctuation, set
\[
Z_{n_1,k}^{A}(X,\xi)
=H_{n_1,k}^{A}-\overline H_{n_1,k}^{A}(X).
\]
Conditional on \(X,\mathcal D_t\), let \(\xi'\) be an independent copy of
\(\xi\), and let \(H_{n_1,k}^{A\prime}\) be obtained from \(H_{n_1,k}^{A}\)
by replacing \(\xi\) with \(\xi'\).
The supremum representation in the proof of
Proposition~\ref{eacv:prop:variance} gives
\[
|H_{n_1,k}^{A}-H_{n_1,k}^{A\prime}|
\le 2a_{n_1,k}^{A}(X)|\xi-\xi'|.
\]
By conditional Jensen, exchangeability of the two copies, and the
conditional sub-Gaussian assumption, for every \(t\in\mathbb R\),
\[
\begin{aligned}
\mathbb E(e^{tZ_{n_1,k}^{A}}\mid X,\mathcal D_t)
&\le\mathbb E\!\left[
\cosh\{t(H_{n_1,k}^{A}-H_{n_1,k}^{A\prime})\}
\mid X,\mathcal D_t\right]\\
&\le\mathbb E\!\left[
\cosh\{2t a_{n_1,k}^{A}(X)(\xi-\xi')\}
\mid X,\mathcal D_t\right]\\
&\le\exp\!\left\{4\sigma^2\bigl(a_{n_1,k}^{A}(X)\bigr)^2t^2\right\}.
\end{aligned}
\]
Expanding the last exponential and using
\(\mathbb E_X(a_{n_1,k}^{A})^{2j}
\le B^{2j-2}R_{n_1,k}^{A}\) for \(j\ge1\), we obtain, whenever
\(2\sigma B|t|<1\),
\[
\log\mathbb E(e^{tZ_{n_1,k}^{A}}\mid\mathcal D_t)
\le \frac{4\sigma^2R_{n_1,k}^{A}t^2}{1-4\sigma^2B^2t^2}
\le \frac{4\sigma^2R_{n_1,k}^{A}t^2}{1-2\sigma B|t|}.
\]
Multiplying these bounds over independent validation observations and
applying exponential Markov to both tails gives
\[
\max_{k\le K_n}\left|
\frac1{n_2}\sum_{i=n_1+1}^{n}Z_{n_1,k}^{A}(X_i,\xi_i)\right|
\le 4\sigma U\sqrt{\frac{u}{n_2}}+\frac{4\sigma Bu}{n_2}
\]
except on a conditional event of probability at most \(2K_ne^{-u}\).
Here the exponential Markov calculation is the one used in
\eqref{eacv:eq:bernsteintool}, with variance parameter
\(8n_2\sigma^2R_{n_1,k}^{A}\) and scale parameter \(2\sigma B\).
If \(\sigma B=0\) or \(R_{n_1,k}^{A}=0\), the corresponding
\(Z_{n_1,k}^{A}\) vanishes almost surely.
Combining the two events proves \eqref{eacv:eq:uniformD}, since
\(4K_ne^{-u}=\alpha\).
\qed

Applying Propositions~\ref{eacv:prop:uniform} and
\ref{eacv:prop:uniform-dacv} with failure probability \(\alpha/2\)
controls both remainders simultaneously with conditional probability
at least \(1-\alpha\).
If the training event has probability tending to one and
\(B,U,\Lambda,\sigma\) remain bounded, both remainders converge to zero
in probability whenever \(n_2\to\infty\) and \(\log K_n=o(n_2)\).

\subsection{Structural Reversal under DACV}
\label{supp:dacv_structural}

\subsubsection{A Lower Bound for the Target Mismatch}
\label{subsec:supp-proof-adversarial-target-lower-bound}

For the general DACV mismatch analysis, consider the squared latent-regression adversarial
robust loss \(R_{n_1,k}^A=L_{R,\infty,2}^2(\hat f_{n_1,k},f)\). Writing
\(u_k(x,z):=f(x)-\hat f_{n_1,k}(z)\), the target loss and the
candidate-dependent population target of DACV are, respectively,
\begin{align*}
R^A_{n_1,k}
&=
\mathbb E\!\left[
\sup_{z\in A(X)}u_k(X,z)^2
\,\middle|\,\mathcal D_t
\right],\\
T^A_{n_1,k}
&=
\mathbb E\!\left[
\sup_{z\in A(X)}
\left\{
u_k(X,z)^2+2\xi\,u_k(X,z)
\right\}
\,\middle|\,\mathcal D_t
\right].
\end{align*}
The second identity follows from
\(
\{Y-\hat f_{n_1,k}(z)\}^2
=u_k(X,z)^2+2\xi u_k(X,z)+\xi^2
\)
after removing the candidate-independent noise term. For fixed \(z\), the
cross term is conditionally mean zero; after the supremum, however, the
maximizing perturbation can depend on \(\xi\), so \(T^A_{n_1,k}\) need not
equal \(R^A_{n_1,k}\).

\begin{lemma}[General lower bound for the adversarial target mismatch]
\label{lem:adv_target_lower_bound_main}
Assume that \(A\) is a measurable correspondence with compact values and
\(x\in A(x)\) for \(P_X\)-almost every \(x\). For each \(k\), assume that
\(u_k\) is jointly measurable in \((x,z,\mathcal D_t)\) on the graph of
\(A\), and that \(z\mapsto u_k(x,z)\) is continuous on \(A(x)\). Write
\(S_k(x):=\sup_{z\in A(x)}|u_k(x,z)|\)
and assume, almost surely, that
\(
\mathbb E\!\left[
S_k(X)^2+|\xi|S_k(X)
\,\middle|\,\mathcal D_t
\right]<\infty,
\)
while the conditional law of \(\xi\) given \((X,\mathcal D_t)\) has finite
first moment and mean zero. Then there is a selector
\(a_k^\star(x;\mathcal D_t)\in A(x)\), jointly measurable in
\((x,\mathcal D_t)\), such that
\(|u_k(x,a_k^\star(x;\mathcal D_t))|=S_k(x)\). Let
\(s_k(x):=u_k(x,a_k^\star(x;\mathcal D_t))\) and \(r_k(x):=u_k(x,x)\).
Then, almost surely,
\begin{equation}
\begin{split}
T^A_{n_1,k}-R^A_{n_1,k}
&\ge
\frac12
\mathbb E\!\biggl[
|s_k(X)-r_k(X)| \\
&\quad{}\times
\biggl\{
\mathbb E\!\left[
|s_k(X)+r_k(X)+2\xi|
\,\middle|\,
X,\mathcal D_t
\right]
-
|s_k(X)+r_k(X)|
\biggr\}
\,\biggm|\,
\mathcal D_t
\biggr].
\end{split}
\label{eq:adv_target_lower_bound_main}
\end{equation}
\end{lemma}

Conditional Jensen's inequality makes the term in braces nonnegative, so
\(T^A_{n_1,k}\ge R^A_{n_1,k}\). The gap is strict when attack-induced
residual variation and a nondegenerate noise kink occur together on a set of
positive conditional probability.

\begin{proof}[Proof of Lemma~\ref{lem:adv_target_lower_bound_main}]
The measurable maximum theorem applies under the conditions of
Lemma~\ref{lem:adv_target_lower_bound_main} and yields the jointly measurable
maximizer \(a_k^\star\) used in its statement.
Fix \(k\), and suppress the subscript \(k\). By construction,
\(|s(X)|=\sup_{z\in A(X)}|u(X,z)|\) and \(r(X)=u(X,X)\).
Write \(S(X):=\sup_{z\in A(X)}|u(X,z)|\).  The moment assumptions imply
\[
\mathbb E\!\left[
S(X)^2+|\xi|S(X)
\,\middle|\,\mathcal D_t
\right]<\infty,
\]
so all conditional expectations and applications of the tower property below
are well defined.  Since \(X\in A(X)\), we also have
\(|s(X)|\ge |r(X)|\), and the supremum in \(T^A_{n_1,k}\) may be evaluated at
both \(z=a^\star(X;\mathcal D_t)\) and \(z=X\). Hence
\begin{align*}
T^A_{n_1,k}
&\ge
\mathbb E\!\left[
\max\{s(X)^2+2\xi s(X),\,r(X)^2+2\xi r(X)\}
\middle|\mathcal D_t
\right] \\
&=
\frac12\,
\mathbb E\!\left[
s(X)^2+r(X)^2+2\xi\{s(X)+r(X)\}
+
|s(X)-r(X)|\,|s(X)+r(X)+2\xi|
\middle|\mathcal D_t
\right],
\end{align*}
Moreover,
\begin{align*}
R^A_{n_1,k}
&=\mathbb E[s(X)^2\mid\mathcal D_t],\\
\mathbb E[\xi\{s(X)+r(X)\}\mid\mathcal D_t]
&=
\mathbb E\!\left[
\mathbb E(\xi\mid X,\mathcal D_t)\{s(X)+r(X)\}
\middle|\mathcal D_t
\right]=0.
\end{align*}
Also, \(|s(X)|\ge |r(X)|\) implies
\[
r(X)^2-s(X)^2
=
-|s(X)-r(X)|\,|s(X)+r(X)|.
\]
Therefore,
\begin{align*}
T^A_{n_1,k}-R^A_{n_1,k}
&\ge
\frac12
\mathbb E\!\left[
r(X)^2-s(X)^2
+
|s(X)-r(X)|\,|s(X)+r(X)+2\xi|
\middle|\mathcal D_t
\right] \\
&=
\frac12
\mathbb E\!\left[
|s(X)-r(X)|
\left\{
|s(X)+r(X)+2\xi|-|s(X)+r(X)|
\right\}
\middle|\mathcal D_t
\right] \\
&=
\frac12
\mathbb E\!\left[
|s(X)-r(X)|
\left\{
\mathbb E\!\left[|s(X)+r(X)+2\xi|\,\middle|\,X,\mathcal D_t\right]
-
|s(X)+r(X)|
\right\}
\middle|\mathcal D_t
\right],
\end{align*}
which proves \eqref{eq:adv_target_lower_bound_main}.
\end{proof}

\subsubsection{Sufficient Conditions for Reversal}
\label{subsec:supp-proof-structural-inconsistency}

To connect \(T^A\) to the empirical DACV rule, remove the common noise-variance
term and define, for \(k=1,2\),
\[
\tilde C^A_{n_1,k}
:=
\frac{1}{n_2}
\left(
CV_{n_1,n_2}^{A,D}(k)-\sum_{i=n_1+1}^{n}\xi_i^2
\right),
\qquad
\arg\min_{k=1,2}\tilde C^A_{n_1,k}
=
\arg\min_{k=1,2}CV_{n_1,n_2}^{A,D}(k).
\]
The following result combines concentration around \(T^A\) with a
population-level reversal between \(T^A\) and \(R^A\).

\begin{proposition}[Structural inconsistency of DACV]
\label{prop:structural_inconsistency_main}
Assume the conditions of Lemma~\ref{lem:adv_target_lower_bound_main}, and
suppose there are two candidate procedures \(\mathcal A_1\) and
\(\mathcal A_2\). Suppose also that there exist constants
\(\delta,c,p_0,m_0,\eta_R>0\) and events
\(E_n\in\sigma(\mathcal D_t)\), with \(\mathbb P(E_n)\to1\), such that the
following conditions hold.
\begin{enumerate}
\item[(i)] \emph{Concentration around the direct adversarial target.}
The centered DACV scores satisfy
\(\epsilon_{n_1,n_2}^{A,D}:=
\max_{k=1,2}|\tilde C^A_{n_1,k}-T^A_{n_1,k}|=o_p(1)\).

\item[(ii)] \emph{Persistent attack-induced oscillation for \(\mathcal A_2\).}
On \(E_n\),
\[
\mathbb P\!\left(
|s_2(X)-r_2(X)|\ge \delta,\,
|s_2(X)+r_2(X)|\le c
\,\middle|\,\mathcal D_t
\right)\ge p_0.
\]

\item[(iii)] \emph{A nondegenerate noise kink.}
On \(E_n\),
\[
\inf_{|t|\le c}
\left\{
\mathbb E(|t+2\xi|\mid X=x,\mathcal D_t)-|t|
\right\}
\ge m_0
\quad\text{for \(P_{X\mid\mathcal D_t}\)-almost every \(x\)}.
\]

\item[(iv)] \emph{Negligible target mismatch for \(\mathcal A_1\).}
The first procedure satisfies
\(T^A_{n_1,1}-R^A_{n_1,1}=o_p(1)\).

\item[(v)] \emph{A moderate true adversarial robust-loss advantage for \(\mathcal A_2\).}
\[
\mathbb P\!\left\{
\eta_R\le R^A_{n_1,1}-R^A_{n_1,2}
\le \delta p_0m_0/4
\right\}\to 1.
\]
\end{enumerate}
Then the DACV selector is not selection-consistent
for the adversarial robust loss. More precisely, it selects \(\mathcal A_1\)
with probability tending to one, whereas \(R^A_{n_1,2}<R^A_{n_1,1}\) with
probability tending to one.
\end{proposition}

\begin{proof}[Proof of Proposition~\ref{prop:structural_inconsistency_main}]
Apply Lemma~\ref{lem:adv_target_lower_bound_main} to \(\mathcal A_2\), and set
\[
h_n(t,X)
:=
\mathbb E(|t+2\xi|\mid X,\mathcal D_t)-|t|.
\]
Conditional Jensen's inequality and
\(\mathbb E(\xi\mid X,\mathcal D_t)=0\) give
\[
h_n(t,X)
\ge
\left|t+2\mathbb E(\xi\mid X,\mathcal D_t)\right|-|t|
=0
\]
for every \(t\).  Thus the integrand in the lemma's lower bound is
nonnegative everywhere.  On \(E_n\), it is at least \(\delta m_0\) on the
event
\[
\left\{
|s_2(X)-r_2(X)|\ge\delta,\quad
|s_2(X)+r_2(X)|\le c
\right\}.
\]
Consequently, on \(E_n\),
\begin{align*}
T^A_{n_1,2}-R^A_{n_1,2}
&\ge
\frac12
\mathbb E\!\biggl[
|s_2(X)-r_2(X)| \\
&\quad{}\times
\biggl\{
\mathbb E\!\left[
|s_2(X)+r_2(X)+2\xi|
\,\middle|\,
X,\mathcal D_t
\right]
-
|s_2(X)+r_2(X)|
\biggr\}
\,\biggm|\,
\mathcal D_t
\biggr]  \\
&\ge
\frac12\delta m_0\,
\mathbb P\!\left(
|s_2(X)-r_2(X)|\ge \delta,\,
|s_2(X)+r_2(X)|\le c
\,\middle|\,
\mathcal D_t
\right)
\\
&\ge
\frac12\delta p_0m_0.
\end{align*}
Thus
\[
\mathbb P\!\left(
T^A_{n_1,2}-R^A_{n_1,2}
\ge
\frac12\delta p_0m_0
\right)\to 1.
\]
Together with assumptions (iv) and (v), this yields
\begin{align*}
T^A_{n_1,2}-T^A_{n_1,1}
&=
(R^A_{n_1,2}-R^A_{n_1,1})
+
(T^A_{n_1,2}-R^A_{n_1,2})
-
(T^A_{n_1,1}-R^A_{n_1,1})  \\
&\ge
-\frac14\delta p_0m_0
+
\frac12\delta p_0m_0
-
o_p(1).
\end{align*}
Hence, with \(\eta_T:=\delta p_0m_0/8\),
\[
\mathbb P\!\left(
T^A_{n_1,2}-T^A_{n_1,1}\ge \eta_T
\right)\to 1.
\]

Let \(\varepsilon\in(0,\eta_T/2)\).  By assumption (i),
\[
\mathbb P\!\left(
\epsilon_{n_1,n_2}^{A,D}\le \varepsilon,\,
T^A_{n_1,2}-T^A_{n_1,1}\ge \eta_T
\right)\to 1.
\]
On this event,
\[
\tilde C^A_{n_1,1}
\le
T^A_{n_1,1}+\varepsilon
<
T^A_{n_1,2}-\varepsilon
\le
\tilde C^A_{n_1,2},
\]
and therefore
\[
\mathbb P\!\left(
\arg\min_{k=1,2}\tilde C^A_{n_1,k}=\{1\}
\right)\to 1.
\]
Since \(\tilde C^A_{n_1,k}\) and \(CV_{n_1,n_2}^{A,D}(k)\) have
the same minimizer over \(k=1,2\), the DACV
selector chooses \(\mathcal A_1\) with probability tending to one.  Assumption
(v), however, implies
\[
\mathbb P(R^A_{n_1,2}<R^A_{n_1,1})\to 1.
\]
Thus the direct adversarial selector is not selection-consistent for the
adversarial robust loss.
\end{proof}

\subsubsection{Verification in Nested Gaussian Regression}
\label{subsec:supp-proof-gaussian-direct-inconsistency}

The following calculation verifies the sufficient conditions for the model
in Section~\ref{subsec:nested_dacv_example}. The proof of
Theorem~\ref{eacv:thm:nested} in Section~\ref{eacv:proof:nested} gives the
exact switching radii for adversarial risk, DACV, and EACV.

\begin{proposition}[Gaussian example for DACV inconsistency]
\label{prop:gaussian_example_verifies_direct_inconsistency}
In the Gaussian nested-linear setting of
Section~\ref{subsec:nested_dacv_example}, suppose that
\(\sigma>0\), \(\beta_2\neq0\), and \(n_1,n_2\to\infty\).  There is
\(r_0\in(0,1)\) such that, for each fixed \(r\in(r_0,1)\), the two OLS
candidates satisfy the hypotheses of
Proposition~\ref{prop:structural_inconsistency_main}. For every such \(r\),
\[
\mathbb P\!\left(
\arg\min_{k=1,2}CV_{n_1,n_2}^{A,D}(k)=\{1\}
\right)\to 1,
\qquad
\mathbb P\!\left(
R^A_{n_1,2}<R^A_{n_1,1}
\right)\to 1.
\]
Thus, on this radius range, DACV selects the reduced model even though the full
model is adversarially preferred, so it is not selection-consistent for the
adversarial robust loss.
\end{proposition}

\begin{proof}[Proof of Proposition~\ref{prop:gaussian_example_verifies_direct_inconsistency}]
We use the fitted coefficients from
Section~\ref{subsec:nested_dacv_example} and write
\(\tau_{n_1,2}^2=(\hat\beta_{1,n_1}-\beta_1)^2+
(\hat\beta_{2,n_1}-\beta_2)^2\).
The attack set \(A_r(x)\) is compact and contains \(x\), and the residual
maps are measurable and affine in the perturbed input. The two clean residuals are
\[
Z^{(1)}_{n_1}=(\beta_1-\hat\alpha_{n_1})X_1+\beta_2X_2,\qquad
Z_{n_1}=(\beta_1-\hat\beta_{1,n_1})X_1+(\beta_2-\hat\beta_{2,n_1})X_2 .
\]
The corresponding envelopes are \(S_1=|Z^{(1)}_{n_1}|\) and
\(S_2=|Z_{n_1}|+r|\hat\beta_{2,n_1}|\). Conditional on training they
have finite moments of every order. Independence and integrability of the
Gaussian noise then give \(\mathbb E(|\xi|S_k\mid\mathcal D_t)<\infty\),
as required by Lemma~\ref{lem:adv_target_lower_bound_main}.

For condition (i) of Proposition~\ref{prop:structural_inconsistency_main},
let \(W_{i,k}=\sup_{z\in A_r(X_i)}\{u_k(X_i,z)^2+2\xi_i u_k(X_i,z)\}\).
Its validation average is \(\tilde C^A_{n_1,k}\) and its conditional mean
is \(T^A_{n_1,k}\). Since \(|W_{i,k}|\le S_k(X_i)^2+2|\xi_i|S_k(X_i)\),
OLS consistency and Gaussian moments give
\(\max_{k=1,2}\operatorname{Var}(W_{i,k}\mid\mathcal D_t)=O_p(1)\).
Conditional Chebyshev for the two averages yields
\(\epsilon_{n_1,n_2}^{A,D}=O_p(n_2^{-1/2})=o_p(1)\).
Condition (iv) follows because the reduced fit is constant over each attack
set, so \(T^A_{n_1,1}=R^A_{n_1,1}\).

For condition (ii), for \(z=(X_1,X_2+\delta)\),
\(u_2(X,z)=Z_{n_1}-\hat\beta_{2,n_1}\delta\) and \(r_2(X)=Z_{n_1}\).  With the
convention \(\operatorname{sgn}(0)=1\), an endpoint maximizer is
\[
s_2(X)
=
Z_{n_1}+r|\hat\beta_{2,n_1}|\operatorname{sgn}(Z_{n_1}),
\]
and hence
\[
|s_2(X)-r_2(X)|=r|\hat\beta_{2,n_1}|,
\qquad
|s_2(X)+r_2(X)|
=
|2Z_{n_1}+r|\hat\beta_{2,n_1}|\operatorname{sgn}(Z_{n_1})|.
\]
Least-squares consistency gives \(\hat\beta_{2,n_1}\to\beta_2\) and
\(\tau_{n_1,2}\to0\) in probability.  Since
\(Z_{n_1}\mid\mathcal D_t\sim N(0,\tau_{n_1,2}^2)\), define
\[
\begin{split}
E_n
:={}&
\left\{
|\hat\beta_{2,n_1}|
\in
\left[\frac{|\beta_2|}{2},2|\beta_2|\right]
\right\}\\
&{}\cap
\left\{
\mathbb P\!\left(
|Z_{n_1}|\le \frac{r|\beta_2|}{2}
\,\middle|\,
\mathcal D_t
\right)
\ge\frac12
\right\}.
\end{split}
\]
Then \(E_n\in\sigma(\mathcal D_t)\) and
\(\mathbb P(E_n)\to1\).  Define the fixed constants
\[
\delta_0:=\frac{r|\beta_2|}{2},
\qquad
c_0:=3r|\beta_2|,
\qquad
p_0:=\frac12.
\]
On \(E_n\),
\[
\mathbb P\!\left(
|s_2(X)-r_2(X)|\ge \delta_0,\,
|s_2(X)+r_2(X)|\le c_0
\,\middle|\,
\mathcal D_t
\right)
\ge p_0,
\]
which verifies condition (ii).

Condition (iii) follows from the nondegenerate Gaussian validation noise. The
function \(g(t)=\mathbb E|t+2\xi|-|t|\) is continuous and strictly positive on
the compact interval \([-c_0,c_0]\), so
\[
m_0:=\inf_{|t|\le c_0}\{\mathbb E|t+2\xi|-|t|\}>0.
\]
Independence of \(\xi\) from \((X,\mathcal D_t)\) gives the required conditional
lower bound by the same \(m_0\) for
\(P_{X\mid\mathcal D_t}\)-almost every \(x\).

For condition (v), \eqref{eacv:eq:linearcenters} in
Theorem~\ref{eacv:thm:nested} and least-squares consistency give
\[
R^A_{n_1,1}-R^A_{n_1,2}\xrightarrow{p}\beta_2^2(1-r^2).
\]
Thus the full procedure is adversarially preferred for every fixed \(r<1\).
To choose one radius interval on which the upper bound in condition (v) holds,
set
\[
\underline m
:=
\inf_{|t|\le3|\beta_2|}g(t)
>0.
\]
For \(r\in[1/2,1)\), \(c_0=3r|\beta_2|\le3|\beta_2|\), and hence
\[
m_0\ge\underline m,
\qquad
\frac{\delta_0p_0m_0}{4}
=
\frac{r|\beta_2|m_0}{16}
\ge
\frac{|\beta_2|\underline m}{32}.
\]
Since \(\beta_2^2(1-r^2)\to0\) as \(r\uparrow1\), there exists
\(r_0\in(1/2,1)\) such that, for every \(r\in(r_0,1)\),
\[
0
<
\beta_2^2(1-r^2)
<
\frac{|\beta_2|\underline m}{32}
\le
\frac{\delta_0p_0m_0}{4}.
\]
For each fixed \(r\in(r_0,1)\), taking
\(\eta_R=\beta_2^2(1-r^2)/2\) verifies condition (v).

All assumptions of Proposition~\ref{prop:structural_inconsistency_main} are
verified. The claimed inconsistency of DACV
therefore follows directly from
Proposition~\ref{prop:structural_inconsistency_main}.
\end{proof}

\subsection{Separate and Joint Selection Failures}
\label{supp:selection_examples}

\subsubsection{Separate Failures of EACV and DACV}
\label{eacv:proof:preservation}
\label{eacv:proof:rate}
\label{eacv:sec:rate}

\begin{proposition}[Prediction-range inclusion]
\label{eacv:prop:range}
Write \(I_{n_1,k}^{A}(x)=[m_{n_1,k}^{A}(x),M_{n_1,k}^{A}(x)]\).
Suppose \(I_{n_1,k}^{A}(x)\subseteq I_{n_1,j}^{A}(x)\) for
\(P_X\)-almost every \(x\), and both latent risks are finite. Then, for \(P_X\)-almost every \(x\) and every \(y\),
\[
S_{n_1,k}^{A,D}(x,y)\le S_{n_1,j}^{A,D}(x,y).
\]
Consequently, \(R_{n_1,k}^{A}\le R_{n_1,j}^{A}\).
If \(I_{n_1,k}^{A}(x)\subset\operatorname{int}I_{n_1,j}^{A}(x)\)
on a set of \(P_X\)-probability \(p>0\), then the risk inequality is strict.
For a comparison of these two candidates,
\begin{equation}
\mathbb P\{\hat k_{n_1,n_2}^{A,D}\ne k\mid\mathcal D_t\}
\le(1-p)^{n_2}.
\label{eacv:eq:range-selection}
\end{equation}
In particular, if \(p=1\), DACV selects \(k\) on every nonempty validation
sample, almost surely.
\end{proposition}

\paragraph*{Proof of Proposition~\ref{eacv:prop:range}.}
The maximum of the squared loss over a smaller interval cannot exceed its
maximum over a larger interval. Apply this fact with target \(y\) to obtain
the score ordering, and with target \(f(x)\) to obtain the pointwise
latent-loss ordering. Integration gives the risk ordering.
The identity between interval and adversarial maxima remains valid when
the predictor does not attain its extrema, as shown in the proof of
Proposition~\ref{eacv:prop:centers}.

On the strict-inclusion set, each endpoint of the smaller interval is a
strict convex combination of the outer endpoints. Strict convexity of
the squared loss makes its value at each inner endpoint smaller than the
maximum at the outer endpoints, for every real target. Both score and
latent-loss inequalities are therefore strict on this set. Since \(p>0\)
and the risks are finite, \(R_{n_1,k}^{A}<R_{n_1,j}^{A}\).
If at least one validation covariate belongs to this set, DACV strictly
prefers \(k\): the other observations cannot reverse the comparison.
The conditional probability that none of the \(n_2\) independent
validation covariates belongs to the set is \((1-p)^{n_2}\).
This proves \eqref{eacv:eq:range-selection}, including any tie rule
outside the strict-inclusion set.
\qed

\paragraph*{EACV failure in Example~\ref{eacv:ex:separate}.}
Let \(X=0\), \(f(0)=0\), and \(A(0)=[-1,1]\). For \(1<b<\sqrt2\),
take \(\hat f_{n_1,1}(z)=1\) and \(\hat f_{n_1,2}(z)=b(1+z)/2\).
The centers and radii are \((1,0)\) and \((b/2,b/2)\), which give the
stated risks and population EACV scores. For every response \(y\),
\[
\begin{aligned}
S_{n_1,2}^{A,D}(0,y)
&=\max\{y^2,(y-b)^2\}\\
&\ge(1-1/b)y^2+(1/b)(y-b)^2\\
&=(y-1)^2+b-1>S_{n_1,1}^{A,D}(0,y).
\end{aligned}
\]
Thus DACV selects candidate 1 for every nonempty sample. In contrast,
\[
S_{n_1,2}^{A,E}(0,Y)-S_{n_1,1}^{A,E}(0,Y)
=(2-b)\xi+b^2/2-1.
\]
This difference is integrable and has strictly negative mean under any
fixed mean-zero noise law with finite variance. The law of large numbers
therefore gives EACV selection of candidate 2 with probability tending to
one. Its expected selected risk tends to \(b^2\), while the DACV selected
risk equals one for every sample.
\qed

\paragraph*{DACV failure and risk-rate separation in Example~\ref{eacv:ex:separate}.}

\begin{proposition}[Risk-rate separation]
\label{eacv:thm:rate}
Let \(X=0\), \(f(0)=0\), \(A(0)=[-1,1]\), and \(\xi\sim N(0,1)\).
For a predeclared \(0<a<1\), take deterministic candidates
\(\hat f_{n_1,1}(z)=az\) and \(\hat f_{n_1,2}(z)=\sqrt a\). Then
\begin{equation}
R_{n_1,1}^{A}=Q_{n_1,1}^{A}=a^2,\qquad R_{n_1,2}^{A}=Q_{n_1,2}^{A}=a,\qquad
T_{n_1,1}^{A}=a^2+2\sqrt{2/\pi} a>T_{n_1,2}^{A}=a.
\label{eacv:eq:ratecenters}
\end{equation}
The DACV population selector has risk ratio \(1/a\) relative to the oracle,
whereas the EACV population selector is the oracle.
For \(n_2\ge1\), the exact EACV error probability is
\begin{equation}
\mathbb P(\hat k_{n_1,n_2}^{A,E}=2)
=\Phi\!\left(-\frac{(1-a)\sqrt{n_2 a}}2\right),
\label{eacv:eq:exactpe}
\end{equation}
where \(\Phi\) is the standard normal distribution function.
If \(a=a_{n_2}\to0\) and
\(n_2 a_{n_2}\to\infty\), empirical DACV selects candidate 2 with probability
tending to one. For \(a_{n_2}=n_2^{-\gamma}\), \(0<\gamma<1\), the expected risks satisfy
\begin{equation}
\mathbb E R_{n_1,\hat k_{n_1,n_2}^{A,E}}^{A}\sim n_2^{-2\gamma},\qquad
\mathbb E R_{n_1,\hat k_{n_1,n_2}^{A,D}}^{A}\sim n_2^{-\gamma}.
\label{eacv:eq:rateresult}
\end{equation}
The error law and attack set remain fixed throughout this sequence.
\end{proposition}

\paragraph*{Proof of Proposition~\ref{eacv:thm:rate} and \eqref{eacv:eq:exactpe}.}
The centers and radii are $(c_{n_1,1}^{A},\rho_{n_1,1}^{A})=(0,a)$ and $(c_{n_1,2}^{A},\rho_{n_1,2}^{A})=(\sqrt a,0)$. Hence $(\theta_{n_1,1}^{A},\theta_{n_1,2}^{A})=(0,-\sqrt a)$ and both interactions $\Gamma_{n_1,k}^{A}$ are zero. This proves the risk and EACV identities. For DACV, $T_{n_1,1}^{A}=a^2+2a\mathbb{E}|\xi|=a^2+2\sqrt{2/\pi} a$ and $T_{n_1,2}^{A}=a$. Since $2\sqrt{2/\pi}>1$, their ordering is reversed.

The single-observation EACV difference, candidate 1 minus candidate 2, is
\[
 Z_{n_1,E}^{A}=\xi^2+a^2-(\xi-\sqrt a)^2=a^2-a+2\sqrt a\,\xi.
\]
Its average is exactly Gaussian with mean $-a(1-a)$ and variance $4a/n_2$, so the positive-tail error is \eqref{eacv:eq:exactpe}. Equality has probability zero.
The DACV difference is
\[
 Z_{n_1,D}^{A}=Z_{n_1,E}^{A}+2a|\xi|,
 \qquad \mathbb{E} Z_{n_1,D}^{A}=a(a+2\sqrt{2/\pi}-1)>0.
\]
Symmetry gives $\operatorname{Cov}(\xi,|\xi|)=0$, while
$\operatorname{Var}|\xi|=1-2/\pi$. Consequently
\[
 \operatorname{Var} Z_{n_1,D}^{A}=4a+4a^2(1-2/\pi).
\]
For all sufficiently small $a$, $(\mathbb{E} Z_{n_1,D}^{A})^2\ge(2\sqrt{2/\pi}-1)^2a^2$ and $\operatorname{Var} Z_{n_1,D}^{A}\le Ca$. If $n_2 a\to\infty$, Cantelli bounds the probability of selecting candidate 1 by $C/(n_2 a)\to0$.

For the expectation rates,
\[
 \mathbb{E} R_{n_1,\hat k_{n_1,n_2}^{A,E}}^{A}=a^2+(a-a^2)p_{n_1,n_2,E}^{A},\qquad
 \mathbb{E} R_{n_1,\hat k_{n_1,n_2}^{A,D}}^{A}=a-(a-a^2)p_{n_1,n_2,D}^{A},
\]
where $p_{n_1,n_2,E}^{A}=\mathbb{P}(\hat k_{n_1,n_2}^{A,E}=2)$ and $p_{n_1,n_2,D}^{A}=\mathbb{P}(\hat k_{n_1,n_2}^{A,D}=1)$. If $a=n_2^{-\gamma}$, $0<\gamma<1$, then for large $n_2$ the Gaussian tail bound gives
$p_{n_1,n_2,E}^{A}\le\exp(-n_2 a/32)$, so $p_{n_1,n_2,E}^{A}/a\to0$. Also $p_{n_1,n_2,D}^{A}\to0$. Dividing the two displays by $a^2$ and $a$, respectively, proves \eqref{eacv:eq:rateresult}.
\qed

\paragraph*{A samplewise comparison.}

\begin{proposition}[DACV can be strictly better on every sample]\label{eacv:prop:reverse}
Let $X=0$, $f(0)=0$, ${A}(0)=[-1,1]$, and let $\xi$ take values $\pm1/10$ with equal probabilities. For
$\widehat f_{n_1,1}(z)=z-1$ and $\widehat f_{n_1,2}(z)=\sqrt3$, the latent risks are $R_{n_1,1}^{A}=4$ and $R_{n_1,2}^{A}=3$. EACV selects candidate 1 on every sample of every positive size, whereas DACV selects candidate 2 on every such sample.
\end{proposition}

\begin{proof}

In Proposition~\ref{eacv:prop:reverse}, the centers and radii are $(-1,1)$ and $(\sqrt3,0)$, giving risks $4$ and $3$. For every observed response $Y=\xi\in\{-1/10,1/10\}$,
\[
 S_{n_1,1}^{A,E}-S_{n_1,2}^{A,E}=-1+2(1+\sqrt3)\xi<0,
\]
because its maximum is $-1+(1+\sqrt3)/5<0$. Also $1+\xi>0$, so
\[
 S_{n_1,1}^{A,D}-S_{n_1,2}^{A,D}=(2+\xi)^2-(\xi-\sqrt3)^2
 =1+2(2+\sqrt3)\xi .
\]
Its minimum over the two possible responses is \(1-(2+\sqrt3)/5>0\).
Averaging preserves both strict signs on every nonempty validation sample.
\end{proof}

\subsubsection{Joint Failure and Common Convex Combinations}
\label{eacv:proof:counterexamples}

\begin{proposition}[Agreement can be persistently wrong]
\label{eacv:prop:joint}
Let \(X=0\), \(f(0)=0\), \(A(0)=[-1,1]\), and \(\xi\sim N(0,1)\).
For \(\hat f_{n_1,1}(z)=z\) and \(\hat f_{n_1,2}(z)=-3/5+(3/5)z\),
the adversarial risks satisfy \(R_{n_1,1}^{A}=1<R_{n_1,2}^{A}=36/25\),
and both EACV and DACV select candidate 2 with probability tending to
one as \(n_2\to\infty\).
\end{proposition}

Proposition~\ref{eacv:prop:joint} also applies to every criterion
\begin{equation}
\begin{split}
CV_{n_1,n_2}^{A,\lambda_{n_2}}(k)
&=(1-\lambda_{n_2})CV_{n_1,n_2}^{A,E}(k)
+\lambda_{n_2}CV_{n_1,n_2}^{A,D}(k),\\
&\hspace{2em}0\le\lambda_{n_2}\le1,
\end{split}
\label{eacv:eq:interpolation}
\end{equation}
including a weight $\lambda_{n_2}$ chosen from the validation data, provided
both candidates use the same weight. The latent risk gap is $11/25$, so
correction triggered only by a statistically small uncorrected score
difference can miss the failure. The construction covers these two
criteria and their common convex combinations; it leaves open the use of
other estimators based on the regression data.

\begin{proof}

In Proposition~\ref{eacv:prop:joint}, $(\theta_{n_1,1}^{A},\rho_{n_1,1}^{A})=(0,1)$ and $(\theta_{n_1,2}^{A},\rho_{n_1,2}^{A})=(3/5,3/5)$. Therefore
\[
 R_{n_1,1}^{A}=1,\quad R_{n_1,2}^{A}=36/25,\quad Q_{n_1,1}^{A}=1,\quad Q_{n_1,2}^{A}=18/25.
\]
The EACV population difference candidate 1 minus 2 is $7/25>0$. DACV gives $T_{n_1,1}^{A}=1+2\sqrt{2/\pi}$ and
\[
 T_{n_1,2}^{A}=18/25+(6/5)\mathbb{E}|3/5+\xi|
 \le18/25+(6/5)(3/5+\sqrt{2/\pi})=36/25+(6/5)\sqrt{2/\pi}.
\]
Thus
\[
 T_{n_1,1}^{A}-T_{n_1,2}^{A}\ge(4/5)\sqrt{2/\pi}-11/25>0;
\]
for example, $\pi<4$ implies $\sqrt{2/\pi}>1/\sqrt2>11/20$. Both score differences have finite variances, so their empirical averages converge to strictly positive means. On an event with probability tending to one they are both at least a fixed positive constant $c$. Every common convex combination then has normalized difference at least $(1-\lambda_{n_2})c+\lambda_{n_2}c=c$, even if $\lambda_{n_2}$ depends on the validation data. It chooses candidate 2.

\end{proof}

\section{AACV: Consistency, Corrections, and Oracle Inequality}
\label{supp:aacv_proofs}

\subsection{Pairwise Consistency}
\label{subsec:supp-proof-aacv-consistency}

\begin{proof}[Proof of Theorem~\ref{thm:adv_consistency_main}]
For each validation observation put \(a_{i,k}=|\theta_{i,k}^A|+\rho_{i,k}^A\)
and \(Z_{i,k}=a_{i,k}^2\). Conditional on training, \(Z_{i,k}\) has mean
\(R_{n_1,k}^A\). Assumption~\ref{ass:adversarial_moments} gives the fourth
moment bound for \(a_{i,k}\) in \eqref{supp:eq:pairwise-empirical-separation}.
With \(s=s_{n_1}^A\), that bound and \eqref{eq:split_adv_main} imply
\(\max_{k=1,2}|\bar Z_k-R_{n_1,k}^A|=o_p(s^2)\) and
\(\max_{k=1,2}\bar Z_k=O_p(s^2)\).

Subtracting the common squared noise from the average AACV score leaves
\[
\frac{CV_{n_1,n_2}^{A,\psi}(k)}{n_2}-\overline{\xi^2}
=\bar Z_k+2\overline{\xi\theta_k^A}
  +2\overline{\rho_k^A(\hat\psi_k^A-|\theta_k^A|)}.
\]
Condition on \(\mathcal F_v=\sigma(\mathcal D_t,X_{n_1+1},\ldots,X_n)\).
The noise term has mean zero and conditional variance at most
\(4\bar\sigma^2\bar Z_k/n_2\), since \(|\theta_{i,k}^A|\le a_{i,k}\).
After division by \(s^4\), this bound is \(O_p(1/(n_2s^2))=o_p(1)\).
Equation~\eqref{supp:eq:conditional-small-error} gives
\(2\overline{\xi\theta_k^A}=o_p(s^2)\).

For the correction, let \(m_{i,k}=\mathbb E(\hat\psi_{i,k}^A\mid
\mathcal D_t,X_i)\). By locality this is also its conditional mean given
\(\mathcal F_v\). On the event of Assumption~\ref{ass:abstract_psi},
Cauchy--Schwarz and \(\rho_{i,k}^A\le a_{i,k}\) bound the absolute
conditional bias \(2|\overline{\rho_k^A(m_k-|\theta_k^A|)}|\) by
\(2b_n^A\sqrt{\bar Z_k}\). Conditional independence across \(i\) gives
\[
\operatorname{Var}\!\left(2\overline{\rho_k^A(\hat\psi_k^A-m_k)}
                          \mid\mathcal F_v\right)
\le \frac{4v_n^A}{n_2}\bar Z_k .
\]
The bias divided by \(s^2\) is \(O_p(b_n^A/s)=o_p(1)\).
On the same \(\mathcal F_v\)-measurable event, the variance bound divided
by \(s^4\) is \(O_p(v_n^A/(n_2s^2))=o_p(1)\). Its complement has
probability \(o(1)\), so \eqref{supp:eq:conditional-small-error} gives
\(2\overline{\rho_k^A(\hat\psi_k^A-m_k)}=o_p(s^2)\).
Adding these bounds for each of the two candidates yields
\[
\frac{CV_{n_1,n_2}^{A,\psi}(2)-CV_{n_1,n_2}^{A,\psi}(1)}{n_2}
=R_{n_1,2}^A-R_{n_1,1}^A+o_p(s^2).
\]
The argument following \eqref{supp:eq:pairwise-risk-separation} proves
\(\mathbb P(\hat k_{n_1,n_2}^{A,\psi}=1)\to1\).
\end{proof}

\subsection{Constructions of the Alignment Correction}
\label{subsec:supp-aacv-additional-details}

\subsubsection{Gaussian--Hermite Correction}
\label{subsec:supp-proof-gaussian-hybrid}
\label{subsec:supp-proof-gaussian-known-error}

The probabilists' Hermite polynomials are defined by
\[
\mathcal{H}_m(x):=(-1)^m e^{x^2/2}\frac{d^m}{dx^m}e^{-x^2/2}.
\]

\begin{lemma}[Hermite translation and orthogonality]
\label{lem:hermite_translation_orthogonality_main}
Let \(\mathcal H_\ell\) denote the probabilists' Hermite polynomial, and let
\(Z\sim N(0,1)\). For any \(a\in\mathbb R\) and integer \(\ell\ge0\),
\[
\mathcal H_\ell(x+a)
=
\sum_{j=0}^{\ell}
\binom{\ell}{j}a^j\mathcal H_{\ell-j}(x).
\]
Moreover, for integers \(p,q\ge0\),
\[
\mathbb E\{\mathcal H_p(Z)\mathcal H_q(Z)\}
=
p!\,\mathbf 1\{p=q\}.
\]
\end{lemma}

\begin{proof}
The generating function for the probabilists' Hermite polynomials is
\[
\exp\{tx-t^2/2\}
=
\sum_{\ell=0}^\infty \mathcal H_\ell(x)\frac{t^\ell}{\ell!}.
\]
Replacing \(x\) by \(x+a\) gives
\[
\exp\{t(x+a)-t^2/2\}
=
\left(\sum_{j=0}^\infty a^j\frac{t^j}{j!}\right)
\left(\sum_{r=0}^\infty \mathcal H_r(x)\frac{t^r}{r!}\right).
\]
Comparing the coefficient of \(t^\ell/\ell!\) gives the translation formula.
For orthogonality, use the same generating function twice:
\[
\mathbb E\!\left[
\exp\{sZ-s^2/2\}\exp\{tZ-t^2/2\}
\right]
=
\exp\{st\}.
\]
Expanding both sides in powers of \(s\) and \(t\) and comparing coefficients
gives
\[
\frac{\mathbb E\{\mathcal H_p(Z)\mathcal H_q(Z)\}}{p!\,q!}
=
\frac{\mathbf 1\{p=q\}}{p!},
\]
which proves the claim.
\end{proof}

\begin{lemma}[Chebyshev and Hermite bounds used in the Gaussian correction]
\label{lem:cailow_bounds_main}
Let
\[
G_J(u)
=
\frac{2}{\pi}T_0(u)
+
\frac{4}{\pi}\sum_{j=1}^{J}
(-1)^{j+1}\frac{T_{2j}(u)}{4j^2-1}
=
\sum_{m=0}^J g_{2m}u^{2m}.
\]
Then
\[
\sup_{|u|\le1}\left|G_J(u)-|u|\right|
\le
\frac{2}{\pi(2J+1)},
\qquad
\max_{0\le m\le J}|g_{2m}|\le 2^{3J}.
\]
In addition, if \(Z\sim N(\mu,1)\), \(|\mu|\le M\), and \(M^2\ge \ell\), then
\[
\mathbb E\{\mathcal H_\ell^2(Z)\}\le (2M^2)^\ell .
\]
\end{lemma}

\begin{proof}
For the truncation used by \textcite{CaiLow2011},
\(|T_q(u)|\le1\) on \([-1,1]\), and
\(\sum_{j>J}(4j^2-1)^{-1}=1/\{2(2J+1)\}\) by telescoping.
These give the approximation bound. The recurrence
\(T_{q+1}=2uT_q-T_{q-1}\) bounds the sum of the absolute monomial
coefficients of \(T_q\) by \((1+\sqrt2)^q\), by induction.
The absolute Chebyshev coefficients in \(G_J\) sum to at most \(4/\pi\).
Thus each \(|g_{2m}|\le(4/\pi)(1+\sqrt2)^{2J}\le 2^{3J}\) for
\(J\ge1\), and \(G_0=2/\pi\).

By Lemma~\ref{lem:hermite_translation_orthogonality_main},
\(\mathbb E\mathcal H_\ell(Z)^2
=\sum_{a=0}^{\ell}\binom{\ell}{a}^2a!\,\mu^{2(\ell-a)}\).
Using \(\binom{\ell}{a}a!\le\ell^a\) bounds the sum by
\((\mu^2+\ell)^\ell\le(2M^2)^\ell\) for \(\ell\ge1\).
For \(\ell=0\) the moment is one.
\end{proof}

\begin{lemma}[Derivative envelope for the Chebyshev truncation]
\label{lem:chebyshev_derivative_envelope_main}
For \(J\ge1\), let \(G_J\) be as in
Lemma~\ref{lem:cailow_bounds_main}. There is a universal constant \(C_D>0\)
such that, for every \(1\le a\le2J\),
\[
\sup_{|u|\le1}|G_J^{(a)}(u)|
\le
\left(\frac{C_DJ^2}{a}\right)^a .
\]
Consequently, for every \(\lambda\ge0\),
\[
\sum_{a=1}^{2J}
\frac{\lambda^{2a}}{a!}
\left\{\sup_{|u|\le1}|G_J^{(a)}(u)|\right\}^2
\le
C_D\left[
\exp\!\left\{
C_D(\lambda^2J^4)^{1/3}
\right\}
-1
\right].
\]
\end{lemma}

\begin{proof}
We use the standard derivative bound for Chebyshev polynomials,
\[
\sup_{|u|\le1}|T_q^{(a)}(u)|
\le
\frac{q^{2a}}{(2a-1)!!},
\qquad 1\le a\le q.
\]
We spell out the ingredients. For \(\lambda>0\), the Gegenbauer polynomials
\(C_m^{(\lambda)}\) are defined by the generating function
\[
(1-2ut+t^2)^{-\lambda}
=
\sum_{m=0}^{\infty}C_m^{(\lambda)}(u)t^m .
\]
The second-kind Chebyshev polynomial satisfies \(U_m=C_m^{(1)}\), and
\(T_q'(u)=qU_{q-1}(u)\). Differentiating the generating function with respect
to \(u\) gives
\[
\frac{d}{du}C_m^{(\lambda)}(u)
=
2\lambda C_{m-1}^{(\lambda+1)}(u),\qquad m\ge1.
\]
Iterating this identity yields, for \(0\le r\le m\),
\[
\frac{d^r}{du^r}C_m^{(\lambda)}(u)
=
2^r(\lambda)_r C_{m-r}^{(\lambda+r)}(u),
\]
where \((\lambda)_r=\lambda(\lambda+1)\cdots(\lambda+r-1)\). Applying this
with \(m=q-1\), \(\lambda=1\), and \(r=a-1\) gives
\[
\frac{d^a}{du^a}T_q(u)
=
q2^{a-1}(a-1)!C_{q-a}^{(a)}(u),
\qquad 1\le a\le q.
\]
For positive Gegenbauer parameter, the endpoint controls the sup-norm:
\[
\sup_{|u|\le1}|C_m^{(\lambda)}(u)|\le C_m^{(\lambda)}(1).
\]
Indeed, Gegenbauer's integral representation expresses
\(C_m^{(\lambda)}(u)\), up to a positive normalizing constant, as
\[
\int_0^\pi
\{u+i(1-u^2)^{1/2}\cos\phi\}^{m}
\sin^{2\lambda-1}\phi\,d\phi ,
\qquad |u|\le1.
\]
The complex power has modulus at most one. Integrating against the positive
weight \(\sin^{2\lambda-1}\phi\) bounds the modulus by its value at \(u=1\). Hence the maximum of \(|T_q^{(a)}|\) is bounded by \(T_q^{(a)}(1)\).
Finally, evaluating the generating function at \(u=1\) gives
\[
C_m^{(\lambda)}(1)=\frac{(2\lambda)_m}{m!}.
\]
Therefore
\[
\begin{aligned}
T_q^{(a)}(1)
&=
q2^{a-1}(a-1)!
\frac{(2a)_{q-a}}{(q-a)!}  \\
&=
\frac{q^2(q^2-1^2)\cdots(q^2-(a-1)^2)}
{1\cdot3\cdots(2a-1)}
\le
\frac{q^{2a}}{(2a-1)!!}.
\end{aligned}
\]
If \(a>q\), the derivative is zero.

Using the Chebyshev expansion of \(G_J\) and
\((4j^2-1)^{-1}\le Cj^{-2}\), we obtain
\[
\begin{aligned}
\sup_{|u|\le1}|G_J^{(a)}(u)|\le
C\sum_{j=1}^{J}
j^{-2}\sup_{|u|\le1}|T_{2j}^{(a)}(u)| \le
C\frac{4^a}{(2a-1)!!}
\sum_{j=1}^{J}j^{2a-2}
\le
C\frac{4^aJ^{2a-1}}{(2a-1)!!}.
\end{aligned}
\]
Because \((2a-1)!!\ge (2a/e)^a\), the last display is bounded by
\((C_DJ^2/a)^a\), after increasing \(C_D\).

It remains to sum over \(a\). With \(y=C_D\lambda^2J^4\), Stirling's lower
bound \(a!\ge(a/e)^a\) gives
\[
\frac{\lambda^{2a}}{a!}
\left(\frac{C_DJ^2}{a}\right)^{2a}
\le
\left(\frac{Cy}{a^3}\right)^a .
\]
The elementary bound
\[
\sum_{a=1}^{\infty}\left(\frac{y}{a^3}\right)^a
\le
C\{\exp(Cy^{1/3})-1\},\qquad y\ge0,
\]
follows by splitting the sum at \(2y^{1/3}\) and using geometric decay in the
tail. Applying this bound, with constants enlarged, proves the claim.
\end{proof}

\begin{proof}[Proof of Proposition~\ref{prop:gaussian_hybrid_bounds_main}]
By Assumption~\ref{ass:uniform_envelope},
\(\mathbb P(\mathcal E^{BE}_{n_1})\to1\). On this event, the envelope bound
applies to the finite validation sample (up to null sets). For each \(i\) and
\(k\), the endpoints
\[
M^A_{i,k}:=\sup_{x'\in A(X_i)}\hat f_{n_1,k}(x'),
\qquad
m^A_{i,k}:=\inf_{x'\in A(X_i)}\hat f_{n_1,k}(x')
\]
both lie in \([f(X_i)-B_{n_1},f(X_i)+B_{n_1}]\). Their midpoint
\(c^A_{i,k}\) therefore lies in the same interval, which gives
\(|\theta^A_{i,k}|\le B_{n_1}\). The same endpoint bound gives
\(M^A_{i,k}-m^A_{i,k}\le2B_{n_1}\), hence
\(\rho^A_{i,k}\le B_{n_1}\). Fix \(i\) and \(k\), and condition on
\((\mathcal D_t,X_i)\). Write
\[
\theta=\theta^A_{i,k},\qquad c=c^A_{i,k},\qquad
\sigma=\sigma_i,\qquad W=Y_i-c=\theta+\xi_i .
\]
Then \(W/\sigma\sim N(\theta/\sigma,1)\). Since
\[
\mathbb E\!\left[
\mathcal H_{2m}\!\left(\frac{W}{\sigma}\right)
\middle| \mathcal D_t,X_i
\right]
=
\left(\frac{\theta}{\sigma}\right)^{2m},
\]
we have
\[
\begin{aligned}
\mathbb E\!\left(\hat\psi^{A,BE}_{i,k}\mid \mathcal D_t,X_i\right)=
\sum_{m=0}^{J_n}g_{2m}B_{n_1}^{1-2m}\theta^{2m}=
B_{n_1}G_{J_n}\!\left(\frac{\theta}{B_{n_1}}\right).
\end{aligned}
\]
On \(\mathcal E^{BE}_{n_1}\), \(|\theta|\le B_{n_1}\). Lemma~\ref{lem:cailow_bounds_main}
therefore gives
\[
\left|
\mathbb E\!\left(\hat\psi^{A,BE}_{i,k}\mid \mathcal D_t,X_i\right)-|\theta|
\right|
\le
\frac{2B_{n_1}}{\pi(2J_n+1)}.
\]
Taking the maximum over \(i\) and \(k\) proves
\eqref{eq:gaussian_hybrid_bias_main}.

It remains to bound the conditional variance. For \(\ell\ge0\), define
\[
V_\ell:=\sigma^\ell \mathcal H_\ell(W/\sigma).
\]
Let \(Z\sim N(0,1)\). Conditionally on \((\mathcal D_t,X_i)\), write
\(W=\theta+\sigma Z\). By
Lemma~\ref{lem:hermite_translation_orthogonality_main},
\[
\begin{aligned}
V_\ell=
\sigma^\ell \mathcal H_\ell(Z+\theta/\sigma)=
\sum_{j=0}^{\ell}
\binom{\ell}{j}\theta^j\sigma^{\ell-j}
\mathcal H_{\ell-j}(Z).
\end{aligned}
\]
Therefore,
\[
\begin{aligned}
\mathbb E(V_\ell^2\mid\mathcal D_t,X_i)=
\sum_{j=0}^{\ell}\sum_{j'=0}^{\ell}
\binom{\ell}{j}\binom{\ell}{j'}
\theta^{j+j'}\sigma^{2\ell-j-j'} \times
\mathbb E\{\mathcal H_{\ell-j}(Z)\mathcal H_{\ell-j'}(Z)\}.
\end{aligned}
\]
The orthogonality in
Lemma~\ref{lem:hermite_translation_orthogonality_main} leaves only the terms
with \(j=j'\). Hence
\[
\begin{aligned}
\mathbb E(V_\ell^2\mid\mathcal D_t,X_i)
=
\sum_{j=0}^{\ell}
\binom{\ell}{j}^2
\theta^{2j}\sigma^{2\ell-2j}(\ell-j)! =
\ell!\sum_{j=0}^{\ell}\binom{\ell}{j}
\frac{\theta^{2j}\sigma^{2\ell-2j}}{j!}.
\end{aligned}
\]
On \(\mathcal E^{BE}_{n_1}\), \(|\theta|\le B_{n_1}\) and
\(\sigma\le\bar\sigma\), so
\[
\mathbb E(V_\ell^2\mid\mathcal D_t,X_i)
\le
\ell!\,(B_{n_1}^2+\bar\sigma^2)^\ell .
\]
If \(J_n=0\), then \(\hat\psi^{A,BE}_{i,k}=2B_{n_1}/\pi\) is deterministic, so
the variance is zero. Assume next that \(J_n\ge1\). The \(m=0\) term in
\(\hat\psi^{A,BE}_{i,k}\) is still deterministic, and
\[
\hat\psi^{A,BE}_{i,k}
-
\mathbb E(\hat\psi^{A,BE}_{i,k}\mid\mathcal D_t,X_i)
=
\sum_{m=1}^{J_n}
g_{2m}B_{n_1}^{1-2m}
\{V_{2m}-\mathbb E(V_{2m}\mid\mathcal D_t,X_i)\}.
\]
Taking the conditional \(L_2\) norm and applying Minkowski's inequality gives
\[
\begin{aligned}
&\operatorname{Var}\!\left(
\hat\psi^{A,BE}_{i,k}\mid\mathcal D_t,X_i
\right)^{1/2}  \le
\sum_{m=1}^{J_n}
|g_{2m}|B_{n_1}^{1-2m}
\operatorname{Var}(V_{2m}\mid\mathcal D_t,X_i)^{1/2}.
\end{aligned}
\]
Since
\(\operatorname{Var}(V_{2m}\mid\mathcal D_t,X_i)
\le \mathbb E(V_{2m}^2\mid\mathcal D_t,X_i)\), the second-moment bound above
implies
\[
\operatorname{Var}(V_{2m}\mid\mathcal D_t,X_i)^{1/2}
\le
\left\{(2m)!(B_{n_1}^2+\bar\sigma^2)^{2m}\right\}^{1/2}.
\]
Therefore
\[
\begin{aligned}
\operatorname{Var}\!\left(\hat\psi^{A,BE}_{i,k}\mid\mathcal D_t,X_i\right)^{1/2}
&\le
\sum_{m=1}^{J_n}
|g_{2m}|B_{n_1}^{1-2m}
\left\{(2m)!(B_{n_1}^2+\bar\sigma^2)^{2m}\right\}^{1/2}.
\end{aligned}
\]
For \(1\le m\le J_n\), Lemma~\ref{lem:cailow_bounds_main} gives
\(|g_{2m}|\le2^{3J_n}\), while
\[
\{(2m)!\}^{1/2}\le (2m)^m\le(2J_n)^{J_n}
\]
and
\[
B_{n_1}^{1-2m}(B_{n_1}^2+\bar\sigma^2)^m
=
B_{n_1}
\left(1+\frac{\bar\sigma^2}{B_{n_1}^2}\right)^m
\le
B_{n_1}
\left(1+\frac{\bar\sigma^2}{B_{n_1}^2}\right)^{J_n}.
\]
Summing the \(J_n\) terms gives
\[
\operatorname{Var}\!\left(\hat\psi^{A,BE}_{i,k}\mid\mathcal D_t,X_i\right)^{1/2}
\le
B_{n_1}J_n2^{3J_n}(2J_n)^{J_n}
\left(1+\frac{\bar\sigma^2}{B_{n_1}^2}\right)^{J_n}.
\]
After squaring and increasing \(C_v\), this proves the first bound inside the
minimum defining \(\mathfrak v_{J_n}(B_{n_1})\).

For the derivative bound write \(t=\theta/B_{n_1}\),
\(\lambda=\sigma/B_{n_1}\), and \(G=G_{J_n}\).

On \(\mathcal E^{BE}_{n_1}\), \(|t|\le1\), and \(\lambda\le
\bar\sigma/B_{n_1}\). Since \(W=\theta+\sigma Z\),
\[
\hat\psi^{A,BE}_{i,k}
=
B_{n_1}\sum_{m=0}^{J_n}
g_{2m}\lambda^{2m}
\mathcal H_{2m}(Z+t/\lambda).
\]
Using the translation formula and then collecting the coefficient of
\(\mathcal H_a(Z)\) gives
\[
\begin{aligned}
\hat\psi^{A,BE}_{i,k}=
B_{n_1}\sum_{m=0}^{J_n}g_{2m}
\sum_{a=0}^{2m}
\binom{2m}{a}t^{2m-a}\lambda^a\mathcal H_a(Z) =
B_{n_1}\sum_{a=0}^{2J_n}
\frac{\lambda^a}{a!}G^{(a)}(t)\mathcal H_a(Z).
\end{aligned}
\]
The \(a=0\) term is \(B_{n_1}G(t)\), the conditional expectation. By the
orthogonality in Lemma~\ref{lem:hermite_translation_orthogonality_main},
\[
\operatorname{Var}\!\left(\hat\psi^{A,BE}_{i,k}\mid\mathcal D_t,X_i\right)
=
B_{n_1}^2
\sum_{a=1}^{2J_n}
\frac{\lambda^{2a}}{a!}\{G^{(a)}(t)\}^2.
\]
Lemma~\ref{lem:chebyshev_derivative_envelope_main}, with
\(\lambda\le\bar\sigma/B_{n_1}\), yields
\[
\operatorname{Var}\!\left(\hat\psi^{A,BE}_{i,k}\mid\mathcal D_t,X_i\right)
\le
C_vB_{n_1}^2
\left[
\exp\!\left\{
C_v\left(\frac{\bar\sigma^2J_n^4}{B_{n_1}^2}\right)^{1/3}
\right\}-1
\right],
\]
after increasing \(C_v\). Together with the triangular bound, this proves
\eqref{eq:gaussian_hybrid_var_main}.

If \(J_n\ge1\) and \(B_{n_1}^2\ge2J_n\bar\sigma^2\), the exponent's factor
\((\bar\sigma^2J_n^4/B_{n_1}^2)^{1/3}\) is at most \(J_n\), so the variance
is at most \(C_v B_{n_1}^2 e^{C_v J_n}\) after increasing \(C_v\).
For \(J_n=0\) the correction equals the constant \(2B_{n_1}/\pi\).
\end{proof}

\paragraph*{Consistency and degree selection.}

\begin{proof}[Proof of Corollary~\ref{thm:gaussian_known_error_main}]
The estimator \(\hat\psi^{A,BE}_{i,k}\) is constructed observationwise from
\((\mathcal D_t,X_i,Y_i)\) and deterministic tuning constants. Hence the
locality requirement in Assumption~\ref{ass:abstract_psi} holds. The i.i.d.\
sampling model then gives conditional independence across validation
observations.

By Proposition~\ref{prop:gaussian_hybrid_bounds_main}, on
\(\mathcal E^{BE}_{n_1}\), the conditional bias and variance are bounded by
\[
b_n^A=\frac{2B_{n_1}}{\pi(2J_n+1)},
\qquad
v_n^A=\mathfrak v_{J_n}(B_{n_1}).
\]
If \(v_n^A=0\), it may be replaced in Assumption~\ref{ass:abstract_psi} by the
positive upper bound \(1\); the split condition implies
\(n_2(s_{n_1}^A)^2\to\infty\), so this replacement still
satisfies the required variance rate. Since
\(\mathbb P(\mathcal E^{BE}_{n_1})\to1\), these bounds verify
Assumption~\ref{ass:abstract_psi} with probability tending to one.

The first rate condition in Corollary~\ref{thm:gaussian_known_error_main} gives
\(b_n^A=o(s_{n_1}^A)\). The second gives
\[
\frac{v_n^A}{n_2(s_{n_1}^A)^2}
\to 0.
\]
Hence the correction-rate conditions hold, the Gaussian validation-error
condition implies Assumption~\ref{ass:validation_noise}, and
Theorem~\ref{thm:adv_consistency_main} applies.
\end{proof}

An explicit admissible sequence of truncation orders follows from the same bounds. If
\(B_{n_1}\) is bounded above and below by positive constants, write
\(N_n:=n_2(s_{n_1}^A)^2\). Suppose further that
\[
N_n\to\infty,
\qquad
s_{n_1}^A\frac{\log N_n}{\log\log N_n}\to\infty.
\]
Then the choice
\[
J_n=\left\lfloor c\frac{\log N_n}{\log\log N_n}\right\rfloor
\]
with \(c>0\) small enough gives
\(\mathfrak v_{J_n}(B_{n_1})\le N_n^{1/2+o(1)}=o(N_n)\). Moreover,
\[
\frac{B_{n_1}}{J_n+1}
=
O\!\left(\frac{\log\log N_n}{\log N_n}\right)
=o(s_{n_1}^A),
\]
where the last equality follows from the additional rate condition. Thus both
rate conditions in Corollary~\ref{thm:gaussian_known_error_main} hold.

\paragraph*{A global Gaussian construction.}
The main construction uses the envelope to approximate \(|\theta|\) only on
\([-B_{n_1},B_{n_1}]\). The global hybrid estimator of
\textcite[Proposition~1]{CaiLow2011} uses Gaussian splitting and truncation
without requiring this envelope. After rescaling, the uniform upper bounds
on absolute bias and conditional variance are \(O(\bar\sigma/\sqrt{\log n_2})\)
and \(O(\bar\sigma^2 n_2^{1/2}\log^5 n_2)\), respectively.

\subsubsection{Reciprocal-Transform Correction}
\label{subsec:supp-proof-transform-known-error}

\begin{proof}[Proof of Corollary~\ref{thm:transform_known_error_main}]
The conditional characteristic function \(\varphi_{\xi,i}\) is continuous
in \(t\), so the infimum of \(|\varphi_{\xi,i}|\) on the working band
equals its infimum over a countable dense subset. The branch condition in
\eqref{eq:transform_estimator_main} is therefore measurable with respect
to \((\mathcal D_t,X_i)\). When it holds, the reciprocal is bounded on the
band and \(t_n>0\), so the integral is absolutely convergent for every
residual; otherwise the correction is zero.
For each fixed \(k\), conditional independence of
\(\{\hat\psi^{A,TR}_{i,k}:n_1+1\le i\le n\}\) given
\((\mathcal D_t,\{X_i:n_1+1\le i\le n\})\) follows from the i.i.d.\ sampling
model because \(\hat\psi^{A,TR}_{i,k}\) is an observationwise measurable
function of \((\mathcal D_t,X_i,Y_i)\). The i.i.d.\ sampling model also
implies that conditioning on the other validation covariates does not
change its conditional law, which verifies locality in
Assumption~\ref{ass:abstract_psi}.

Fix \(i\) with \(n_1+1\le i\le n\) and \(k\in\{1,2\}\). Conditional on \((\mathcal D_t,X_i)\),
\[
W^A_{i,k}=\theta^A_{i,k}+\xi_i,
\qquad
\mathbb E\!\left(e^{itW^A_{i,k}}\mid \mathcal D_t,X_i\right)
=
e^{it\theta^A_{i,k}}\varphi_{\xi,i}(t).
\]
On \(E_n^{\mathrm{band}}\), every observation uses the integral branch in
\eqref{eq:transform_estimator_main}. The bounded reciprocal permits
interchanging conditional expectation and integration, giving
\begin{equation}
\mathbb E\!\left(
\hat\psi^{A,TR}_{i,k}\mid \mathcal D_t,X_i
\right)
=
\frac{2}{\pi}
\int_{t_n}^{T_n}
\frac{1-\cos(t\theta^A_{i,k})}{t^2}\,dt.
\label{eq:transform_mean_main}
\end{equation}
Using
\begin{equation}
|u|
=
\frac{2}{\pi}\int_0^\infty \frac{1-\cos(tu)}{t^2}\,dt,
\qquad u\in\mathbb R,
\label{eq:absolute_value_fourier_main}
\end{equation}
together with \(1-\cos u\le u^2/2\) and \(1-\cos u\le 2\), we obtain
\begin{equation}
\left|
\mathbb E\!\left(
\hat\psi^{A,TR}_{i,k}\mid \mathcal D_t,X_i
\right)-|\theta^A_{i,k}|
\right|
\le
\frac{(\theta^A_{i,k})^2t_n}{\pi}
+
\frac{4}{\pi T_n}.
\label{eq:transform_bias_raw_main}
\end{equation}

Let
\[
E_{n_1}^{\mathrm{env}}
:=
\left\{
\max_{k=1,2}L_{R,\infty,\infty}(\hat f_{n_1,k},f)\le B_{n_1}
\right\}.
\]
By Assumption~\ref{ass:uniform_envelope}, \(\mathbb P(E_{n_1}^{\mathrm{env}})\to 1\). On this event,
\[
|\theta^A_{i,k}|
\le
a_{i,k}^A
=
\sup_{x'\in A(X_i)}
|f(X_i)-\hat f_{n_1,k}(x')|
\le B_{n_1},
\]
and therefore on \(E_{n_1}^{\mathrm{env}}\cap E_n^{\mathrm{band}}\),
\begin{equation}
\sup_{n_1+1\le i\le n}\max_{k=1,2}
\left|
\mathbb E\!\left(
\hat\psi^{A,TR}_{i,k}\mid \mathcal D_t,X_i
\right)-|\theta^A_{i,k}|
\right|
\le
C\bigl(B_{n_1}^2t_n+T_n^{-1}\bigr).
\label{eq:transform_bias_bound_main}
\end{equation}

It remains to bound the conditional variance on \(E_n^{\mathrm{band}}\).
Put
\[
Z_{i,k}(t):=e^{itW^A_{i,k}}/\varphi_{\xi,i}(t).
\]
By Minkowski's integral inequality and \(\mathrm{Var}(\Re Z)\le \mathbb E|Z|^2\),
\[
\mathrm{Var}\!\left(\hat\psi^{A,TR}_{i,k}\mid \mathcal D_t,X_i\right)^{1/2}
\le
\frac{2}{\pi}
\int_{t_n}^{T_n}
\frac{
\mathbb E\!\left(|Z_{i,k}(t)|^2\mid \mathcal D_t,X_i\right)^{1/2}
}{t^2}\,dt.
\]
Since \(|e^{itW^A_{i,k}}|=1\), on \(E_n^{\mathrm{band}}\),
\[
\mathbb E\!\left(|Z_{i,k}(t)|^2\mid \mathcal D_t,X_i\right)^{1/2}
=
\frac{1}{|\varphi_{\xi,i}(t)|}.
\]
Thus, on \(E_n^{\mathrm{band}}\),
\begin{equation}
\mathrm{Var}\!\left(\hat\psi^{A,TR}_{i,k}\mid \mathcal D_t,X_i\right)
\le
C\left(
\int_{t_n}^{T_n}\frac{dt}{t^2\,|\varphi_{\xi,i}(t)|}
\right)^2
\le
C\kappa_n^2.
\label{eq:transform_var_bound_main}
\end{equation}

Equations \eqref{eq:transform_bias_bound_main} and \eqref{eq:transform_var_bound_main} verify
Assumption~\ref{ass:abstract_psi} on
\(E_{n_1}^{\mathrm{env}}\cap E_n^{\mathrm{band}}\), with
\[
b_n^A\le C\bigl(B_{n_1}^2t_n+T_n^{-1}\bigr),
\qquad
v_n^A\le C\kappa_n^2.
\]
Since \(\mathbb P(E_{n_1}^{\mathrm{env}}\cap E_n^{\mathrm{band}})\to 1\), the rate conditions in the statement imply
\[
b_n^A=o(s_{n_1}^A),
\qquad
v_n^A=o\bigl(n_2(s_{n_1}^A)^2\bigr).
\]
The conclusion follows from Theorem~\ref{thm:adv_consistency_main}.
\end{proof}

\paragraph*{Reciprocal-transform scope.}
The observationwise fallback in \eqref{eq:transform_estimator_main} makes
the correction finite for every sample and leaves it unchanged on
\(E_n^{\mathrm{band}}\). Under the finite-variance condition,
the theorem covers zero-free ordinary-smooth laws such as Laplace and centered
gamma-type errors, as well as Gaussian errors, provided the tuning sequences
control the reciprocal integral and truncation bias. Laws with zeros entering
\([t_n,T_n]\), such as uniform or Rademacher noise, or with excessively fast
reciprocal growth require a different zero-handling construction, for example
the one-sided Laplace-kernel approach of
\textcite{BelomestnyGoldenshluger2021}.

\subsubsection{Information for Unknown Error Laws}

When the validation-error law is unknown, constructing an observationwise
absolute-value correction with controlled bias and variance generally requires
additional identification information. Available routes include replicated
measurements or auxiliary noise samples
\parencite{DelaigleHallMeister2008,ComteLacour2011,KappusMabon2014},
Kotlarski-type restrictions \parencite{Kotlarski1967,LiVuong1998}, and other
identification structures
\parencite{DelaigleHall2016,GassiatLeCorffLehericy2022,CapitaoMiniconiGassiatLehericy2025}.

\subsection{Oracle Inequality for AACV}
\label{subsec:supp-proof-oracle-adversarial}
\label{subsec:supp-proof-uniform-adversarial}

\begin{proof}[Proof of Theorem~\ref{thm:oracle_adversarial_main}]
Let \(a_{i,k}=|\theta_{i,k}^A|+\rho_{i,k}^A\), \(Z_{i,k}=a_{i,k}^2\)
and \(R_k=R_{n_1,k}^A\). With bars denoting validation averages, the
centered score \(\tilde R_k=CV_{n_1,n_2}^{A,\psi}(k)/n_2-\overline{\xi^2}\)
satisfies
\[
\tilde R_k-R_k
=(\bar Z_k-R_k)+2\overline{\xi\theta_k^A}
  +2\overline{\rho_k^A(\hat\psi_k^A-|\theta_k^A|)} .
\]
On the training event of the theorem,
\(0\le Z_{i,k}\le B_{n_1}^2\), \(R_k\le U^2\), and
\(\mathbb E(Z_{i,k}^2\mid\mathcal D_t)\le(\Lambda_{n_1}^A U)^4\),
where \(U=U_{n_1}^A\). Conditional on training, independence across
validation observations gives \eqref{supp:eq:squared-loss-concentration}
with \(B=B_{n_1}\) and \(\Lambda=\Lambda_{n_1}^A\).
In particular, except on a set of conditional probability at most
\(2K_ne^{-x}\), \(\max_k\bar Z_k\le M_x^2:=U^2+d(x)\).
On this validation event, both \(\overline{(\theta_k^A)^2}\) and
\(\overline{(\rho_k^A)^2}\) are at most \(M_x^2\) for every \(k\).

Condition now on \(\mathcal F_v=\sigma(\mathcal D_t,X_{n_1+1},\ldots,X_n)\).
For each candidate the noise term has conditional mean zero and
sub-Gaussian variance proxy \(4\sigma^2\overline{(\theta_k^A)^2}/n_2\).
For the correction, set \(m_{i,k}=\mathbb E(\hat\psi_{i,k}^A\mid
\mathcal D_t,X_i)\). Locality in Assumption~\ref{ass:abstract_psi}
makes this also the conditional mean given \(\mathcal F_v\).
On the joint bias and tail event, Cauchy--Schwarz gives
\(2|\overline{\rho_k^A(m_k-|\theta_k^A|)}|\le 2b_n^A M_x\)
whenever \(\max_k\bar Z_k\le M_x^2\). Conditional independence across
\(i\) and Assumption~\ref{ass:psi_quality} give
\(2\overline{\rho_k^A(\hat\psi_k^A-m_k)}\) conditional sub-Gaussian
variance proxy \(4v_n^A\overline{(\rho_k^A)^2}/n_2\).

Apply the two sub-Gaussian bounds separately and take a union bound over
candidates and terms. Together with \eqref{supp:eq:squared-loss-concentration}
this gives
\[
\epsilon_{n_1,n_2}^{A,\psi}
\le d(x)+2\bigl\{b_n^A+(\sigma+\sqrt{v_n^A})\sqrt{2x/n_2}\bigr\}M_x .
\]
The quadratic fluctuation and each of the two noise terms contribute
at most \(2K_ne^{-x}\) to the failure probability. The training and
correction assumptions contribute a further \(o(1)\) after averaging
over the validation design. For \(x=\log(6K_n/\delta)\) and fixed
\(0<\delta<1\), the displayed bound thus holds with probability at least
\(1-\delta-o(1)\). Since
\(d(x)=O_\delta(\eta_n^A)\) and \(M_x=O_\delta((U^2+\eta_n^A)^{1/2})\),
this gives \(\epsilon_{n_1,n_2}^{A,\psi}=O_p(\omega_n^A)\).
The common centering of the
scores gives \eqref{supp:eq:centered-minimizer} with
\(\epsilon=\epsilon_{n_1,n_2}^{A,\psi}\), proving both risk inequalities.
\end{proof}

\subsubsection{Two-Candidate Consequence}
\label{subsec:supp-proof-adversarial-oracle-corollary}

\begin{corollary}[Two-procedure consistency from the AACV oracle inequality]
\label{cor:consistency_from_adversarial_oracle_main}
For \(K_n=2\), Theorem~\ref{thm:oracle_adversarial_main} gives
\(\mathbb P(\hat k_{n_1,n_2}^{A,\psi}=1)\to1\) under
Assumptions~\ref{ass:uniform_envelope},
\ref{ass:sg_validation_noise_oracle}, and
\ref{ass:abstract_psi}--\ref{ass:psi_quality}, the split condition
\eqref{eq:split_adv_main}, and \(b_n^A=o(s_{n_1}^A)\),
\(v_n^A=o\bigl(n_2(s_{n_1}^A)^2\bigr)\).
\end{corollary}

\begin{proof}
Let \(s=s_{n_1}^A\), \(\Lambda=\Lambda_{n_1}^A\), and \(B=B_{n_1}\).
Assumption~\ref{ass:adversarial_rates} gives
\(\max_k\sqrt{R_{n_1,k}^A}=O_p(s)\), and
\eqref{supp:eq:pairwise-risk-separation} applies to these risks.
Choose \(C_n\to\infty\) slowly enough that
\[
\frac{C_n^2\Lambda^2}{\sqrt{n_2}}\to0,\qquad
\frac{C_n}{\sqrt{n_2}s}\to0,\qquad
\frac{C_n b_n^A}{s}\to0,\qquad
\frac{C_n\sqrt{v_n^A}}{\sqrt{n_2}s}\to0 .
\]
For example, take \(C_n=h_n^{-1/4}\), where \(h_n\) is the maximum
of the four quantities in the last display with \(C_n\) replaced by one.
All four tend to zero by the split and correction conditions.
Then \(U_{n_1}^A=C_ns\) bounds both root losses with probability tending
to one. Since \(K_n=2\) and \(B/(\sqrt{n_2}s)\to0\), the two terms in
\(\eta_n^A\) sum to
\(o(s^2)\). Thus \(\{(U_{n_1}^A)^2+\eta_n^A\}^{1/2}=O(C_ns)\), and the
last three limits above give \(\omega_n^A=o(s^2)\). The selected excess
risk is \(o_p(s^2)\) by Theorem~\ref{thm:oracle_adversarial_main}.
As in the SRCV corollary, \eqref{supp:eq:pairwise-risk-separation} now
implies that candidate~1 is selected with probability tending to one.
\end{proof}

\section{Inference on Adversarial Risk Differences}
\label{supp:certification_proofs}

Except in comparisons of full-data experiments, condition on the training
sample \(\mathcal D_t\), the fitted candidates and training-measurable tuning.
Validation pairs are then i.i.d. with \(\mathbb E(\xi\mid X,\mathcal D_t)=0\).
Expectations and covariances in these proofs are conditional on training
unless another law is specified. Write \(\mathbb E_X\) for integration over a
fresh covariate, and sum over \(i=n_1+1,\ldots,n\). A computable confidence
radius requires the numerical bounds stated in its construction.

\subsection{Certification from Simultaneous Risk Bounds}
\label{proof:cert:thm:cert}

\begin{proof}[Proof of Proposition~\ref{cert:thm:cert}]
Cauchy--Schwarz gives $\Gamma_{n_1,k}^{A}\le2\sqrt{Q_{n_1,k}^{A,\rho}Q_{n_1,k}^{A,\theta}}$, while $\Gamma_{n_1,j}^{A}\ge0$. Hence, for every pair,
\begin{equation}
R_{n_1,j}^{A}-R_{n_1,k}^{A}
=g_{n_1,k,j}^{A,E}+\Gamma_{n_1,j}^{A}-\Gamma_{n_1,k}^{A}
\ge g_{n_1,k,j}^{A,E}
-2\sqrt{Q_{n_1,k}^{A,\rho}Q_{n_1,k}^{A,\theta}}.
\label{cert:eq:margin}
\end{equation}
On $\mathcal E_{n_1,n_2}$, its right side is at least $g_{n_1,n_2,k,j}^{A,E,-} -2\sqrt{Q_{n_1,n_2,k}^{A,\rho,+}Q_{n_1,n_2,k}^{A,\theta,+}}$. Taking the largest nonnegative risk difference from each candidate proves \eqref{cert:eq:regret} simultaneously for all $k$. The bound therefore remains valid at any data-selected index. Strict positivity of every target advantage gives uniqueness.
\end{proof}

\subsubsection{Simultaneous Intervals for Adversarial Risk Differences}
\label{proof:cert:prop:twosided}

\begin{proposition}[Simultaneous intervals for adversarial risk differences]
\label{cert:prop:twosided}
Suppose \(K_n\ge2\) and \(R_{n_1,k}^{A}<\infty\) for all \(k\).
Let the intervals
\([\Gamma_{n_1,n_2,k}^{A,-},\Gamma_{n_1,n_2,k}^{A,+}]\) and
$[g_{n_1,n_2,k,j}^{A,E,-},g_{n_1,n_2,k,j}^{A,E,+}]$
have joint coverage at least \(1-\alpha\) conditional on \(\mathcal D_t\)
for \(\Gamma_{n_1,k}^{A}\) and
\(g_{n_1,k,j}^{A,E}=Q_{n_1,j}^{A}-Q_{n_1,k}^{A}\), respectively,
over all candidates and ordered pairs \(k\ne j\), where \(0<\alpha<1\).
Then the intervals in \eqref{cert:eq:twosided} simultaneously cover every
$R_{n_1,k}^{A}-R_{n_1,j}^{A}$, including pairs selected after inspecting
the data. Upper endpoints strictly below zero against every competitor
certify a unique oracle. A lower endpoint exceeding $\varepsilon\ge0$
against one competitor proves excess risk greater than $\varepsilon$.
An interval crossing zero gives neither conclusion.
\end{proposition}

\begin{proof}
On the common coverage event, use
$R_{n_1,k}^{A}-R_{n_1,j}^{A}
=-g_{n_1,k,j}^{A,E}+\Gamma_{n_1,k}^{A}-\Gamma_{n_1,j}^{A}$.
Inserting the simultaneous bounds reverses the endpoints of the $g$
interval and gives \eqref{cert:eq:twosided}. If the $g$ upper bounds are
constructed as $g_{n_1,n_2,k,j}^{A,E,+}
=-g_{n_1,n_2,j,k}^{A,E,-}$, the identity
$g_{n_1,k,j}^{A,E}=-g_{n_1,j,k}^{A,E}$ gives simultaneous coverage of both
endpoints on the original lower-bound event.
Simultaneous coverage protects data-dependent indices. If the lower
endpoint is positive, $R_{n_1,k}^{A}$ exceeds the displayed competitor
and hence exceeds the oracle by at least that amount.

For the construction in Section~\ref{subsec:certification_routes},
conditional mean-zero noise gives
$t_{n_1,k}^{A}=\mathbb E_X(\rho_{n_1,k}^{A}\theta_{n_1,k}^{A})$.
The triangle inequality and interval coverage give
$\Gamma_{n_1,k}^{A}\ge2|t_{n_1,k}^{A}|
\ge2\max(0,t_{n_1,n_2,k}^{A,-},-t_{n_1,n_2,k}^{A,+})$.
Cauchy--Schwarz gives the energy upper bound for $\Gamma_{n_1,k}^{A}$.
Thus joint coverage of the $t$ intervals and energy bounds yields the
required interaction intervals.
\end{proof}

\subsection{Confidence Bounds for Energies and Paired Moments}
\label{supp:certification_moment_bounds}

\begin{proof}
Fix \(\mathcal D_t\) in \(\mathcal H_{n_1}^{A}\). The bound
\(|\theta_{n_1,k}^{A}|+\rho_{n_1,k}^{A}\le B_{n_1}\) gives
\[
0\le(\rho_{n_1,k}^{A})^2\le B_{n_1}^2,\qquad
0\le q_{n_1,k}^{A}\le B_{n_1}^2,\qquad
|\rho_{n_1,k}^{A}\theta_{n_1,k}^{A}|\le B_{n_1}^2/4,
\]
where \(q_{n_1,k}^{A}=(\theta_{n_1,k}^{A})^2+
(\rho_{n_1,k}^{A})^2\).
Conditional mean-zero noise makes the two sample averages in
\eqref{cert:eq:paired-bounds} unbiased for \(g_{n_1,k,j}^{A,E}\) and
\(t_{n_1,k}^{A}\), respectively.
Hoeffding's inequality for the independent validation radii gives
failure probability at most \(\alpha_\rho/K_n\) for each candidate in
\eqref{cert:eq:radius-upper}. Capping at \(B_{n_1}^2\) preserves coverage.

For a pair \(k,j\), the score difference is
\[
S_{n_1,j}^{A,E}(X_i,Y_i)-S_{n_1,k}^{A,E}(X_i,Y_i)
=q_{n_1,j}^{A}(X_i)-q_{n_1,k}^{A}(X_i)
+2\xi_i(\theta_{i,j}^{A}-\theta_{i,k}^{A}).
\]
The two terms are uncorrelated by conditional mean-zero noise.
The first is bounded in absolute value by \(B_{n_1}^2\); the second
has variance at most \(16B_{n_1}^2\bar\sigma^2\).
Thus
\[
V_{n_1,k,j}^{A,E}\le B_{n_1}^4+16B_{n_1}^2\bar\sigma^2.
\]
Chebyshev's inequality gives failure probability at most
\(2\alpha_g/\{K_n(K_n-1)\}\) for each unordered pair. A union bound over
the \(K_n(K_n-1)/2\) pairs covers all ordered comparisons because both
the population and empirical differences change sign upon reversing
the indices.

Finally, \(\rho_{i,k}^{A}W_{i,k}^{A}
=\rho_{i,k}^{A}\theta_{i,k}^{A}+\rho_{i,k}^{A}\xi_i\).
Again the terms are uncorrelated, and
\[
\operatorname{Var}(\rho_{i,k}^{A}W_{i,k}^{A}\mid\mathcal D_t)
\le B_{n_1}^4/16+B_{n_1}^2\bar\sigma^2.
\]
Chebyshev's inequality gives failure probability at most
\(\alpha_t/K_n\) for each interval. The three groups have simultaneous
conditional coverage at least \(1-\alpha_\rho\), \(1-\alpha_g\), and
\(1-\alpha_t\), respectively. A union bound gives their joint coverage.
\end{proof}

\subsubsection{Center Energy from Validation Residuals}
\label{supp:certification_residual_bounds}

\begin{proof}[Proof of Proposition~\ref{cert:prop:residual_bounds}]
Condition on \(\mathcal D_t\) in \(\mathcal H_{n_1}^{A}\).
Put
\[
H_{i,k}=(\theta_{i,k}^{A})^2+2\theta_{i,k}^{A}\xi_i.
\]
Conditional mean-zero noise gives
\[
\mathbb E(H_{i,k}\mid\mathcal D_t)=Q_{n_1,k}^{A,\theta},
\qquad
\operatorname{Var}(H_{i,k}\mid\mathcal D_t)
\le B_{n_1}^4+4B_{n_1}^2\bar\sigma^2.
\]
The covariance between the two terms in \(H_{i,k}\) is zero by
conditioning on \(X_i\). Moreover,
\(H_{i,k}=(W_{i,k}^{A})^2-\xi_i^2\le(W_{i,k}^{A})^2\).
Chebyshev's inequality and a union bound therefore give
\[
\mathbb P\left\{
Q_{n_1,k}^{A,\theta}
\le\frac1{n_2}\sum_{i=n_1+1}^n(W_{i,k}^{A})^2
+\sqrt{\frac{K_n(B_{n_1}^4+4B_{n_1}^2\bar\sigma^2)}
{n_2\alpha_\theta}}
\text{ for all }k\mid\mathcal D_t
\right\}\ge1-\alpha_\theta.
\]
Since \(Q_{n_1,k}^{A,\theta}\le B_{n_1}^2\), capping at \(B_{n_1}^2\)
preserves coverage and proves \eqref{cert:eq:center-basic}.
The unobserved \(H_{i,k}\) is used only in the proof.
This argument bounds the center energy directly; it does not provide an
upper confidence bound for the mean squared residual from which a
noise-variance lower bound could be subtracted.
Unconditional simultaneous coverage for \eqref{cert:eq:center-basic}
is at least \(1-\alpha_\theta-\mathbb P\{(\mathcal H_{n_1}^{A})^c\}\).
\end{proof}

\subsection{Additional Center-Energy Bounds}
\label{supp:certification_energy_extensions}

\subsubsection{Noise-Variance Correction}
\label{supp:certification_residual_variance_bounds}

\begin{proposition}[Center-energy bounds with noise-variance information]
\label{cert:prop:residual_variance_bounds}
Under the conditions of Proposition~\ref{cert:prop:residual_bounds},
suppose \(\mathbb E\xi^4\le M_4<\infty\) for known \(M_4\).
Choose \(\alpha_W,\alpha_\sigma>0\) with
\(\alpha_W+\alpha_\sigma\le\alpha_\theta\), and let
\(\underline\sigma^2\) satisfy
\(\mathbb P(\underline\sigma^2\le\mathbb E\xi^2\mid\mathcal D_t)
\ge1-\alpha_\sigma\).
Define
\begin{equation}
Q_{n_1,n_2,k}^{A,W,+}
=\frac1{n_2}\sum_{i=n_1+1}^n(W_{i,k}^{A})^2
+\sqrt{\frac{8K_n(B_{n_1}^4+M_4)}{n_2\alpha_W}}
\label{cert:eq:residual-upper}
\end{equation}
and
\begin{equation}
Q_{n_1,n_2,k,\mathrm{var}}^{A,\theta,+}
=\min\left\{B_{n_1}^2,\;
\big[Q_{n_1,n_2,k}^{A,W,+}-\underline\sigma^2\big]_+\right\}.
\label{cert:eq:floor}
\end{equation}
Then, almost surely on \(\mathcal H_{n_1}^{A}\),
\[
\mathbb P\{Q_{n_1,k}^{A,\theta}
\le Q_{n_1,n_2,k,\mathrm{var}}^{A,\theta,+}
\text{ for all }k\mid\mathcal D_t\}
\ge1-\alpha_W-\alpha_\sigma\ge1-\alpha_\theta.
\]
A known lower bound on \(\mathbb E\xi^2\) satisfies the variance-bound
condition. Alternatively, if
\(\widetilde\xi_1,\ldots,\widetilde\xi_{N_\sigma}\) are i.i.d.\ auxiliary
observations with \(N_\sigma\ge1\), independent of \(\mathcal D_t\), and
\(\mathbb E\widetilde\xi_\ell^2=\mathbb E\xi^2\), then
\begin{equation}
\underline\sigma^2
=\left[
\frac1{N_\sigma}\sum_{\ell=1}^{N_\sigma}\min(\widetilde\xi_\ell^2,T_\sigma)
-T_\sigma\sqrt{\frac{\log(1/\alpha_\sigma)}{2N_\sigma}}
\right]_+
\label{cert:eq:variance-lower}
\end{equation}
also satisfies this condition for any deterministic \(T_\sigma>0\).
\end{proposition}

\begin{proof}[Proof of Proposition~\ref{cert:prop:residual_variance_bounds}]
Condition on \(\mathcal D_t\) in \(\mathcal H_{n_1}^{A}\).
The validation errors are independent of the training sample, so
\(\mathbb E(\xi_i^4\mid\mathcal D_t)\le M_4\).
Since \(W_{i,k}^{A}=\theta_{i,k}^{A}+\xi_i\) and
\((a+b)^4\le8(a^4+b^4)\),
\[
\operatorname{Var}\{(W_{i,k}^{A})^2\mid\mathcal D_t\}
\le\mathbb E\{(W_{i,k}^{A})^4\mid\mathcal D_t\}
\le8(B_{n_1}^4+M_4).
\]
The squared residuals are conditionally i.i.d.\ across validation
observations. Chebyshev's inequality bounds the probability that their
mean falls below its expectation by the radius in
\eqref{cert:eq:residual-upper} by \(\alpha_W/K_n\).
A union bound gives, almost surely on \(\mathcal H_{n_1}^{A}\),
\begin{equation}
\mathbb P\bigl\{
\mathbb E[(Y-c_{n_1,k}^{A}(X))^2\mid\mathcal D_t]
\le Q_{n_1,n_2,k}^{A,W,+}
\text{ for all }k\mid\mathcal D_t\bigr\}
\ge1-\alpha_W.
\label{cert:eq:residual-coverage}
\end{equation}
Intersecting this event with
\(\{\underline\sigma^2\le\mathbb E\xi^2\}\) gives simultaneous
coverage at least \(1-\alpha_W-\alpha_\sigma\) for
\eqref{cert:eq:floor}, since
\[
Q_{n_1,k}^{A,\theta}
=\mathbb E[(Y-c_{n_1,k}^{A}(X))^2\mid\mathcal D_t]-\mathbb E\xi^2
\le Q_{n_1,n_2,k}^{A,W,+}-\underline\sigma^2.
\]
Taking the positive part and capping at \(B_{n_1}^2\) preserve coverage.
No independence between the confidence bounds is needed.
The auxiliary construction \eqref{cert:eq:variance-lower} has the
required conditional coverage by
Proposition~\ref{cert:prop:variance_floor}.
Unconditional coverage is at least
\(1-\alpha_W-\mathbb P\{(\mathcal H_{n_1}^{A})^c\}\) for the residual
bounds and
\(1-\alpha_W-\alpha_\sigma-\mathbb P\{(\mathcal H_{n_1}^{A})^c\}\)
for the center-energy bounds.
For the sub-Gaussian special case,
\[
\mathbb E(\xi_i^4\mid X_i,\mathcal D_t)
\le8\int_0^\infty u^3e^{-u^2/(2\sigma^2)}\,du
=16\sigma^4.
\]
\end{proof}

The fourth-moment bound controls the sampling error of the mean squared
residual in \eqref{cert:eq:residual-upper}. Assumption~\ref{ass:sg_validation_noise_oracle}
with known \(\sigma\) permits \(M_4=16\sigma^4\). The auxiliary observations
may be measured calibration errors. Repeated responses and an alternative
using validation residuals are treated below. A loose variance lower
bound can leave the energy bound too large for certification.

For the construction in \eqref{cert:eq:floor}, with
\(Q_{n_1,n_2,k}^{A,\rho,+}>0\) and
\(\min_{j\ne k}g_{n_1,n_2,k,j}^{A,E,-}>0\), the sufficient condition
\begin{equation}
\underline\sigma^2>
Q_{n_1,n_2,k}^{A,W,+}
-\frac{(\min_{j\ne k}g_{n_1,n_2,k,j}^{A,E,-})^2}
{4Q_{n_1,n_2,k}^{A,\rho,+}}
\label{cert:eq:required-floor}
\end{equation}
makes the lower advantage exceed the interaction upper bound.
Capping the center-energy bound at \(B_{n_1}^2\) can only strengthen
this conclusion.

\paragraph{Lower confidence bounds for noise variance.}
\label{supp:certification_variance_floor}

\begin{proposition}[Lower bounds on average noise variance]
\label{cert:prop:variance_floor}
Let \(0<\alpha_\sigma<1\) and \(T_\sigma>0\) be deterministic.
If \(\widetilde\xi_1,\ldots,\widetilde\xi_{N_\sigma}\) are i.i.d., independent of
\(\mathcal D_t\), and satisfy
\(\mathbb E\widetilde\xi_\ell^2=\mathbb E\xi^2<\infty\), then
\eqref{cert:eq:variance-lower} satisfies
\[
\mathbb P(\underline\sigma^2\le\mathbb E\xi^2\mid\mathcal D_t)
\ge1-\alpha_\sigma.
\]
Alternatively, under Assumption~\ref{ass:validation_noise} and the
independent split, define
\begin{equation}
\underline\sigma_{\mathrm{env}}^2
=\left[
\max_{1\le k\le K_n}
\left\{\frac1{n_2}\sum_{i=n_1+1}^n
\min((W_{i,k}^{A})^2,T_\sigma)
-T_\sigma\sqrt{\frac{\log(K_n/\alpha_\sigma)}{2n_2}}\right\}
-B_{n_1}^2
\right]_+.
\label{cert:eq:variance-lower-envelope}
\end{equation}
This bound has conditional coverage at least \(1-\alpha_\sigma\)
almost surely on \(\mathcal H_{n_1}^{A}\).
A known deterministic lower bound may replace either construction
without using an error allocation.
\end{proposition}

\begin{proof}
For the auxiliary construction,
\(0\le\min(\widetilde\xi_\ell^2,T_\sigma)\le T_\sigma\) and
\[
\mathbb E\min(\widetilde\xi_\ell^2,T_\sigma)
\le\mathbb E\widetilde\xi_\ell^2=\mathbb E\xi^2.
\]
Hoeffding's inequality bounds the probability that the empirical
truncated mean exceeds its expectation by
\(T_\sigma\{\log(1/\alpha_\sigma)/(2N_\sigma)\}^{1/2}\)
by \(\alpha_\sigma\). Independence from training gives the conditional
claim, and taking the positive part is valid because the target is
nonnegative.

For the envelope construction, condition on \(\mathcal D_t\) in
\(\mathcal H_{n_1}^{A}\). Hoeffding's inequality and a union bound give
simultaneous lower bounds for
\(\mathbb E\{\min((W_{i,k}^{A})^2,T_\sigma)\mid\mathcal D_t\}\).
For every \(k\),
\[
\mathbb E\xi^2
=\mathbb E\{(W_{i,k}^{A})^2\mid\mathcal D_t\}-Q_{n_1,k}^{A,\theta}
\ge\mathbb E\{\min((W_{i,k}^{A})^2,T_\sigma)\mid\mathcal D_t\}
-B_{n_1}^2.
\]
Taking the maximum of the simultaneous lower bounds proves the result.
\end{proof}

Repeated responses supply the auxiliary observations when each pair
shares a covariate \(\widetilde X_\ell\sim P_X\), the two errors are
conditionally independent with the same conditional law, and the pairs
are independent of each other and of training. For
\(\widetilde\xi_\ell=(\widetilde Y_{\ell,1}-\widetilde Y_{\ell,2})/\sqrt2\),
\[
\mathbb E(\widetilde\xi_\ell^2\mid\widetilde X_\ell)
=\mathbb E(\xi^2\mid X=\widetilde X_\ell),
\]
so averaging over the target design gives the required noise moment.
Differences of responses at different covariate values do not generally
provide this identity.
For a fixed auxiliary law, fixed confidence level and thresholds with
\(T_\sigma\to\infty\) and \(T_\sigma/\sqrt{N_\sigma}\to0\),
the auxiliary bound converges in probability to \(\mathbb E\xi^2\).
This is a pointwise statement, not a uniform rate over all
finite-variance laws. The envelope construction can remain zero or
well below the true variance. Thresholds chosen after inspecting the
same observations require additional simultaneous control.

For either center-energy route, combine its coverage with the moment
bounds using allocations summing to at most \(\alpha\).
The probability of false certification is then at most
\(\alpha+\mathbb P\{(\mathcal H_{n_1}^{A})^c\}\).
If several energy upper bounds are computed and their minimum is used,
all must be included in the joint coverage event.

\subsubsection{Projection Bounds}
\label{proof:cert:thm:energy}

The residual bounds in Section~\ref{subsec:certification_routes} estimate
center energy through squared validation residuals. The expected squared
residual contains both center energy and noise variance. The basic bound retains
this noise contribution; the refinement in
Proposition~\ref{cert:prop:residual_variance_bounds} subtracts a noise-variance
lower bound and uses fourth-moment information to control the squared
residual mean. We develop an alternative that uses information about the
regression function through a residual approximation space.

The idea is to estimate the coefficients of the center residual in a
known orthonormal basis. Conditional mean-zero noise makes each
residual-feature product unbiased for the corresponding coefficient.
Products from distinct validation observations then estimate the squared
coefficient norm without a noise-variance contribution. An approximation
bound accounts for the energy outside the chosen space. Thus the method
requires design inner products and an approximation budget, together with
a numerical covariance bound, but does not require a noise-variance lower
bound or a fourth noise moment. The quadratic estimation device is used
in loss estimation and confidence-set theory
\parencite{RobinsVanDerVaart2006,RobinsEtAl2016}.

Fix the training data and \(J\ge1\), and assume i.i.d.\ sampling, an
independent split and Assumption~\ref{ass:validation_noise}.
Let \(\phi_1,\ldots,\phi_J\) be training-measurable functions orthonormal
in \(L_2(P_X)\), such as normalized orthogonal polynomials. Write
\(\phi=(\phi_1,\ldots,\phi_J)^\top\), and let \(\mathcal P_J\) project
onto their span. Assume known design inner products and supplied bounds
\begin{equation}
\mathbb E_X
\big(\theta_{n_1,k}^{A}-\mathcal P_J\theta_{n_1,k}^{A}\big)^2
\le(\epsilon_{n_1,J,k}^{A,\mathrm{app}})^2.
\label{cert:eq:tail}
\end{equation}
For \(n_2\ge2\), set
\(z_{i,n_1,k}^{A}=\phi(X_i)W_{i,k}^{A}\) and define
\begin{equation}
\widehat Q_{n_1,n_2,J,k}^{A,\theta}
=
\frac{
\left\lVert\sum_{i=n_1+1}^{n}z_{i,n_1,k}^{A}\right\rVert_2^2
-\sum_{i=n_1+1}^{n}\lVert z_{i,n_1,k}^{A}\rVert_2^2
}{n_2(n_2-1)}.
\label{cert:eq:ustat}
\end{equation}
The subtraction removes products of an observation with itself.
The remaining terms estimate the projected energy; the bound in
\eqref{cert:eq:tail} controls the omitted energy.

\begin{theorem}[Projected center-energy bounds]
\label{cert:thm:energy}
Let $\mu_{n_1,k}^{A}=\mathbb E(z_{i,n_1,k}^{A}\mid\mathcal D_t)$ and $\Sigma_{n_1,k}^{A}=\operatorname{Cov}(z_{i,n_1,k}^{A}\mid\mathcal D_t)$ be finite. Conditional on training,
\begin{align}
\mathbb E(\widehat Q_{n_1,n_2,J,k}^{A,\theta}\mid\mathcal D_t)&=Q_{n_1,J,k}^{A,\theta}:=\lVert \mu_{n_1,k}^{A}\rVert_2^2=\lVert \mathcal P_J\theta_{n_1,k}^{A}\rVert_2^2,\\
\operatorname{Var}(\widehat Q_{n_1,n_2,J,k}^{A,\theta}\mid\mathcal D_t)
&=\frac{4\bigl(\mu_{n_1,k}^{A}\bigr)^{\top}\Sigma_{n_1,k}^{A}\mu_{n_1,k}^{A}}{n_2}
+\frac{2\operatorname{tr}(\bigl(\Sigma_{n_1,k}^{A}\bigr)^{2})}{n_2(n_2-1)}.
\label{cert:eq:exactvar}
\end{align}
Suppose a training-measurable numerical bound $\Sigma_{n_1,k}^{A}\preceq V_{n_1,k}^{A} I_J$ is supplied, and choose $0<\eta_k<1$. Put
\[
\ell_{n_1,n_2,k}^{A}=2\sqrt{\frac{V_{n_1,k}^{A}}{n_2\eta_k}},\qquad
\upsilon_{n_1,n_2,k}^{A}=V_{n_1,k}^{A}\sqrt{\frac{2J}{n_2(n_2-1)\eta_k}},
\]
\begin{equation}
Q_{n_1,n_2,k}^{A,\theta,\mathrm{proj},+}=\bigl(\epsilon_{n_1,J,k}^{A,\mathrm{app}}\bigr)^2+
\left\{\frac{\ell_{n_1,n_2,k}^{A}}{2}+
\sqrt{\left[\widehat Q_{n_1,n_2,J,k}^{A,\theta}+\upsilon_{n_1,n_2,k}^{A}+\frac{\bigl(\ell_{n_1,n_2,k}^{A}\bigr)^2}{4}\right]_+}\right\}^2.
\label{cert:eq:energyucb}
\end{equation}
Then $\mathbb P(Q_{n_1,k}^{A,\theta}\le Q_{n_1,n_2,k}^{A,\theta,\mathrm{proj},+}\mid\mathcal D_t)\ge1-\eta_k$. Taking $\sum_k\eta_k\le\alpha_\theta$ gives simultaneous coverage. The theorem requires only second moments of $z_{i,n_1,k}^{A}$, not fourth moments of the response error.
\end{theorem}

\begin{proof}
Conditional mean zero of $\xi$ implies $\mu_{n_1,k}^{A}=\mathbb E_X(\phi\theta_{n_1,k}^{A})$, so orthonormality identifies $\lVert \mu_{n_1,k}^{A}\rVert^2$ with projected energy. Fix $k$ and, only in the following algebra, write $\mu=\mu_{n_1,k}^{A}$, $\Sigma=\Sigma_{n_1,k}^{A}$, $z_i=z_{i,n_1,k}^{A}$, $Q_J^{\theta}=Q_{n_1,J,k}^{A,\theta}$, $\widehat Q_J^{\theta}=\widehat Q_{n_1,n_2,J,k}^{A,\theta}$, $V=V_{n_1,k}^{A}$, and $\eta=\eta_k$. Put $e_i=z_i-\mu$. Expanding the off-diagonal sum gives
\[
\widehat Q_J^{\theta}-\lVert \mu\rVert^2
=\frac{2}{n_2}\sum_i\mu^\top e_i
+\frac{2}{n_2(n_2-1)}\sum_{i<j}e_i^\top e_j.
\]
Both terms have mean zero. In each mixed product, choose an index that occurs only once and condition on the training sample and all the other observations. The remaining centered vector has conditional mean zero, so the covariance vanishes. The same argument shows that distinct pair terms are uncorrelated even when they share one index. Finally,
\[
\mathbb E(e_i^\top e_j)^2=\operatorname{tr}(\Sigma^2),\qquad i\ne j.
\]
These facts yield \eqref{cert:eq:exactvar}; only independence of distinct observations and second vector moments were used.

The covariance bound gives
\[
\operatorname{Var}(\widehat Q_J^{\theta})\le4V Q_J^{\theta}/n_2+2V^2J/[n_2(n_2-1)].
\]
Set $a=\ell_{n_1,n_2,k}^{A}$ and $b=\upsilon_{n_1,n_2,k}^{A}$. Chebyshev's inequality and $\sqrt{x+y}\le\sqrt x+\sqrt y$ imply, with probability at least $1-\eta$,
\[
|\widehat Q_J^{\theta}-Q_J^{\theta}|\le a\sqrt{Q_J^{\theta}}+b.
\]
Writing $s=\sqrt{Q_J^{\theta}}$, its lower-tail part gives
\[
s^2-as\le\widehat Q_J^{\theta}+b,
\quad (s-a/2)^2\le\widehat Q_J^{\theta}+b+a^2/4.
\]
On this event the right side is nonnegative, and $s$ is at most the upper root used in \eqref{cert:eq:energyucb}. Pythagoras and \eqref{cert:eq:tail} give $Q_{n_1,k}^{A,\theta}\le Q_{n_1,J,k}^{A,\theta}+\bigl(\epsilon_{n_1,J,k}^{A,\mathrm{app}}\bigr)^2$. A union bound gives simultaneous coverage without independence between candidates.
\end{proof}

\begin{corollary}[Envelope-based projected energy bound]
\label{cert:cor:projected_bounds}
Assume i.i.d.\ sampling, an independent split and
Assumption~\ref{ass:validation_noise} with known \(\bar\sigma^2\).
Let \(n_2\ge2\), fix \(0<\alpha_\theta<1\), and suppose the
training-measurable basis and approximation bounds in
\eqref{cert:eq:tail} hold for every candidate.
For known \(B_{n_1}>0\), take
\(V_{n_1,k}^{A}=B_{n_1}^2+\bar\sigma^2\) and
\(\eta_k=\alpha_\theta/K_n\) in Theorem~\ref{cert:thm:energy}, so that
\[
\ell_{n_1,n_2,k}^{A}
=2\sqrt{\frac{K_n(B_{n_1}^2+\bar\sigma^2)}{n_2\alpha_\theta}},
\qquad
\upsilon_{n_1,n_2,k}^{A}
=(B_{n_1}^2+\bar\sigma^2)
\sqrt{\frac{2JK_n}{n_2(n_2-1)\alpha_\theta}}.
\]
For these choices, \eqref{cert:eq:energyucb} becomes
\begin{equation}
\begin{split}
Q_{n_1,n_2,k}^{A,\theta,\mathrm{proj},+}
&=(\epsilon_{n_1,J,k}^{A,\mathrm{app}})^2\\
&\quad+\left(\frac{\ell_{n_1,n_2,k}^{A}}2
+\sqrt{\left[
\widehat Q_{n_1,n_2,J,k}^{A,\theta}
+\upsilon_{n_1,n_2,k}^{A}
+\frac{(\ell_{n_1,n_2,k}^{A})^2}{4}
\right]_+}\right)^2.
\end{split}
\label{cert:eq:projected-upper}
\end{equation}
These bounds satisfy, almost surely on \(\mathcal H_{n_1}^{A}\),
\[
\mathbb P\{Q_{n_1,k}^{A,\theta}
\le Q_{n_1,n_2,k}^{A,\theta,\mathrm{proj},+}
\text{ for all }k\mid\mathcal D_t\}\ge1-\alpha_\theta.
\]
\end{corollary}

\begin{proof}
On \(\mathcal H_{n_1}^{A}\), conditional mean-zero noise gives
\[
\begin{split}
\Sigma_{n_1,k}^{A}
&\preceq\mathbb E(z_{i,n_1,k}^{A}(z_{i,n_1,k}^{A})^\top
\mid\mathcal D_t)\\
&=\mathbb E_X\!\left[
\phi(X)\phi(X)^\top
\{(\theta_{n_1,k}^{A}(X))^2+\mathbb E(\xi^2\mid X)\}\right]\\
&\preceq(B_{n_1}^2+\bar\sigma^2)I_J.
\end{split}
\]
In particular the second vector moments are finite.
Apply Theorem~\ref{cert:thm:energy} with
\(V_{n_1,k}^{A}=B_{n_1}^2+\bar\sigma^2\) and
\(\eta_k=\alpha_\theta/K_n\), and take a union bound over candidates.
\end{proof}

A regression-class restriction can supply the approximation budget.
If \(\|f-\mathcal P_Jf\|_2\le a_J\) is known, the triangle inequality
permits
\[
\epsilon_{n_1,J,k}^{A,\mathrm{app}}
=a_J+\|c_{n_1,k}^{A}-\mathcal P_Jc_{n_1,k}^{A}\|_2.
\]
The second term is determined by the fitted center and the design
inner products. If both \(f\) and the center belong to the declared
span, the budget is zero.

\paragraph{A pointwise Wald implementation.}
\label{supp:certification_wald}

For fixed \(J\) and a fixed conditional model, suppose
\(\Sigma_{n_1,k}^{A}\) is positive definite and the residual-feature
vector has finite second moments. Let \(\bar z_{n_1,n_2,k}^{A}\) and
\(\widehat\Sigma_{n_1,n_2,k}^{A}\) denote its empirical mean and covariance.
The multivariate central limit theorem and the law of large numbers give
\[
n_2(\bar z_{n_1,n_2,k}^{A}-\mu_{n_1,k}^{A})^\top
\bigl(\widehat\Sigma_{n_1,n_2,k}^{A}\bigr)^{-1}
(\bar z_{n_1,n_2,k}^{A}-\mu_{n_1,k}^{A})
\ \Rightarrow\ \chi_J^2.
\]
Writing \(\chi^2_{J,1-\eta_k}\) for the corresponding quantile, a
pointwise asymptotic energy upper bound is
\begin{equation}
Q_{n_1,n_2,k}^{A,\theta,\mathrm{Wald},+}
=\bigl(\epsilon_{n_1,J,k}^{A,\mathrm{app}}\bigr)^2
+\left(\lVert\bar z_{n_1,n_2,k}^{A}\rVert_2+
\sqrt{\frac{\chi^2_{J,1-\eta_k}
\lambda_{\max}(\widehat\Sigma_{n_1,n_2,k}^{A})}{n_2}}\right)^2.
\label{cert:eq:wald}
\end{equation}
If the empirical covariance is singular, define this bound as \(+\infty\);
the probability of that event tends to zero. For fixed \(K_n=K\), taking
\(\sum_k\eta_k\le\alpha_\theta\) gives simultaneous pointwise asymptotic
coverage at least \(1-\alpha_\theta+o(1)\). This implementation estimates
the covariance instead of requiring a numerical covariance bound.
The fixed-model limit above requires separate verification for
training-dependent sequences.

\paragraph*{The nested-linear model.}
The projection construction also applies to the model of
Theorem~\ref{cert:thm:recovery}. Take \(\phi(X)=X=(X_1,X_2)^\top\).
The center residual lies exactly in this span, so
\(\epsilon_{n_1,2,2}^{A,\mathrm{app}}=0\). Writing
\(\delta_{n_1}=\beta-\widehat\beta_{n_1}\), the residual-feature vector is
\[
z_{i,n_1,2}^{A}=X_i(Y_i-X_i^\top\widehat\beta_{n_1}),
\qquad
\mu_{n_1,2}^{A}=\delta_{n_1}.
\]
Gaussian covariate moments and independence of the error give
\begin{equation}
\operatorname{Cov}(z_{i,n_1,2}^{A}\mid\mathcal D_t)
=(\mathbb E\xi^2+\|\delta_{n_1}\|_2^2)I_2
+\delta_{n_1}\delta_{n_1}^\top.
\label{cert:eq:linearcov}
\end{equation}
Indeed,
\(\mathbb E_X\{XX^\top(X^\top\delta_{n_1})^2\}
=\|\delta_{n_1}\|_2^2I_2+2\delta_{n_1}\delta_{n_1}^\top\), and the mixed
noise terms have mean zero. A supplied bound
\(\|\delta_{n_1}\|_2\le D\) therefore permits the covariance envelope
\(\bar\sigma^2+2D^2\) in Theorem~\ref{cert:thm:energy}.

The Wald implementation is also valid along this particular training
sequence. Since \(\delta_{n_1}=O_{\mathbb P}(n_1^{-1/2})\),
\[
\sqrt{n_2}(\bar z_{n_1,n_2,2}^{A}-\delta_{n_1})
=\frac1{\sqrt{n_2}}\sum_{i=n_1+1}^n X_i\xi_i
+\sqrt{n_2}\left(\frac{G_{n_2}}{n_2}-I_2\right)\delta_{n_1}.
\]
The first term converges to \(N(0,\mathbb E\xi^2 I_2)\), and the second
is \(o_{\mathbb P}(1)\). The empirical covariance converges to
\(\mathbb E\xi^2 I_2\): the vector \(X\xi\) has finite second moments,
and the empirical second moment of \(XX^\top\delta_{n_1}\) is
\(o_{\mathbb P}(1)\) by the Gaussian fourth moment. Cauchy--Schwarz
controls the mixed products. Hence the square root of
\eqref{cert:eq:wald} is
\(O_{\mathbb P}(n_1^{-1/2}+n_2^{-1/2})\), the same order as the
coefficient-based bound \eqref{cert:eq:linear-energy-upper}.

\paragraph{Approximation scales.}
\label{supp:certification_scales}

Fix the number of candidates and the confidence allocations. If \(J\)
is fixed, \(V_{n_1,k}^{A}=O(1)\) and
\(\epsilon_{n_1,J,k}^{A,\mathrm{app}}=0\), then
\eqref{cert:eq:exactvar}--\eqref{cert:eq:energyucb} imply
\begin{equation}
\sqrt{Q_{n_1,n_2,k}^{A,\theta,\mathrm{proj},+}}
=O_{\mathbb P}(\|\theta_{n_1,k}^{A}\|_2+n_2^{-1/2}).
\label{cert:eq:paramscale}
\end{equation}
Indeed, the variance formula gives
\[
\widehat Q_{n_1,n_2,J,k}^{A,\theta}
=Q_{n_1,k}^{A,\theta}
+O_{\mathbb P}\!\left(
\sqrt{\frac{Q_{n_1,k}^{A,\theta}}{n_2}}+\frac1{n_2}\right),
\]
and substitution into the quadratic root bound yields
\eqref{cert:eq:paramscale}. At zero center energy, the energy upper bound
is thus \(O_{\mathbb P}(n_2^{-1})\). By comparison, with known noise
variance and bounded fourth-moment and envelope constants, the explicit
residual bound in \eqref{cert:eq:residual-upper} has a correction of order
\(n_2^{-1/2}\). The improved small-energy scale uses the approximation-space
information in \eqref{cert:eq:tail}.

For growing \(J\), a uniformly bounded covariance envelope gives, at
\(\theta_{n_1,k}^{A}=0\),
\[
\sqrt{Q_{n_1,n_2,k}^{A,\theta,\mathrm{proj},+}}
=O_{\mathbb P}\!\left(
\epsilon_{n_1,J,k}^{A,\mathrm{app}}
+\frac{J^{1/4}}{\sqrt{n_2}}\right).
\]
The \(J^{1/4}\) term comes from the second term of
\eqref{cert:eq:exactvar}. A Euclidean confidence ball for the coefficient
mean based on
\(\mathbb E(\|\bar z_{n_1,n_2,k}^{A}-\mu_{n_1,k}^{A}\|_2^2
\mid\mathcal D_t)\le JV_{n_1,k}^{A}/n_2\)
instead gives a term of order \(J^{1/2}/\sqrt{n_2}\).
Thus estimating the squared coefficient norm directly can improve the
dimension dependence of the energy bound.

If a declared approximation class supplies
\(\epsilon_{n_1,J,k}^{A,\mathrm{app}}\le L J^{-\beta/d}\), choosing
\(J\asymp n_2^{2d/(4\beta+d)}\) balances the approximation and sampling
terms at \(n_2^{-2\beta/(4\beta+d)}\). This is the quadratic-testing scale
discussed in \textcite{RobinsVanDerVaart2006,IngsterSapatinas2009}.
The calculation assumes the stated design information, approximation
budget and covariance bound; it is an upper-bound calculation for this
construction.

\subsection{Observable Pairwise Upper Bounds}
\label{supp:local_certificates}
\label{eacv:proof:certificate}

The following statistics bound a pairwise risk difference using validation
responses and the fitted prediction centers and radii. They also give the
comparisons used in the power-plant study.

\begin{theorem}[Observable upper bounds on latent risk differences]\label{eacv:thm:certificate}
Condition on the training sample and assume each fitted risk \(R_{n_1,k}^{A}\)
and \(\mathbb E(\xi^2\mid\mathcal D_t)\) are finite. For each ordered pair $k\ne j$, define
\begin{align}
 Z^{(1)}_{n_1,k,j}&=S_{n_1,k}^{A,D}-S_{n_1,j}^{A,E},\label{eacv:eq:sandwichstat}\\
 h_{n_1,k,j}^{A}&=2\min(\rho_{n_1,k}^{A},\rho_{n_1,j}^{A})|c_{n_1,k}^{A}-c_{n_1,j}^{A}|
       +2(\rho_{n_1,k}^{A}-\rho_{n_1,j}^{A})_+|Y-c_{n_1,k}^{A}|,\label{eacv:eq:hcert}\\
 Z^{(2)}_{n_1,k,j}&=S_{n_1,k}^{A,E}-S_{n_1,j}^{A,E}+h_{n_1,k,j}^{A}.\label{eacv:eq:structstat}
\end{align}
Then
\begin{equation}\label{eacv:eq:certmean}
 R_{n_1,k}^{A}-R_{n_1,j}^{A}\le\mathbb E Z^{(1)}_{n_1,k,j},\qquad R_{n_1,k}^{A}-R_{n_1,j}^{A}\le\mathbb E Z^{(2)}_{n_1,k,j}.
\end{equation}
Under $\max_{k\le K_n}\lVert|\theta_{n_1,k}^{A}|+\rho_{n_1,k}^{A}\rVert_\infty\le B_{n_1}$, both statistics have finite variance; valid bounds on their second moments are
\begin{equation}\label{eacv:eq:certmoments}
 \mathbb E[(Z^{(1)}_{n_1,k,j})^2]\le8B_{n_1}^4+32B_{n_1}^2\mathbb E(\xi^2\mid\mathcal D_t),
 \qquad
 \mathbb E[(Z^{(2)}_{n_1,k,j})^2]\le128B_{n_1}^4+72B_{n_1}^2\mathbb E(\xi^2\mid\mathcal D_t).
\end{equation}
Suppose upper bounds $\mathcal U^{(l)}_{n_1,n_2,k,j}$ are constructed so that, conditional on training,
\begin{equation}\label{eacv:eq:coverage}
 \mathbb P\{\mathbb E Z^{(l)}_{n_1,k,j}\le \mathcal U^{(l)}_{n_1,n_2,k,j}\text{ for every }k\ne j,
       \ l=1,2\mid\mathcal D_t\}\ge1-\alpha.
\end{equation}
Let $\mathcal U_{n_1,n_2,k,j}=\min(\mathcal U^{(1)}_{n_1,n_2,k,j},\mathcal U^{(2)}_{n_1,n_2,k,j})$. On the same event, every data-selected candidate $\widehat k_{n_1,n_2}$, including the DACV and EACV choices, satisfies
\begin{equation}\label{eacv:eq:certregret}
 R_{n_1,\widehat k_{n_1,n_2}}^{A}-\min_{1\le j\le K_n}R_{n_1,j}^{A}
 \le\max\{0,\max_{j\ne\widehat k_{n_1,n_2}}\mathcal U_{n_1,n_2,\widehat k_{n_1,n_2},j}\}.
\end{equation}
If $\mathcal U_{n_1,n_2,\widehat k_{n_1,n_2},j}<0$ for every $j\ne\widehat k_{n_1,n_2}$, that candidate is the unique latent oracle. For $K_n=1$ the excess is zero and no pairwise statistics are needed.
\end{theorem}

The first bound uses $Q_{n_1,k}^{A}\le R_{n_1,k}^{A}\le T_{n_1,k}^{A}$. The second retains candidate similarity. In particular, if $c_{n_1,k}^{A}=c_{n_1,j}^{A}$ and $\rho_{n_1,k}^{A}\le\rho_{n_1,j}^{A}$ pointwise, then $h_{n_1,k,j}^{A}=0$ and $S_{n_1,k}^{A,E}-S_{n_1,j}^{A,E}=\bigl(\rho_{n_1,k}^{A}\bigr)^{2}-\bigl(\rho_{n_1,j}^{A}\bigr)^{2}\le0$. No response correction is needed to establish that structural dominance.

The simultaneous coverage in \eqref{eacv:eq:coverage} permits reuse of the validation sample for selection and certification. The minimum is taken between two upper bounds for two population expectations; it is not an unjustified interchange of expectation and minimum. Multiple-comparison protection itself is familiar from model confidence sets \parencite{HansenLundeNason2011}. Here the additional step is to bound a latent loss difference by observable statistics.

\paragraph{A finite-sample implementation with moment bounds.}
For $M=2K_n(K_n-1)$, suppose available $\mathcal D_t$-measurable bounds $\overline V^{(l)}_{n_1,k,j}$ satisfy
$\operatorname{Var}(Z^{(l)}_{n_1,k,j}\mid\mathcal D_t)\le\overline V^{(l)}_{n_1,k,j}$.
Then a simple choice is
\begin{equation}\label{eacv:eq:chebcert}
 \mathcal U^{(l)}_{n_1,n_2,k,j}=\frac{1}{n_2}\sum_{i=n_1+1}^{n}Z^{(l)}_{n_1,k,j}(X_i,Y_i)
       +\sqrt{\frac{M\overline V^{(l)}_{n_1,k,j}}{n_2\alpha}}.
\end{equation}
Chebyshev's inequality and a union bound give \eqref{eacv:eq:coverage}. The bounds in \eqref{eacv:eq:certmoments} can be used if the corresponding envelope and variance bounds are known or independently certified. Unknown variance with no tail information does not automatically provide such bounds.

For a fixed conditional experiment with fixed finite $K_n$ and positive finite comparison variances, studentized mean intervals and Bonferroni yield a pointwise asymptotic alternative. This follows from the i.i.d. CLT and consistency of the sample second moment. It is not a finite-sample or uniform guarantee for arbitrary changing candidates. Uniform studentization would require additional triangular-array conditions.

\begin{proof}[Proof of Theorem~\ref{eacv:thm:certificate}]

The sandwich $Q_{n_1,j}^{A}\le R_{n_1,j}^{A}$ and $R_{n_1,k}^{A}\le T_{n_1,k}^{A}$ gives
\[
 R_{n_1,k}^{A}-R_{n_1,j}^{A}\le T_{n_1,k}^{A}-Q_{n_1,j}^{A}=\mathbb E(S_{n_1,k}^{A,D}-S_{n_1,j}^{A,E}),
\]
because the common $\mathbb E(\xi^2\mid\mathcal D_t)$ cancels. This proves the first inequality in \eqref{eacv:eq:certmean}.

For the second, fix $x$. If $\rho_{n_1,k}^{A}\ge\rho_{n_1,j}^{A}$, then
\begin{align*}
 \rho_{n_1,k}^{A}|\theta_{n_1,k}^{A}|-\rho_{n_1,j}^{A}|\theta_{n_1,j}^{A}|
 &=(\rho_{n_1,k}^{A}-\rho_{n_1,j}^{A})|\theta_{n_1,k}^{A}|+\rho_{n_1,j}^{A}(|\theta_{n_1,k}^{A}|-|\theta_{n_1,j}^{A}|)\\
 &\le(\rho_{n_1,k}^{A}-\rho_{n_1,j}^{A})|\theta_{n_1,k}^{A}|+\rho_{n_1,j}^{A}|c_{n_1,k}^{A}-c_{n_1,j}^{A}|.
\end{align*}
If $\rho_{n_1,k}^{A}<\rho_{n_1,j}^{A}$, then
\begin{align*}
 \rho_{n_1,k}^{A}|\theta_{n_1,k}^{A}|-\rho_{n_1,j}^{A}|\theta_{n_1,j}^{A}|
 &=\rho_{n_1,k}^{A}(|\theta_{n_1,k}^{A}|-|\theta_{n_1,j}^{A}|)-(\rho_{n_1,j}^{A}-\rho_{n_1,k}^{A})|\theta_{n_1,j}^{A}|\\
 &\le\rho_{n_1,k}^{A}|c_{n_1,k}^{A}-c_{n_1,j}^{A}|.
\end{align*}
Here $|\theta_{n_1,k}^{A}|-|\theta_{n_1,j}^{A}|\le|\theta_{n_1,k}^{A}-\theta_{n_1,j}^{A}|=|c_{n_1,k}^{A}-c_{n_1,j}^{A}|$ in both cases. Since
$|\theta_{n_1,k}^{A}|=|\mathbb E(Y-c_{n_1,k}^{A}\mid X,\mathcal D_t)|\le\mathbb E(|Y-c_{n_1,k}^{A}|\mid X,\mathcal D_t)$,
combining the cases, multiplying by two, and integrating proves
\[
 \Gamma_{n_1,k}^{A}-\Gamma_{n_1,j}^{A}\le\mathbb E h_{n_1,k,j}^{A}.
\]
It follows that
$R_{n_1,k}^{A}-R_{n_1,j}^{A}=Q_{n_1,k}^{A}-Q_{n_1,j}^{A}+\Gamma_{n_1,k}^{A}-\Gamma_{n_1,j}^{A}\le\mathbb E Z^{(2)}_{n_1,k,j}$.
This proof uses the known conditional-mean-zero property, not knowledge of the error distribution.

For the moment bounds, on the envelope event we have
$|\theta_{n_1,k}^{A}|,\rho_{n_1,k}^{A}\le B_{n_1}$ and $|c_{n_1,k}^{A}-c_{n_1,j}^{A}|\le|\theta_{n_1,k}^{A}|+|\theta_{n_1,j}^{A}|\le2B_{n_1}$. The centered score bounds in \ref{eacv:proof:variance} give
\[
 |Z^{(1)}_{n_1,k,j}|\le2B_{n_1}^2+4B_{n_1}|\xi|,
 \qquad |S_{n_1,k}^{A,E}-S_{n_1,j}^{A,E}|\le2B_{n_1}^2+4B_{n_1}|\xi|.
\]
Also,
\[
 0\le h_{n_1,k,j}^{A}\le4B_{n_1}^2+2B_{n_1}(B_{n_1}+|\xi|)=6B_{n_1}^2+2B_{n_1}|\xi|.
\]
Therefore $|Z^{(2)}_{n_1,k,j}|\le8B_{n_1}^2+6B_{n_1}|\xi|$. Squaring with $(a+b)^2\le2a^2+2b^2$ and taking conditional expectation given $\mathcal D_t$ prove \eqref{eacv:eq:certmoments}.

On the simultaneous event \eqref{eacv:eq:coverage}, both mean bounds imply
$R_{n_1,k}^{A}-R_{n_1,j}^{A}\le \mathcal U_{n_1,n_2,k,j}$ for every ordered pair. This remains true after selecting $\widehat k_{n_1,n_2}$ from the same data because the event already covers all possible indices. If $\widehat k_{n_1,n_2}\ne k_{n_1}^{A,\star}$, use $j=k_{n_1}^{A,\star}$; if it equals an oracle, its excess is zero. This proves \eqref{eacv:eq:certregret}. Strictly negative upper bounds against every other candidate establish a strict ordering and hence a unique oracle.

For \eqref{eacv:eq:chebcert}, each conditional sample-mean variance is at most $\overline V^{(l)}_{n_1,k,j}/n_2$. Chebyshev's lower-tail bound gives failure probability at most $\alpha/M$ for that upper interval. If the upper variance bound is zero, the statistic is constant almost surely and the failure probability is zero. Summing over the $M$ intervals gives \eqref{eacv:eq:coverage}. Independence between different candidate-pair statistics is not needed.

\end{proof}

\subsection{Variance Uncertainty and the Threshold for Certification}
\label{proof:cert:thm:impossibility}

\begin{proof}[Proof of Proposition~\ref{cert:thm:impossibility}]
Let $a=\sqrt w$, let $Z_1$ take values $\pm a$ equiprobably, and let $Z_2$ independently take values $\pm t$ equiprobably. Set $X=(X_0,0)$ with $X_0\sim\mathrm{Unif}[0,1]$, and attack only the second coordinate:
\[
A_r(u,0)=\{(u,z):|z|\le r\}.
\]
Use the fixed predictors $\hat f_{n_1,1}(u,z)=z$ and $\hat f_{n_1,2}(u,z)=b$, where $b=\sqrt{r^2+\Delta_0}$. They ignore training, which is a valid submodel of procedure selection.

At $P_0$, let $f_0=0$ and let the independent error have the law of $Z_1+Z_2$. Both interactions are zero, so
\[
R_{n_1,1}^{A}=Q_{n_1,1}^{A}=r^2,\qquad R_{n_1,2}^{A}=Q_{n_1,2}^{A}=b^2=r^2+\Delta_0.
\]
The DACV difference after removal of common noise is
\[
T_{n_1,1}^{A}-T_{n_1,2}^{A}=-\Delta_0+2r\mathbb E|Z_1+Z_2|\ge-\Delta_0+2ra>0.
\]
The inequality follows by conditional Jensen given $Z_1$. Bounded responses imply concentration of both empirical score differences. Thus EACV is correct and DACV is wrong at $P_0$.

For any integer $D$, partition $[0,1]$ into $2D$ equal intervals $I_{j,+},I_{j,-}$. For each deterministic vector $\vartheta\in\{-a,a\}^D$, define $f_\vartheta$ to be $\vartheta_j$ on $I_{j,+}$ and $-\vartheta_j$ on $I_{j,-}$. Let its errors have law $Z_2$, independently of $X$. Then
\[
\mathbb E_X f_\vartheta=0,\quad \mathbb E_X f_\vartheta^2=w,\quad \mathbb E_X|f_\vartheta|=a,
\]
and for every such vector
\[
R_{n_1,1}^{A}-R_{n_1,2}^{A}=2ra-\Delta_0>0.
\]
Every such model satisfies \(\mathbb E_X f_\vartheta=0\),
\(|f_\vartheta|\le\sqrt w\), \(|\xi|=t\le t+\sqrt w\), and
\(\operatorname{Var}(\xi)=t^2\in[t^2,t^2+w]\), so both \(P_0\) and all
alternatives for every finite \(D\) belong to \(\mathcal P\).

For a testing argument put the product Rademacher prior on $\vartheta$. Conditional on the full covariate vector, if no two observations belong to the same paired group, their signal coordinates are independent under the prior and each has law $Z_1$. The signs of the interval labels do not change that law. Thus their joint response law is the same product of $Z_1+Z_2$ laws as under $P_0$. The probability of a repeated paired group is at most
\[
\frac{N(N-1)}{2D}.
\]
If $Q_D$ is the full-data mixture distribution, total variation therefore satisfies
\[
\mathrm{TV}(Q_D,P_0^{\otimes N})\le\frac{N(N-1)}{2D}.
\]
Honesty at every alternative implies $Q_D(C_N=1)\le\alpha_N$. Hence
\[
\mathbb P_{P_0}(C_N=1)\le\alpha_N+\frac{N(N-1)}{2D}.
\]
For each fixed $N$, \(\mathcal P\) contains these alternatives for every $D$, so letting $D\to\infty$ proves the claimed bound. Independent randomization can be appended to both experiments without increasing total variation.
\end{proof}

\subsubsection{Matching Variance Threshold}
\label{proof:cert:prop:sharp}

\begin{proposition}[Matching variance threshold]
\label{cert:prop:sharp}
For arbitrary \(r,w,t,\Delta_0>0\), retain the design \(X=(X_0,0)\),
attack set \(A_r(X_0,0)\), and two predictors from
Section~\ref{subsec:certification_limits}. Every joint law on this
design with the response marginal of \(P_0\),
\(\mathbb E(\xi\mid X)=0\), and \(\mathbb E\xi^2\ge t^2\) satisfies
\[
R_{n_1,1}^{A}-R_{n_1,2}^{A}\le-\Delta_0+2r\sqrt w.
\]
Hence \(\Delta_0>2r\sqrt w\) certifies candidate 1 at the population level from
these moments alone. Together with Proposition~\ref{cert:thm:impossibility},
this gives the sharp worst-case threshold
\[
w<\left(\frac{\Delta_0}{2r}\right)^2
\]
for this comparison. Equality does not guarantee a unique oracle.
\end{proposition}
\begin{proof}
The fixed response marginal has $\mathbb E Y=0$ and $\mathbb E Y^2=t^2+w$. Conditional mean zero of the error gives $\mathbb E_X f=0$ and $\mathbb E_X f^2=\mathbb E Y^2-\mathbb E\xi^2\le w$. Direct expansion yields
\[
R_{n_1,1}^{A}-R_{n_1,2}^{A}=-\Delta_0+2r\mathbb E_X|f|\le-\Delta_0+2r\sqrt{\mathbb E_X f^2}\le-\Delta_0+2r\sqrt w.
\]
If $\Delta_0>2r\sqrt w$ this is strictly negative. At equality the alternative in the previous construction has tied risks.
\end{proof}

\subsection{Limits of Response-Local Scores and Unknown Error Laws}
\label{supp:complementary_limits}

\subsubsection{Existence of a Universal Response-Local Score}
\label{eacv:proof:affine}

Fix a covariate value and suppress its argument in the fixed centers
and radii. Define
\begin{equation}\label{eacv:eq:Gdef}
G_{kj}(t)=(|t-c_{n_1,k}^{A}|+\rho_{n_1,k}^{A})^2-(|t-c_{n_1,j}^{A}|+\rho_{n_1,j}^{A})^2.
\end{equation}
A response-local difference is a measurable function $h(Y)$ fixed before
the response and not indexed by its unknown law. Independent auxiliary
randomization is integrated out before defining $h$.
\begin{theorem}[When a universal local score exists]\label{eacv:thm:affine}
There is a response-local score $h$ with finite expectation under every finitely supported probability law $H$ such that
\begin{equation}\label{eacv:eq:localunbiased}
 \mathbb E_H h(Y)=G_{kj}(\mathbb E_HY)\qquad\text{for every such }H
\end{equation}
if and only if $G_{kj}$ is affine. For \eqref{eacv:eq:Gdef}, this is equivalent to
\begin{equation}\label{eacv:eq:jumpzero}
 \rho_{n_1,k}^{A}\delta_{c_{n_1,k}^{A}}-\rho_{n_1,j}^{A}\delta_{c_{n_1,j}^{A}}=0
\end{equation}
as a signed measure, where $\delta_c$ is the unit point mass at $c$. When the centers differ, \eqref{eacv:eq:jumpzero} requires both radii to be zero; when the centers coincide, it requires equal radii.

For example, with $(c_{n_1,k}^{A},\rho_{n_1,k}^{A})=(0,r)$, $(c_{n_1,j}^{A},\rho_{n_1,j}^{A})=(b,0)$, $r>0$, and any $a>0$, every fixed $h$ has worst absolute bias at least $ra$ over the three laws $\delta_{-a}$, $\delta_a$, and $(\delta_{-a}+\delta_a)/2$.
\end{theorem}

Take the response law to be $H=\delta_t$. Equation \eqref{eacv:eq:localunbiased} implies $h(t)=G_{kj}(t)$ for every real $t$. For $H=\lambda\delta_u+(1-\lambda)\delta_v$, $0\le\lambda\le1$, it then implies
\[
 G_{kj}(\lambda u+(1-\lambda)v)
 =\lambda G_{kj}(u)+(1-\lambda)G_{kj}(v).
\]
Since $G_{kj}$ is continuous, it is affine. In fact the equality for every real mixture weight directly fixes its linear interpolation on every interval. Conversely, if $G_{kj}(t)=at+b$, the choice $h(Y)=aY+b$ has the required expectation under every integrable response law.

Expanding the squares in \eqref{eacv:eq:Gdef} cancels $t^2$ and gives
\[
\begin{aligned}
 G_{kj}(t)&=2(c_{n_1,j}^{A}-c_{n_1,k}^{A})t
 +\bigl(c_{n_1,k}^{A}\bigr)^{2}-\bigl(c_{n_1,j}^{A}\bigr)^{2}\\
 &\quad+\bigl(\rho_{n_1,k}^{A}\bigr)^{2}-\bigl(\rho_{n_1,j}^{A}\bigr)^{2}\\
 &\quad+2\rho_{n_1,k}^{A}|t-c_{n_1,k}^{A}|-2\rho_{n_1,j}^{A}|t-c_{n_1,j}^{A}|.
\end{aligned}
\]
The slope jumps are $4\rho_{n_1,k}^{A}$ at $c_{n_1,k}^{A}$ and $-4\rho_{n_1,j}^{A}$ at $c_{n_1,j}^{A}$, combined when the locations coincide. A continuous piecewise-affine function is affine exactly when every slope jump is zero. This is \eqref{eacv:eq:jumpzero} and gives the two cases in the statement. Independent auxiliary randomization changes none of the argument: integrate it out at each $t$ first.

For the quantitative example,
$G(t)=2bt+r^2-b^2+2r|t|$ and
$\{G(a)+G(-a)\}/2-G(0)=2ra$.
Let $\epsilon$ be the largest of the three absolute biases. The expectations of a fixed score under the mixture and point masses obey the exact averaging identity. Subtracting that identity from the preceding display and using the triangle inequality gives
$2ra\le\epsilon+\epsilon=2\epsilon$.
Thus $\epsilon\ge ra$. This lower bound does not assume the score equals $G$ pointwise.
\qed

\subsubsection{Optimality of the Universal Local Upper Score}
\label{supp:certification_local_optimality}
\label{proof:cert:prop:local}

When the comparison candidate $j$ has $\rho_{n_1,j}^{A}=0$, both upper statistics in Theorem~\ref{eacv:thm:certificate} reduce to
\[
S_{n_1,k}^{A,D}-S_{n_1,j}^{A,D}.
\]
If population DACV favors $j$ even though $k$ has lower latent risk, both statistics have positive expectation. On the simultaneous coverage event, neither upper bound can then certify $k$ over $j$. The next proposition extends this limitation to a class of upper scores.

\begin{proposition}[Best universal response-local upper score]
\label{cert:prop:local}
Fix centers $c_{n_1,k}^{A},c_{n_1,j}^{A}\in\mathbb{R}$, $\rho_{n_1,k}^{A}\ge0$, and $\rho_{n_1,j}^{A}=0$. Define
\[
G(t)=(|t-c_{n_1,k}^{A}|+\rho_{n_1,k}^{A})^2-(t-c_{n_1,j}^{A})^2.
\]
Suppose a measurable function $h$, fixed independently of the response distribution, satisfies
\[
\mathbb E_H h(Y)\ge G(\mathbb E_HY)
\]
for every finitely supported response law $H$. Then $h(t)\ge G(t)$ for every real $t$. Conversely, $h=G$ has the required property. Consequently, under any law for which the relevant expectations exist,
\[
\mathbb E h(Y)\ge\mathbb E G(Y)=\mathbb E(S_{n_1,k}^{A,D}-S_{n_1,j}^{A,D}).
\]
Independent auxiliary randomization does not improve the bound after taking its conditional expectation.
\end{proposition}

\begin{proof}
Apply the asserted inequality to $H=\delta_t$ to obtain $h(t)\ge G(t)$. Expanding the squares gives
\[
G(t)=2(c_{n_1,j}^{A}-c_{n_1,k}^{A})t+\bigl(c_{n_1,k}^{A}\bigr)^{2}-\bigl(c_{n_1,j}^{A}\bigr)^{2}+\bigl(\rho_{n_1,k}^{A}\bigr)^{2}+2\rho_{n_1,k}^{A}|t-c_{n_1,k}^{A}|.
\]
It is convex, so Jensen's inequality gives $\mathbb E G(Y)\ge G(\mathbb E Y)$. Thus $G$ itself is a valid upper score and every other admissible score is pointwise above it. Integrating proves the final inequality. Integrating independent auxiliary randomization first produces another fixed function $h$ and the same argument applies.
\end{proof}

The proposition does not cover statistics that pool responses across observations, restrict the error class, or exploit conditional-mean structure. It shows why narrower confidence intervals for the same local bound cannot resolve that failure. The energy construction in Section~\ref{subsec:energy_certificate} changes the information used for certification.

\subsubsection{Selection under Known Variance and Unknown Error Shape}
\label{eacv:proof:unknown}

\begin{theorem}[Known variance does not suffice without signal structure]\label{eacv:thm:unknown}
Fix $r,a>0$. There is a regression class with a fixed covariate distribution, bounded conditional means, and two fixed candidate predictors for which the following holds. The errors are independent of the covariates, symmetric, bounded, and have the known variance $\mathbb E(\xi^2\mid\mathcal D_t)=a^2$, but their distributions are otherwise unknown. No calibration sample or repeated-response information is supplied. Let $k_{n_1}^{A,\star}(P)$ denote a minimizing index under a fixed tie-breaking rule. For every selector using all $N$ responses, there are constants $c_0,c_1>0$, independent of $N$, such that for all sufficiently large $N$,
\begin{equation}\label{eacv:eq:unknownlower}
 \sup_{P}\mathbb P_P\{\widehat k_N\ne k_{n_1}^{A,\star}(P)\}\ge c_0,
 \qquad
 \sup_{P}\mathbb E_P\{R_{n_1,\widehat k_N}^{A}(P)-R_{n_1,k_{n_1}^{A,\star}(P)}^{A}(P)\}\ge c_1ra.
\end{equation}
The lower bounds can be witnessed on parameters whose latent risk gap is bounded below by a positive constant times $ra$.
\end{theorem}

The supremum in this theorem is over the fixed class constructed below.
The hard deterministic parameter may change with $N$. The result does not
assert failure at every fixed distribution, nor failure of identification
of $f$ from the complete joint law. Here $N$ counts all available training
and validation observations; the fixed predictors ignore training.

Let $X=(U_0,0)$ with $U_0\sim\operatorname{Unif}[0,1]$. For an integer $D$, split $[0,1]$ into $2D$ equal intervals $I_{j,+},I_{j,-}$, $1\le j\le D$. For a fixed vector $\vartheta\in[-M,M]^D$ define
\[
 f_\vartheta(u,0)=\vartheta_j\quad(u\in I_{j,+}),\qquad
 f_\vartheta(u,0)=-\vartheta_j\quad(u\in I_{j,-}).
\]
The parameter class is the union over all finite $D$ of these bounded measurable functions, with $M=\sqrt2a$. Thus the class and covariate law are fixed, although the lower-bound alternatives can use $D=D_N=\lceil N^4\rceil$ as $N$ increases. Interval boundaries are assigned consistently and have probability zero. We have
\[
 \mathbb E_X f_\vartheta=0,\qquad T(\vartheta):=\mathbb E_X|f_\vartheta|=D^{-1}\sum_{j=1}^D|\vartheta_j|.
\]
Set ${A}_r(u,0)=\{(u,z):|z|\le r\}$ and choose fixed candidate functions
\[
 \hat f_{n_1,1}(u,z)=z,\qquad \hat f_{n_1,2}(u,z)=b,
 \qquad b=\sqrt{r^2+2r\tau},
 \quad \tau=\frac{a+a/\sqrt2}{2}.
\]
They ignore training observations, which is allowed for a regression procedure. Their latent risks satisfy
\begin{equation}\label{eacv:eq:lowerreduction}
 R_{n_1,1}^{A}-R_{n_1,2}^{A}
 =\mathbb E_X f_\vartheta^2+r^2+2rT(\vartheta)
  -\{\mathbb E_X f_\vartheta^2+b^2-2b\mathbb E_X f_\vartheta\}
 =2r\{T(\vartheta)-\tau\}.
\end{equation}

Let the two symmetric laws be
\[
 \mathsf U=\tfrac12\delta_a+\tfrac12\delta_{-a},\qquad
 \mathsf V=\tfrac12\delta_0+\tfrac14\delta_{\sqrt2a}+\tfrac14\delta_{-\sqrt2a}.
\]
Both have mean zero and variance $a^2$, and both are supported on $[-\sqrt2a,\sqrt2a]$. Their absolute means are $a$ and $a/\sqrt2$.
Consider two priors on valid regression experiments. Under prior A, the coordinates $\vartheta_j$ are i.i.d. with law $\mathsf U$ and the errors are i.i.d. with law $\mathsf V$. Under prior B, the coordinates $\vartheta_j$ are i.i.d. with law $\mathsf V$ and the errors are i.i.d. with law $\mathsf U$. Under each prior, the signal vector, the covariates and the errors are mutually independent. The priors are only tools for proving a lower bound over deterministic regression functions.

Let $C_N$ be the event that two of the $N$ observed covariates fall in the same paired group $I_{j,+}\cup I_{j,-}$. Since every group has probability $1/D$,
\[
 \mathbb P(C_N)\le\binom N2/D\longrightarrow0.
\]
On $C_N^c$, condition on the full covariate vector, including interval labels and exact positions. Distinct observations then use independent prior coordinates. Symmetry makes a positive or negative interval label irrelevant to the marginal response law. The responses under prior A have law $\mathsf U*\mathsf V$ and under prior B have law $\mathsf V*\mathsf U$, which are equal. These conditional joint laws are identical products. If $Q_A,Q_B$ denote the two full-data mixture distributions, decomposition over the common covariate law gives
\begin{equation}\label{eacv:eq:tvbound}
 \operatorname{TV}(Q_A,Q_B)\le\mathbb P(C_N)=o(1).
\end{equation}
This proves that access to all covariates and all training responses does not bypass this construction.

Let $d_0=a-a/\sqrt2>0$. Under A, $T=a$ identically and $R_{n_1,1}^{A}-R_{n_1,2}^{A}=rd_0$. Under B, $\mathbb E T=a/\sqrt2$ and $\operatorname{Var} T\le M^2/D$. Chebyshev gives
\[
 \mathbb P_B\{|T-a/\sqrt2|>d_0/4\}\le\frac{16M^2}{Dd_0^2}=o(1).
\]
Outside this small prior event, $T-\tau\le-d_0/4$, so $R_{n_1,1}^{A}-R_{n_1,2}^{A}\le-rd_0/2$. The true oracle is therefore candidate 2 under A and candidate 1 on the good part of B, with gap at least $rd_0/2$ in both cases.

Any selector induces a test between A and B by interpreting candidate 2 as A and candidate 1 as B. If $A_0$ is the event of declaring A, its average testing error is
\[
 \tfrac12\{Q_A(A_0^c)+Q_B(A_0)\}
 =\tfrac12\{1-[Q_A(A_0)-Q_B(A_0)]\}
 \ge\tfrac12\{1-\operatorname{TV}(Q_A,Q_B)\}.
\]
The same conclusion holds for randomized selectors by conditioning on their independent randomization. By \eqref{eacv:eq:tvbound}, the average testing error tends to at least $1/2$. Subtract the vanishing bad-prior mass under B. The remaining error occurs on valid deterministic parameter values with opposite latent oracles and gap at least $rd_0/2$. Hence, for all sufficiently large $N$, some such parameter has selection error at least $1/4$, and the supremum of expected excess is at least $rd_0/8$. Thus one may take $c_0=1/4$ and $c_1=(1-1/\sqrt2)/8$. The construction covers every selector based on all $N$ responses; it is not restricted to observation-local scores or a particular split.
\qed

\subsubsection{A Certified Selection Rule with AACV Fallback}
\label{eacv:proof:shortcut}

\begin{corollary}[A certified shortcut with AACV fallback]\label{eacv:cor:shortcut}
Compute the DACV and EACV winners. If one of them has all pairwise upper bounds strictly negative, select a certified winner; use a fixed priority rule if both are certified. Otherwise use the predeclared AACV winner $\hat k_{n_1,n_2}^{A,\psi}$. If \eqref{eacv:eq:coverage} holds, then
\begin{equation}\label{eacv:eq:shortcut}
 \mathbb P(\hat k_{n_1,n_2}^{A,\mathrm{short}}\ne k_{n_1}^{A,\star}\mid\mathcal D_t)
 \le\alpha+\mathbb P(\hat k_{n_1,n_2}^{A,\psi}\ne k_{n_1}^{A,\star}\mid\mathcal D_t).
\end{equation}
No independence between certification and AACV is needed. Unconditional statements include any training-event failure probability. If $\alpha_n\to0$ and AACV is consistent, the shortcut is consistent.
\end{corollary}

On the simultaneous coverage event, every certificate accepted by the
shortcut selects the unique latent oracle. Therefore an incorrect final
selection implies either certificate failure or an incorrect AACV fallback
selection. Taking probabilities and a union bound proves
Corollary~\ref{eacv:cor:shortcut}. Independence between the audit and the
fallback is not required, but both guarantees must remain valid under the
declared tuning and information assumptions. \qed

\section{Robust-Loss Orders and Data Splitting}
\label{supp:rcv_guidelines}
\label{supp:rcv_split_examples}

Let \(s_m=\max(p_m,q_m)\) denote the exact root-loss order of the two fitted
candidates in the relevant regime. Under the other conditions of
Theorems~\ref{thm:sr_consistency_main} and~\ref{thm:adv_consistency_main},
bounded envelopes and moment ratios reduce the shared sufficient split conditions
to \(n_1,n_2\to\infty\) and \(n_2s_{n_1}^2\to\infty\).

\paragraph*{Fixed-radius nonvanishing losses.}
For \(X\sim\mathrm{Unif}[0,1]\), \(f(x)=x\), and \(X'=X+U\) with
independent \(U\sim\mathrm{Unif}[-h,h]\) and fixed \(h>0\), the conditional
law of \(X\) given \(X'=z\) is uniform on \([0,1]\cap[z-h,z+h]\).
This interval has positive length almost surely. Consequently
\(\inf_g\mathbb E\{X-g(X')\}^2=\mathbb E\{\operatorname{Var}(X\mid X')\}>0\).
For candidates of bounded loss, \(s_m^{SR}\asymp1\), so any growing validation
sample meets the split requirement. An adversarial example comes from the
Gaussian linear model of \textcite{XingZhangCheng2021}. At a fixed Euclidean
attack radius \(\delta\), their OLS-based estimator satisfies
\(R_0(\hat\theta_m(\delta),\delta)-R_0(\theta^\star(\delta),\delta)
=o_p(\|\theta_0\|_\Sigma^2+\sigma^2)\), where \(R_0\) is squared adversarial
risk and \(\theta^\star(\delta)\) its minimizer. Fixed dimension and model
parameters with positive optimal risk give constant-order root loss. Applying
a CV guarantee to unbounded Gaussian covariates and linear fits requires
a direct concentration argument.

\paragraph*{Shrinking-radius nonparametric losses.}
For the regression class and shift-in-at-least-one-direction attacks of
\textcite[Definition~4 and Theorems~1--2]{PengYang2025}, the piecewise local-polynomial
estimator attains minimax squared adversarial risk of order
\(m^{-2\beta/(2\beta+d)}+r^{2(\beta\wedge1)}\) for \(q=2\).
If the fitted candidates have exact root-loss order
\(s_m^A\asymp m^{-\beta/(2\beta+d)}+r_m^{\beta\wedge1}\), the sufficient split condition becomes
\[
n_2\{n_1^{-\beta/(2\beta+d)}+r_{n_1}^{\beta\wedge1}\}^2\longrightarrow\infty .
\]
When estimation error dominates, this gives \(n_2\gg n_1^{2\beta/(2\beta+d)}\),
or \(n_2\gg n_1^{1/2}\) for \(\beta=1,d=2\). When the perturbation dominates,
it gives \(n_2r_{n_1}^{2(\beta\wedge1)}\to\infty\).

\paragraph*{Parametric-rate losses.}
If shrinking perturbations or perturbation-invariant candidates give
\(s_m\asymp m^{-1/2}\), the sufficient split condition becomes \(n_2/n_1\to\infty\), as in
classical parametric model selection \parencite{Shao1993,Yang2007}.
For AACV, Theorem~\ref{thm:adv_consistency_main} also requires
\(b_n^A=o(n_1^{-1/2})\) and \(v_n^A=o(n_2/n_1)\).

\section{Additional Details for Numerical Studies}
\label{sec:supp_simulation_details}

\subsection{Nested-Linear Theory: Switch Points, Local Limits, and Certification}
\label{supp:nested_linear_theory}

In the Gaussian model \eqref{eq:nested-linear-dgp}, recall
that \(b_{n_1}=|\hat\beta_{2,n_1}|\) and that \(\tau_{n_1,1}^2\) and
\(\tau_{n_1,2}^2\) are the unperturbed risks of the reduced and full
fits given the training sample. The full training design has rank two almost surely for \(n_1\ge2\).
Its normalized Gram matrix converges to \(I_2\) and its normalized
cross product with the errors converges to zero in probability. For the
reduced fit,
\[
\hat\alpha_{n_1}-\beta_1
=\frac{\sum_{i=1}^{n_1}X_{i1}(\beta_2X_{i2}+\xi_i)}
       {\sum_{i=1}^{n_1}X_{i1}^2}
\xrightarrow{\mathbb P}0.
\]
Thus \((b_{n_1},\tau_{n_1,1},\tau_{n_1,2})\xrightarrow{\mathbb P}
(|\beta_2|,|\beta_2|,0)\). Since \(\beta_2\ne0\), the event
\(b_{n_1}>0,\ \tau_{n_1,1}^2>\tau_{n_1,2}^2\) has probability tending
to one. We derive the switching radii on this event and set them to zero
elsewhere for the limit statements.

\subsubsection{Stochastic Risk and the SRCV Switching Radius}
\label{subsec:supp-proof-switching-thresholds}

\begin{proof}[Proof of Proposition~\ref{prop:switching-thresholds-unified}]
The reduced fit ignores \(X_2\), so its stochastic risk remains
\(\tau_{n_1,1}^2\). For the full fit,
\[
f(X)-\hat f_{n_1,2}(X')
=(\beta_1-\hat\beta_{1,n_1})X_1+(\beta_2-\hat\beta_{2,n_1})X_2
-\hat\beta_{2,n_1}\delta.
\]
The independent perturbation has mean zero and variance \(r^2/3\).
Squaring and averaging gives
\(R_{n_1,2}^{SR}=\tau_{n_1,2}^2+r^2b_{n_1}^2/3\).
The response error \(\xi\) has mean zero and is independent of \((X,\delta)\).
Thus for \(k=1,2\),
\[
\frac{1}{n_2}\mathbb E\{CV_{n_1,n_2}^{SR}(k)\mid\mathcal D_t\}
=\mathbb E\{(f(X)+\xi-\hat f_{n_1,k}(X'))^2\mid\mathcal D_t\}
=R_{n_1,k}^{SR}+\sigma^2.
\]
The stochastic risk difference and the population SRCV score difference
(full minus reduced) both equal
\(\tau_{n_1,2}^2-\tau_{n_1,1}^2+r^2b_{n_1}^2/3\).
This difference increases strictly on \([0,\infty)\) from a negative value and vanishes
only at \(r_{n_1,SR}=\sqrt{3(\tau_{n_1,1}^2-\tau_{n_1,2}^2)}/b_{n_1}\).
The coefficient limits above give
\(r_{n_1,SR}\xrightarrow{\mathbb P}\sqrt3\).
\end{proof}

\subsubsection{Adversarial Risk and the Switching Radii of DACV and EACV}
\label{eacv:proof:nested}

\begin{proof}[Proof of Theorem~\ref{eacv:thm:nested}]
For the attack set \(A_r\), each prediction range is centered at the fitted
value at \(X\). The radii of the reduced and full fits are \(0\) and
\(rb_{n_1}\), respectively. Given \(\mathcal D_t\), the center error
\(\theta_{n_1,k}^A(X)\) is Gaussian with mean zero and variance
\(\tau_{n_1,k}^2\), independently of the fresh error \(\xi\). In particular,
the reduced fit has \(Q_{n_1,1}^A=R_{n_1,1}^A=T_{n_1,1}^A=\tau_{n_1,1}^2\).
For the full fit, the worst squared prediction error is
\((|\theta_{n_1,2}^A(X)|+rb_{n_1})^2\). The Gaussian absolute moments are
\[
\mathbb E_X|\theta_{n_1,2}^A(X)|=\sqrt{2/\pi}\,\tau_{n_1,2},
\qquad
\mathbb E\{|\theta_{n_1,2}^A(X)+\xi|\mid\mathcal D_t\}
=\sqrt{2/\pi}\sqrt{\tau_{n_1,2}^2+\sigma^2}.
\]
Substitution into \eqref{eacv:eq:qgamma} and \eqref{eacv:eq:centers}
gives \eqref{eacv:eq:linearcenters}, including the case \(\tau_{n_1,2}=0\).

Write \(a=\tau_{n_1,1}^2-\tau_{n_1,2}^2>0\). In each comparison the difference
(full minus reduced) is \(b_{n_1}^2r^2+2db_{n_1}r-a\), with
\(d=0\) for EACV, \(d=\sqrt{2/\pi}\,\tau_{n_1,2}\) for adversarial risk,
and \(d=\sqrt{2/\pi}\sqrt{\tau_{n_1,2}^2+\sigma^2}\) for DACV.
Each difference increases strictly for \(r\ge0\) and changes sign at
\(r(d)=(\sqrt{d^2+a}-d)/b_{n_1}\). Substitution gives
\begin{align}
 r_{n_1,E}&=\frac{\sqrt{\tau_{n_1,1}^2-\tau_{n_1,2}^2}}{b_{n_1}},\label{eacv:eq:switchE}\\
 r_{n_1,A}&=\frac{\sqrt{\tau_{n_1,1}^2-(1-2/\pi)\tau_{n_1,2}^2}-\sqrt{2/\pi}\,\tau_{n_1,2}}{b_{n_1}},\label{eacv:eq:switchA}\\
 r_{n_1,D}&=\frac{\sqrt{\tau_{n_1,1}^2-\tau_{n_1,2}^2+(2/\pi)(\tau_{n_1,2}^2+\sigma^2)}
                 -\sqrt{2/\pi}\sqrt{\tau_{n_1,2}^2+\sigma^2}}{b_{n_1}}.\label{eacv:eq:switchD}
\end{align}
Since \(r'(d)=(d/\sqrt{d^2+a}-1)/b_{n_1}<0\) and \(\sigma>0\),
\(r_{n_1,D}<r_{n_1,A}\le r_{n_1,E}\), with equality on the right exactly
when \(\tau_{n_1,2}=0\). The continuous mapping theorem gives
\eqref{eacv:eq:rdlimit}.

For fixed \(r\), the conditional fourth moments of
\(|\theta_{n_1,1}^A(X)|\) and \(|\theta_{n_1,2}^A(X)|+rb_{n_1}\)
are bounded in probability by the Gaussian moment formulas and OLS
consistency. Proposition~\ref{eacv:prop:variance} therefore gives
\(V_{n_1,2,1}^{A,C}=O_p(1)\) for \(C\in\{D,E\}\). Let \(\bar D_C\) denote the
validation average of the full fit's score minus the reduced fit's score.
For \(M,t>0\), conditional Chebyshev's inequality gives
\[
\mathbb P\!\left(\sqrt{n_2}\,
 \big|\bar D_C-\mathbb E(\bar D_C\mid\mathcal D_t)\big|>t\right)
\le \mathbb P(V_{n_1,2,1}^{A,C}>M)+M/t^2.
\]
Choosing \(M\) and then \(t\) large proves an \(O_p(n_2^{-1/2})\)
deviation without a uniform bound on the Gaussian covariates.

The adversarial risk difference and the average EACV score difference
both converge in probability to \(\beta_2^2(r^2-1)\). The average DACV
score difference converges to
\(\beta_2^2(r^2-1)+2\sqrt{2/\pi}\,r|\beta_2|\sigma\).
The first limit is nonzero for \(r\ne1\), which proves EACV consistency.
On \(r_D^\infty<r<1\) the first limit is negative and the second is
positive, so DACV selects the inferior reduced fit with probability
tending to one.
\end{proof}

\paragraph*{Decisions on the same validation sample.}
The reduced predictor has zero radius, so
\(CV_{n_1,n_2}^{A,D}(1)=CV_{n_1,n_2}^{A,E}(1)\). For the full predictor,
\begin{equation}\label{eacv:eq:sampleinclusion}
\begin{split}
 CV_{n_1,n_2}^{A,D}(2)
 &=CV_{n_1,n_2}^{A,E}(2)
 +2rb_{n_1}\sum_{i=n_1+1}^n|Y_i-\widehat f_{n_1,2}(X_i)|\\
 &\ge CV_{n_1,n_2}^{A,E}(2).
\end{split}
\end{equation}
With the same tie rule, whenever DACV selects the full fit, EACV does
too. Thus if the full fit is the unique oracle, every correct DACV
decision is also a correct EACV decision. If the reduced fit is the
unique oracle, the implication reverses. This comparison uses the
reduced fit's zero radius.

\subsubsection{First-Order Limits of the Two Oracle Switching Radii}
\label{supp:nested_switch_limits}

\begin{proposition}[First-order limits of the switching radii]
\label{prop:switching-asymptotics-supp}
Under \eqref{eq:nested-linear-dgp}, let \(r_{n_1,SR}\) and \(r_{n_1,A}\)
be the oracle radii in Proposition~\ref{prop:switching-thresholds-unified}
and Theorem~\ref{eacv:thm:nested}, respectively.
Let \((\zeta_1,\zeta_2)\sim N(0,\sigma^2 I_2)\).
As \(n_1\to\infty\),
\[
\begin{aligned}
\sqrt{n_1}\bigl(r_{n_1,SR}-\sqrt{3}\bigr)
&\xrightarrow{d}
N\!\left(0,\frac{3\sigma^2}{\beta_2^2}\right),
\\
\sqrt{n_1}\bigl(r_{n_1,A}-1\bigr)
&\xrightarrow{d}
-\frac{1}{|\beta_2|}
\left[
\sqrt{\frac{2}{\pi}}\sqrt{\zeta_1^2+\zeta_2^2}
+
\operatorname{sgn}(\beta_2)\,\zeta_2
\right].
\end{aligned}
\]
Thus stochastic switching has a Gaussian first-order limit, whereas
adversarial switching does not.
\end{proposition}

\begin{proof}[Proof of Proposition~\ref{prop:switching-asymptotics-supp}]
Let \(m=n_1\), \(A_m=\sqrt m(\hat\alpha_m-\beta_1)\), and
\(\zeta_{j,m}=\sqrt m(\hat\beta_{j,m}-\beta_j)\), \(j=1,2\). Standard OLS
expansions give
\[
\begin{pmatrix}A_m\\ \zeta_{1,m}\\ \zeta_{2,m}\end{pmatrix}
=
\frac1{\sqrt m}\sum_{i=1}^m
\begin{pmatrix}
X_{i1}(\beta_2X_{i2}+\xi_i)\\
X_{i1}\xi_i\\
X_{i2}\xi_i
\end{pmatrix}
+o_p(1).
\]
The multivariate central limit theorem gives a centered Gaussian limit with
covariance matrix
\[
\begin{pmatrix}
\beta_2^2+\sigma^2 & \sigma^2 & 0\\
\sigma^2 & \sigma^2 & 0\\
0 & 0 & \sigma^2
\end{pmatrix}.
\]
Write \(\zeta=(\zeta_1,\zeta_2)^\top\) for the last two coordinates of
the limit, so \(\zeta\sim N(0,\sigma^2 I_2)\).

Write \(D_m=(\zeta_{1,m}^2+\zeta_{2,m}^2)^{1/2}\). The fitted root errors
satisfy \(\tau_{m,2}=D_m/\sqrt m\) and \(\tau_{m,1}^2=\beta_2^2+A_m^2/m\).
Both square roots \(\sqrt{\tau_{m,1}^2-\tau_{m,2}^2}\) and
\(\sqrt{\tau_{m,1}^2-(1-c^2)\tau_{m,2}^2}\) therefore equal
\(|\beta_2|+O_p(m^{-1})\), where \(c=\sqrt{2/\pi}\).
In the common denominator,
\(|\hat\beta_{2,m}|=|\beta_2|+\operatorname{sgn}(\beta_2)\zeta_{2,m}/\sqrt m
+o_p(m^{-1/2})\). Substituting into the SRCV radius in
Proposition~\ref{prop:switching-thresholds-unified} and the adversarial
oracle radius in \eqref{eacv:eq:switchA} gives
\[
\begin{aligned}
\sqrt m\,(r_{m,SR}-\sqrt3)
 &= -\frac{\sqrt3}{\beta_2}\zeta_{2,m}+o_p(1),\\
\sqrt m\,(r_{m,A}-1)
 &= -\frac{cD_m+\operatorname{sgn}(\beta_2)\zeta_{2,m}}{|\beta_2|}
    +o_p(1).
\end{aligned}
\]
The joint Gaussian limit and the continuous mapping theorem yield the two
claimed laws. To verify that the second law is non-Gaussian, put
\(R=\|\zeta\|_2\) and \(\mu=\mathbb E R=\sigma\sqrt{\pi/2}\).
The Rayleigh radius is independent of the uniform direction, with
\(\mathbb E R^2=2\sigma^2\) and \(\mathbb E R^3=3\sigma^2\mu\).
Hence \(\mathbb E(R-\mu)^3=\mu\sigma^2(\pi-3)\) and
\(\mathbb E[(R-\mu)\zeta_2^2]=\mu\sigma^2/2\).
By symmetry, the third centered moment of
\(cR+\operatorname{sgn}(\beta_2)\zeta_2\) is
\(\mu\sigma^2\{c^3(\pi-3)+3c/2\}>0\).

\end{proof}

\subsubsection{Local Behavior at the Adversarial Oracle Switch}
\label{supp:eacv_local}
\label{eacv:proof:local}

\begin{theorem}[Local switch displacement and selection error]\label{eacv:thm:local}
In \eqref{eq:nested-linear-dgp}, suppose for notational simplicity that $\beta_2>0$. Let
$\sqrt{n_1}(\widehat\beta_{n_1}-\beta)\Rightarrow(\zeta_1,\zeta_2)$, where $\zeta\sim N(0,\sigma^2I_2)$. Then
\begin{equation}\label{eacv:eq:switchwidth}
 r_{n_1,E}-r_{n_1,A}=\frac{\sqrt{2/\pi}\tau_{n_1,2}}{b_{n_1}}+{O_{\mathbb{P}}}(n_1^{-1}).
\end{equation}
For $r_n=1+h/\sqrt{n_1}$ with fixed $h\in\mathbb{R}$,
\begin{align}
 \sqrt{n_1}(Q_{n_1,2}^{A}-Q_{n_1,1}^{A})&\Rightarrow q_h:=2\beta_2(\beta_2h+\zeta_2),\label{eacv:eq:localQ}\\
 \sqrt{n_1}(R_{n_1,2}^{A}-R_{n_1,1}^{A})&\Rightarrow d_h:=2\beta_2(\beta_2h+\zeta_2+\sqrt{2/\pi}\|\zeta\|_2).\label{eacv:eq:localR}
\end{align}
If $n_2/n_1\to\infty$, the EACV probability of disagreeing with the split-trained latent oracle converges to $\mathbb{P}(q_h<0<d_h)$. At $h=0$, this limit is
\begin{equation}\label{eacv:eq:arcsin}
 p_E^0=\frac{\arcsin\sqrt{2/\pi}}{\pi}\simeq0.2940.
\end{equation}
DACV selects the reduced model with probability tending to one in this local regime. At $h=0$, its limiting oracle-disagreement probability is
\begin{equation}\label{eacv:eq:Dlocal}
 p_D^0=\frac12-\frac{\arcsin\sqrt{2/\pi}}{\pi}\simeq0.2060.
\end{equation}
For either rule, the selected excess risk at $r_n$ is ${O_{\mathbb{P}}}(n_1^{-1/2})$, even though these disagreement probabilities need not vanish.
\end{theorem}

At the limiting switch \(r=1\), DACV is asymptotically less likely to disagree
with the oracle, despite failing over a fixed interval of
radii. Both rules nevertheless have vanishing excess risk in this local
regime. Since the limiting scaled gap has no atom at zero, an AACV
risk-difference error of ${o_{\mathbb{P}}}(n_1^{-1/2})$ suffices to recover
the local ranking. A consistency result
under fixed relative risk separation does not by itself provide this
local accuracy.

\begin{proof}[Proof of Theorem~\ref{eacv:thm:local}]

The full OLS normal equations give
\[
 \sqrt{n_1}(\widehat\beta_{n_1}-\beta)
 =\left(n_1^{-1}\sum_{i=1}^{n_1}X_iX_i^\top\right)^{-1}
   n_1^{-1/2}\sum_{i=1}^{n_1}X_i\xi_i.
\]
The first factor converges in probability to $I_2$. The summands in the second have mean zero and covariance $\sigma^2I_2$, so the multivariate central limit theorem and Slutsky's theorem give the displayed Gaussian limit. The reduced-fit expansion in the proof of Proposition~\ref{prop:switching-asymptotics-supp} gives
$\widehat\alpha_{n_1}-\beta_1={O_{\mathbb{P}}}(n_1^{-1/2})$. It follows that
\[
 \tau_{n_1,2}={O_{\mathbb{P}}}(n_1^{-1/2}),\quad
 \tau_{n_1,1}^2=\beta_2^2+{O_{\mathbb{P}}}(n_1^{-1}),\quad
 b_{n_1}^2=\beta_2^2+2\beta_2(\widehat\beta_{2,n_1}-\beta_2)+{O_{\mathbb{P}}}(n_1^{-1}),
\]
and $\sqrt{n_1}\tau_{n_1,2}\Rightarrow\|\zeta\|_2$. The event $\widehat\beta_{2,n_1}>0$ has probability tending to one, so $b_{n_1}=\widehat\beta_{2,n_1}$ on that event.

For the switch displacement, subtract \eqref{eacv:eq:switchA} from \eqref{eacv:eq:switchE}:
\[
 r_{n_1,E}-r_{n_1,A}=\frac{\sqrt{2/\pi}\tau_{n_1,2}}{b_{n_1}}
 +\frac{\sqrt{\tau_{n_1,1}^2-\tau_{n_1,2}^2}-\sqrt{\tau_{n_1,1}^2-(1-2/\pi)\tau_{n_1,2}^2}}{b_{n_1}}.
\]
Rationalization writes the second numerator as
\[
 \frac{-2/\pi\tau_{n_1,2}^2}
 {\sqrt{\tau_{n_1,1}^2-\tau_{n_1,2}^2}+\sqrt{\tau_{n_1,1}^2-(1-2/\pi)\tau_{n_1,2}^2}}.
\]
The denominator and $b_{n_1}$ are bounded away from zero in probability, while $\tau_{n_1,2}^2={O_{\mathbb{P}}}(n_1^{-1})$. This proves \eqref{eacv:eq:switchwidth}.

At $r_n=1+h/\sqrt{n_1}$, expand the exact quadratic difference:
\[
 Q_{n_1,2}^{A}-Q_{n_1,1}^{A}=\tau_{n_1,2}^2+r_n^2b_{n_1}^2-\tau_{n_1,1}^2
 =2\beta_2(\widehat\beta_{2,n_1}-\beta_2)
   +\frac{2h\beta_2^2}{\sqrt{n_1}}+{O_{\mathbb{P}}}(n_1^{-1}).
\]
The additional latent interaction is $2\sqrt{2/\pi} r_nb_{n_1}\tau_{n_1,2}$. Multiplying both expressions by $\sqrt{n_1}$ gives the joint limits \eqref{eacv:eq:localQ}--\eqref{eacv:eq:localR}.
The conditional comparison variances remain ${O_{\mathbb{P}}}(1)$ since $r_n$ stays bounded. Thus
\[
\begin{split}
\sqrt{n_1}\left\{
\frac{CV_{n_1,n_2}^{A,E}(2)-CV_{n_1,n_2}^{A,E}(1)}{n_2}
-(Q_{n_1,2}^{A}-Q_{n_1,1}^{A})\right\}
&={O_{\mathbb P}}\!\left(\sqrt{n_1/n_2}\right)\\
&={o_{\mathbb P}}(1).
\end{split}
\]

The variables $q_h$ and $d_h$ have no atom at zero. This is immediate for $q_h$. For $d_h$, use polar coordinates $\zeta=R(\cos\Theta,\sin\Theta)$: the direction is continuous and uniform, and the positive radius has a continuous density. Conditional on every direction except the measure-zero set $\sin\Theta=-\sqrt{2/\pi}$, the equation $\beta_2h+R(\sin\Theta+\sqrt{2/\pi})=0$ has at most one radius. Hence its probability is zero, also at $h=0$. The joint continuous mapping theorem therefore permits taking signs. Since $d_h-q_h=2\sqrt{2/\pi}\beta_2\|\zeta\|_2\ge0$, disagreement is exactly $q_h<0<d_h$ up to null events.

For $h=0$, this is $-\sqrt{2/\pi}<\sin\Theta<0$. Its total angular length is $2\arcsin\sqrt{2/\pi}$, giving \eqref{eacv:eq:arcsin}. DACV's full-minus-reduced population difference converges to $2\sqrt{2/\pi}\beta_2\sigma>0$; its empirical difference therefore does too. It selects the reduced candidate, and its limiting error at $h=0$ is $\mathbb{P}(\sin\Theta<-\sqrt{2/\pi})=(\pi-2\arcsin\sqrt{2/\pi})/(2\pi)$, proving \eqref{eacv:eq:Dlocal}. Each selected excess is bounded by $|R_{n_1,2}^{A}-R_{n_1,1}^{A}|={O_{\mathbb{P}}}(n_1^{-1/2})$. This last statement is in probability; no expectation limit is inferred from it without uniform integrability.

\end{proof}

\subsubsection{Certification in the Nested-Linear Model}
\label{proof:cert:thm:recovery}

The linear model permits a direct center-energy bound from a confidence
region for the regression coefficients. Retain the Gaussian covariates in
\eqref{eq:nested-linear-dgp}, but allow any independent mean-zero error
with \(0<\mathbb E\xi^2\le\bar\sigma^2\), where \(\bar\sigma^2\) is known.
Write \(\widehat\beta_{n_1}=(\hat\beta_{1,n_1},\hat\beta_{2,n_1})^\top\).
For \(n_2\ge2\), define the validation OLS estimator by
\[
G_{n_2}=\sum_{i=n_1+1}^{n}X_iX_i^\top,\qquad
\widetilde\beta_{n_2}=G_{n_2}^{-1}\sum_{i=n_1+1}^{n}X_iY_i.
\]
The matrix \(G_{n_2}\) is invertible almost surely. For
\(0<\alpha_\theta<1\), set
\begin{equation}
Q_{n_1,n_2,2}^{A,\theta,+}
=\left(
\|\widehat\beta_{n_1}-\widetilde\beta_{n_2}\|_2
+\sqrt{\frac{\bar\sigma^2\operatorname{tr}(G_{n_2}^{-1})}
{\alpha_\theta}}
\right)^2.
\label{cert:eq:linear-energy-upper}
\end{equation}
The target center energy is
\(Q_{n_1,2}^{A,\theta}=\|\widehat\beta_{n_1}-\beta\|_2^2
=\tau_{n_1,2}^2\), and the radius energy
\(Q_{n_1,2}^{A,\rho}=r^2b_{n_1}^2\) (with \(b_{n_1}=|\hat\beta_{2,n_1}|\))
is known given training.

\begin{theorem}[Certification where DACV is inconsistent]
\label{cert:thm:recovery}
In the preceding model, the bound \eqref{cert:eq:linear-energy-upper}
satisfies
\[
\mathbb P\{Q_{n_1,2}^{A,\theta}\le Q_{n_1,n_2,2}^{A,\theta,+}
\mid\mathcal D_t\}\ge1-\alpha_\theta.
\]
Suppose \(\beta_2\ne0\), and fix \(\alpha_\theta,\alpha_g>0\) with
\(\alpha_\theta+\alpha_g<1\). Use a conditionally valid
\((1-\alpha_g)\) lower confidence bound for \(g_{n_1,2,1}^{A,E}\)
satisfying
\(g_{n_1,2,1}^{A,E}-g_{n_1,n_2,2,1}^{A,E,-}
=O_{\mathbb P}(n_2^{-1/2})\).
For every fixed \(0<r<1\), as \(n_1,n_2\to\infty\), the certificate based on
Proposition~\ref{cert:thm:cert} certifies candidate~2 as the unique
adversarial-risk oracle with probability tending to one. Write
\[
\mu_\xi=\mathbb E|\xi|,\qquad
r_{D,\xi}^{\infty}
=\sqrt{1+(\mu_\xi/|\beta_2|)^2}-\mu_\xi/|\beta_2|.
\]
For every fixed \(r\in(r_{D,\xi}^{\infty},1)\), DACV instead selects
candidate~1 with probability tending to one.
For \(r_n<1\) tending to one, the same certification conclusion holds if
\[
1-r_n\gg n_1^{-1/2}+n_2^{-1/2}.
\]
\end{theorem}

The energy upper bound has square root
\(O_{\mathbb P}(n_1^{-1/2}+n_2^{-1/2})\), while the fixed-radius EACV
advantage tends to \(\beta_2^2(1-r^2)>0\). The certificate therefore
recovers the full interval where EACV is preferable to DACV without
specifying the noise shape. For Gaussian errors,
\(\mu_\xi=\sigma\sqrt{2/\pi}\), so
\(r_{D,\xi}^{\infty}=r_D^\infty\) in \eqref{eacv:eq:rdlimit}.
If confidence levels tend to one, their confidence radii must also be
included in the local separation condition.

\begin{proof}[Proof of Theorem~\ref{cert:thm:recovery}]
Write \(X_v=(X_{n_1+1},\ldots,X_n)\) and condition on
\((\mathcal D_t,X_v)\). For
\(n_2\ge2\), the Gaussian design makes \(G_{n_2}\) invertible almost surely,
and
\[
\widetilde\beta_{n_2}-\beta
=G_{n_2}^{-1}\sum_{i=n_1+1}^nX_i\xi_i.
\]
Independence and the noise second-moment bound imply
\[
\mathbb E(\widetilde\beta_{n_2}-\beta\mid\mathcal D_t,X_v)=0,\qquad
\operatorname{Cov}(\widetilde\beta_{n_2}\mid\mathcal D_t,X_v)
\preceq\bar\sigma^2G_{n_2}^{-1},
\]
Markov's inequality applied to
\(\|\widetilde\beta_{n_2}-\beta\|_2^2\) gives
\[
\mathbb P\!\left\{
\|\widetilde\beta_{n_2}-\beta\|_2
\le\sqrt{\frac{\bar\sigma^2\operatorname{tr}(G_{n_2}^{-1})}
{\alpha_\theta}}
\ \middle|\ \mathcal D_t,X_v\right\}\ge1-\alpha_\theta.
\]
The triangle inequality bounds
\(\|\widehat\beta_{n_1}-\beta\|_2\) by the square root of
\eqref{cert:eq:linear-energy-upper} on this event. Integrating over
\(X_v\) proves the stated conditional coverage. The energy and
paired-score bounds hold jointly with conditional probability at least
\(1-\alpha_\theta-\alpha_g\), even though they use the same validation
sample.

Correct fixed-dimensional OLS and \(G_{n_2}/n_2\to I_2\) give
\[
\|\widehat\beta_{n_1}-\beta\|_2=O_{\mathbb P}(n_1^{-1/2}),\qquad
\|\widetilde\beta_{n_2}-\beta\|_2=O_{\mathbb P}(n_2^{-1/2}),\qquad
\operatorname{tr}(G_{n_2}^{-1})=O_{\mathbb P}(n_2^{-1}).
\]
The OLS rates follow from the central limit theorem for \(X\xi\), which
has finite second moments. Consequently,
\[
\sqrt{Q_{n_1,n_2,2}^{A,\theta,+}}
=O_{\mathbb P}(n_1^{-1/2}+n_2^{-1/2}).
\]
Since \(Q_{n_1,2}^{A,\rho}=r^2b_{n_1}^2\) is known given training,
\(2rb_{n_1}\sqrt{Q_{n_1,n_2,2}^{A,\theta,+}}\) is a valid upper bound
for the full candidate's interaction and tends to zero for fixed \(r\).

The reduced slope satisfies
\(\hat\alpha_{n_1}-\beta_1=O_{\mathbb P}(n_1^{-1/2})\). For fixed
\(0<r<1\),
\[
g_{n_1,2,1}^{A,E}
=Q_{n_1,1}^{A}-Q_{n_1,2}^{A}
=(\hat\alpha_{n_1}-\beta_1)^2+\beta_2^2
-\tau_{n_1,2}^2-r^2b_{n_1}^2
\xrightarrow{\mathbb P}\beta_2^2(1-r^2)>0.
\]
The assumed precision of the paired-score lower bound therefore gives,
with probability tending to one,
\[
g_{n_1,n_2,2,1}^{A,E,-}
>2rb_{n_1}\sqrt{Q_{n_1,n_2,2}^{A,\theta,+}}.
\]
This is the strict certification condition from
Proposition~\ref{cert:thm:cert}. Indeed,
\(R_{n_1,2}^{A}-R_{n_1,1}^{A}
=-g_{n_1,2,1}^{A,E}+\Gamma_{n_1,2}^{A}\), since the reduced
candidate's interaction is zero. The empirical EACV advantage is also
positive with probability tending to one: its estimation
error is \(O_{\mathbb P}(n_2^{-1/2})\), because paired scores cancel
\(\xi^2\) and have bounded-in-probability variances in this model.

For DACV, write \(\delta_{n_1}=\beta-\widehat\beta_{n_1}\) and
\(\mu_\xi=\mathbb E|\xi|\). The full residual satisfies
\[
\left|\mathbb E(|X^\top\delta_{n_1}+\xi|\mid\mathcal D_t)-\mu_\xi\right|
\le\mathbb E_X|X^\top\delta_{n_1}|
\le\tau_{n_1,2}.
\]
Its full-minus-reduced population score difference thus converges to
\[
\beta_2^2(r^2-1)+2r|\beta_2|\mu_\xi.
\]
This is positive for \(r>r_{D,\xi}^{\infty}\). Paired DACV scores also
have bounded-in-probability variances, so for
\(r\in(r_{D,\xi}^{\infty},1)\) empirical DACV selects candidate 1 with
probability tending to one, although candidate 2 has smaller
adversarial risk.

Finally, for \(r_n<1\) tending to one,
\[
g_{n_1,2,1}^{A,E}
=\beta_2^2(1-r_n^2)+O_{\mathbb P}(n_1^{-1/2}).
\]
The lower confidence bound differs by \(O_{\mathbb P}(n_2^{-1/2})\),
and the interaction upper bound is
\(O_{\mathbb P}(n_1^{-1/2}+n_2^{-1/2})\). The stated separation
condition makes the strict certification inequality hold with
probability tending to one.
\end{proof}

\subsection{Nested Linear Simulation Design}
\label{subsec:supp_nested_linear_details}

Unless otherwise stated, \((\beta_1,\beta_2,\sigma)=(1,1,0.5)\) and the
training-to-validation ratios range from \(1:9\) to \(9:1\) in increments
of one tenth of the total sample.

At each ratio both candidates are fitted on \(\mathcal D_t\) and scored
on the same validation observations. We average each candidate's scores.
The increasing-sample-size experiment compares SRCV, DACV, EACV and AACV
with each of the two corrections below. The separate radius sweep uses the
original randomized local G--H implementation. Ties within \(10^{-12}\) in
scores or true losses favor the reduced model \(\mathcal A_1\) in both the
selector and oracle.

\subsubsection{Alignment Corrections Used in the Simulations}
\label{supp:nested_implementations}

For the nested-linear example, we evaluate the AACV criterion
\eqref{eq:cv_adv_aligned} in the center--radius notation used in the main text.
The G--H correction follows the same Hermite-polynomial principle as
Section~\ref{subsec:gaussian_impl_main}, but uses a local tuning tailored to
this example. For \(\mathcal A_1\), the radius is zero,
\(\rho^A_{i,1}=0\), and hence the correction term vanishes. We therefore set
\(
\hat\psi^{A,GH}_{i,1}\equiv 0 .
\)
For \(\mathcal A_2\), the local hybrid Gaussian--Hermite score supplies
the base estimator for zero-signal calibration. For the correctly specified
full linear fit, under
\(n_1\asymp n_2\),
\(
\frac1{n_2}\sum_{i=n_1+1}^n(\theta^A_{i,2})^2
=
O_p(n_1^{-1})
=
o_p(1).
\)
Thus the relevant Gaussian means stay in a local neighborhood of the origin.

Set \(W^A_{i,2}=Y_i-c^A_{i,2}\) and \(Z^A_{i,2}=W^A_{i,2}/\sigma\).
Generate \(U_i\sim N(0,1)\) independently across observations and
independently of the data. Set

\[
X^A_{i,2,1}:=\frac{Z^A_{i,2}+U_i}{\sqrt2},
\qquad
X^A_{i,2,2}:=\frac{Z^A_{i,2}-U_i}{\sqrt2}.
\]
Conditional on \((\mathcal D_t,X_i)\), these variables are independent
\(N(\nu^A_{i,2},1)\), where
\(\nu^A_{i,2}=\theta^A_{i,2}/(\sqrt2\sigma)\).

We fix the local polynomial degree and scale as
\(
K^{\mathrm{loc}}_{n_2}=1,
\;
M^{\mathrm{loc}}_{n_2}=c_0 n_2^{-1/4},
\)
where \(c_0>0\) is fixed throughout the experiment. With
\(
S_{1,M}(x)=g_0M+g_2M^{-1}\mathcal H_2(x),
\)
let \(t_{n_2}=2\sqrt{2\log n_2}\) and define
\[
\widetilde S_{1,M,n_2}(x_1,x_2)
:=
\begin{cases}
\min\{S_{1,M}(x_1),n_2\}, & |x_2|\le t_{n_2},\\
|x_1|, & |x_2|>t_{n_2}.
\end{cases}
\]
The randomized base estimator for \(\mathcal A_2\) is
\begin{equation}
\hat\psi^{A,G}_{i,2}
=
\sqrt2\,\sigma\,
\widetilde S_{1,M^{\mathrm{loc}}_{n_2},n_2}
(X^A_{i,2,1},X^A_{i,2,2}),
\qquad n_1+1\le i\le n.
\label{eq:illustration_local_GH_psi_final}
\end{equation}
Thus the local polynomial is used on the central branch, with the same tail
switch and upper clipping as in the simulation code.

\paragraph*{Zero-signal calibration of the local Gaussian--Hermite correction.}
Let \(m=n_2\), and use a bar for the average over the \(m\) validation
observations. Write \(Z_i=W^A_{i,2}/\sigma\),
\(\nu_i=\theta^A_{i,2}/(\sqrt{2}\sigma)\), and \(\Psi=\overline{|\nu|}\).
Conditional on the training data and validation covariates, denoted by
\(\mathcal F\), the \(Z_i\) are independent \(N(\sqrt{2}\nu_i,1)\).
For the full hybrid score in \eqref{eq:illustration_local_GH_psi_final},
including its cap and tail branch, define
\[
 h_m(z)=\mathbb E_U\!\left[
 \widetilde S_{1,M,m}\!\left((z+U)/\sqrt{2},(z-U)/\sqrt{2}\right)\right],
 \qquad d_m=\mathbb E_Z h_m(Z),
\]
where \(U\) and \(Z\) are independent standard normals.
Both G--H curves in Figure~\ref{fig:nested-omitted-selection} use the
zero-calibrated estimate
\(\hat\psi^{A,GH}_{i,2}=\sqrt{2}\sigma\{h_m(Z_i)-d_m\}\).
The constant \(d_m\) can be computed
before observing the validation responses. Each point uses its own residual,
so conditional independence across validation points is preserved.

\paragraph*{Reciprocal-transform AACV in the Gaussian example.}
Let \(m=n_2\), \(m_0=\max(m,10)\), and take the deterministic cutoffs
\[
 t_m=m_0^{-1/4}/\sigma,\qquad T_m=\sqrt{(\log m_0)/2}/\sigma .
\]
For the full fit, write \(\theta_i=\theta^A_{i,2}\) and \(W_i=Y_i-c^A_{i,2}\).
The Gaussian characteristic function in \eqref{eq:transform_estimator_main}
gives the signed point estimate
\[
 P_m(W_i)=\frac{2}{\pi}\int_{t_m}^{T_m}
 \frac{1-\exp(\sigma^2t^2/2)\cos(tW_i)}{t^2}\,dt .
\]
For \(|W_i|/\sigma\le10\), we used cubic Hermite interpolation on a grid
of values and derivatives computed by Gauss--Legendre quadrature.
We used adaptive quadrature outside this range. For Figure~\ref{fig:nested-omitted-selection}, we
recomputed the RT correction by direct 192-node Gauss--Legendre
quadrature over the same frequency band. Across \(11{,}000\) splits at
two radii, the largest absolute change in the difference between the two
mean AACV (RT) scores was \(1.28\times10^{-11}\). All \(22{,}000\)
selections were unchanged.

\subsubsection{Sample Size, Selection, and Certification}
\label{supp:nested_sample_size}

The common radius grid for all five rules is
\[
 \{0.50,0.70,0.75,0.80,0.90,0.95,1.00,1.05,1.20,1.50,2.00,2.20\}.
\]
SRCV also uses the limiting stochastic switching radius \(\sqrt3\). The sample
sizes are \(n\in\{100,300,500,1000,1500,2000,2500,3000,3500,4000,5000\}\).
The G--H calibration uses \(M^4=32/m\) throughout.
With base seed \(20260319\), each of the \(99\) split and sample-size pairs
has \(1000\) independent draws of training data, validation data and stochastic
validation perturbations. The reproducibility files record the derived seeds,
the scores, both true risks, the selected model and the oracle. For a reported
frequency \(\hat p\), the pointwise Monte Carlo standard error is
\(\sqrt{\hat p(1-\hat p)/1000}\), at most \(0.016\).

The validation OLS fit \(\widetilde\beta_{n_2}\) gives a single confidence ball
for the coefficient vector. Write \(b_1=(\hat\alpha_{n_1},0)^\top\),
\(b_2=\widehat\beta_{n_1}\), \(\rho=r|\hat\beta_{2,n_1}|\), and take
\(\bar\sigma^2=0.25\) and \(\alpha=0.05\). Define
\[
\begin{aligned}
 s&=\{\bar\sigma^2\operatorname{tr}(G_{n_2}^{-1})/\alpha\}^{1/2},&
 \widehat d&=\|b_1\|_2^2-\|b_2\|_2^2+
  2(b_2-b_1)^\top\widetilde\beta_{n_2}-\rho^2,\\
 u&=2\|b_2-b_1\|_2s,&
 v&=2\rho(\|b_2-\widetilde\beta_{n_2}\|_2+s).
\end{aligned}
\]
On the ball \(\|\widetilde\beta_{n_2}-\beta\|_2\le s\), the error of the
endpoint gap is at most \(u\). The full model's population interaction is
between zero and \(v\) by Cauchy--Schwarz and the identity covariate covariance.
Thus \([L,U]=[\widehat d-u-v,\widehat d+u]\) covers the reduced-minus-full
adversarial risk difference with conditional probability at least \(0.95\).
This single event also covers all observed choices for that split and radius.

For a selection of the full model, \([l,h]=[L,U]\) bounds its advantage over
the other fit. For a selection of the reduced model use \([l,h]=[-U,-L]\).
Unique optimality requires \(l>0\). The tolerance-only outcome occurs when
\(-\epsilon\le l\le0\). We certify excess risk above \(\epsilon\) when
\(h<-\epsilon\). All remaining decisions are unresolved.
With \(\epsilon=0.05\), all \(1{,}188{,}000\) intervals covered their true gaps
and no false certification was observed. As a separate conditional check,
we fixed three training fits at \(n=1000\) with equal training and validation
sizes and drew \(1000\) fresh validation samples for each fit. All \(24{,}000\)
intervals covered their true gaps across the eight calibration radii
\(r\in\{0.70,0.75,0.80,0.90,0.95,1.00,1.05,1.20\}\).

\subsubsection{Omitted-Covariate Experiment}
\label{supp:nested_omitted}

For Figure~\ref{fig:nested-omitted-selection}, the regression mean is
\(X_1+X_2+\gamma X_3\), where \(\gamma=0.25\) and \(X_3\sim N(0,1)\) is
independent of \((X_1,X_2,\xi)\). Both candidates omit \(X_3\). Conditional
on training, its contribution to each center-error variance is \(\gamma^2\),
so \eqref{eacv:eq:linearcenters} applies with
\(\tau_{n_1,k}^2+\gamma^2\) in place of \(\tau_{n_1,k}^2\) for \(k=1,2\).
At each sample size we use base seed \(2026120124\) and score the same
fitted pair on the same validation observations at \(r=0.80\) and \(0.95\).
For each radius we recompute the two fitted risks and compare the selected
fit with that replication's oracle.

The population least squares predictors are \(X_1\) and \(X_1+X_2\).
The reduced predictor has center error \(X_2+\gamma X_3\) and zero
prediction radius, so its risk and both centered scores equal \(1+\gamma^2\).
The full predictor has center error \(\gamma X_3\) and radius \(r\),
giving an EACV score of \(\gamma^2+r^2\). The adversarial risk
adds \(2r\,\mathbb E|\gamma X_3|\) to this score, and DACV adds
\(2r\,\mathbb E|\gamma X_3+\xi|\). For \(Z\sim N(0,s^2)\),
\(\mathbb E|Z|=s\sqrt{2/\pi}\). The differences between the full and
reduced fits therefore satisfy
\[
\begin{aligned}
Q_{n_1,2}^{A}-Q_{n_1,1}^{A}
  &\xrightarrow{\mathbb P} r^2-1,\\
R_{n_1,2}^{A}-R_{n_1,1}^{A}
  &\xrightarrow{\mathbb P} r^2-1+2r\sqrt{2/\pi}\,|\gamma|,\\
T_{n_1,2}^{A}-T_{n_1,1}^{A}
  &\xrightarrow{\mathbb P} r^2-1+2r\sqrt{2/\pi}\sqrt{\gamma^2+\sigma^2}.
\end{aligned}
\]
Writing \(a_\gamma=\sqrt{2/\pi}\,|\gamma|\), the limiting risk difference
changes sign at \(r_\gamma=\sqrt{1+a_\gamma^2}-a_\gamma\). The full fit has
lower limiting risk below \(r_\gamma\), and the reduced fit above it.
Here \(r_\gamma\simeq0.8202\). At \(r=0.95\) and \(\sigma=0.5\), the three
limits are \(-0.0975\), \(0.2815\) and \(0.7500\), respectively, to four
decimal places. By OLS consistency and finite Gaussian fourth moments, each
paired DACV or EACV score difference has conditional variance
\(O_{\mathbb P}(1)\). Its average over
independent validation observations has conditional variance
\(O_{\mathbb P}(1/n_2)\). Since the limiting gaps are nonzero, the probability of
selecting the adversarial-risk oracle tends to one for DACV and to zero
for EACV as \(n_1,n_2\to\infty\) at this radius. At \(r=0.80\) the
limiting true and EACV gaps are negative and the DACV gap is positive,
so DACV selects the inferior reduced fit with probability tending to one.
More generally, EACV's
limiting switch is \(1\), so its ordering is reversed precisely on
\((r_\gamma,1)\) among fixed radii away from the two switches.
Proposition~\ref{prop:supp_omitted_aacv} gives the two AACV limits.

At \(n=5{,}000\) (\(n_1=n_2=2{,}500\)) and \(r=0.95\), the reduced fit has
lower adversarial risk in all \(1{,}000\) replications; oracle agreement is
\(100.0\%\) for DACV, \(0.7\%\) for EACV, \(100.0\%\) for AACV (G--H),
\(73.7\%\) for AACV (RT), and \(100.0\%\) when using the true absolute
center error on the validation sample (Monte Carlo standard errors are at
most \(1.4\) percentage points). Across replications, the full fit's true
interaction averages \(0.379\), compared with \(0.127\) for the RT
estimate, explaining the slower rise of AACV (RT) in
Figure~\ref{fig:nested-omitted-selection}.

At the same sample size, the full fit is the oracle on \(989\) of the
\(1{,}000\) splits at \(r=0.80\). DACV agrees with the oracle on \(11\)
splits, EACV on \(989\), local G--H on \(557\), and RT on \(989\)
(Monte Carlo standard errors for G--H and RT are \(1.57\) and \(0.33\)
percentage points). Local G--H agreement at this radius first rises to
\(80.7\%\) at \(n=1{,}500\) before decreasing to \(55.7\%\) at \(n=5{,}000\).
In each split the centers and pointwise corrections are independent of
the chosen radius. The full fit's radius \(r|\hat\beta_{2,n_1}|\) scales
its true and estimated interaction equally across panels. Underestimating it
therefore also favors the full fit at the smaller radius.

\subsubsection{Switching-Radius Experiments}
\label{supp:nested_radius_sweep}

The switching-radius experiment uses \(n\in\{1000,2000\}\).

For adversarial robust cross-validation, the radius grid is
\[
r\in
\{0,0.25,0.5,0.75,
0.8,0.85,0.9,0.95,1.0,1.05,1.1,1.15,1.2,
1.25,1.5,1.75,2.0\},
\]
which is dense near \(r_A^\star=1\). For SRCV, the radius grid is
\[
r\in
\{0,0.5,1.0,1.25,
1.5,1.55,1.6,1.65,1.7,\sqrt3,1.75,1.8,1.85,1.9,
2.0,2.5,3.0\},
\]
which is dense near \(r_{SR}^\star=\sqrt3\). Each configuration is repeated
\(1000\) times. For each value of \(r\), we report the closed-form robust losses
of \(\hat f_{n_1,1}\) and \(\hat f_{n_1,2}\), the selection probabilities
\[
\mathbb P(\hat k^{A,GH}_{\mathrm{align}}=2),
\qquad
\mathbb P(\hat k_A=2),
\qquad
\mathbb P(\hat k_{SR}=2),
\]
and the empirical distributions of the stochastic and adversarial oracle
radii in Proposition~\ref{prop:switching-thresholds-unified} and
Theorem~\ref{eacv:thm:nested}, respectively.

\begin{figure}[htbp]
\centering
\captionsetup[subfigure]{font=footnotesize,skip=1pt}
\begin{subfigure}[t]{0.48\textwidth}
\centering
\includegraphics[width=\linewidth]{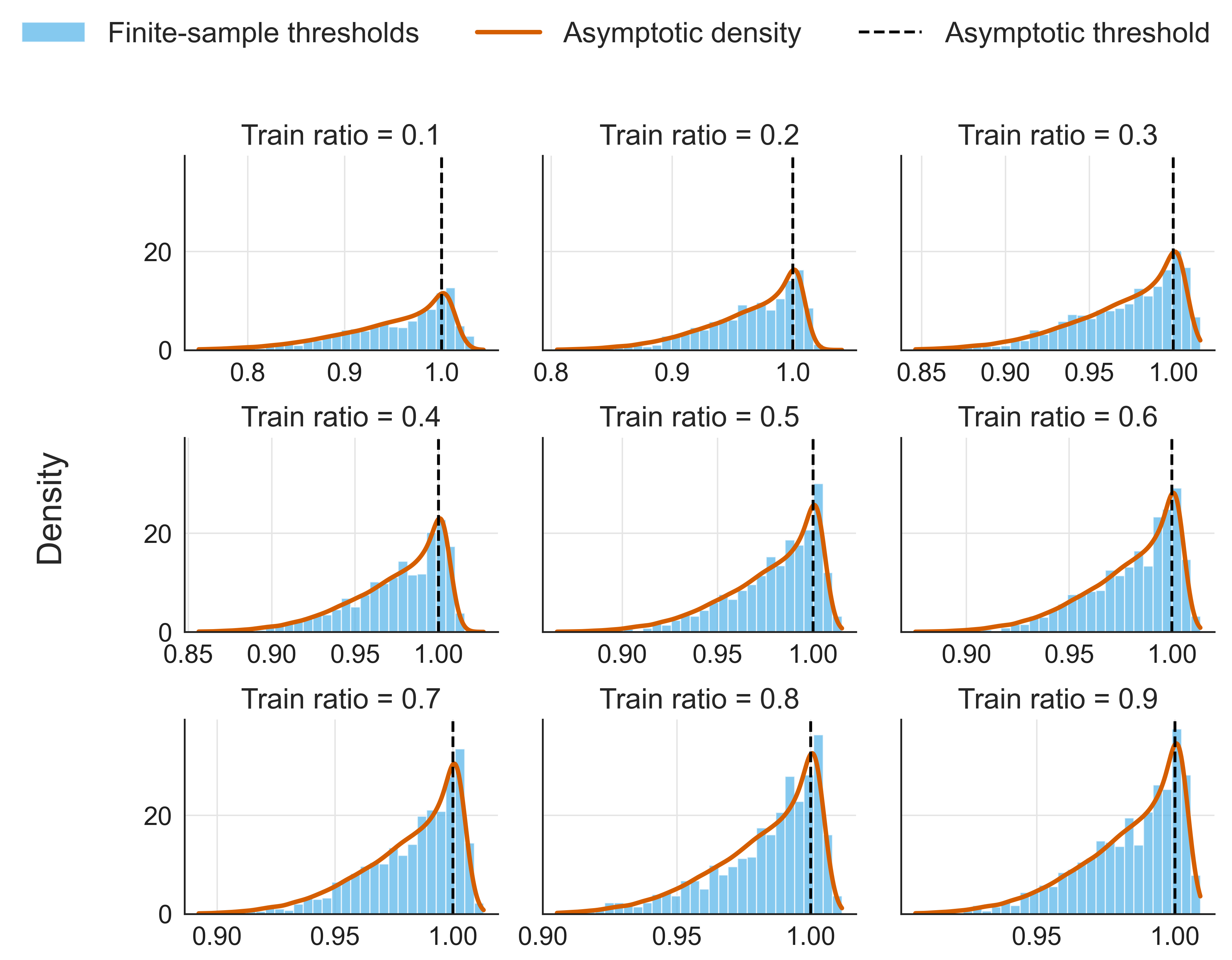}
\caption{Adversarial threshold.}
\end{subfigure}\hfill
\begin{subfigure}[t]{0.48\textwidth}
\centering
\includegraphics[width=\linewidth]{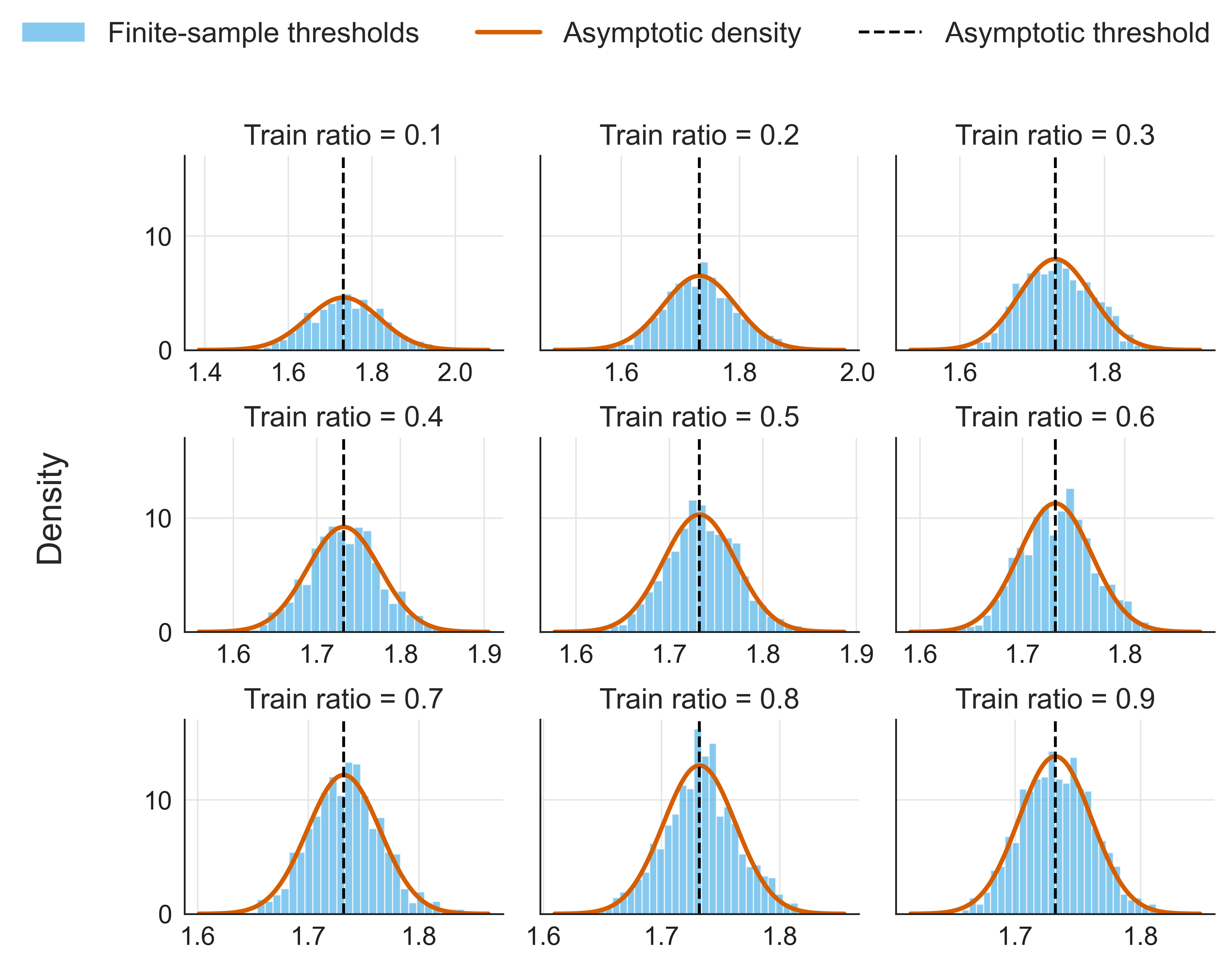}
\caption{Stochastic threshold.}
\end{subfigure}
\caption{Finite-sample switching thresholds in the nested-linear example
(\(n=1000\), 1000 replications). Panels vary
\(n_1:n_2\in\{1:9,2:8,\ldots,9:1\}\). Dashed lines mark
\(r_A^\star=1\) and \(r_{SR}^\star=\sqrt3\), and curves show the first-order
limiting densities.}
\label{fig:nested-thresholds}
\end{figure}

Figure~\ref{fig:nested-thresholds} compares these distributions with the
limits in Proposition~\ref{prop:switching-asymptotics-supp}. The
stochastic thresholds concentrate symmetrically around
\(r_{SR}^\star=\sqrt3\), whereas the adversarial thresholds concentrate near
\(r_A^\star=1\) with the asymmetric shape predicted by the non-Gaussian limit.
Across split ratios, the empirical thresholds track the corresponding
first-order approximations.

\subsection{Properties of the Local Corrections}
\label{supp:nested_local_corrections}

We analyze the fixed-degree Gaussian--Hermite and reciprocal-transform
implementations specified in Section~\ref{supp:nested_implementations}.

\subsubsection{The Local Gaussian--Hermite Correction}

\begin{proposition}[Local Gaussian--Hermite bias--variance tradeoff]
\label{prop:illustration_rate_optimal_local_GH_final}
In the correctly specified Gaussian model \eqref{eq:nested-linear-dgp},
assume \(n_1\asymp n_2\to\infty\), \(\sigma>0\) known, and \(\beta_2\neq0\). Let
\( \nu^A_{i,2}:= \frac{\theta^A_{i,2}}{\sqrt{2}\sigma},
\;
\Psi_2
:=
\frac1{n_2}\sum_{i=n_1+1}^n|\nu^A_{i,2}|,
\;
\widehat\Psi^{GH}_2
:=
\frac1{n_2}\sum_{i=n_1+1}^n
\widetilde S_{1,M^{\mathrm{loc}}_{n_2},n_2}
(X^A_{i,2,1},X^A_{i,2,2}).
\)
Then, conditionally on \((\mathcal D_t,\{X_i:n_1+1\le i\le n\})\),
\begin{equation}
\left|
\mathbb E\!\left[
\widehat\Psi^{GH}_2-\Psi_2
\,\middle|\,
\mathcal D_t,\{X_i:n_1+1\le i\le n\}
\right]
\right|
=
O_p(n_2^{-1/4}),
\label{eq:illustration_local_GH_bias_final}
\end{equation}
\begin{equation}
\operatorname{Var}\!\left(
\widehat\Psi^{GH}_2
\,\middle|\,
\mathcal D_t,\{X_i:n_1+1\le i\le n\}
\right)
=
O_p(n_2^{-1/2}).
\label{eq:illustration_local_GH_var_final}
\end{equation}
Consequently,
\begin{equation}
\mathbb E\!\left[
\left(
\widehat\Psi^{GH}_2-\Psi_2
\right)^2
\,\middle|\,
\mathcal D_t,\{X_i:n_1+1\le i\le n\}
\right]
=
O_p(n_2^{-1/2}).
\label{eq:illustration_local_GH_mse_final}
\end{equation}
At the local null \(\nu^A_{i,2}\equiv0\), the polynomial branch in the
nonconstant degree-two Gaussian--Hermite family
\(
S_{1,M}(x)=g_0M+g_2M^{-1}\mathcal H_2(x).
\)
balances squared bias and variance at
\(M^{\mathrm{loc}}_{n_2}\asymp n_2^{-1/4}\), with MSE order
\(n_2^{-1/2}\); the hybrid modification is of smaller order.
\end{proposition}

\begin{proof}[Proof of Proposition~\ref{prop:illustration_rate_optimal_local_GH_final}]
Conditional on \(\mathcal D_t\), the fitted coefficients are fixed and
\(\theta^A_{i,2}\sim N(0,\tau_{n_1,2}^2)\). Hence
\(\nu^A_{i,2}\mid\mathcal D_t\sim
N(0,\tau_{n_1,2}^2/(2\sigma^2))\). The OLS expansion in the proof of
Proposition~\ref{prop:switching-asymptotics-supp} gives
\(\tau_{n_1,2}=O_p(n_1^{-1/2})\), so
\(
\frac1{n_2}\sum_{i=n_1+1}^n(\nu^A_{i,2})^2
=
O_p(n_1^{-1}),
\;
\frac1{n_2}\sum_{i=n_1+1}^n|\nu^A_{i,2}|
=
O_p(n_1^{-1/2}).
\)
A Gaussian maximal bound also gives
\[
\max_{n_1+1\le i\le n}|\nu^A_{i,2}|
=
O_p\!\left(\sqrt{\frac{\log n_2}{n_1}}\right)
=o_p(1).
\]

First consider the polynomial-branch average
\[
\widehat\Psi^P_{2,M}
:=
\frac1{n_2}\sum_{i=n_1+1}^n
S_{1,M}(X^A_{i,2,1}).
\]

For \(X\sim N(\nu,1)\), \(\mathbb E_\nu\mathcal H_2(X)=\nu^2\). Thus,
conditionally on \((\mathcal D_t,\{X_i:n_1+1\le i\le n\})\),
\begin{align*}
\left|
\mathbb E\!\left[
\widehat\Psi^P_{2,M}-\Psi_2
\,\middle|\,
\mathcal D_t,\{X_i:n_1+1\le i\le n\}
\right]
\right|
&\le
g_0M
+
g_2M^{-1}
\frac1{n_2}\sum_{i=n_1+1}^n(\nu^A_{i,2})^2 \\
&\quad+
\frac1{n_2}\sum_{i=n_1+1}^n|\nu^A_{i,2}|,
\end{align*}
Taking \(M=M^{\mathrm{loc}}_{n_2}\) and using \(n_1\asymp n_2\),
the three terms on the right are \(O(n_2^{-1/4})\),
\(O_p(n_2^{-3/4})\), and \(O_p(n_2^{-1/2})\), respectively.

For the variance,
\(\operatorname{Var}_\nu\{\mathcal H_2(X)\}=2+4\nu^2\), so
\[
\operatorname{Var}\!\left(
\widehat\Psi^P_{2,M}
\,\middle|\,
\mathcal D_t,\{X_i:n_1+1\le i\le n\}
\right)
\le
\frac{C}{n_2M^2}
\left(
1+
\frac1{n_2}\sum_{i=n_1+1}^n(\nu^A_{i,2})^2
\right).
\]
The average squared \(\nu^A_{i,2}\) term is \(O_p(n_1^{-1})=o_p(1)\); with
\(M=c_0n_2^{-1/4}\), the variance is \(O_p(n_2^{-1/2})\).

It remains to compare the implemented hybrid score with its polynomial branch.
Let
\[
\Delta_{i,M}
:=
\widetilde S_{1,M,n_2}(X^A_{i,2,1},X^A_{i,2,2})
-S_{1,M}(X^A_{i,2,1}).
\]
On the event \(\max_i|\nu^A_{i,2}|\le1\), which has probability tending to one,
\[
\max_i
\mathbb P\!\left(
|X^A_{i,2,2}|>t_{n_2}
\,\middle|\,\mathcal D_t,\{X_j:n_1+1\le j\le n\}
\right)
\le
2\exp\!\left\{-\frac{(t_{n_2}-1)^2}{2}\right\}
=2n_2^{-4+o(1)}.
\]
Because \(S_{1,M}\) is quadratic and \(M\le1\),
\[
|S_{1,M}(x)|\le C M^{-1}(1+x^2).
\]
The two cloning variables are conditionally independent. Moreover,
\(S_{1,M}(X^A_{i,2,1})>n_2\) requires
\(|X^A_{i,2,1}|\ge c(n_2M)^{1/2}\). Gaussian tail bounds therefore give, for
\(q=1,2\),
\[
\max_i
\mathbb E\!\left(
|\Delta_{i,M}|^q
\,\middle|\,\mathcal D_t,\{X_j:n_1+1\le j\le n\}
\right)
\le
C M^{-q}n_2^{-4+o(1)}
+\exp(-c n_2M).
\]
With \(M=c_0n_2^{-1/4}\), Jensen's inequality now yields
\[
\left|
\mathbb E\!\left(
\widehat\Psi^{GH}_2-\widehat\Psi^P_{2,M}
\,\middle|\,\mathcal D_t,\{X_i:n_1+1\le i\le n\}
\right)
\right|
=o_p(n_2^{-1/4})
\]
and
\[
\mathbb E\!\left[
\left(\widehat\Psi^{GH}_2-\widehat\Psi^P_{2,M}\right)^2
\,\middle|\,\mathcal D_t,\{X_i:n_1+1\le i\le n\}
\right]
=o_p(n_2^{-1/2}).
\]
Combining these bounds with the polynomial-branch calculations proves
\eqref{eq:illustration_local_GH_bias_final}--\eqref{eq:illustration_local_GH_mse_final}.

Finally, at \(\nu^A_{i,2}\equiv0\), the target is \(\Psi_2=0\), and
\[
\mathbb E_0\!\left[
\left(\widehat\Psi^P_{2,M}\right)^2
\right]
=
g_0^2M^2+\frac{2g_2^2}{n_2M^2}.
\]
This expression is minimized at \(M\asymp n_2^{-1/4}\), with minimum order
\(n_2^{-1/2}\). The hybrid discrepancy is \(o(n_2^{-1/2})\) in MSE at this
choice, which proves the final claim.
\end{proof}

\subsubsection{Zero-Signal Calibration}

Write \(\widehat\Psi_G=\widehat\Psi^{GH}_2\) for the original randomized
average, \(\widehat\Psi_I=\overline{h_m(Z)}\) for its average after
integrating out the auxiliary normals, and
\(\widehat\Psi_C=\widehat\Psi_I-d_m\) for the calibrated average.
All three use the same \(M=c_0m^{-1/4}\).
For \(j\in\{G,I,C\}\) let
\(B_j=\mathbb E(\widehat\Psi_j-\Psi\mid\mathcal F)\) and
\(\mathcal R_j=\mathbb E[(\widehat\Psi_j-\Psi)^2\mid\mathcal F]\).
Set \(a=g_0c_0\) and \(s=g_2/(\sqrt{2}c_0)>0\), where the degree-two
polynomial used here has \(g_0=2/(3\pi)\) and \(g_2=8/(3\pi)\).

\begin{proposition}[Conditional bias and mean squared error after zero-signal calibration]
\label{prop:supp_zero_gh_risk}
For every \(m\ge2\) and every fixed validation signal vector,
\(\mathcal R_I-\mathcal R_C=d_m(2B_I-d_m)\). At the zero signal,
\(B_C=0\) and the reduction in conditional mean squared error is \(d_m^2\).
In the Gaussian nested OLS model \eqref{eq:nested-linear-dgp}, suppose the
two-variable model is correctly specified, the noise standard deviation
\(\sigma>0\) is known, \(\beta_2\ne0\), \(c_0>0\) is fixed and
\(n_1\asymp m\to\infty\). Then
\[
 B_G=B_I=a m^{-1/4}+O_p(m^{-1/2}),\qquad
 B_C=-\Psi+O_p(m^{-3/4})=O_p(m^{-1/2}),
\]
and
\[
 \sqrt m\,(\mathcal R_C,\mathcal R_I,\mathcal R_G)
 \ \xrightarrow{p}\ (s^2,\,s^2+a^2,\,4s^2+a^2).
\]
At the simulation bandwidth \(c_0^4=32\), the ratios
\(\mathcal R_C/\mathcal R_I\) and \(\mathcal R_C/\mathcal R_G\)
converge in probability to \(1/5\) and \(1/8\), respectively.
For \(r>0\) the same ratios apply to estimation of the validation interaction
\(2r|\hat\beta_{2,n_1}|\sqrt{2}\sigma\Psi\) whenever
\(\hat\beta_{2,n_1}\ne0\).
\end{proposition}

\begin{proof}
Integrating over \(U\) preserves the conditional mean of the original score.
Subtracting \(d_m\) changes its mean by \(-d_m\) and preserves the variance
of the integrated score. Expanding the two squared biases yields the
finite-sample identity. At zero, \(\Psi=0\) and \(\mathbb E_0\widehat\Psi_I=d_m\).

On the uncapped polynomial branch, integration gives
\(h_m^P(z)=g_0M+g_2(z^2-1)/(2M)\).
The proof of Proposition~\ref{prop:illustration_rate_optimal_local_GH_final}
gives \(\overline{\nu^2}=O_p(m^{-1})\), \(\Psi=O_p(m^{-1/2})\), and
\(\max_i|\nu_i|\le1\) with probability tending to one. On this event the
conditional moments of orders \(q=1,2\) of the absolute hybrid-minus-polynomial
difference at each point are bounded by
\(C M^{-q}m^{-4+o(1)}+\exp(-c mM)\), uniformly in the point.
The same bound applies at the null and after integration over \(U\), by
Jensen's inequality. Thus \(d_m=g_0M+o(m^{-3/4})\). For each average the
hybrid-minus-polynomial difference has conditional mean \(o_p(m^{-3/4})\)
and conditional \(L_2\) norm \(o_p(m^{-1/4})\).

Write \(\mathbb E_{\mathcal F}\) and \(\operatorname{Var}_{\mathcal F}\)
for conditional moments and use the superscript \(P\) for the polynomial
averages. The second and fourth normal moments give
\[
\begin{aligned}
 \mathbb E_{\mathcal F}\widehat\Psi_I^P
   &=g_0M+(g_2/M)\overline{\nu^2},\\
 \operatorname{Var}_{\mathcal F}(\widehat\Psi_I^P)
   &=\frac{g_2^2}{2mM^2}(1+4\overline{\nu^2}),\qquad
 \operatorname{Var}_{\mathcal F}(\widehat\Psi_G^P)
   =\frac{2g_2^2}{mM^2}(1+2\overline{\nu^2}).
\end{aligned}
\]
Subtracting \(d_m\) removes \(g_0M\) from the mean up to \(o_p(m^{-3/4})\).
The conditional \(L_2\) bound also controls the difference of the
conditional standard deviations. Substituting \(M=c_0m^{-1/4}\) and
adding squared bias to variance gives the three limits.
Here \(g_2/g_0=4\), so \(a^2=4s^2\) when \(c_0^4=32\). The interaction
multiplies all three estimation errors by the same \(\mathcal F\)-measurable factor.
\end{proof}

The shrinking center errors of the correctly specified fit matter here.
For a fixed \(0<|\nu|\le1\) and \(Z_i\sim N(\sqrt{2}\nu,1)\), the same
hybrid bound gives \(\mathbb E\{h_m(Z_i)-d_m\}=g_2\nu^2/M+o(1)\).
This mean diverges while its target \(|\nu|\) stays fixed.

\begin{corollary}[Oracle agreement near the adversarial switching radius]
\label{cor:supp_zero_gh_switch}
Under the assumptions of Proposition~\ref{prop:supp_zero_gh_risk}, let
\(\hat k_j\) minimize the AACV score using correction \(j\), and let
\(k^\star(r)\) minimize the true adversarial risk of the two training fits.
Both minimizations assign exact ties to the reduced model.
For each fixed \(r\ge0\), \(r\ne1\), all three selectors satisfy
\(\Pr\{\hat k_j=k^\star(r)\}\to1\).
For \(r_m=1-hm^{-1/4}\) with fixed \(h\ne0\), put
\(t_h=h|\beta_2|/(\sqrt{2}\sigma)\) and set
\[
 (\mu_C,s_C)=(0,s),\qquad(\mu_I,s_I)=(a,s),\qquad(\mu_G,s_G)=(a,2s).
\]
With \(\Phi\) the standard normal distribution function,
\[
 \Pr\{\hat k_j=k^\star(r_m)\}\ \longrightarrow\
 \Phi\!\left(\frac{\operatorname{sgn}(h)(t_h-\mu_j)}{s_j}\right).
\]
For \(h>0\) the calibrated selector has strictly larger limiting agreement
than either comparator. For \(h<0\) the integrated uncalibrated selector
has strictly larger limiting agreement than the calibrated selector.
At \(r=1\) the calibrated selector has limiting agreement \(1/2\).
\end{corollary}

\begin{proof}
Conditional on \(\mathcal F\), write \(Z_i=\sqrt{2}\nu_i+\epsilon_i\)
with independent standard normal \(\epsilon_i\). In
\(m^{-1/2}\sum_i(Z_i^2-1)\), the term linear in the \(\epsilon_i\)
has conditional variance \(8\overline{\nu^2}=o_p(1)\) and the signal term is
\(2\sqrt m\,\overline{\nu^2}=o_p(1)\). The remaining term
\(m^{-1/2}\sum_i(\epsilon_i^2-1)\) converges to \(N(0,2)\).
The same argument applies to the original polynomial using the independent
first clones \(N(\nu_i,1)\). The preceding hybrid remainder bound therefore
gives conditional convergence in distribution, in probability, of
\(m^{1/4}\widehat\Psi_j\) to \(N(\mu_j,s_j^2)\) for each \(j\).

Let \(D_E(r)\) be the difference of the mean endpoint validation scores,
reduced minus full, and \(D_\star(r)\) the corresponding true risk gap.
Given the training data, the expected endpoint gap is
\(\tau_{n_1,1}^2-\tau_{n_1,2}^2-r^2\hat\beta_{2,n_1}^2\).
The empirical endpoint gap differs from this mean by \(O_p(m^{-1/2})\)
by independence of the validation rows and their bounded-in-probability
conditional fourth residual moments. The true gap subtracts the additional
term \(2r|\hat\beta_{2,n_1}|\sqrt{2/\pi}\,\tau_{n_1,2}\) from the same mean.
The OLS coefficient errors are \(O_p(n_1^{-1/2})\). Thus for bounded
deterministic \(r\), both gaps are \(\beta_2^2(1-r^2)+O_p(m^{-1/2})\).
The AACV gap is \(D_E(r)-2r|\hat\beta_{2,n_1}|\sqrt{2}\sigma\widehat\Psi_j\).
For fixed \(r\ne1\) its sign and the true sign converge to the sign of
\(1-r^2\).

At \(r_m\), \(m^{1/4}D_E(r_m)\) and \(m^{1/4}D_\star(r_m)\) both converge
in probability to \(2h\beta_2^2\). For \(h\ne0\) the sign of the true
gap is therefore the sign of \(h\) with probability tending to one.
Dividing the AACV gap by its positive correction multiplier and applying
the conditional normal limit gives the stated probabilities. For \(h>0\),
\(t_h>(t_h-a)/2\) and \(t_h>t_h-a\). For \(h<0\), \(a-t_h>-t_h\).
At \(r=1\),
\(m^{1/4}D_E(1)\to_p0\), also in conditional probability in probability,
since the expectations of the conditional tail probabilities tend to zero.
The calibrated AACV gap consequently has either sign with conditional
probability tending to \(1/2\). The oracle choice is determined by the training
data, so its agreement probability has the same limit. These local limits
also hold for a tie tolerance \(\eta_m=o(m^{-1/4})\), since
\(m^{1/4}\eta_m\to0\) and the oracle remains training-measurable. With the fixed positive tolerance
used in the simulations, both local gaps eventually fall within tolerance
with probability tending to one, so both decisions then favor the reduced fit.
\end{proof}

\subsubsection{Fixed-Radius Selection with the Reciprocal Transform}
\label{supp:nested_rt_fixed}

Use the Gaussian cutoffs and estimator \(P_m(W_i)\) from
Section~\ref{supp:nested_implementations}, with \(m=n_2\) and
\(\theta_i=\theta^A_{i,2}\).

Under the assumptions of Proposition~\ref{prop:supp_zero_gh_risk}, RT-AACV
selects the adversarial oracle with probability tending to one at each
fixed \(r\ne1\) under exact risk and score ordering. To see this, condition on
training and all validation covariates, as in that proposition. The conditional
expectation cancels the Gaussian multiplier. The omitted low- and high-frequency
integrals give
\[
 0\le |\theta_i|-\mathbb E(P_m(W_i)\mid\mathcal F)
 \le \theta_i^2t_m/\pi+4/(\pi T_m).
\]
The conditional variance of the average is at most
\(4\kappa_m^2/(\pi^2m)\), where
\(\kappa_m=\int_{t_m}^{T_m}\exp(\sigma^2t^2/2)t^{-2}\,dt\).
Indeed the random part of each integral is bounded in absolute value
by \(2\kappa_m/\pi\), and the validation errors are conditionally
independent. Splitting the integral at \(\sigma t=1\) gives
\(\kappa_m\le\sigma(e^{1/2}+1)m^{1/4}\) for sufficiently large \(m\).
Since \(m^{-1}\sum_i\theta_i^2=O_p(n_1^{-1})\), the average bias and
variance both vanish. Thus the average correction differs from the empirical
mean of \(|\theta_i|\) by \(o_p(1)\). Its population mean given training and
its empirical mean are both \(O_p(n_1^{-1/2})\). The full fit's radius
\(r|\hat\beta_{2,n_1}|\) is bounded in probability and the reduced fit's
radius is zero. The conditional law of large numbers for the squared residuals
and \eqref{eacv:eq:linearcenters} now give the same nonzero limit
\(\beta_2^2(1-r^2)\) for the reduced-minus-full score and risk differences.
This moment argument applies directly to the unbounded Gaussian covariates.
Every noncritical radius in the experiments has a limiting gap larger in absolute
value than the numerical tie tolerance.

\subsubsection{Selection with a Shared Omitted Covariate}
\label{supp:nested_omitted_limits}

\begin{proposition}[AACV with a shared omitted covariate]
\label{prop:supp_omitted_aacv}
In the Gaussian design of Section~\ref{supp:nested_omitted}, let
\(\gamma\ne0\) be fixed and \(\sigma>0\) known. Take independent training
and validation samples with sizes \(n_1\to\infty\) and \(m=n_2\to\infty\).
Use the zero-calibrated degree-two G--H correction with
\(M=c_0m^{-1/4}\), \(c_0>0\) fixed, and the
RT integral \(P_m\) with the cutoffs of Section~\ref{supp:nested_implementations}.
Use exact score and risk ordering for both selectors.
For every fixed \(r>0\), local G--H selects the reduced fit with
probability tending to one. Its probability of oracle agreement tends to zero
for \(0<r<r_\gamma\) and to one for \(r>r_\gamma\).
For every fixed \(r\ge0\) with \(r\ne r_\gamma\), RT selects the fitted
adversarial-risk oracle with probability tending to one.
\end{proposition}

\begin{proof}
Write \(s^2=\tau_{n_1,2}^2+\gamma^2\) for the full fit's center-error
variance conditional on training. By OLS consistency \(s^2\to_p\gamma^2\).
The standardized validation residuals \(Z_i\) are conditionally independent
\(N(0,v)\), where \(v=1+s^2/\sigma^2\). To evaluate \(h_m\), take
independent standard normals \(G,U\) and put \(V_\pm=(\sqrt v G\pm U)/\sqrt2\).
For any deterministic \(v_m\to v_*>0\), use \(v=v_m\) in this representation.
Since \(mM\to\infty\) and the branch threshold tends to infinity,
\(M\widetilde S_{1,M,m}(V_+,V_-)\) converges pointwise to
\(g_2\{(\sqrt{v_*}G+U)^2/2-1\}\).
The absolute scaled score is bounded by \(C(1+G^2+U^2)\) for bounded \(v\),
on both the clipped polynomial and the tail branch. Dominated convergence
gives limiting mean \(g_2(v_*-1)/2\) and bounded second moments.
Taking \(v=1\) gives \(Md_m\to0\). Applying the same limit at the
training variance \(v\to_p1+\gamma^2/\sigma^2\), Jensen's inequality
and conditional Chebyshev for the independent \(Mh_m(Z_i)\) give
\[
 M\,\overline{\hat\psi^{A,GH}_{2}}
 =\sqrt2\,\sigma M\{\overline{h_m(Z)}-d_m\}
 \ \xrightarrow{p}\ \frac{g_2\gamma^2}{\sqrt2\,\sigma}>0 .
\]
The reduced radius is zero and the full radius tends to \(r\). Adding twice
the full radius times this average correction to the \(O_p(1)\) EACV
difference sends the full-minus-reduced average score to \(+\infty\)
in probability at every fixed \(r>0\).

The same second-moment bound and conditional independence give
\(\operatorname{Var}(\overline{\hat\psi^{A,GH}_{2}}\mid\mathcal D_t)
=O_p((mM^2)^{-1})=O_p(m^{-1/2})\). Thus the validation average concentrates
even as its bias grows. Omitting zero-signal calibration adds the deterministic
quantity \(\sqrt2\,\sigma d_m\) to that average, preserving its variance.
Since \(Md_m\to0\), the uncalibrated integral over the auxiliary normal has
the same positive scaled limit and the same fixed-radius selection behavior.

For RT, condition on training and all validation covariates, including
\(X_3\). The bias and variance bounds in Section~\ref{supp:nested_rt_fixed}
bound the absolute bias of \(\overline{P_m(W)}\) for
\(\overline{|\theta|}\) by \(t_m\overline{\theta^2}/\pi+4/(\pi T_m)\)
and its conditional variance by \(O(m^{-1/2})\).
Given training, the full fit's center errors are independent \(N(0,s^2)\),
so \(\overline{\theta^2}=O_p(1)\) and
\(\overline{|\theta|}\to_p\sqrt{2/\pi}\,|\gamma|\).
The cutoffs satisfy \(t_m\to0\) and \(T_m\to\infty\).
Thus \(\overline{P_m(W)}\) has the same limit as \(\overline{|\theta|}\).
The full-minus-reduced average RT score and fitted risk difference both
converge to \(r^2-1+2ra_\gamma\), which has a fixed nonzero sign for
\(r\ne r_\gamma\).
\end{proof}

\subsection{Power-Plant Case Study Details}
\label{subsec:supp_ccpp_details}

The UCI CCPP data contain \(9568\) complete observations. Table~\ref{tab:ccpp_data_summary}
summarizes the four predictors and their marginal association with power output.
Temperature and exhaust vacuum have the strongest linear relationships with
\(\mathrm{PE}\), while ambient pressure and relative humidity add weaker signal.
An ordinary least-squares fit using all four predictors has full-sample
\(R^2=0.929\) and mean squared error \(20.77\). These summaries motivate
including linear models in the candidate set.

\begin{table}[htbp]
\centering
\caption{Descriptive statistics for the CCPP covariates. The last column is the
sample correlation with \(\mathrm{PE}\), the net hourly electrical energy
output.}
\label{tab:ccpp_data_summary}
\begin{tabular}{llrrrrr}
\toprule
Variable & Description & Mean & SD & Min & Max & Corr. with \(\mathrm{PE}\) \\
\midrule
\(\mathrm{AT}\) & Ambient temperature & 19.65 & 7.45 & 1.81 & 37.11 & -0.948 \\
\(\mathrm{V}\) & Exhaust vacuum & 54.31 & 12.71 & 25.36 & 81.56 & -0.870 \\
\(\mathrm{AP}\) & Ambient pressure & 1013.26 & 5.94 & 992.89 & 1033.30 & 0.518 \\
\(\mathrm{RH}\) & Relative humidity & 73.31 & 14.60 & 25.56 & 100.16 & 0.390 \\
\bottomrule
\end{tabular}
\end{table}

\subsubsection{Candidate procedures}

The candidate family \(\mathcal M\), listed in tie-breaking order, consists
of ordinary least squares, ridge regression with internal five-fold
cross-validation over \(n_{\mathrm{tr}}\)
times a log-spaced grid from \(10^{-6}\) to \(10^2\), lasso with internal
five-fold cross-validation, distance-weighted \(k\)-nearest neighbors with
\(\lceil\sqrt{n_{\mathrm{tr}}}\rceil\) neighbors clipped to \([25,150]\),
random forests with \(300\) trees and sample-size-scaled leaf sizes, and
histogram gradient boosting with early stopping and a \(300\)-iteration cap.
All preprocessing and internal tuning use only the current inner training set.

\subsubsection{SRCV and Stochastic Test Loss}
\label{supp:ccpp_srcv_results}

In each SRCV outer replication, \(20\%\) of the observations are held out as a
fixed test set and the remaining \(80\%\) form the model-selection pool. The
pool is split \(15\) times, with \(75\%\) used for training and \(25\%\) for
validation. These proportions correspond to \(60\%\), \(20\%\), and \(20\%\)
of the complete data set. The full run has \(25\) outer replications and radius
grid
\[
\begin{aligned}
\mathcal R_{\mathrm{ccpp}}=\{&
0,0.025,0.05,0.075,0.1,0.125,0.15,0.17,0.18,0.19,\\
&0.195,0.2,0.205,0.21,0.22,0.24,0.27,0.32,0.4,0.5
\}.
\end{aligned}
\]
The base seed is \(20260521\), and the reported run is
\texttt{run\_20260522\_004859}. The same outer splits, inner splits, and
model-fitting seeds are reused across radii, so comparisons across \(r\) are
paired.

All continuous covariates are standardized within each inner training split, and
the same affine transformation is applied to the corresponding validation and
test observations. Perturbation radii are measured on this standardized scale.
For radius \(r\), SRCV draws independent perturbations from the product uniform
law on \([-r,r]^4\); the stochastic robust test score uses the same perturbation
law on the outer test set.

The validation criterion is either ordinary clean CV or SRCV with one stochastic
perturbation draw per validation observation. The stochastic robust test score
also uses one perturbation draw per test observation. Perturbations are held
common across candidate procedures within a split. After the \(15\) inner
replications, the outer clean-CV and SRCV choices are obtained by majority vote,
with the corresponding average validation score as the tie-breaker. For outer
replication \(a\), let \(\bar R^{\mathrm{test}}_{a,m}(r)\) be the stochastic
robust test score of candidate \(m\), averaged over its split-trained models.
The radius-specific held-out best candidate and matched regret are
\[
m_a^\star(r)
\in
\arg\min_{m\in\mathcal M}\bar R^{\mathrm{test}}_{a,m}(r),
\qquad
\operatorname{Regret}^{s}_a(r)
=
\bar R^{\mathrm{test}}_{a,\widehat m^s_a(r)}(r)
-
\bar R^{\mathrm{test}}_{a,m_a^\star(r)}(r),
\]
for \(s\in\{\mathrm{clean},\mathrm{SRCV}\}\), where \(\widehat m^s_a(r)\) is
the candidate selected by criterion \(s\) at radius \(r\). Exact benchmark
ties use the listed candidate order. For a radius mismatch, compare
\(\widehat m^s_a(r_{\mathrm{val}})\) with \(m_a^\star(r_{\mathrm{eval}})\),
using test scores at \(r_{\mathrm{eval}}\).

Within the transition band, SRCV selects KNN in \(72\%\) of the outer
replications at \(r=0.22\) and \(96\%\) at \(r=0.24\); it selects KNN in every
replication for \(r\ge0.27\). Its mean regret is zero for \(r\ge0.32\), whereas
the clean-CV regret rises from \(1.50\) at \(r=0.32\) to \(4.71\) at \(r=0.5\).

The SRCV radius-mismatch summaries used in the main text were produced by the
post-processing script
\texttt{scripts/make\_ccpp\_radius\_mismatch\_analysis.py}. The script uses the
same run directory \texttt{run\_20260522\_004859}, takes the full
\(\mathcal R_{\mathrm{ccpp}}\) grid as validation radii, and evaluates on
\(\{0,0.025,0.10,0.15,0.19,0.20,0.21,0.24,0.32,0.40,0.50\}\). It writes the
derived outer-level table, aggregated regret and held-out-best match summaries,
selection-frequency table, adjacent-radius stability table, validation-score
summary, and reproducibility report under
\texttt{radius\_mismatch\_posthoc}. Before recombining radii, the script checks
that all radii have the same \(25\) outer replications and that clean-CV scores
are radius-invariant up to numerical tolerance; in the reported run, the maximum
clean-CV span across radii is \(5.9\times10^{-14}\).

\begin{figure}[htbp]
\centering
\includegraphics[width=\textwidth]{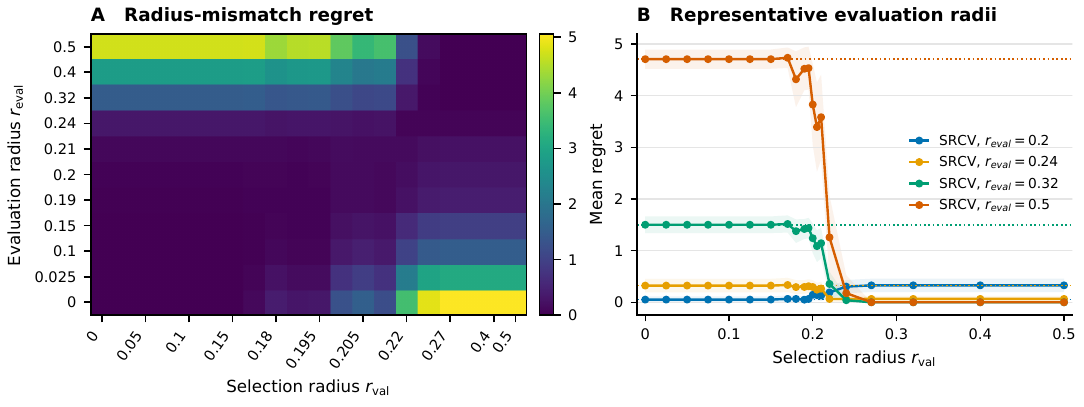}
\caption{SRCV excess test loss under radius mismatch. The heatmap varies
the selection and evaluation radii. The curves show representative evaluation
radii with \(1.96\) split standard errors and clean-CV reference levels.}
\label{fig:supp_ccpp_srcv_excess}
\end{figure}

The SRCV mismatch pattern in Figure~\ref{fig:supp_ccpp_srcv_excess} is asymmetric. At \(r_{\mathrm{eval}}=0.10\), using
\(r_{\mathrm{val}}=0.24\) gives mean regret \(1.44\), whereas
\(r_{\mathrm{val}}\le0.15\) has zero regret. At
\(r_{\mathrm{eval}}=0.24\), validation radii from \(0.22\) to \(0.50\) give
mean regret between \(0.063\) and \(0.065\), with Monte Carlo standard errors
about \(0.030\); using \(r_{\mathrm{val}}\le0.15\) instead has mean regret
\(0.323\) (MCSE \(0.067\)). For \(r_{\mathrm{eval}}\ge0.32\), every
\(r_{\mathrm{val}}\ge0.27\) selects KNN in all outer replications and has zero
benchmark regret. Clean CV always selects histogram gradient boosting, with
mean regrets \(1.50\), \(2.83\), and \(4.71\) at evaluation radii
\(0.32\), \(0.40\), and \(0.50\), respectively.

\subsubsection{Adversarial Selection under the Working Benchmark}
\label{supp:ccpp_working_results}

The AACV run uses the same outer test proportion, model-selection pool, and
inner training-validation proportion. It has \(30\) outer replications, three
inner splits per outer replication, and the radius grid
\[
\begin{aligned}
\mathcal R_{\mathrm{ccpp}}^A=\{&
0,0.0025,0.005,0.0075,0.0085,0.01,0.02,0.04,0.05,0.055,\\
&0.06,0.065,0.07,0.075,0.08,0.10,0.15,0.22,0.30,0.40,0.50,\\
&0.60,0.68,0.70,0.705,0.71,0.715,0.72,0.725,0.73,0.74,\\
&0.75,0.76,0.78,0.82,0.86,0.90\}.
\end{aligned}
\]
The base seed is \(20260521\). The reported output directory is
\texttt{aacv\_full\_r37\_o30\_i3}; its manifest records scientific schema
version \(3\) and code commit \texttt{e6359d5}.

AACV evaluates a deterministic, radius-specific attack set on the standardized
features. At \(r=0\) the set contains only the origin. For \(r>0\), it contains
the origin and the 16 corners \(rs\), \(s\in\{-1,+1\}^4\). Validation and
held-out evaluation use the same set and enumerate it exactly. The construction
is grid independent, but it does not optimize over the continuous cube
\([-r,r]^4\).

The Gaussian correction requires a working reference and scale. Before the AACV
run, histogram gradient boosting was frozen as the reference learner using the
\(375\) radius-zero clean-validation splits from the SRCV analysis. Its mean
clean MSE was \(12.414\), compared with \(15.532\) for the runner-up random
forest, and it won all \(375\) splits. The same CCPP data are used in this
preselection and in AACV, so the choice is not independent external validation
and does not identify the conditional mean.

Within each AACV inner training sample, the reference learner is fitted by
five-fold cross-fitting with fold-specific preprocessing. If
\(\widehat\xi_i=Y_i-\widehat f_{\mathrm{ref}}^{(-v(i))}(X_i)\) is the
out-of-fold residual, the primary scale is
\[
\widehat\sigma^2
=
\frac{1}{n_{\mathrm{tr}}-1}
\sum_{i=1}^{n_{\mathrm{tr}}}
(\widehat\xi_i-\bar{\widehat\xi})^2.
\]
Neither validation nor outer-test responses enter this calculation. A
predeclared floor of \(10^{-8}\) times the training-response variance is
available for numerical stability; it was not used in any of the \(90\) inner
splits. Every candidate within a split uses the same \(\widehat\sigma\). The
primary Gaussian--Hermite correction has \(J=2\),
\(B=6\widehat\sigma\), and no clipping.

For each candidate and observation, the prediction minimum and maximum are
computed over the finite attack set, then converted to the center and radius
used by the AACV score. Inner selections are aggregated by majority vote, with
mean AACV score as the tie-breaker. The held-out best candidate minimizes the
corresponding average AACV score on the fixed outer test set. Exact ties use the
candidate order above. This benchmark uses the declared plug-in criterion and
is not an oracle for the unknown physical error law.

For outer replication \(a\), let \(\bar C^{A,\mathrm{test}}_{a,m}(r)\) be the
held-out AACV score of candidate \(m\), averaged over its split-trained models.
If \(\widehat m^s_a(r_{\mathrm{val}})\) is the candidate selected by
\(s\in\{\mathrm{clean},\mathrm{DACV},\mathrm{EACV},\mathrm{AACV}\}\), define its \emph{score excess} at
evaluation radius \(r_{\mathrm{eval}}\) as
\[
\operatorname{Excess}^s_a(r_{\mathrm{val}},r_{\mathrm{eval}})
=
\bar C^{A,\mathrm{test}}_{a,\widehat m^s_a(r_{\mathrm{val}})}(r_{\mathrm{eval}})
-
\min_{m\in\mathcal M}\bar C^{A,\mathrm{test}}_{a,m}(r_{\mathrm{eval}}).
\]
Matched-radius results set \(r_{\mathrm{val}}=r_{\mathrm{eval}}\). Score excess
measures the difference under the declared working criterion, not the unknown
latent-regression adversarial robust loss.

The predeclared sensitivity analysis changes one nuisance component at a time.
Reference-learner variants use each of the five alternative candidates with
its own cross-fitted residual scale. Two additional variants replace the
primary scale by a multivariate difference estimator or a local
residual-variance estimator. The Gaussian--Hermite variants use
\(J\in\{1,3\}\) with \(B=6\widehat\sigma\), or \(J=2\) with
\(B\in\{4\widehat\sigma,8\widehat\sigma\}\). Candidate fits and attack-set
extrema are held fixed across these comparisons.

\paragraph*{Diagnostics and sensitivity.}

\begin{figure}[htbp]
\centering
\includegraphics[width=\textwidth]{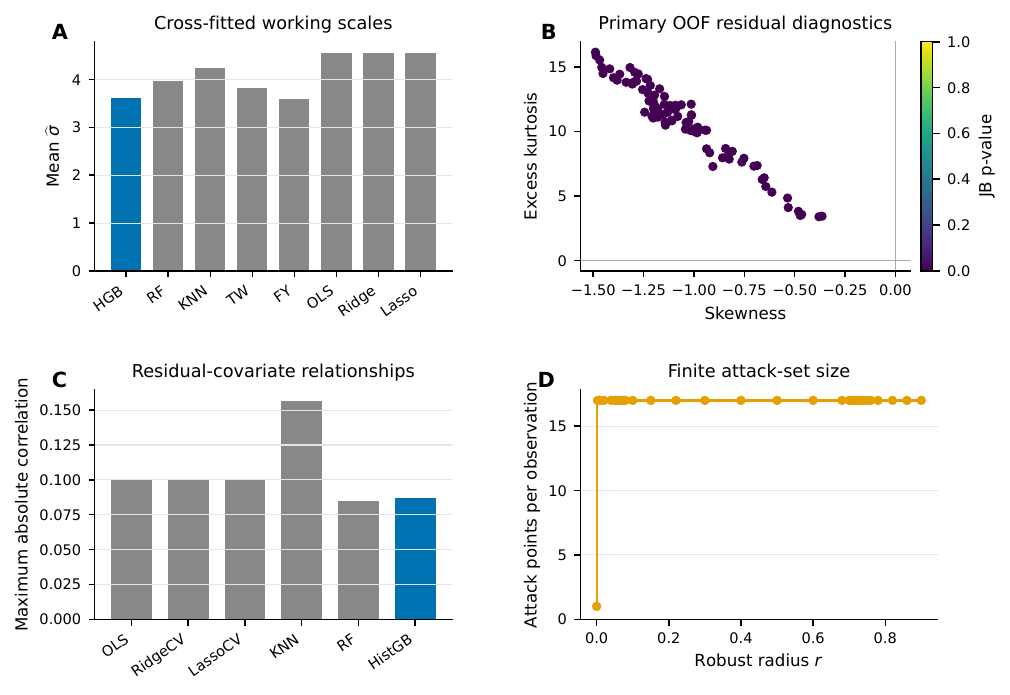}
\caption{AACV working-model diagnostics. Panel A compares cross-fitted scale
estimates. Panel B shows the skewness and excess kurtosis of the primary
out-of-fold residuals, colored by the Jarque--Bera \(p\)-value. Panel C
summarizes residual-covariate correlations, and Panel D verifies one attack
point at \(r=0\) and 17 at each positive radius.}
\label{fig:supp_ccpp_aacv_diagnostics}
\end{figure}

The mean primary scale across the \(90\) inner splits is \(3.608\), and the
variance floor is never active. The residual mean averages \(0.006\), but the
Gaussian shape diagnostics are unfavorable: mean skewness is \(-1.054\), mean
excess kurtosis is \(10.776\), and the Jarque--Bera test rejects at the
\(5\%\) level in every split. Across covariates, the largest absolute Pearson or Spearman correlation
is \(0.059\) for the primary residuals and \(0.087\) for their squares. Figure~\ref{fig:supp_ccpp_aacv_diagnostics} records these diagnostics
and verifies the finite attack-set size.

\begin{figure}[htbp]
\centering
\includegraphics[width=\textwidth]{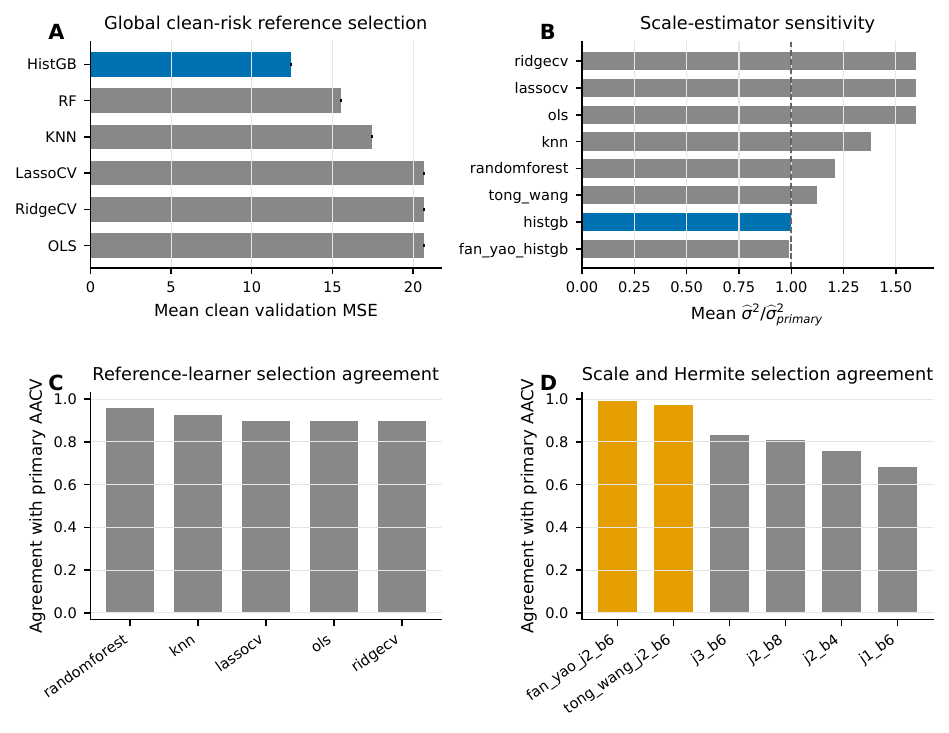}
\caption{Predeclared AACV sensitivity analyses. Panel A shows the clean-loss
comparison used to freeze the working reference. Panel B compares scale
estimates with the primary residual variance. Panels C and D report mean
selected-model agreement with primary AACV for the reference, scale, and
Gaussian--Hermite variants.}
\label{fig:supp_ccpp_aacv_sensitivity}
\end{figure}

Selection is relatively stable to the reference learner and scale estimator,
but less stable to the Gaussian--Hermite tuning. Averaged over the \(37\)
radii, selected-model agreement with primary AACV ranges from \(0.897\) to
\(0.959\) for the alternative references and equals \(0.974\) and \(0.993\)
for the two scale variants. Across the four Hermite variants, agreement ranges
from \(0.682\) to \(0.833\). Figure~\ref{fig:supp_ccpp_aacv_sensitivity} shows
the complete comparison. Together with the residual diagnostics, this supports
treating the AACV analysis as a sensitivity study under a declared working law.

\paragraph*{Held-out working scores and radius mismatch.}

For the three adversarial selectors we also evaluate all \(37\times37\) pairs
of selection and evaluation radii using the same held-out working AACV score.

Under the common AACV working benchmark, DACV, EACV and AACV matched the
held-out best in 934, 644 and 953 of the 1,110 grid cells, respectively.
The corresponding mean score excesses were \(0.132\), \(0.912\) and \(0.108\)
MW\({}^2\). At \(r=0.22\), all three methods chose KNN and matched this
benchmark in all 30 splits.

\begin{figure}[htbp]
\centering
\includegraphics[width=\textwidth]{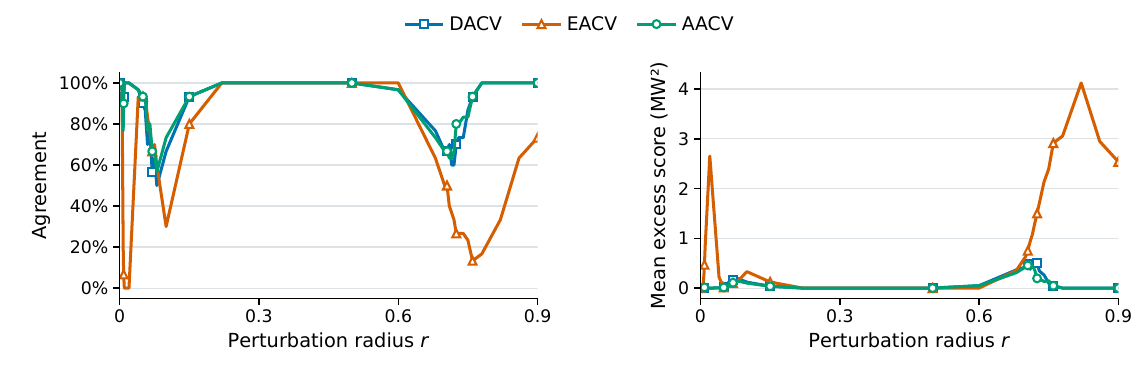}
\caption{Adversarial selections evaluated against the common held-out AACV
working benchmark. The panels show agreement with its minimum and mean score
excess for the three selectors at matched radii.}
\label{fig:supp_ccpp_heldout_excess}
\end{figure}

\begin{figure}[htbp]
\centering
\includegraphics[width=\textwidth]{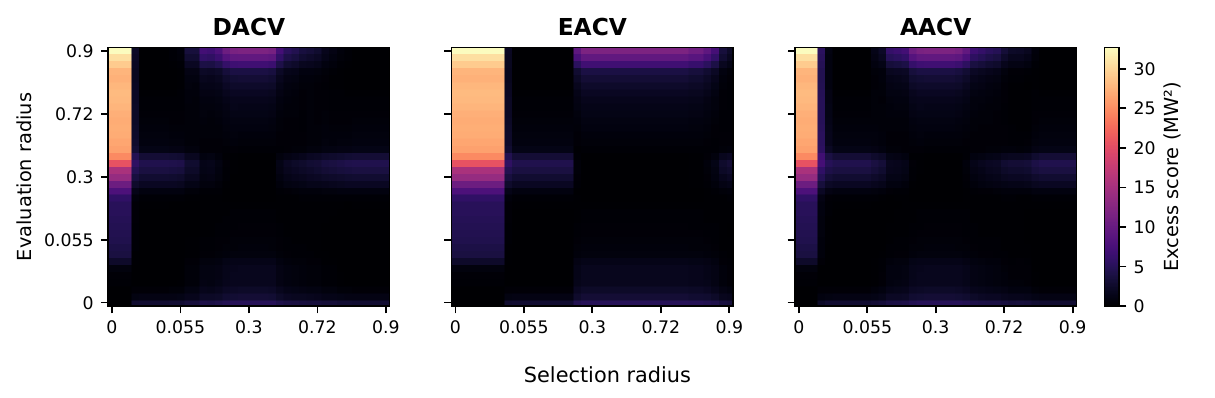}
\caption{Mean excess in the common held-out AACV working score as the
selection and evaluation radii vary. Each panel uses the choices of the
indicated adversarial selector.}
\label{fig:supp_ccpp_mismatch_excess}
\end{figure}

The AACV mismatch pattern in Figure~\ref{fig:supp_ccpp_mismatch_excess} is
nonmonotone because random forests lead under the working score in both an
early and a late regime. At evaluation radii \(0.15\) and \(0.60\), AACV
choices at selection radii from \(0.22\) to \(0.50\) have nearly zero or zero mean
working-score excess.

\subsubsection{Paired Certification on the Outer Holdout}
\label{supp:ccpp_pair_certification}

For each ordered pair \(k,j\), test record and radius, compute the two
upper-bound statistics in \eqref{eacv:eq:sandwichstat} and
\eqref{eacv:eq:structstat} for each of the three trained fits. Average each
statistic over fits within the same record. Linearity preserves both bounds
for the difference of the candidates' mean latent risks, conditional on the
development data and splits. Let \(\bar Z_l,s_l\) be the sample mean and
standard deviation of the resulting \(n_{\rm test}=1914\) record-level values.
With \(K=6\), use
\[
 U_l=\bar Z_l+\Phi^{-1}\!\left(1-\frac{0.05}{2K(K-1)}\right)
                   \frac{s_l}{\sqrt{n_{\rm test}}},\qquad
 U_{kj}=\min_{l=1,2}U_l .
\]
A zero sample variance disables that component bound by setting it to positive infinity.
The normal critical value is \(3.144\). This Bonferroni family covers both
bounds for all 30 ordered pairs within one split at one radius. The
asymptotic calibration assumes independent test records from a common law
and finite, positive comparison variances. For hourly power-plant records,
this is a working sampling assumption. Coverage applies separately to each
split and radius. At \(r=0\), the two statistics reduce to the same paired
squared-loss difference. Neither statistic requires the AACV error law,
reference learner or working noise scale.

\begin{table}[htbp]
\centering
\caption{Direct held-out comparisons when selectors chose different candidates.
Each row covers 30 splits and 37 radii. A direction is supported when the
corresponding paired upper limit is strictly negative.}
\label{tab:ccpp_disagreements}
\begin{tabular}{lrrrr}
\toprule
Selectors (first, second) & Disagree & First better & Second better & Unresolved\\
\midrule
DACV, EACV & 535 & 0 & 0 & 535\\
DACV, AACV & 73 & 0 & 0 & 73\\
EACV, AACV & 476 & 0 & 0 & 476\\
\bottomrule
\end{tabular}
\end{table}

Of the \(6\times30\times37=6{,}660\) candidate assessments, 2,245 were
certified nonoptimal. At least one candidate could be excluded in 697 of
the 1,110 split--radius cells. The limits left all direct comparisons between
disagreeing selectors unresolved (Table~\ref{tab:ccpp_disagreements}).

At \(r=0.22\) the paired limits left the selected KNN fit unresolved in
all 30 splits.

\FloatBarrier
\printbibliography[filter=supplementonly,title={Supplementary References},label=supp:references]
\end{document}